\documentclass[11pt]{article}
\usepackage{array,amsmath,amssymb,amsthm,mathtools}
\usepackage{graphicx}
\usepackage{tikz}
\usetikzlibrary{arrows.meta,positioning,shapes.geometric}
\usepackage[margin=1in]{geometry}
\usepackage{microtype}
\usepackage[hidelinks]{hyperref}
\hypersetup{
 pdftitle={Bare Oscillator Cutoffs, Clustering and Thermodynamic Limits in the Holstein Model},
 pdfauthor={Davis Rens}
}
\definecolor{safeBlue}{HTML}{0072B2}
\definecolor{safeOrange}{HTML}{D55E00}
\definecolor{safeGreen}{HTML}{009E73}
\definecolor{safeGray}{HTML}{5B6573}
\newtheorem{theorem}{Theorem}
\newtheorem{proposition}[theorem]{Proposition}
\newtheorem{lemma}[theorem]{Lemma}

\theoremstyle{remark}
\newtheorem{remark}[theorem]{Remark}
\theoremstyle{plain}
\makeatletter
\newcommand{\HolsteinAppendixLabel}[1]{%
  \ifnum#1>26
    \HolsteinAppendixLabel{\number\numexpr(#1-1)/26\relax}%
    \@Alph{\numexpr#1-26*((#1-1)/26)\relax}%
  \else
    \@Alph{#1}%
  \fi}
\makeatother
\newcommand{\Tr}{\operatorname{Tr}}
\newcommand{\norm}[1]{\lVert #1\rVert}
\newcommand{\abs}[1]{\lvert #1\rvert}
\newcommand{\ee}{\mathrm e}
\title{Bare Oscillator Cutoffs, Clustering and Thermodynamic Limits in the Holstein Model}
\author{Davis Rens\thanks{Email: \href{mailto:davisrens@gmail.com}{davisrens@gmail.com}.}\\
Independent researcher, Berkeley, California, United States\\
\href{https://orcid.org/0000-0001-5839-5197}{ORCID: 0000-0001-5839-5197}}
\date{}
\begin{document}
\maketitle
\begin{abstract}
We study what a finite bare oscillator basis does to local thermal predictions in the spinful Holstein model. At each site we retain number states only through $N$ before exponentiating the Hamiltonian, and compare this Gibbs state with the full-Fock state. Under theorem-specific hopping conditions, we prove volume-uniform local cutoff estimates, cutoff-uniform exponential clustering, and thermodynamic-limit statements for bounded even observables. For nonzero coupling, every real hopping has a volume-uniform lower bound on the worst local cutoff error at scale $F_N=N^{-1/8}\ee^{-\beta\omega N+h\sqrt N}$, where $h=2|g/\omega|\sinh(\beta\omega)$. Explicit hopping and graph-degree regions yield matching volume-uniform upper bounds. On each fixed finite simple graph, at arbitrary hopping, the same power has an exact positive leading cavity coefficient; this fixed-graph asymptotic is not uniform in graph size. Separate results treat centered and weakly biased onsite products and compare a cutoff imposed after the full-Fock Lang--Firsov transformation.
\end{abstract}

\section{Introduction}
\subsection{Why control a local phonon cutoff?}
This paper asks how much a local thermal prediction can change when every phonon site is restricted to number states through $N$. A small discarded weight at one site does not by itself bound the change in a local expectation uniformly in volume. We prove volume-uniform comparisons and identify a sharp cutoff scale under the stated hopping hypotheses. Clustering and thermodynamic limits have their own hypotheses.

The Holstein model assigns an unbounded oscillator to every lattice site. The electron--oscillator coupling is $g$, the oscillator frequency is $\omega>0$, and the electron hopping amplitude is $t$. Numerical calculations often replace each local oscillator by a finite set of number states: this is the standard finite local space used in exact diagonalization and in many density-matrix renormalization calculations. Some quantum Monte Carlo formulations handle phonons in a different representation, so their approximation is not necessarily a number-basis cutoff. Whenever a finite local oscillator space is used, however, the same practical question arises: how much can the omitted states change a thermal prediction?

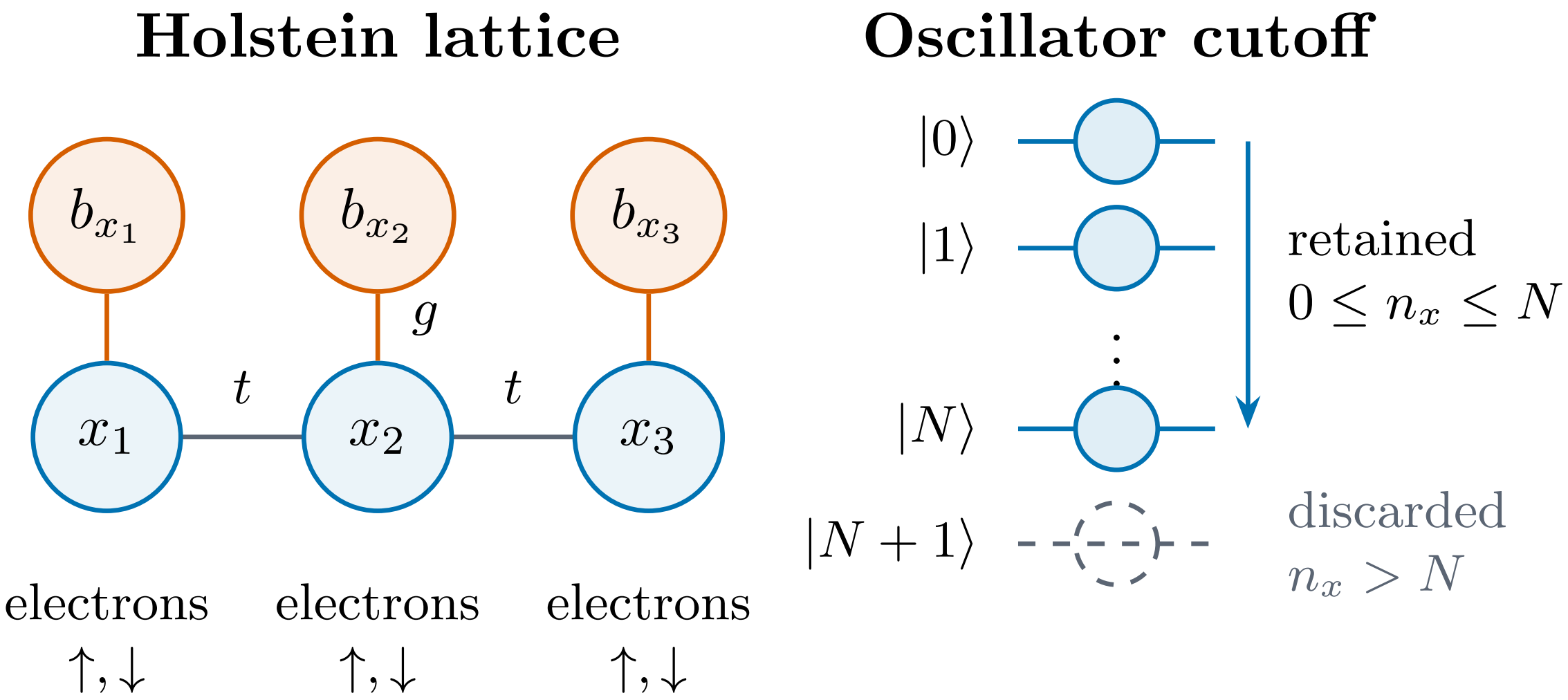
\begin{figure}[tbp]
\centering
\resizebox{0.94\linewidth}{!}{\begin{tikzpicture}[
  font=\small,
  site/.style={circle,draw=safeBlue,fill=safeBlue!8,thick,minimum size=9mm},
  oscillator/.style={circle,draw=safeOrange,fill=safeOrange!10,thick,minimum size=8mm},
  lattice/.style={safeGray,thick},
  retained/.style={circle,draw=safeBlue,fill=safeBlue!12,thick,minimum size=5mm},
  discarded/.style={circle,draw=safeGray,dashed,thick,minimum size=5mm},
  arrow/.style={-{Stealth[length=2mm]},thick}
]
  \node[font=\bfseries] at (1.65,2.45) {Holstein lattice};
  \draw[lattice] (0,0) -- (1.65,0) -- (3.3,0);
  \node[site] (x1) at (0,0) {$x_1$};
  \node[site] (x2) at (1.65,0) {$x_2$};
  \node[site] (x3) at (3.3,0) {$x_3$};
  \node[oscillator] (o1) at (0,1.35) {$b_{x_1}$};
  \node[oscillator] (o2) at (1.65,1.35) {$b_{x_2}$};
  \node[oscillator] (o3) at (3.3,1.35) {$b_{x_3}$};
  \draw[safeOrange,thick] (o1.south) -- (x1.north);
  \draw[safeOrange,thick] (o2.south) -- (x2.north);
  \draw[safeOrange,thick] (o3.south) -- (x3.north);
  \node[below=3pt,align=center,font=\footnotesize] at (0,-0.65) {electrons\\$\uparrow,\downarrow$};
  \node[below=3pt,align=center,font=\footnotesize] at (1.65,-0.65) {electrons\\$\uparrow,\downarrow$};
  \node[below=3pt,align=center,font=\footnotesize] at (3.3,-0.65) {electrons\\$\uparrow,\downarrow$};
  \node[above=2pt,font=\footnotesize] at (0.825,0) {$t$};
  \node[above=2pt,font=\footnotesize] at (2.475,0) {$t$};
  \node[right=2pt,font=\footnotesize] at (1.65,0.72) {$g$};
  \node[font=\bfseries] at (6.15,2.45) {Oscillator cutoff};
  \draw[safeBlue,thick] (5.55,1.8) -- (6.75,1.8);
  \draw[safeBlue,thick] (5.55,1.15) -- (6.75,1.15);
  \draw[safeBlue,thick] (5.55,0.05) -- (6.75,0.05);
  \draw[safeGray,dashed,thick] (5.55,-0.65) -- (6.75,-0.65);
  \node[retained] at (6.15,1.8) {};
  \node[retained] at (6.15,1.15) {};
  \node at (6.15,0.57) {$\vdots$};
  \node[retained] at (6.15,0.05) {};
  \node[discarded] at (6.15,-0.65) {};
  \node[left=3pt,font=\footnotesize] at (5.55,1.8) {$|0\rangle$};
  \node[left=3pt,font=\footnotesize] at (5.55,1.15) {$|1\rangle$};
  \node[left=3pt,font=\footnotesize] at (5.55,0.05) {$|N\rangle$};
  \node[left=3pt,font=\footnotesize] at (5.55,-0.65) {$|N+1\rangle$};
  \draw[arrow,safeBlue] (6.95,1.8) -- (6.95,0.05);
  \node[right=3pt,align=left,font=\footnotesize] at (6.95,1.0) {retained\\$0\le n_x\le N$};
  \node[right=3pt,align=left,font=\footnotesize,text=safeGray] at (6.95,-0.65) {discarded\\$n_x>N$};
\end{tikzpicture}}
\caption{Schematic of the physical setup and bare cutoff (conceptual illustration, not data or measurement): lattice sites carry spin-up and spin-down electrons together with one local oscillator each; the right panel shows the retained number states and discarded tail. The picture is based on the Hamiltonian and bare projection in Eqs.~\eqref{eq:holstein-hamiltonian} and~\eqref{eq:bare-cutoff}.}
\label{fig:cutoff-schematic}
\end{figure}

The comparison is between the full Gibbs state and the state obtained by compressing the bare Hamiltonian to $n_x\le N$ at every site and only then exponentiating. Here $n_x$ is the oscillator number operator at site $x$. Compressing the bare Hamiltonian before exponentiation differs both from projecting an already exponentiated heat kernel and from imposing the cutoff after a full-Fock Lang--Firsov displacement. Figure~\ref{fig:cutoff-schematic} illustrates the lattice coupling and number-state truncation; the statements below give the precise states, observables, and hypotheses.

The earlier Holstein results cited below concern correlation bounds for the untruncated oscillator Hamiltonian; they do not compare a bare number cutoff with the full Gibbs state. Our results keep that distinction explicit. They show both what can be certified uniformly in volume in stated hopping regions and what lower-bound obstruction remains at arbitrary hopping.

\subsection{Results in plain language}
\begin{figure}[htb]
\centering
\includegraphics[width=0.90\linewidth,height=0.50\textheight,keepaspectratio]{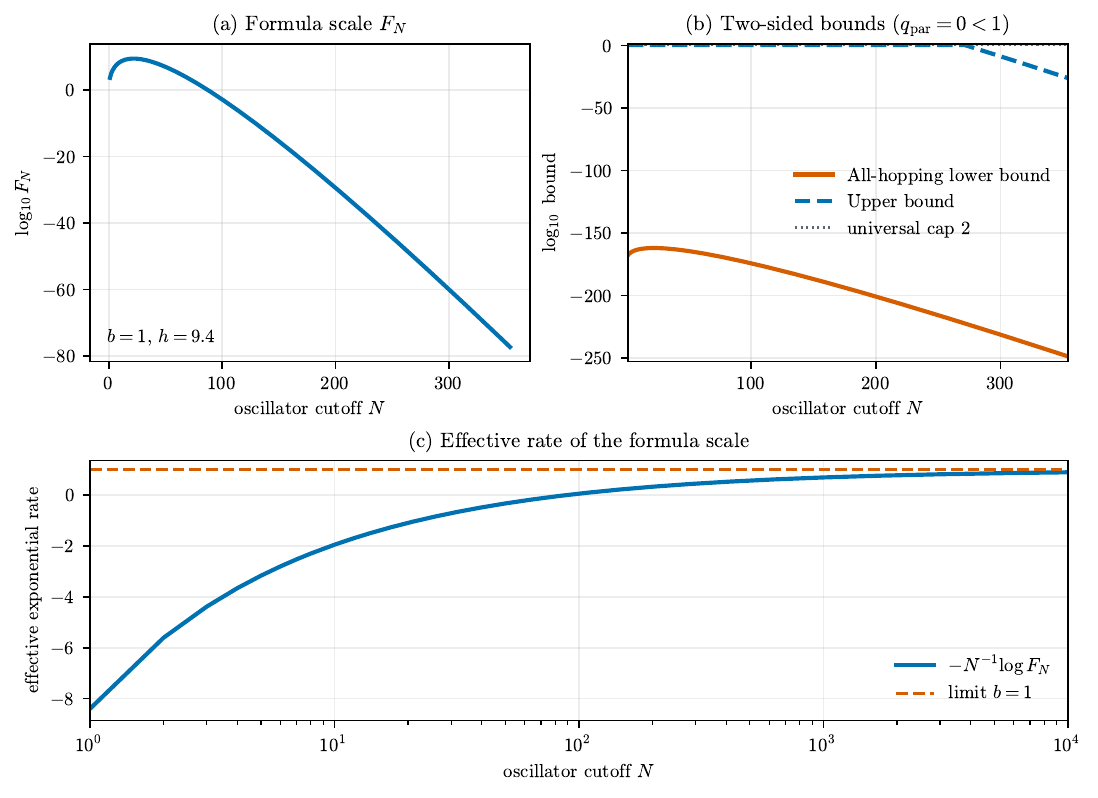}
\caption{Formula-derived cutoff scale, theorem bounds, and rate for $\beta=1$, $\omega=1$, $g=4$, $t=0$, degree $\Delta=4$, and one-site support. Panel (a) plots $F_N$ from Eq.~\eqref{eq:cutoff-scale}; panel (b) plots the theorem bounds from Theorems~\ref{thm:all-hopping} and~\ref{thm:sqrt-correction}; panel (c) plots the exact effective rate $-N^{-1}\log F_N$ and its limit $\beta\omega$. Data source: Eq.~\eqref{eq:cutoff-scale} and the formulas in those theorems. This is a formula/bound illustration, not a certificate or measurement; the plotted bound curves are proved theorem bounds, not measured errors or predictions.}
\label{fig:error-scale}
\end{figure}

Let $\beta>0$ be the inverse temperature. For $g\ne0$ and $N\ge1$, the sharp estimates use the scale
\begin{equation}\label{eq:cutoff-scale}
 F_N=N^{-1/8}\exp\{-\beta\omega N+h\sqrt N\},
 \qquad h=2|g/\omega|\sinh(\beta\omega).
\end{equation}
Figure~\ref{fig:error-scale} shows the formula, theorem bounds and effective rate for one choice of parameters; the curves are not simulations. For nonzero coupling and any real hopping, Theorem~\ref{thm:all-hopping} gives a lower bound at this scale, uniform over the allowed tori, on the supremum of the cutoff error over even observables of norm at most one on a fixed nonempty support. Theorems~\ref{thm:sqrt-correction} and~\ref{thm:two-copy-window} prove matching-scale upper bounds in their respective sufficient hopping regions. At any real hopping, Theorem~\ref{thm:fg-asymptotic} gives the exact leading coefficient for this local supremum on each fixed finite simple graph, without uniformity in graph size. Table~\ref{tab:results-map} summarizes the results and points to their proofs.

\begin{table}[tbp]
\centering\small
\setlength{\tabcolsep}{3pt}
\renewcommand{\arraystretch}{1.12}
\begin{tabular}{|>{\raggedright\arraybackslash}p{0.18\linewidth}|>{\raggedright\arraybackslash}p{0.44\linewidth}|>{\raggedright\arraybackslash}p{0.32\linewidth}|}
\hline
\textbf{Result} & \textbf{Scope} & \textbf{Where proved} \\
\hline
Local cutoff comparison & Fixed support; bounded even observables; volume-uniform bounds in theorem-specific small-hopping regions; the Lang--Firsov-frame comparison is separate. & Appendices~\ref{sec:machinery}, \ref{sec:local-modulus-proof}, and \ref{sec:exp-modulus-proof}; Lang--Firsov statement in Section~\ref{sec:main-results} and proof in Appendix~\ref{sec:machinery}. \\

\hline
Sharp cutoff scale & For nonzero $g$, the lower bound holds for every real hopping; matching upper bounds are proved in explicit sufficient windows. The fixed-graph leading coefficient is not uniform over graph size. & Appendices~\ref{app:all-hopping-proof}, \ref{sec:cmp-proof}, \ref{app:cmp-two-copy-window}, and \ref{app:fg-proof}. \\
\hline
Correlations and limits & Separate small-hopping and symmetry or mean hypotheses apply to the product, clustering, and thermodynamic results. & Appendices~\ref{sec:product-proofs}, \ref{sec:bias-proofs}, \ref{sec:general-clustering-proof}, and \ref{sec:thermodynamic-proofs}. \\
\hline
\end{tabular}
\caption{A map of the main results. The theorem statements contain the full hypotheses and constants; the final column points to complete proofs.}
\label{tab:results-map}
\end{table}

\subsection{Where the hypotheses apply}
The small-hopping statements use several different dimensionless windows. Put $u=\beta|t|$, $b=\beta\omega$, and $\alpha=|g|/\omega$, and let $\Delta$ denote the graph's maximum degree. Theorem~\ref{thm:local} ($u\le\beta t_1$) and the product, weak-bias, and product-clustering results (Theorems~\ref{thm:products}--\ref{thm:clustering}, with their stated $t_3$ or $t_6$ windows) assume $X=2\alpha^2\ge2$. By contrast, the Lang--Firsov comparison (Theorem~\ref{thm:lf}, $u\le\beta t_1$), the general local modulus, general clustering, and thermodynamic-limit results (Theorems~\ref{thm:local-modulus}, \ref{thm:general-clustering}, and~\ref{thm:volume-limit}, $u\le\beta t_*$), and the exponential bare-cutoff estimate (Theorem~\ref{thm:exp-modulus}, $u\le\beta t_9(b,\alpha,\Delta)$) hold for all real $g$. For $g\ne0$, the sharp upper bounds require $q_{\rm par}<1$ (Theorem~\ref{thm:sqrt-correction}), or $Q(u)<1$ for maximum degree at most two / $Q_\Delta<1$ for maximum degree $\Delta\ge3$ (Theorem~\ref{thm:two-copy-window}); the lower bound holds at every real $t$. The formal statements retain the exact definitions.

\begin{figure}[tb]
\centering
\includegraphics[width=0.84\linewidth]{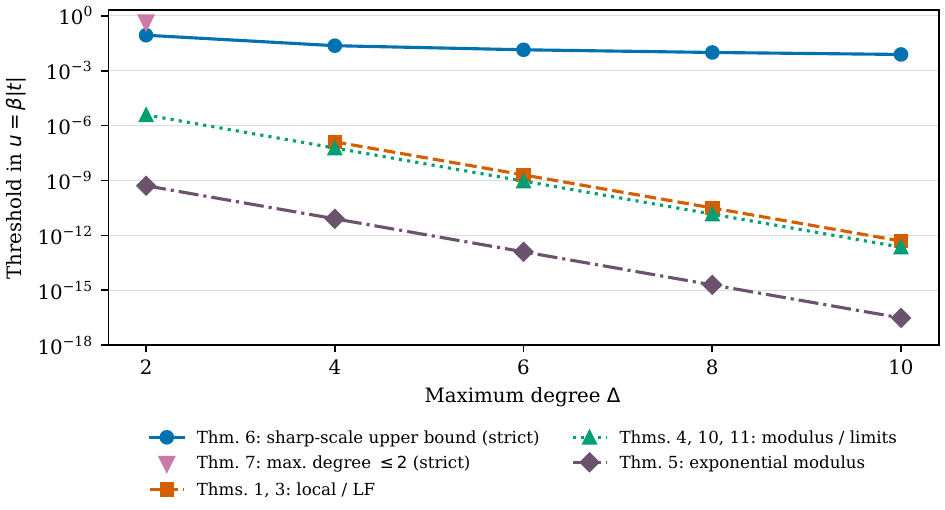}
\caption{Sufficient hopping thresholds at $\beta=\omega=g=1$, with $u=\beta\lvert t\rvert$ and maximum degree $\Delta$ ($\Delta=2d$ on the tori). Segments connect the sampled degrees as guides. Theorems~\ref{thm:local} and~\ref{thm:lf} start at $\Delta=4$ under their standing torus assumption. Theorem~\ref{thm:sqrt-correction} also gives an upper bound on finite simple graphs of maximum degree at most $\Delta$; its lower bound is for the allowed tori. Theorem~\ref{thm:two-copy-window}'s marker applies to finite simple graphs of maximum degree at most two. The $q_{\rm par}=1$ and $Q(u)=1$ endpoints are excluded; the other plotted endpoints are included. Theorem~\ref{thm:two-copy-window}'s $\Delta\ge3$ condition is omitted because its reported first crossings are not certified endpoints. All other theorem hypotheses still apply. Theorems~\ref{thm:bridge}, \ref{thm:all-hopping} and~\ref{thm:fg-asymptotic} have no small-hopping restriction but give different conclusions: a fixed-volume bridge for the transformed cutoff, a volume-uniform bare-cutoff lower bound on the allowed tori and a bare-cutoff asymptotic on each fixed finite simple graph, respectively.}
\label{fig:parameter-regions}
\end{figure}

Figure~\ref{fig:parameter-regions} compares sufficient hopping thresholds at one choice of $\beta,\omega,g$. None of the curves is a phase boundary.

\par\medskip
\subsection{Strategy of proof}
One-site heat-kernel tail estimates, combined with a linked-cluster expansion in the hopping, give volume-uniform cutoff comparisons. Parity and charge flow sharpen the upper bounds in explicit windows. An off-diagonal observable gives the lower bound at every hopping, and cavity partition ratios determine the fixed-graph coefficient. A two-replica expansion gives the clustering estimate; a two-time covariance bound controls changes in volume.

\subsection{Reader's guide}
Section~2 defines the model and bare cutoff and states the first local comparison. Section~3 gives the main theorems and their limitations; each theorem points to its proof. Appendix~\ref{app:bridge-lf} gives the fixed-volume bridge proof. The next appendices collect supplementary results and obstructions; the longer proofs and supporting estimates begin in Appendix~\ref{sec:machinery}.

\subsection{Relation to previous work and scope}
Quantum-contour and Duhamel polymer expansions for small quantum perturbations of classical systems \cite{datta}, abstract polymer cluster expansions \cite{kp}, and weighted polymer correlation bounds \cite{ueltschi} are standard. The bounded-interaction assumptions of \cite{datta} do not directly treat the unbounded oscillator and linear displacement here. Our explicit small-hopping thresholds are sufficient, not optimal.

The nearest numerical context is more specific than a blanket “phonon truncation” claim. Zhang, Jeckelmann, and White build optimized local phonon spaces from reduced density matrices and report finite-system energy comparisons; those are not volume-uniform finite-temperature error bounds for a bare number cutoff \cite{zhang}. Jeckelmann and Fehske's review distinguishes total-occupation exact-diagonalization cutoffs from optimized local DMRG spaces and discusses numerical convergence diagnostics, not a theorem of the type proved here \cite{jeckelmannfehske}. By contrast, Weber, Assaad, and Hohenadler's continuous-time QMC formulation integrates harmonic phonons into a retarded fermionic interaction and avoids a local oscillator-number cutoff \cite{weber}. These are the closest methodological contexts, not an exhaustive literature survey or a priority claim.

For an even number of electrons on a finite graph, \cite{freericks} proves existence of a spin-singlet ground state for a broad class of electron--phonon Hamiltonians; it makes no thermodynamic-limit claim. For its half-filled static binary-nuclei model on hypercubic lattices, \cite{kennedy} proves low-temperature nuclear order in $d\ge2$ and sufficiently high-temperature exponential decay of nuclear correlations. For unbounded-spin systems on $L^2(\mathbb R^d)$ with scalar potentials, \cite{parkyoo} proves high-temperature uniqueness and clustering for bounded local observables; we assert neither a decay rate nor inclusion or exclusion of our model under its hypotheses. For bounded local terms, \cite{kliesch} proves high-temperature exponential clustering with a minimum-boundary prefactor, including a fermionic version, but \mbox{explicitly excludes} bosonic systems. Its norm-dependent estimate degenerates for oscillator cutoffs as the local energy norm grows like $\omega N$; ours is uniform in $N$ for bounded even observables at small hopping.

The earlier Holstein preprints \cite{rensfrequency,rensceiling} treat equal-time onsite electronic pair correlations. At the particle-hole symmetric point (zero chemical potential relative to the half-filled oscillator coupling $q_x=n_{x\uparrow}+n_{x\downarrow}-1$, matching $\mu=0$ in \cite{rensfrequency,rensceiling}), these observables are even and onsite-centered, so our results include their correlations where our hypotheses hold. The cited theorems concern the original, untruncated oscillator Hamiltonian; neither establishes a comparison between oscillator cutoffs. Their detailed parameter regions and observables are distinct from the general even-observable cutoff, clustering, and thermodynamic conclusions proved here.

The model and full-Fock displacement are associated with \cite{holstein,langfirsov}. The abstract weighted correlation estimates of \cite{ueltschi} require model-specific convergence and source-insertion bounds in an application; we supply those bounds below. No physical ordering conclusion follows from the present estimates.

For applications, the cutoff-error supremum controls every parity-even thermal prediction on a chosen support after multiplication by the observable norm. The fixed-graph all-hopping result identifies an exact leading cavity coefficient, but its constants do not certify a practical onset of the asymptotic regime. The factorial majorant that extends the cavity coefficient to arbitrary hopping is a fixed-graph argument; it does not extend the windowed volume-uniform upper bound. The explicit constants in the small-hopping regions certify sufficiency, not optimality.

\section{Model and main estimates}
Let $\Lambda$ be a finite simple even $d$-dimensional torus, $d\ge2$, of side at least four, with nearest-neighbor edge set $E$ and degree $\Delta=2d$. On the fermion Fock space with spin $\uparrow,\downarrow$ at each site and one boson Fock space per site, write $n_x=b_x^*b_x$ for the oscillator number and $q_x=n_{x\uparrow}+n_{x\downarrow}-1$. For $\beta,\omega>0$, real $g,t$, take the grand-canonical Hamiltonian without chemical potential
\begin{equation}\label{eq:holstein-hamiltonian}
 H=\sum_x\bigl(\omega b_x^*b_x+gq_x(b_x+b_x^*)\bigr)
 -t\sum_{\{x,y\}\in E}\sum_{\sigma}
 (c_{x\sigma}^*c_{y\sigma}+c_{y\sigma}^*c_{x\sigma}).
\end{equation}
Its onsite parts are self-adjoint and bounded below, and its hopping is bounded in finite volume. The bare cutoff is applied before exponentiation:
\begin{equation}\label{eq:bare-cutoff}
 p_{N,x}=\mathbf1_{[0,N]}(b_x^*b_x),\qquad P_N=\prod_xp_{N,x},\qquad H_N=P_NHP_N.
\end{equation}
For a generic oscillator with annihilator $\mathfrak a$, write $p_N=\mathbf1_{[0,N]}(\mathfrak a^*\mathfrak a)$. We write $\langle B\rangle$ for the full Gibbs expectation and $\langle B\rangle_N$ for that of $P_NBP_N$ under $H_N$. Products of even operators on disjoint sites are identified with their graded tensor products. Unless otherwise stated, our model results assume $X=2(g/\omega)^2\ge2$.

We use $h:=2|g/\omega|\sinh(\beta\omega)$ below. Precise hypotheses and constants follow; longer estimates appear in the appendices.

Put $G=2^{3\Delta+2}$, $M=N+1$, $m=\lfloor M^{1/4}\rfloor$, $K=(\sqrt m+|g|/\omega)^2+1$, $D_N=1-(K/M)^2$, and $b=\beta\omega$. If $D_N>0$ define
\[
 z_N=\frac{(\sqrt{m-1}+K/\sqrt M)^2}{D_N}-(m-1),\qquad
 h_N=bz_N-\log(1-\ee^{-bm}),\qquad v_N=\min\{2,\sqrt{2h_N}\}.
\]
If $D_N\le0$ put $v_N=2$. For $0<v_N<1$ set $L_N=\log(1/v_N)$, $\ell_N=\lfloor\sqrt{L_N}\rfloor$ and
\[
 \eta_{N,k}=\frac{4(k+2\ell_N+2)}{L_N}+2^{1-\ell_N},\qquad
 r_N=\min\left\{1,\frac{4(2\ell_N+3)}{L_N}+2^{1-\ell_N}\right\}.
\]
For $v_N\ge1$ put $r_N=1$; use the limiting value $r_N=0$ if $v_N=0$. Define $\epsilon_{N,k}=\eta_{N,k}$ if $0<v_N<1$ and $\eta_{N,k}\le1/8$, and $\epsilon_{N,k}=1$ otherwise, with the obvious limiting convention at $v_N=0$. Then $r_N\to0$ and $\epsilon_{N,k}\to0$ for each fixed $k,\beta,\omega,g$.

\begin{theorem}[Bare-cutoff local comparison]\label{thm:local}
Let $B$ be bounded and supported on $k\ge1$ sites, and set
\[
 t_1=\frac{\log(1+1/(16G\ee^2))}{4\beta},\quad
 C_k=\frac{512}{15}\ee^{19k/60}.
\]
For $|t|\le t_1$, all $N$, and every allowed finite torus,
\[
 |\langle B\rangle_N-\langle B\rangle|
 \le C_k\norm B\epsilon_{N,k},
 \qquad
 |\langle B\rangle_N-\langle B\rangle|
 \le 8k C_k\norm B\,r_N.
\]
\end{theorem}
\medskip
\noindent\emph{The proof combines the onsite cutoff-tail estimate with a convergent hopping expansion; full details are in Appendix~\ref{sec:machinery}.}

\section{Headline results}\label{sec:main-results}
The results map in Table~\ref{tab:results-map} separates conclusions with different hypotheses. The following statements give the headline results; their theorem statements are reproduced verbatim, and complete proofs are in the cited appendices.

\subsection{Fixed-volume bridges and local cutoff control}
\begin{theorem}[Fixed-volume trace-norm bridge]\label{thm:bridge}
For finite $v$, $\omega,\beta>0$, $U\ge0$, and any bounded self-adjoint $W$, let $H=H_0+W$ and $H_N=P_NH_0P_N+P_NWP_N$ on the retained space. Set
\[
 T=\left[\frac{2(1+\ee^{-\beta U/2})}{1-\ee^{-\beta\omega}}\right]^v,\quad
 a=1-(1-\ee^{-\beta\omega(N+1)})^v,\quad x=\beta\norm W.
\]
Then, with the cutoff heat kernel extended by zero,
\[
 \norm{\ee^{-\beta H_N}P_N-\ee^{-\beta H}}_1
 \le T\left[a+\frac{\ee^x(x^2+2x)}{\log(1/a)}\right].
\]
Thus all bounded-observable expectations converge at fixed volume.
\end{theorem}
\noindent Proof in Appendix~\ref{app:bridge-lf}.

\begin{theorem}[Local comparison in the LF frame]\label{thm:lf}
Let $g$ be any real number, $A$ be bounded and supported on $k\ge1$ sites, and $|t|\le t_1$. Set $M=N+1$, $\ell=\lfloor\sqrt M\rfloor$, $h=\ee^{-\beta\omega M}$ and
\[
 \eta^{\rm LF}_{N,k}=(k+2\ell+2)h+\frac8{\beta\omega M}+2^{1-\ell}.
\]
If $\log(k+2\ell+2)\le\beta\omega M/2$ and $\eta^{\rm LF}_{N,k}\le1/8$, let $\epsilon^{\rm LF}_{N,k}=\eta^{\rm LF}_{N,k}$; otherwise set it to $1$. Then
\[
 |\langle A\rangle_N^{\rm LF}-\langle A\rangle^{\rm LF}|
 \le32\ee^k\left(1+\frac{2^{\Delta k+1}}{15}\right)\norm A\epsilon^{\rm LF}_{N,k}.
\]
The bound is uniform in volume and all real $g$, and its rate tends to zero for fixed $k,\beta,\omega$.
\end{theorem}
The Lang--Firsov comparison concerns a transformed cutoff, separate from the bare-cutoff results; its proof uses the polymer estimates in Appendix~\ref{sec:machinery}.

\begin{theorem}[Local bare-cutoff modulus]\label{thm:local-modulus}
Let $d\ge1$ be an integer, $\Delta=2d$, and $G=2^{3\Delta+2}$. Fix
$\beta,\omega>0$ and $g,t\in\mathbb R$ with
\[
 |t|\le t_*:=\frac{1}{4\beta(256G+1)}.
\]
On a finite simple nearest-neighbor torus $T$ of even side, use the
spinful Holstein Hamiltonian with onsite term
$h_x=\omega n_x+gq_x(b_x+b_x^*)$, where $n_x=b_x^*b_x$ and
$q_x=n_{x\uparrow}+n_{x\downarrow}-1$, and edge term
$V_e=-t\sum_\sigma(c_{x\sigma}^*c_{y\sigma}+c_{y\sigma}^*c_{x\sigma})$
for $e=\{x,y\}$. Use the grand-canonical trace without chemical potential.
For finite $N$, the Hamiltonian is compressed to $n_x\le N$ at all sites
before exponentiation, and observables are compressed to the same space.

Let $S\subset\mathbb Z^d$ be finite and nonempty, with injective reduction
into $T$, and let $O$ be a bounded even observable supported on $S$.
Write $s=|S|$ and let $\partial S$ be the exterior nearest-neighbor vertex
boundary in $\mathbb Z^d$. For integer $N\ge1$, set
\begin{align*}
 h&=\beta\omega/2, &\alpha&=g/\omega,\\
 a&=1+\left\lceil 2\alpha^2(\ee^h-\ee^{-h})\right\rceil,
 & B_1&=2\left\lceil 4\beta|t|\Delta+\beta g^2/\omega\right\rceil,\\
 \kappa&=\max\{1,\lceil 2/h\rceil\}, & B&=\lceil\beta|g|\rceil,\\
 r&=\left\lfloor N^{1/(2d)}\right\rfloor, & M&=s(2r+1)^d,\\
 m&=\max\{0,\lfloor N/\kappa\rfloor-a-B_1M\},
 & C_d&=24\Delta^2 3^d d!4^{d+1}.
\end{align*}
Then, with $\langle\cdot\rangle_{T,\infty}$ denoting the full-Fock
expectation,
\begin{align}
 \epsilon(N,S)&=\min\bigl\{2,\ C_d|\partial S|2^{-\lfloor r/2\rfloor}
       +2BM(N+1)2^{-\lfloor m/2\rfloor}+2M2^{-m}\bigr\},
 \label{eq:local-modulus-epsilon}\\
 \bigl|\langle O\rangle_{T,N}-\langle O\rangle_{T,\infty}\bigr|
     &\le \epsilon(N,S)\norm O.\label{eq:local-modulus-finite}
\end{align}
The same estimate holds for the even-torus limit states
$\omega_N$ and $\omega_\infty$. For fixed $S$ and model parameters the
modulus tends to zero at a stretched-exponential rate in $N$, with power
$1/(2d)$. For empty support the observable is scalar and the difference
is zero.
\end{theorem}
The volume-uniform local modulus is proved by cutting oscillator links on a finite region and using a two-time covariance bound to choose that region; see Appendix~\ref{sec:local-modulus-proof}.

\begin{theorem}[Exponential bare-cutoff modulus]\label{thm:exp-modulus}
Under the model, cutoff and compressed-observable convention of
Theorem~\ref{thm:local-modulus}, let $d\ge1$, $g\in\mathbb R$,
$\beta,\omega>0$, $\Delta=2d$ and $G=2^{3\Delta+2}$. Put
\begin{align*}
 b&=\beta\omega, & \alpha&=g/\omega, & \gamma&=\beta g^2/\omega,\\
 Z_{1/2}&=(1-\ee^{-b/2})^{-1}, & F&=\ee^\gamma Z_{1/2},\\
 D&=\ee^{2\gamma+\alpha^2(\ee^{b/4}-\ee^{-b/4})}
       Z_{1/2}(1+\ee^{-b/4}),&
 B&=\ee^\gamma\sqrt{DF},\\
 C_0&=4(1+F),&
 A_0&=(1+F)B(1+\beta|g|)(1+16/b).
\end{align*}
For a nonempty finite support $S$ with $s=|S|$, define
\[
 K(s,d)=32(s+1)A_0C_0^{2s}\ee^s
       \left(1+\frac{2^{\Delta s+1}}{15}\right),\qquad
 t_9=\frac{\log(1+(256G\ee^2C_0^2)^{-1})}{4\beta}.
\]
For every bounded even $O$ supported on $S$, every integer $N\ge0$,
and $|t|\le t_9$,
\[
 \bigl|\langle O\rangle_{T,N}-\langle O\rangle_{T,\infty}\bigr|
 \le K(s,d)\norm O\,\ee^{-\beta\omega N/16}.
\]
The same estimate holds for the even-torus limit states; for empty
support the difference is zero. The threshold satisfies $t_9\le t_*$:
indeed $\log(1+x)\le x$ and
$256G\ee^2C_0^2\ge256G+1$.
\end{theorem}
The exponential modulus uses onsite path estimates and linked-cluster control; see Appendix~\ref{sec:exp-modulus-proof}.

\subsection{Sharp cutoff scale and all-hopping lower bound}
\begin{theorem}[Exact coefficient and power on an explicit region]
\label{thm:sqrt-correction}
Use the model and cutoff conventions of Theorem~\ref{thm:local-modulus},
with $d\ge1$, $\beta,\omega>0$ and arbitrary real $g,t$. Let
$S$ be nonempty, put $s=|S|$, $b=\beta\omega$, $\alpha=g/\omega$,
$\gamma=\beta g^2/\omega$ and $r=\ee^{-b}$.

For $g\ne0$, define
\[
 a=\alpha^2(1-r)^2/r,\quad v=\alpha^2(1-r)/r,\quad
 h=2|\alpha|\sinh b.
\]
Further put
\begin{align*}
 \delta_{\rm sh}&=h-2\sqrt a,\quad
 \lambda_0=2\delta_{\rm sh}/\beta,\quad
 A_{\min}=4\alpha^2\sinh^2(b/2),\\
 E_{\rm sh}&=\tfrac12\pi^{1/4}A_{\min}^{-1/8},\quad
 J_{\rm sh}=(4\ee\delta_{\rm sh})^{-1/4},\\
 T_{\rm b}&=\frac{\ee^{\gamma+a-v}r\ee^{2\sqrt a}}{1-\ee^{-b/2}},\\
 W_{\rm b}&=\frac{4\sqrt2|g|E_{\rm sh}\ee^{\gamma+h^2+h}}{\lambda_0}
 +J_{\rm sh}T_{\rm b},\quad
 N_{\rm b}=\max\{1,\lceil4a/b^2\rceil-1\}.
\end{align*}
Set $u=\beta|t|$ and define
\[
 B_2=1,\qquad
 B_\Delta=\frac{(\Delta-1)^{\Delta-1}}{(\Delta-2)^{\Delta-2}}
 \quad(\Delta\ge3),\qquad
 q_{\rm new}=B_\Delta\ee^{4\Delta u}(\ee^{8u}-1),\qquad
 q_{\rm par}=\tfrac12q_{\rm new},
\]
\[
 F_2(q)=\frac{1+q}{(1-q)^3},\qquad
 F_\Delta(q)=\frac{[(\Delta-1)/(\Delta-2)]^\Delta}{1-q}
 \quad(\Delta\ge3).
\]
If $q_{\rm par}<1$, let
\[
 K_{\rm all}=\max\left\{2^{9/8}s\ee^{4\Delta u}
 F_\Delta(q_{\rm par})W_{\rm b},
 2(N_{\rm b}+1)^{1/8}\ee^{bN_{\rm b}}\right\}.
\]
Then, for every integer $N\ge0$, uniformly in allowed finite volumes
and in any paired local limits,
\[
 L_{\rm all}(t)(N+1)^{-1/8}\ee^{-bN+h\sqrt N}
 \le D_N(S)\le K_{\rm all}(N+1)^{-1/8}\ee^{-bN+h\sqrt N},
\]
where the explicit positive $L_{\rm all}(t)$ is given in
Theorem~\ref{thm:all-hopping}. More precisely, for $N\ge N_{\rm b}$,
\[
 D_N(S)\le\min\left\{2,\,
 2s\ee^{4\Delta u}F_\Delta(q_{\rm par})W_{\rm b}
 N^{-1/8}\ee^{-bN+h\sqrt N}\right\}.
\]
The proof is unconditional and uses neither a polymer convergence
hypothesis nor existence of local limits. Thus $h$ is the exact
square-root coefficient and $-1/8$ the exact two-sided power on the
region. The upper bound also holds on every finite simple graph of
maximum degree at most $\Delta\ge2$. The region strictly contains
$q_{\rm new}<1$ and includes $|t|\le1/(64\beta\Delta^2)$.
For $\Delta=2$ it is $u<(\log2)/8$; for $\Delta=4,6$ the endpoints
are approximately $0.023237$ and $0.013878$, respectively.
An exact rescaled limit on this region is given in
Theorem~\ref{thm:cavity-asymptotic}.

At $g=0$, for every nonempty $S$ and $N\ge0$,
\[
 D_N(S)=2\bigl[1-(1-r^{N+1})^s\bigr].
\]
For empty support the difference is zero.
\end{theorem}
The statement identifies the exact exponential and polynomial scale within its printed region; the proof is in Appendix~\ref{sec:cmp-proof}.
\begin{theorem}[Larger upper-bound regions]
\label{thm:two-copy-window}
Use the constants $b,h,u,W_{\rm b},N_{\rm b}$ of
Theorem~\ref{thm:sqrt-correction}, with $g\ne0$ and $s=|S|\ge1$.
For $u\ge0$ define the series and $Q$ below, and $\mathcal F$ when $Q<1$:
\[\begin{gathered}
 I_m(2u)=\sum_{j\ge0}\frac{u^{2j+m}}{j!(j+m)!},\quad\\
 Q(u)=\max\{I_0(2u)^4-1,I_1(2u)I_0(2u)^3\},\quad\\
 \mathcal F(u)=\frac{1+Q}{(1-Q)^3}+\frac{\ee^{8u}}{(1-Q)^2}.
\end{gathered}\]
On any finite simple graph of maximum degree at most two, if $Q(u)<1$,
then for $N\ge N_{\rm b}$, uniformly in the graph,
\[
 D_N(S)\le\min\left\{2,\,
 2s\,9^{s-1}\mathcal F(u)W_{\rm b}N^{-1/8}\ee^{-bN+h\sqrt N}\right\}.
\]
The condition includes $u=2/5$ and is equivalent to $u<u_*$, where
$u_*\simeq0.42528$ is the unique positive solution of $Q(u_*)=1$.
On allowed one-dimensional tori the all-hopping lower bound matches
these powers.

For $\Delta\ge3$ and $u>0$ define
\[
 Z=\ee^{8u}-1,\quad \ell=(Q/Z)^{1/\Delta},\quad
 p=1-\ell,\quad q=\frac{Z\ell^2}{p},\quad
 Q_\Delta=\max\{2u,q\},\quad
 \mathcal F_\Delta=\frac{Z/Q}{1-q}.
\]
At $u=0$ use the continuous limits $Q_\Delta=0$ and
$\mathcal F_\Delta=8$. If $Q_\Delta<1$, then on every finite simple
graph of maximum degree at most $\Delta$ and $N\ge N_{\rm b}$,
\[
 D_N(S)\le\min\left\{2,\,
 2s\,9^{s-1}\mathcal F_\Delta W_{\rm b}
 N^{-1/8}\ee^{-bN+h\sqrt N}\right\}.
\]
Both bounds extend to any paired local limits that exist. For every
$\Delta\ge3$ the second condition strictly contains $q_{\rm par}<1$.
First-crossing numerical estimates for $\Delta=4,6$ are $0.12441$
and $0.06675$, respectively; these numbers are observations, not
certified endpoints. The exact cavity-weight limit below holds on these
same regions, with an explicit conservative $O(N^{-1/16})$ rescaled remainder
and a positive leading $N^{-1/4}$ correction whose little-o is not quantified.
\end{theorem}
The proof is in Appendix~\ref{app:cmp-two-copy-window}.

\begin{theorem}[All-hopping off-diagonal lower bound]\label{thm:all-hopping}
Use the model and cutoff conventions of Theorem~\ref{thm:local-modulus},
but allow every real $t$, and fix $g\ne0$ and nonempty $S$. Put
$b=\beta\omega$, $r=\ee^{-b}$, $\alpha=g/\omega$,
$\gamma=\beta g^2/\omega$, $c_0=|\alpha|(1-r)$,
$a=c_0^2/r$, $h=2|\alpha|\sinh b$, $x_0=c_0/r$ and
$y_0=c_0(1/r-1)$, and define
\begin{align*}
 B_{\rm h}&=2\Delta|t|,\quad I_{\rm h}=4\Delta|t|,\quad
 \eta_{\rm h}=|g|r/c_0,\\
 \theta_{\rm h}&=\frac{4I_{\rm h}(\ee^{\beta I_{\rm h}}-1)}
 {\eta_{\rm h}y_0},\\
 R_{\rm h}&=\max\{4,16/x_0^2,64/c_0^2,2(x_0+1),2/y_0,\theta_{\rm h}\},\\
 M_{\rm h}&=\lceil R_{\rm h}^2\rceil,\quad
 S_{\rm h}=\gamma-\alpha^2(1-r),\quad
 Z_1=\frac{2(1+\ee^\gamma)}{1-r},\\
 L_{\rm h,0}&=\frac{2\ee^{S_{\rm h}}}{Z_1}\,r
 \frac{\exp[-2-2(x_0+1)^2-4/x_0-16/c_0]}{\sqrt{(x_0+1)(c_0+2)}},\\
 L_{\rm h}&=\frac12\ee^{-\beta B_{\rm h}}L_{\rm h,0},\quad
 L_{\rm all}=L_{\rm h}r^{M_{\rm h}-1}M_{\rm h}^{-1/8}.
\end{align*}
For $N\ge M_{\rm h}-1$, uniformly in allowed finite volumes and paired
local limits,
\[
 D_N(S)\ge L_{\rm h}(N+1)^{-1/8}
 \ee^{-bN+h\sqrt{N+1}}.
\]
For all $N\ge0$ the bound
\[
 D_N(S)\ge L_{\rm all}(N+1)^{-1/8}\ee^{-bN+h\sqrt N}
\]
holds with the same uniformity. In particular $h$ is a lower
square-root coefficient at every hopping. No matching volume-uniform
all-hopping upper bound is asserted.
\end{theorem}
The all-hopping lower bound uses an off-diagonal witness; its proof is in Appendix~\ref{app:all-hopping-proof}.

\subsection{Fixed graphs, clustering, and thermodynamic limits}
Let $\Lambda=(X,E)$ be a finite simple graph with $|X|\ge1$, and let
$\emptyset\ne S\subseteq X$. Here $X$ denotes the vertex set (overriding the standing $X=2(g/\omega)^2\ge2$ and torus assumptions). Use the
centered charge, zero chemical potential, full fermion Fock space and
bare compression convention of the model above, with no lower bound on
$|g|/\omega$ other than $g\ne0$. Let $D_N^\Lambda(S)$ be the supremum
of $|\langle A\rangle_\emptyset-\langle A\rangle_X|$ over even operators
$A$ supported on $S$ with $\|A\|\le1$, as in
Theorem~\ref{thm:cavity-asymptotic}. The subscripts here indicate which
sites have their oscillator Hamiltonians compressed before exponentiation:
none or all, respectively. The retained heat operators are extended by zero.

Use $b=\beta\omega$, $r=\ee^{-b}$, $h=2|g/\omega|\sinh b$ and
$F_N=N^{-1/8}\ee^{-bN+h\sqrt N}$ for $N\ge1$, so $F_N$ is the
$\varphi_N$ of Theorem~\ref{thm:cavity-asymptotic}. Let $C_1=C_\infty(1)>0$
be the one-site coefficient of Theorem~\ref{thm:zero-limit}. Write
$w_{\Lambda,x}=d_{\Lambda,x}=Z_1Z_{\Lambda-x}/Z_\Lambda$ for the cavity
partition ratio of Definition~\ref{def:cavity-ratio}. It compares the
partition function with site $x$ decoupled to that with all edges present;
both are uncut, and $Z_{\Lambda-x}=1$ if $X=\{x\}$. At zero hopping all
these ratios are one.

\begin{theorem}[Fixed-graph cutoff asymptotics]\label{thm:fg-asymptotic}
Fix $\Lambda$, $S$, $\beta,\omega>0$, $g\in\mathbb R\setminus\{0\}$ and
any $t\in\mathbb R$. For every integer $N\ge N_{0,\mathrm{fg}}$,
\begin{equation}\label{eq:fg-rate}
 \left|\frac{D_N^\Lambda(S)}{F_N}-C_1\sum_{x\in S}w_{\Lambda,x}\right|
 \le K_{\mathrm{fg}}N^{-1/16},
\end{equation}
with explicit $N_{0,\mathrm{fg}}$ and $K_{\mathrm{fg}}$ in
\eqref{eq:fg-constants}. In particular, $D_N^\Lambda(S)/F_N$ converges to
$C_1\sum_{x\in S}w_{\Lambda,x}$. With the graph, support and parameters
fixed, the expansion is
\begin{equation}\label{eq:fg-sharp}
 \frac{D_N^\Lambda(S)}{F_N}
 = C_1\bigl(1+\mathsf A_1N^{-1/4}\bigr)\sum_{x\in S}w_{\Lambda,x}
      +o(N^{-1/4}),
\end{equation}
where $\mathsf A_1=\sqrt{\mathsf V/(2h)}>0$ and
$\mathsf V=2r^2(1+r^4)/[(1-r^2)^2(1+r^2)^2]$ as in
Theorem~\ref{thm:cavity-asymptotic}.
\end{theorem}
The fixed-graph result identifies the exact asymptotic coefficient without volume uniformity; its proof is in Appendix~\ref{app:fg-proof}.

For a vertex set $S\subseteq\Lambda$ in a graph $(\Lambda,E)$, define its
exterior vertex boundary by
\[
  \partial S=\{y\in\Lambda\setminus S:\ \{x,y\}\in E\text{ for some }x\in S\}.
\]
For nonempty sets $S_1,S_2$, $\operatorname{dist}(S_1,S_2)$ is the least
number of edges in a graph path from any vertex of $S_1$ to any vertex of $S_2$.
Paths are taken in the underlying graph, not in a graph of hopping terms
that have been retained in an expansion.

Each vertex has two fermionic modes, with annihilation operators
$c_{x,\uparrow},c_{x,\downarrow}$, and one oscillator, with annihilation
operator $b_x$. The fermion number operators are
$n_{x,\sigma}=c_{x,\sigma}^*c_{x,\sigma}$. Support on $S$ means belonging to
the local fermionic algebra tensored with the bounded operators on the
combined oscillator space of $S$. Even means commuting with fermion parity.

\begin{theorem}[Minimum exterior boundary clustering]
\label{thm:general-clustering}
Let $(\Lambda,E)$ be a finite connected graph of maximum degree $\Delta\ge 1$.
Let $g,t\in\mathbb R$ and $\beta,\omega>0$. Use the grand canonical trace,
without a chemical potential, for the Hamiltonian
\[
  H=H_0+\sum_{e\in E}V_e,\qquad H_0=\sum_{x\in\Lambda}h_x,
  \qquad h_x=\omega b_x^*b_x+gq_x(b_x+b_x^*),\qquad
  q_x=n_{x,\uparrow}+n_{x,\downarrow}-1,
\]
where $V_{\{x,y\}}=-t\sum_{\sigma=\uparrow,\downarrow}
(c_{x,\sigma}^*c_{y,\sigma}+c_{y,\sigma}^*c_{x,\sigma})$.
At each finite cutoff $N\in\{0,1,\ldots\}$, compress $H$ to bare oscillator
occupations $0,\ldots,N$ at every site before exponentiating it; $N=\infty$
denotes the full Fock space. Let $O_i$ be bounded even observables supported
on disjoint nonempty vertex sets $S_i$ ($i=1,2$). If
\[
  |t|\le t_*:=\frac{1}{4\beta(256G+1)},\qquad G=2^{3\Delta+2},
\]
then for every such $N$,
\begin{equation}
  \big|\langle O_1O_2\rangle-\langle O_1\rangle\langle O_2\rangle\big|
  \le 12\min\{|\partial S_1|,|\partial S_2|\}\,
       \norm{O_1}\norm{O_2}\,2^{-\operatorname{dist}(S_1,S_2)}.
\label{eq:gc-bound}
\end{equation}
Here the expectation and the operator norms use the respective cutoff space
and its Gibbs state. An observable supported on the empty set is scalar and
has zero covariance with every observable.
\end{theorem}
The exterior boundary factor measures the local interface, while distance gives the stated geometric decay; the proof is in Appendix~\ref{sec:general-clustering-proof}.

\begin{theorem}[Volume limit and interchange of cutoffs]\label{thm:volume-limit}
Fix an integer \(d\ge 1\), \(\beta,\omega>0\), \(g,t\in\mathbb R\), and the
grand-canonical ensemble without chemical potential. Use the onsite and
bare cutoff conventions of Lemma~\ref{lem:two-time}, with uniform hopping
\(t\) on simple nearest-neighbour periodic tori of even side. Set
\[
 \Delta=2d,\qquad G=2^{3\Delta+2},\qquad
 t_*=\frac{1}{4\beta(256G+1)},\qquad C_d=24\Delta^2 3^d d!\,4^{d+1}.
\]
Assume \(|t|\le t_*\). Fix \(N\in\mathbb Z_{\ge 0}\cup\{\infty\}\) and a
bounded even observable \(O\) on a fixed finite support
\(S\subset[-a,a]^d\cap\mathbb Z^d\), where \(a\) is a nonnegative integer.
Use the same local operator under the lattice embeddings in each volume.
If \(L'\ge L\ge 8(a+2)\) are even, and \(R=\lfloor L/4\rfloor-a-1\), then
\begin{equation}\label{eq:thermo-volume-cauchy}
 |\langle O\rangle_{L,N}-\langle O\rangle_{L',N}|
 \le C_d|\partial S|\norm{O}\,2^{-R/2}.
\end{equation}
Here the ensemble, parameters, cutoff, support, and operator on the two
tori are held fixed; the constant is uniform in the cutoff, including
full Fock space. For empty support the difference is zero.

For each such \(N\), the expectations converge along even tori to a
translation-invariant state \(\omega_N\) on the even quasi-local algebra.
The clustering estimate of Theorem~\ref{thm:general-clustering} holds in
\(\omega_N\) with the same constant and lattice distances and boundaries.
For the cutoff comparison, take a fixed bounded local operator \(O\) in
the full local algebra, using its bare compression in the finite cutoff
expectations and in \(\omega_N(O)\). Then
\[
 \lim_{N\to\infty}\omega_N(O)=\omega_\infty(O),\qquad
 \lim_{N\to\infty}\lim_{L\to\infty}\langle O\rangle_{L,N}
 =\lim_{L\to\infty}\lim_{N\to\infty}\langle O\rangle_{L,N}
 =\omega_\infty(O),
\]
where the volume limits are along even tori. Odd parts of local operators
have zero expectation by parity; the assertion for general local
operators is read with that extension of the even states.
\end{theorem}
The thermodynamic result controls volume limits at fixed cutoff and interchanges the cutoff and volume limits under its hypotheses; see Appendix~\ref{sec:thermodynamic-proofs}.

\paragraph{Limitations and open questions.} The cutoff rate bounds concern the fixed-support observable supremum, not every individual observable. For nonzero coupling a polynomial-prefactor endpoint upper bound fails at every real hopping. A matching upper bound uniformly in volume at all hopping remains open, including in one dimension; charge-flow methods give explicit larger regions in every dimension, not an optimal window. Theorem~\ref{thm:fg-asymptotic} resolves the exact rescaled limit for each fixed finite simple graph at every real hopping. Volume-uniform exact rescaled asymptotics outside the charge-flow regions remain open, as do a quantitative modulus for the little-o after the leading correction and the next correction term. A quantitative modulus would follow from sufficiently rapid bounds on the corresponding one-site singular-value and localization errors; such one-site bounds remain open. At zero hopping the rescaled supremum has the explicit limit in Theorem~\ref{thm:zero-limit} and the positive leading correction in Theorem~\ref{thm:zero-rate}. The limit on each fixed graph is given by cavity weights; the optimal parameter-specific all-hopping quadratic deficit coefficient remains open. The positive-insertion comparison does not cover the off-diagonal witness. A support-independent cutoff comparison for arbitrary uncentered products is not established, and neither is a uniform positive-hopping cutoff estimate in an additional companion frame. No long-range-order, phase or uniqueness conclusion is claimed. All conclusions concern the stated Gibbs ensembles and explicitly described limits.

\section*{Use of large language models}
D.R.\ directed the research and is responsible for the final work. Large-language-model agents were used to develop proofs, write auxiliary finite-arithmetic verification and replay scripts, audit citations, and draft and edit the manuscript. Inputs included the research questions, mathematical hypotheses, working drafts, and auxiliary verification artifacts. Model agreement was not used as proof, and no independent human rederivation of every argument is claimed. No AI tool is an author. The proofs are presented in full in the text and appendices and do not rely on finite-truncation or numerical outputs.

\section*{Statements and Declarations}
\paragraph{Funding.}
No external grant was received for this work.
\paragraph{Competing interests.}
The author declares no competing interests.
\paragraph{Data availability.}
No experimental data were generated. Auxiliary finite-arithmetic checks and finite-cutoff numerical outputs are not inputs to the analytic proofs and are not included with this submission.
\paragraph{Code availability.}
The manuscript \TeX{} sources accompany this submission. Auxiliary Python replay, matrix-check, and finite-cutoff observation scripts are not included with this submission.
\paragraph{Author contribution.}
Davis Rens directed the research and is responsible for the final work. The Use of large language models section discloses the substantive use of LLM-based agents.
\paragraph{Use of AI.}
The Use of large language models section describes the substantive use of these tools and the author's responsibility for the manuscript.

\appendix
\renewcommand{\thesection}{\HolsteinAppendixLabel{\value{section}}}

\section{A fixed-volume bridge and the transformed cutoff}\label{app:bridge-lf}
Let $\lambda=g/\omega$, $U=2g^2/\omega$, and $\mathcal U=\prod_x\exp[\lambda q_x(b_x^*-b_x)]$. The Weyl relation gives, with $v=|\Lambda|$,
\[
 \mathcal U H\mathcal U^*+Uv/2=H_0+T_{\rm LF},\quad
 H_0=\sum_x\left(\omega b_x^*b_x+\tfrac U2(1-q_x^2)\right).
\]
Conjugating an edge hopping term gives norm at most $2|t|$, since each of the two spin hopping terms has norm $|t|$. The oscillator-linear perturbation is infinitesimally number-operator bounded; the Weyl transform preserves the number-operator domain, so the identity extends from finite-particle vectors by self-adjointness. The LF cutoff compresses $H_0+T_{\rm LF}$, not $H$.

\begin{proof}[Proof of Theorem~\ref{thm:bridge}]
Let $E(s)=\ee^{-sH_0}$. Bounded perturbation theory expresses both kernels as trace-norm convergent sums of time-ordered products of $W$ and factors $E(s_j)$, with $\sum_j s_j=\beta$. In the truncated product replace each heat factor by $P_NE(s_j)$; these projections commute with $E(s_j)$. Compare corresponding products one heat factor at a time. Schatten Hölder bounds a replacement at gap $s_j>0$ by $T\norm W^m a^{s_j/\beta}$; zero gaps follow by continuity. In an order-$m$ simplex, a gap fraction $u=s_j/\beta$ has density $m(1-u)^{m-1}$ for $m\ge1$, so the mean of $a^u$ is at most $m/\log(1/a)$. There are $m+1$ gaps, and summing the ordered integrals gives $\sum_{m\ge1}m(m+1)x^m/m!=\ee^x(x^2+2x)$. The term without $W$ contributes $Ta$. For unnormalized kernels $A_N,A$ and $Z=\Tr A$, positivity yields $\norm{A_N/\Tr A_N-A/Z}_1\le2\norm{A_N-A}_1/Z$ by inserting $A_N/Z$. Trace duality then proves convergence of bounded-observable expectations.
\end{proof}

Appendix~\ref{sec:local-modulus} gives bare-cutoff estimates in every dimension and
for every real $g$, including a sharp two-sided estimate on an explicit
hopping region, its volume-uniform cavity-weight asymptotics and a
quantitative zero-hopping limit. Appendix~\ref{sec:cavity-weights} establishes
the general cavity-weight bounds and their cutoff comparison consequences.
Appendix~\ref{sec:all-hopping-fg} then develops the all-hopping bounds and,
in Appendix~\ref{sec:fg-asymptotic} (Theorem~\ref{thm:fg-asymptotic}),
gives the exact cavity-weight asymptotics and an explicit leading-order
rate at arbitrary hopping on any fixed finite simple graph.

\section{A volume-uniform local cutoff modulus}\label{sec:local-modulus}

\subsection{Supporting exponential estimates}
The following preliminary estimates supply a cutoff-independent hopping
window and the fixed-support error notation for the sharper result below.

\begin{lemma}[Two-sided exponential cutoff bounds]\label{thm:two-sided}
Under the assumptions and notation of Theorem~\ref{thm:exp-modulus},
write
\begin{align*}
 r&=\ee^{-b/2},& z&=\ee^{3b/8},\\
 D_3&=\frac{\ee^{2\gamma}}{1-rz}
       \exp\!\left(\alpha^2\frac{(z-1)(1-r)}{1-rz}\right),&
 B_3&=\ee^\gamma\sqrt{D_3F},\\
 A_3&=(1+F)B_3(1+\beta|g|)(1+16/b),&
 K_3(s,d)&=32(s+1)A_3C_0^{2s}\ee^s
       \left(1+\frac{2^{\Delta s+1}}{15}\right).
\end{align*}
For every integer $N\ge0$, $|t|\le t_9$, and bounded even $O$ on
nonempty finite support $S$ of size $s$,
\[
 \bigl|\langle O\rangle_{T,N}-\langle O\rangle_{T,\infty}\bigr|
 \le K_3(s,d)\norm O\,\ee^{-bN/8}.
\]
For each site $x$, the full-Fock number-tail projection
$Q_{x,N}=\mathbf1_{\{n_x>N\}}$ satisfies
\[
 \langle Q_{x,N}\rangle_{T,\infty}
 \ge \frac{\ee^{-b-2/15}}{1+\ee^\gamma}\,\ee^{-bN}.
\]
Consequently, if $\mathcal E_{T,N}(x)$ is the supremum of the
absolute cutoff error over even onsite observables at $x$ of norm at
most one, then
\[
 \frac{\ee^{-b-2/15}}{1+\ee^\gamma}\,\ee^{-bN}
 \le\mathcal E_{T,N}(x)\le K_3(1,d)\ee^{-bN/8}.
\]
The same inequalities hold for the paired even-torus limit states.
For empty support the cutoff difference is zero.
\end{lemma}

For any real $t$ and fixed nonempty $S$, let $D_N(S)$ be the
supremum of the absolute full-versus-cutoff expectation difference over
even observables supported in $S$ with norm at most one, either in a
fixed allowed finite volume or in paired limiting states. The observable
may depend on $N$.

\begin{lemma}[Exact fixed-support exponential rate]\label{thm:exact-rate}
Under the assumptions and notation of Theorem~\ref{thm:exp-modulus},
fix $0<\varepsilon<1$ and let $\delta=\varepsilon/4$. Define
\begin{align*}
 H&=\frac{\exp(2\gamma+2b+2\alpha^2b\ee^{4b}/\delta)}
          {2\delta\omega},\\
 E&=H\left[\frac1{\beta\sqrt{\delta(1-\delta)}}+
             \pi|g|\left(1+\frac2{\varepsilon b}\right)\right],\\
 A&=(1+F)E,\quad
 K_\varepsilon(s,d)=32(s+1)AC_0^{2s}\ee^s
                    \left(1+\frac{2^{\Delta s+1}}{15}\right).
\end{align*}
For every bounded even $O$ on a nonempty finite set $S$ of size $s$,
every $N\ge0$ and $|t|\le t_9$,
\[
 |\langle O\rangle_{T,N}-\langle O\rangle_{T,\infty}|
 \le K_\varepsilon(s,d)\norm O\,\ee^{-(1-\varepsilon)bN}.
\]
The bound is uniform in finite volume, remains valid in paired
even-torus limit states, and is zero for empty support. The threshold
$t_9$ is independent of $\varepsilon$ and $N$.

On the stated window,
\[
 \lim_{N\to\infty}-\frac1N\log D_N(S)=b.
\]
The same limit holds for the onsite supremum and for the supremum
over allowed finite volumes and $|t|\le t_9$.
\end{lemma}

\subsection{Exact zero-hopping limit}

\begin{theorem}[Exact zero-hopping limit]\label{thm:zero-limit}
Use the model, cutoff and compressed-observable conventions of
Theorem~\ref{thm:local-modulus} with $t=0$. Fix $\beta,\omega>0$, $g\ne0$ and
a nonempty finite $S$, and put $s=|S|$, $b=\beta\omega$, $r=\ee^{-b}$,
$\alpha=g/\omega$, $\gamma=\beta g^2/\omega$, $h=2\abs\alpha\sinh b$,
$v_2=\alpha^2(1-r^2)/r^2$ and $Z_1=2(1+\ee^\gamma)/(1-r)$. Define
\[
 C_{\rm col}=\frac{\exp\bigl(\gamma+h^2/4-v_2/2\bigr)}
                  {\sqrt2\,\pi^{1/4}\,h^{1/4}},\qquad
 C_\infty(s)=\frac{4s\,r\,C_{\rm col}}{Z_1}
             \sqrt{\frac{1+r^2}{1-r^2}}>0 .
\]
Then $D_N(S)$ is the same in every allowed finite volume containing $S$ and
in the paired local limits, and, as $N\to\infty$ through the integers,
\[
 N^{1/8}\,\ee^{bN-h\sqrt N}\,D_N(S)\longrightarrow C_\infty(s).
\]
The limit is linear in $s$; Theorem~\ref{thm:zero-rate} identifies its
positive leading correction and gives an explicit convergence estimate. This statement does not cover supports growing with
$N$ or a joint limit in the parameters.
\end{theorem}

\noindent\emph{Proof strategy.}
At $t=0$ both Gibbs states factorize over sites into $\rho^{\otimes s}$ and $\sigma_N^{\otimes s}$, reducing $D_N(S)$ by trace duality to $\norm{\rho^{\otimes s}-\sigma_N^{\otimes s}}_1$; the two neutral electronic blocks contribute only $O(r^{N+1})=o(\varphi_N)$, while parity conjugation identifies the two charged blocks with $X_N=K(\beta)-PK_0(\beta)P$ for $H=\omega n-g(\mathsf a+\mathsf a^*)$ and the cut operator $H_0$ removing the link between $N$ and $N+1$. A normal-form heat kernel for $K(\tau)$ yields exact matrix elements and sharp saddle-point asymptotics for the column norm $A_N=\norm{K(\beta)e_{N+1}}\sim rC_{\rm col}\varphi_N$, alignment of columns beyond the cut, and a short-time shift at scale $\xi/\sqrt N$, while half-time link-cutting and product localization control the interior return block. Together these show that $X_N/A_N$ converges in trace norm to the rank-two boundary operator $u_Nw_N^{\mathsf T}+w_Nu_N^{\mathsf T}$ (supported asymptotically above any fixed number cutoff $B$) with vanishing trace, and telescoping with pinching across the $s$ sites of $S$ yields $D_N(S)/\varphi_N\to C_\infty(s)$. The proof is in Appendix~\ref{app:zero-order-proof}.

For orientation, at $\beta=1$ and $\omega=\abs g=\log4$ one has $r=1/4$, $\alpha=1$, $\ee^\gamma=4$, $h=15/4$,
$v_2=15$ and $Z_1=40/3$, so $C_\infty(s)=\dfrac{3\sqrt{17}}{10\,\pi^{1/4}15^{3/4}}\,\ee^{-255/64}\,s\approx2.268\times10^{-3}\,s$
by direct evaluation of the closed form.

\subsection{Zero-hopping rate and sharp correction}

\begin{theorem}[Zero-hopping rate]\label{thm:zero-rate}
Let $\beta,\omega>0$ and $g\ne0$, and let $S$ be a set of $s\ge1$ sites. At hopping $t=0$ put $R_N(S)=D_N(S)/F_N$, where $D_N(S)$ is the quantity of \eqref{eq:zl-D}, $F_N=N^{-1/8}e^{-bN+h\sqrt N}$, and $C=C_\infty(1)=4rC_{\rm col}W/Z$ is the constant of Theorem~\ref{thm:zero-limit}. Put
\begin{equation}\label{eq:zr-AV}
V=\frac{2r^2(1+r^4)}{(1-r^2)^2(1+r^2)^2}>0,\qquad A=\sqrt{V/(2h)}>0 .
\end{equation}
\begin{enumerate}
\item[(i)] $R_N(S)=sC\,[\,1+A\,N^{-1/4}+o(N^{-1/4})\,]$ as $N\to\infty$, with $s$ fixed. In particular the correction to $\lim_NR_N(S)=sC$ is positive for all large $N$.
\item[(ii)] For every $N\ge\max\{N_{\rm lo}(s),N_{\rm up}\}$,
\[
sC-K_{\rm lo}(s)N^{-1/16}\ \le\ R_N(S)\ \le\ sC+K_{\rm up}(s)N^{-1/16},
\]
where $N_{\rm lo}(s),N_{\rm up},K_{\rm lo}(s),K_{\rm up}(s)$ are the explicit numbers in \eqref{eq:zr-const}, which depend only on $(\beta,\omega,|g|)$ and on $s$.
\end{enumerate}
Both statements hold in every finite volume containing $S$ and for the identical product local limits of Theorem~\ref{thm:zero-limit}, because \eqref{eq:zl-D} identifies $D_N(S)$ there. No claim is made at nonzero hopping, for supports that grow with $N$, for phases, or uniformly in $s$; uniformity in $s$ is impossible, since $R_N(S)\le2/F_N$ whereas $sC$ is unbounded in $s$. Only paired limits that exist are used, with $N$ fixed first. No numerical value enters any step, and none is used to decide a sign or a rate.
\end{theorem}

Here $F_N$ is the scale $\varphi_N$ of Theorems~\ref{thm:zero-limit} and~\ref{thm:cavity-asymptotic}, and $C=C_\infty(1)$ is denoted $C_1$ in Appendices~\ref{sec:local-modulus}--\ref{sec:all-hopping-fg}.

\begin{proposition}[One site]\label{prop:zr-one-site}
Let $\rho=e^{-\beta h_x}/Z$ and $\sigma_N=e^{-\beta Ph_xP}/Z_N$ be the one-site states from Part~1 of Appendix~\ref{app:zero-order-proof}, with $Z_N=\Tr e^{-\beta Ph_xP}$, let $\Delta=\rho-\sigma_N$, $z_N=1-Z_N/Z$, and let $H_N=\mathbf 1_{\{n>\lfloor N/8\rfloor\}}$, acting as the identity on the electronic factor. Then
\begin{align}
&0\le z_N\le\frac{C_{z,{\rm up}}}Z\sqrt{N+1}\,e^{-bN+2\sqrt{a(N+1)}}&&(N\ge N_{\rm up}),\label{eq:zr-Z-exp}\\
&0\le z_N\le H_z\,N^{-1/16}F_N&&(N\ge N_{\rm up}),\label{eq:zr-Z}\\
&\|\Delta\|_1\le F_N\,[\,C+K_{\rm up}(1)N^{-1/16}\,]&&(N\ge N_{\rm up}),\label{eq:zr-U}\\
&\|H_N\Delta H_N\|_1\ge CF_N\,[\,1-C_{\rm local}N^{-1/16}\,]&&(N\ge N_{\rm lo}(1)).\label{eq:zr-L}
\end{align}
Moreover $\|\Delta\|_1\le DF_N$ for $N\ge N_{\rm up}$, and, as $N\to\infty$,
\begin{align}
&\|\Delta\|_1=CF_N\,[\,1+A\,N^{-1/4}+o(N^{-1/4})\,],\label{eq:zr-sharp}\\
&\|\Delta-H_N\Delta H_N\|_1=o(N^{-1/4}F_N).\label{eq:zr-sharp-loc}
\end{align}
\end{proposition}

The proof extracts the explicit Bessel-tilt and column asymptotics of the displaced oscillator kernel $K(\tau)$, decomposes the charged cut block $X_N$ via Duhamel's formula into outward columns, inward columns governed by a rescaled path adjacency generator, and a doubly small remainder $\Xi$, and obtains the $N^{-1/4}$ correction by a two-rank approximation on a localized Bargmann-space support; high-sector pinching then lifts the one-site bounds and sharp asymptotics to $s$ sites. The explicit constants \eqref{eq:zr-const} and the proofs of Theorem~\ref{thm:zero-rate} and Proposition~\ref{prop:zr-one-site} are in Appendix~\ref{app:zero-rate-proof}.

\subsection{Exact cavity asymptotics with an explicit rate on the charge-flow windows}

\noindent\textbf{Conventions.}
Fix $\beta,\omega>0$, $g\ne0$, $t\in\mathbb R$ and an integer $\Delta\ge2$, and use the notation of Theorem~\ref{thm:sqrt-correction}: $b=\beta\omega$, $r=\ee^{-b}$, $\alpha=g/\omega$, $\gamma=\beta g^2/\omega$, $h=2|\alpha|\sinh b$, $a=\alpha^2(1-r)^2/r$, $\delta_{\rm sh}=h-2\sqrt a>0$, $\lambda_0=2\delta_{\rm sh}/\beta$, the constants $J=W_{\rm b}$, $T_{\rm b}$, $N_{\rm b}$, and $u=\beta|t|$. Here $h$ and $a$ are the sharp-asymptotic constants, distinct from the local-modulus theorem's $h$ and $a$; $G=|g|$ is local to this subsection and differs from the combinatorial $G$ there. The block size $B$ below is also local to this subsection. The constant $\mathsf K_1$ in the mixed comparison differs from the unadorned $K_1$ in the expansion below. Put
\[
 \varphi_N=N^{-1/8}\ee^{-bN+h\sqrt N},\qquad \varepsilon_N=J\varphi_N .
\]
Note that $\varphi_N$ coincides with the scale factor $F_N$ of Theorems~\ref{thm:zero-rate} and~\ref{thm:fg-asymptotic} ($\varphi_N=F_N$).
Let $Z_1=\Tr\ee^{-\beta\mathfrak h_x}=2(1+\ee^{\gamma})/(1-r)$ be the one-site partition function and $C_1=C_\infty(1)=(4rC_{\rm col}/Z_1)\sqrt{(1+r^2)/(1-r^2)}>0$ the constant of Theorem~\ref{thm:zero-limit}. For $p,d>0$ put $T(p,d)=\sup_{y>0}y^p\ee^{-dy}=(p/(\ee d))^p$. All constants below are explicit finite functions of $(\beta,\omega,g,\Delta,s,u)$ through the quantities of this paragraph and of the next one.

\noindent\textbf{Charge-flow weights, windows and the tilt.}
For $\nu\ge0$ and $m\in\mathbb Z$ let $\mathrm I_m(2\nu)=\sum_{j\ge0}\nu^{2j+|m|}/(j!(j+|m|)!)$ and
\[
 \zeta(\nu)=\ee^{8\nu}-1,\qquad \mathsf Q(\nu)=\max\{\mathrm I_0(2\nu)^4-1,\ \mathrm I_1(2\nu)\mathrm I_0(2\nu)^3\}.
\]
For $\nu>0$ put $\mathsf F^\flat_{\le2}(\nu)=(1+\mathsf Q)(1-\mathsf Q)^{-3}+\ee^{8\nu}(1-\mathsf Q)^{-2}$ and, for $\Delta\ge3$, $\varrho_\Delta=(\mathsf Q/\zeta)^{1/\Delta}$, $\mathsf q_\Delta=\zeta\varrho_\Delta^2/(1-\varrho_\Delta)$, $\mathsf F^\flat_\Delta=(\zeta/\mathsf Q)/(1-\mathsf q_\Delta)$, all evaluated at $\nu$; with no argument, $\mathsf Q,\zeta,\dots$ denote the values at $\nu=u$. These are the quantities $Q$, $Z$, $\ell$, $q$, $\mathcal F$, $\mathcal F_\Delta$ of Theorem~\ref{thm:two-copy-window}, renamed to avoid clashes with partition functions. At $\nu=0$ they have the continuous limits $\mathsf Q=0$, $\varrho_\Delta=8^{-1/\Delta}$, $\mathsf q_\Delta=0$, $\mathsf F^\flat_\Delta=8$, $\mathsf F^\flat_{\le2}=2$. The \emph{window} is
\[
 \mathcal W_\Delta=\{\nu\ge0:\mathsf Q(\nu)<1\}\ (\Delta=2),\qquad \mathcal W_\Delta=\{\nu\ge0:\max\{2\nu,\mathsf q_\Delta(\nu)\}<1\}\ (\Delta\ge3),
\]
and $\mathsf F^\flat$ denotes $\mathsf F^\flat_{\le2}$ for $\Delta=2$ and $\mathsf F^\flat_\Delta$ for $\Delta\ge3$. \emph{We assume $u\in\mathcal W_\Delta$.} By continuity $\mathcal W_\Delta$ is relatively open in $[0,\infty)$. Every $\nu\in\mathcal W_\Delta$ has $\nu<1/2$: for $\Delta\ge3$ by definition, and for $\Delta=2$ because $\mathrm I_0(2\nu)\ge1+\nu^2$ gives $4\nu^2\le(1+\nu^2)^4-1\le\mathsf Q(\nu)<1$. Hence Lemma~\ref{lem:cmp-bessel} (which needs $0<\nu<1$; for $\nu=0$ everything below is trivial) applies with $u$ replaced by any $\nu\in\mathcal W_\Delta$, and gives $0<\mathsf Q(\nu)<\zeta(\nu)$ for $\nu>0$. The \emph{tilt} is $a_0=1+2^{-j}$, with $j\ge0$ the least integer such that $a_0u\in\mathcal W_\Delta$ (it exists since $\mathcal W_\Delta$ is relatively open and contains $u$; $a_0=2$ if $u=0$). Thus $1<a_0\le2$, and $a_0$ depends only on $(u,\Delta)$.

A \emph{cluster} in a finite graph $\Gamma=(X,E)$ is a pair $\varkappa=(V,C)$, where $C\subset E$ is nonempty and connected and $V$ is its set of endpoints, or $C=\emptyset$ and $V=\{v\}$ is one vertex; $v=|V|\le n+1$ with $n=|C|$. For $x\in X$ and $S\subset X$ let $\mathcal C(x,S)$ be the set of clusters with $x\in V$ and $V\cap S\ne\emptyset$. For $\nu\in\mathcal W_\Delta$ put
\[
 \mathsf W_\nu(\varkappa)=\mathsf Q(\nu)^{|V|-1}\zeta(\nu)^{|C|-|V|+1}\qquad(0^0=1),
\]
so that $\mathsf W_\nu(\varkappa)=1$ for $C=\emptyset$, $\mathsf W_0(\varkappa)=0$ for $C\ne\emptyset$, and $\mathsf W_\nu$ increases with $\nu$. Write $\mathsf W=\mathsf W_u$.

\medskip\noindent\textbf{Admissible systems.}
An \emph{admissible system} $(\Gamma,(t_e))$ is a finite simple graph $\Gamma=(X,E)$ with at most $\Delta$ edges at each vertex and real numbers $|t_e|\le|t|$. The model of Theorem~\ref{thm:local-modulus} has $t_e=t$; scaled strengths are used only in the proof of Theorem~\ref{thm:cavity-asymptotic}, and deleting vertices or edges keeps a system admissible. We use the notation of Theorem~\ref{thm:local-modulus}: $\mathcal H=\mathcal B\otimes\mathfrak F(\mathfrak f)$, oscillators $\mathfrak a_y$, $\mathfrak n_y=\mathfrak a_y^*\mathfrak a_y$, fermions $c_{y\sigma}$, parity $\pi$, algebras $\mathfrak A_Y\supset\mathfrak A_Y^{\rm ev}$ and charges $q_y=\sum_\sigma c^*_{y\sigma}c_{y\sigma}-1$. Let $\mathfrak h_y=\omega\mathfrak n_y+gq_y(\mathfrak a_y+\mathfrak a_y^*)$ and $V_e=-t_e\sum_\sigma(c^*_{y\sigma}c_{z\sigma}+c^*_{z\sigma}c_{y\sigma})$ for $e=\{y,z\}$, so $\|V_e\|\le2|t|$. With $p_y=\mathbf 1_{\{\mathfrak n_y\le N\}}$ and $P_U=\prod_{y\in U}p_y$, let $B_U$ and $H_U=B_U+V_{E_\Gamma}$ be the operators of Lemma~\ref{lem:onsite-construction}(vi), with cutoff $N$ at the sites of $U$ and none elsewhere. Then $H_U=P_UHP_U$ on finite vectors, $\ee^{-\beta H_U}$ is trace class, $Z^\Gamma_U=\Tr\ee^{-\beta H_U}$ and $\langle A\rangle_U=\Tr[A\ee^{-\beta H_U}]/Z^\Gamma_U$. Thus $U=\emptyset$ is the full state and $U=X$ the cutoff state. By Lemma~\ref{lem:onsite-construction}(vi),
\begin{equation}\label{eq:cav-ons}
 \Tr\ee^{-\beta B_U}=\prod_{y\in X}z^U_y,\qquad z^U_y=\sum_{\eta\in\{0,1\}^2}\Tr\ee^{-\beta P_Nh_{gq(\eta)}P_N}\ (y\in U),
\end{equation}
and without $P_N$ for $y\notin U$, where $h_\kappa=\omega\mathfrak a^*\mathfrak a+\kappa(\mathfrak a+\mathfrak a^*)$ and $q(\eta)=\eta_\uparrow+\eta_\downarrow-1$. Since $\langle0|h_\kappa|0\rangle=0$, Peierls' inequality gives $z^U_y\ge4$ for $y\in U$. Put $Z_{\rm ons}(Y;U)=\prod_{y\in Y}z^U_y$. For one site, $P=p_N$, $Y_N=\ee^{-\beta\mathfrak h_x}-\ee^{-\beta P\mathfrak h_xP}$, $Z_N=\Tr\ee^{-\beta P\mathfrak h_xP}$, $L_N=Y_N/Z_1$ and $z_N=\Tr L_N=1-Z_N/Z_1$; interlacing gives $Z_N\le Z_1$, so $0\le z_N<1$.

Lemma~\ref{lem:cmp-words} also applies with $t$ replaced by $t_{e(\lambda)}$. Indeed, expanding the finite sum in each Duhamel slot now gives the factor $\prod_{j=1}^m t_{e(\lambda_j)}$ for a word of length $m$. The same Schatten-H\"older estimate bounds its trace norm by $(\beta|t|)^m\Tr\ee^{-\beta B}/m!$; summing over the finite alphabet gives an absolutely convergent trace-norm series. Thus the proof and its word majorants are unchanged. The same holds for Lemmas~\ref{lem:cmp-resolved}, \ref{lem:cmp-cavity} and~\ref{lem:cmp-component} and for \eqref{eq:cmp-diff}, because the edge strengths enter the word operators only through the product $\prod_jt_{e(\lambda_j)}$, of modulus at most $|t|^m$; all bounds depend on the strengths only through $u=\beta|t|$.

\medskip
\refstepcounter{theorem}\label{def:cavity-ratio}\noindent\textbf{Definition \thetheorem\ (cavity partition ratio).}
Let $\Lambda=(X,E)$ be a finite simple graph with edge strength $t$ and $x\in X$. Let $Z_\Lambda=Z^\Lambda_\emptyset=\Tr\ee^{-\beta H_\emptyset}$ be its full partition function (no cutoff, so it does not depend on $N$) and $Z_{\Lambda-x}$ that of $\Lambda-x$, the graph obtained by deleting $x$ and the edges at $x$, with the same parameters ($Z_{\Lambda-x}=1$ if $X=\{x\}$). The \emph{cavity partition ratio} is
\[
 d_{\Lambda,x}=\frac{Z_1\,Z_{\Lambda-x}}{Z_\Lambda}.
\]
At $t=0$, $Z_\Lambda=Z_1^{|X|}$, so $d_{\Lambda,x}=1$. It equals the cavity weight $w_{\Lambda,x}=w_x$ of the full model in Proposition~\ref{prop:cavity-weights} and Theorem~\ref{thm:fg-asymptotic} ($d_{\Lambda,x}=w_{\Lambda,x}=w_x$), whose degree $d_x$ we write $\deg x$ here.

\begin{theorem}[Exact rescaled cavity asymptotics with an explicit rate]\label{thm:cavity-asymptotic}
Let $g\ne0$, $\beta,\omega>0$, $t\in\mathbb R$, an integer $\Delta\ge2$ with $u=\beta|t|\in\mathcal W_\Delta$, and an integer $s\ge1$. For a finite simple graph $\Lambda=(X,E)$ with at most $\Delta$ edges at every vertex, $N\ge N_{\rm b}$ and $S\subset X$ with $|S|=s$, let $D^\Lambda_N(S)$ be the supremum of $|\langle A\rangle_\emptyset-\langle A\rangle_X|$ over $A\in\mathfrak A_S^{\rm ev}$, $\|A\|\le1$. There are explicit finite constants $K$ and $N_0\ge N_{\rm b}$, depending only on $(\beta,\omega,g,\Delta,s,u)$ and given in \eqref{eq:cav-const}, such that (a), (b) and (c) hold, and (e) holds with a function $\varpi$ that is not explicit:
\begin{enumerate}
\item[(a)] (Uniform asymptotics with a rate.) For all $N\ge N_0$, all such $\Lambda$ and all such $S$,
\[
 \Bigl|\frac{D^\Lambda_N(S)}{\varphi_N}-C_1\sum_{x\in S}d_{\Lambda,x}\Bigr|\le K\,N^{-1/16}.
\]
The constants are uniform over the volume, over the graph class and over the position of $S$; no practical threshold $N_0$ is claimed, and the exponent $1/16$ and the size of $K$ are not claimed to be sharp.
\item[(b)] (Weights.) For every finite simple graph $\Lambda$, every $x$ and every $t\in\mathbb R$,
$\mathrm{e}^{-\deg x\,u^2}\le\operatorname{sech}^2\varsigma_x\le 2/(2+\sinh^2\varsigma_x)\le d_{\Lambda,x}\le1$ with $\varsigma_x=\sqrt{\deg x}\,u$, and $1-d_{\Lambda,x}\le\deg x\,u^2/2$ (Proposition~\ref{prop:cavity-weights}(a),(b)); $d_{\Lambda,x}=1$ if and only if $\deg x\cdot t=0$. In particular $d_{\Lambda,x}\ge\ee^{-\Delta u^2}$, and for $N\ge N_0$
\[
 (sC_1\ee^{-\Delta u^2}-KN^{-1/16})\,\varphi_N\ \le\ D^\Lambda_N(S)\ \le\ (sC_1+KN^{-1/16})\,\varphi_N .
\]
\item[(c)] (Paired limits.) Let $\Lambda_k\supset S$ be finite graphs with at most $\Delta$ edges at every vertex such that the full local expectations $\langle A\rangle^{\Lambda_k}_\emptyset$ converge for every $A\in\mathfrak A_S^{\rm ev}$ and, for every $N\ge N_{\rm b}$, the cutoff local expectations $\langle A\rangle^{\Lambda_k}_X$ converge for every $A\in\mathfrak A_S^{\rm ev}$. Then for every $N\ge N_{\rm b}$ the limit $D^\infty_N(S)=\lim_kD^{\Lambda_k}_N(S)$ exists and equals the supremum of the difference of the two limiting local states, and $d_x=\lim_kd_{\Lambda_k,x}$ exists for every $x\in S$, with $\ee^{-\Delta u^2}\le d_x\le1$. For every $N\ge N_0$
\[\begin{gathered}
 \Bigl|\frac{D^\infty_N(S)}{\varphi_N}-C_1\sum_{x\in S}d_x\Bigr|\le K\,N^{-1/16},\qquad\text{hence}\qquad\\
 N^{1/8}\ee^{bN-h\sqrt N}D^\infty_N(S)\longrightarrow C_1\sum_{x\in S}d_x\quad(N\to\infty).
\end{gathered}\]
Here $N$ is fixed first; the limit $k\to\infty$ is taken at fixed $N$, and $N\to\infty$ afterwards.
\item[(d)] (Scope.) The statements are for $u\in\mathcal W_\Delta$, fixed $\Delta$, fixed support size $s$, and fixed $N$ in the limits of (c). The graph-dependent cavity weights $d_{\Lambda,x}$ are not replaced by a common constant, and no claim is made that different graphs have equal coefficients. The rate in (a) is explicit, with $K$ and $N_0$ given by \eqref{eq:cav-const}, and neither the exponent $1/16$ nor $K$ is claimed to be sharp. In (e) the correction $\mathsf A_1N^{-1/4}$ is exact at this order, but $\varpi$ is defined as a supremum that is only shown to tend to zero: no quantitative modulus for the $o(N^{-1/4})$ term, and no explicit $N$ beyond which $\varpi(N)$ lies below a given tolerance, is claimed; the next term of the expansion is not computed, and the remainder is not claimed to have a closed form. Nothing is claimed outside the windows, that is for $u\notin\mathcal W_\Delta$, for growing support or for a rate uniform in $s$, or for the existence, uniqueness or phases of infinite-volume or site-deleted Gibbs limits. Numerical values of $D^\Lambda_N(S)$ at finite $N$ are not part of the statements.
\item[(e)] (Second order.) Let $\mathsf V=2r^2(1+r^4)/[(1-r^2)^2(1+r^2)^2]$ and $\mathsf A_1=\sqrt{\mathsf V/(2h)}>0$ (the constants $V$ and $A$ of \eqref{eq:zr-AV}). There is a function $\varpi$ on the integers $N\ge N_0$, with values in $[0,\infty)$ and $\varpi(N)\to0$ as $N\to\infty$, depending only on $(\beta,\omega,g,t,\Delta,s)$, such that for all $N\ge N_0$ and all $\Lambda$, $S$ as in (a)
\[
 \Bigl|\frac{D^\Lambda_N(S)}{\varphi_N}-C_1\bigl(1+\mathsf A_1N^{-1/4}\bigr)\sum_{x\in S}d_{\Lambda,x}\Bigr|\le\varpi(N)\,N^{-1/4}.
\]
Under the hypotheses of (c) the same holds for $D^\infty_N(S)$ and $d_x$ (at fixed $N$, then $k\to\infty$). Since $d_{\Lambda,x}\ge\ee^{-\Delta u^2}$, the first correction to the leading term is strictly positive, of relative size $\mathsf A_1N^{-1/4}$, uniformly in $\Lambda$ and $S$.
\end{enumerate}
\end{theorem}

\noindent\emph{Proof strategy.}
On each charge-flow window $\mathcal W_\Delta$, the cluster-flow weights satisfy a uniform vertex-weighted bound (summed via the degree-dependent window parameters with a small tilt $a_0>1$), which gives a volume-uniform mixed-versus-full comparison and an exponential-scale one-site tail bound for the full state. Along the site-by-site telescoping path from $U=\emptyset$ to $U=X$, each single-site cutoff step at $x$ splits its cluster words into class $\Xi$ (no copy-$2$ hopping letter at $x$) and class (i) (at least one copy-$2$ letter at $x$). Class-(i) words force an electron charge change at $x$, hence a neutral zero-charge interval on the Duhamel simplex; a heat-kernel normal form and link Duhamel estimate turn typical neutral gaps into a subleading $N^{-\nu_\vartheta}$ gain, while exponentially tilted cluster weights suppress long words. Class-$\Xi$ words vanish up to a small trace correction when $x\notin S$, and decouple $(x,2)$ exactly when $x\in S$ to yield the cavity partition ratio times the one-site difference $L_N$ paired with the cavity state on $\Lambda-x$; interpolating the couplings at $x$ identifies each finite-cutoff ratio with $d_{\Lambda,x}$. Combining this cavity expansion with the one-site high-block localization and pinching yields (a) at $\vartheta=1/8$ and the uniform second-order expansion (e) at $\vartheta=7/16$, while (c) follows from trace-norm Cauchy convergence of the local states. The explicit constants \eqref{eq:cav-const} and the proof of Theorem~\ref{thm:cavity-asymptotic} are in Appendix~\ref{app:cavity-asymptotic-proof}.

\paragraph{Comparison of local moduli.}
Theorem~\ref{thm:exp-modulus} gives an exponential upper bound at fixed
support on the smaller window $|t|\le t_9$. The stretched-exponential
upper bound of Theorem~\ref{thm:local-modulus} remains valid throughout
the larger window $|t|\le t_*$. The exact-rate result does not claim
that an endpoint upper estimate at exponent $b$ is attained.

\paragraph{Comparison with Theorem~\ref{thm:local}.}
That theorem assumes $d\ge2$ and $X=2(g/\omega)^2\ge2$, but applies to
any bounded local observable, without a parity restriction, and to a
strictly larger hopping window. In fact $\log(1+x)\ge x/(1+x)$ for
$x\ge0$ and $\ee^2<9$ give
\[
 t_1=\frac{\log(1+1/(16G\ee^2))}{4\beta}
 \ge \frac{1}{4\beta(144G+1)}>t_*.
\]
Its displayed constant $C_k=(512/15)\ee^{19k/60}$ is exponential in the
support size $k$. With fixed parameters, the leading term of its $z_N$
is $2\sqrt{m-1}K/\sqrt{N+1}$ in that theorem's notation, of order
$(N+1)^{-1/8}$. Hence $v_N$ is of order $(N+1)^{-1/16}$ and the stated
rate at fixed support is of order $(\log(N+1))^{-1/2}$.
Theorem~\ref{thm:local-modulus} instead covers all real $g$ and $d\ge1$
for even observables. Its localization term is linear in $|\partial S|$,
but the other terms depend on $|S|$ through $M$ and $m$; there is no
claim of an overall boundary-linear prefactor. The faster rate here
compares the displayed upper bounds at fixed support, not their
optimality.

\section{Cavity weights}\label{sec:cavity-weights}

\subsection{Setting and statement}\label{sec:cw-setting}

Let $\Lambda$ be a finite simple graph. We use the same letter for its vertex set, write $E$ for its edge set, $d_x$ for the degree of $x\in\Lambda$, and keep the Hamiltonian of the model section, which is defined on every finite simple graph:
\[\begin{gathered}
H=H_{\rm ons}+tY,\qquad
H_{\rm ons}=\sum_{x\in\Lambda}h_x,\quad
h_x=\omega n_x+gq_x(b_x+b_x^*),\qquad\\
Y=-\sum_{\{y,z\}\in E}\sum_\sigma(c_{y\sigma}^*c_{z\sigma}+c_{z\sigma}^*c_{y\sigma}),
\end{gathered}\]
with $n_x=b_x^*b_x$, $q_x=n_{x\uparrow}+n_{x\downarrow}-1$ and $n_{x\sigma}=c_{x\sigma}^*c_{x\sigma}$. The \emph{full model} lives on $\mathcal H=\mathcal F\otimes\bigotimes_{x}\ell^2(\mathbb N_0)$, where $\mathcal F$ is the fermion Fock space over $\Lambda\times\{\uparrow,\downarrow\}$. A \emph{capped model} is given by caps $\mathbf N=(N_x)_{x\in\Lambda}$ with $N_x\in\{0,1,2,\dots\}\cup\{\infty\}$, the projection $P_{\mathbf N}=\prod_x\mathbf 1_{[0,N_x]}(n_x)$, and the Hamiltonian $P_{\mathbf N}HP_{\mathbf N}$ on $P_{\mathbf N}\mathcal H$. All caps equal to $N$ gives $H_N$ of the model section, and all caps equal to $\infty$ gives the full model. Since $Y$ involves only fermion operators, it commutes with $P_{\mathbf N}$.

Write $Y=Y_{\rm inc}+Y_{\rm env}$, where $Y_{\rm inc}$ collects the $d_x$ edges containing a fixed site $x$ and $Y_{\rm env}$ the other edges. Put
\[
T_x=tY_{\rm inc},\qquad H_{\rm dec}=H_{\rm ons}+tY_{\rm env}=H-T_x ,
\]
so that $H_{\rm dec}$ is $H$ with $x$ cut off from its neighbours. In a capped model all three operators are compressed by $P_{\mathbf N}$ and all traces are taken on $P_{\mathbf N}\mathcal H$, with the same $\mathbf N$ in the numerator and the denominator below. The \emph{cavity weight} of $x$ is
\begin{equation}\label{eq:cw-weight}
w_x=\frac{\Tr\ee^{-\beta H_{\rm dec}}}{\Tr\ee^{-\beta H}} .
\end{equation}
In the full model $H_{\rm dec}=h_x+H_{\Lambda\setminus x}$ with commuting even summands, so $\Tr\ee^{-\beta H_{\rm dec}}=Z_1Z_{\Lambda\setminus x}$ and $w_x=Z_1Z_{\Lambda\setminus x}/Z_\Lambda$, where $Z_1=\Tr\ee^{-\beta h_x}$ and $Z_{\Lambda\setminus x}$, $Z_\Lambda$ are the partition functions of the graphs $\Lambda\setminus x$ and $\Lambda$.

We use $b=\beta\omega$, $\gamma=\beta g^2/\omega$, $\alpha=g/\omega$ (so $\alpha^2=\gamma/b$), $u=\beta\abs t$, and
\[
\varsigma_x=\sqrt{d_x}\,u .
\]
Define, for $v\in[0,1]$,
\[
A_\gamma(v)=\frac{\ee^{-\gamma v}+\ee^{-\gamma(1-v)}}{1+\ee^{-\gamma}}=\frac{\cosh(\gamma(v-\frac12))}{\cosh(\gamma/2)},\qquad
F_b(v)=\frac{(1-\ee^{-bv})(1-\ee^{-b(1-v)})}{1-\ee^{-b}},
\]
\[
c_{\rm cav}(b,\gamma)=\frac12\int_0^1A_\gamma(v)^2\exp\Bigl[-2\frac{\gamma}{b}F_b(v)\Bigr]dv .
\]
For $g=0$ we have $\gamma=0$, $A_0\equiv1$, the exponent vanishes and $c_{\rm cav}(b,0)=\frac12$.

\begin{proposition}[Cavity weights]\label{prop:cavity-weights}
Let $\Lambda$ be a finite simple graph, $\beta,\omega>0$, $g,t\in\mathbb R$ and $x\in\Lambda$. Let $w_x$ be the cavity weight~\eqref{eq:cw-weight} of the full model or of a capped model with arbitrary caps $\mathbf N$.
\begin{enumerate}
\item[(a)] \textup{(Spectral Jensen upper bound.)} $0<w_x\le1$, and $w_x=1$ if and only if $d_xt=0$.
\item[(b)] \textup{(Even-multiplicity Dyson lower bound and an all-$u$ envelope.)} For all real $t$,
\[
1-w_x\ \le\ \frac{\sinh^2\varsigma_x}{2+\sinh^2\varsigma_x}\ \le\ \frac{d_xu^2}{2},
\qquad
w_x\ \ge\ \frac{2}{2+\sinh^2\varsigma_x}\ \ge\ \operatorname{sech}^2\varsigma_x\ \ge\ \ee^{-d_xu^2}\ \ge\ 1-d_xu^2 .
\]
If $d_xt\ne0$ the inequalities $\frac{\sinh^2\varsigma_x}{2+\sinh^2\varsigma_x}<\frac{d_xu^2}2$ and $\frac{2}{2+\sinh^2\varsigma_x}>\operatorname{sech}^2\varsigma_x>\ee^{-d_xu^2}>1-d_xu^2$ are strict, and $w_x<1$. If $d_xt=0$ all quantities equal their trivial values, $w_x=1$. The bounds depend on $(\Lambda,x)$ only through $d_x$, and not on $g$, $\omega$, $\beta$ separately, nor on the caps.
\end{enumerate}
In the remaining parts $w_x$ is the weight of the \emph{full} model.
\begin{enumerate}
\item[(c)] \textup{(Second-order coefficient.)} For fixed $\Lambda$, $\beta,\omega,g$ and either sign of $t$,
\[
\lim_{t\to0}\frac{1-w_x}{(\beta t)^2}=d_x\,c_{\rm cav}(b,\gamma),\qquad 0<c_{\rm cav}(b,\gamma)\le\frac12,
\]
with $c_{\rm cav}(b,\gamma)=\frac12$ if and only if $g=0$. For $g\ne0$ one has
$c_{\rm cav}(b,\gamma)\le\dfrac{1+\sinh\gamma/\gamma}{2(1+\cosh\gamma)}$. The error is $O(u)$ with a constant depending on $\Lambda$ (through $\abs E$), $\beta,\omega,g$.
\item[(d)] \textup{(Sharpness of $\tfrac12$.)} For each $b>0$, $\sup_{g\ne0}c_{\rm cav}(b,\gamma)=\frac12$, and the supremum is not attained; for example $\gamma=b/n^2$, i.e.\ $g=\omega/n$, gives $c_{\rm cav}\to\frac12$. Consequently no constant $\kappa<\frac12$ satisfies $1-w_x\le\kappa d_xu^2$ for all $\Lambda,x,\beta,\omega,g,t$. For a single edge and $g=0$ one has exactly $w_x=\operatorname{sech}^4(u/2)$.
\item[(e)] \textup{(The second-order coefficient is not an all-$u$ envelope.)} Let $\Lambda$ be a single edge $\{x,y\}$, $\beta=1$, $\omega=12800$, $g=1280$, $t=8$. Then $b=12800$, $\gamma=128$, $\alpha^2=\frac1{100}$, $u=8$, $d_x=1$, and
\[
d_xc_{\rm cav}(b,\gamma)u^2<\frac{65}{256}<\frac{13}{50}<1-w_x .
\]
Hence $1-w_x\le d_xc_{\rm cav}(b,\gamma)u^2$ fails at this finite parameter point.
\end{enumerate}
\end{proposition}

\paragraph{Scope.}
Parts~(a) and~(b) hold in the full model and in every capped model, for every finite simple graph and all real $g,t$. They are the only parts used for volume-uniform statements. Parts~(c), (d), (e) are statements about the full oscillator at fixed finite graph and fixed parameters; no capped analogue is claimed. In~(c) the remainder constant grows with $\abs E$ (see~\eqref{eq:cw-remainder}), so this remainder estimate is not volume-uniform, and no volume-uniform Taylor expansion is claimed or used; in particular $c_{\rm cav}$ is a small-$u$ coefficient at fixed graph and, by~(e), not a bound valid for all $u$. We do not claim that $\frac12$ or $c_{\rm cav}$ is the optimal coefficient in an all-$u$ envelope for a given parameter pair $(b,\gamma)$: (b) is an envelope with the universal constant $\frac12$ that is sharp by~(d), while (e) shows that the pointwise coefficient cannot replace it.

\noindent\emph{Notation correspondence and proof strategy.}
In the full model the cavity weight $w_{\Lambda,x}=w_x$ of~\eqref{eq:cw-weight} coincides with the cavity partition ratio $d_{\Lambda,x}$ of Definition~\ref{def:cavity-ratio} and Theorem~\ref{thm:fg-asymptotic} ($w_{\Lambda,x}=w_x=d_{\Lambda,x}$), and the scale factor $F_N$ below coincides with $\varphi_N$ of Theorems~\ref{thm:zero-limit} and~\ref{thm:cavity-asymptotic} ($F_N=\varphi_N$). Expanding $\ee^{-\beta H}$ around $H_{\rm dec}$ in a trace-norm Dyson series, part~(a) follows from spectral Jensen in a joint eigenbasis of $H_{\rm dec}$ and the fermion parities $\Pi_\sigma$, which kill the diagonal matrix elements of $T_x$. Writing $T_x=-t\sqrt{d_x}(J_\uparrow+J_\downarrow)$ with $J_\sigma^2=E_\sigma$ and applying a projected H\"older estimate shows that only words with even spin counts survive, each bounded by $\frac12 Z_{\rm dec}$, giving the universal $\sinh^2\varsigma_x$ lower bound and all-$u$ envelope in~(b). Part~(c) evaluates the quadratic term in $t$ via coherent-state mixed oscillator traces, part~(d) takes $g=\omega/n\to0$, and part~(e) pairs a variational lower bound on $Z$ for a single edge with an upper bound on $c_{\rm cav}$. The tools and the proof of Proposition~\ref{prop:cavity-weights} are in Appendix~\ref{app:cavity-weights-proof}.

\subsection{Consequence for the cutoff comparison}\label{sec:cw-cutoff}

Let $F_N=N^{-1/8}\exp(-bN+h\sqrt N)$ with $h=2\abs{g/\omega}\sinh b$ (so $F_N=\varphi_N$), fix $g\ne0$ and an integer $s\ge1$, and let $D_N^\Lambda(S)=\sup_{\|A\|\le1,\ A\in\mathfrak A_S^{\rm ev}}|\langle A\rangle-\langle A\rangle_N|$ for a set $S\subset\Lambda$ of size $s$, and $R_N^\Lambda(S)=D_N^\Lambda(S)/F_N=N^{1/8}\ee^{bN-h\sqrt N}D_N^\Lambda(S)\ge0$. Let $C_1=C_\infty(1)$ be the constant of the zero-hopping limit theorem. Let $\Delta\ge2$, and let $\mathcal G$ be a class of finite simple graphs of maximum degree at most $\Delta$; $w_{\Lambda,x}$ denotes the full-model cavity weight~\eqref{eq:cw-weight}. We use the exact-correction theorem of this paper only through the following hypothesis.
\begin{itemize}
\item[(E)] $\displaystyle\lim_{N\to\infty}\ \sup_{\Lambda\in\mathcal G}\ \sup_{S\subset\Lambda,\,\abs S=s}\ \Bigl|R_N^\Lambda(S)-C_1\sum_{x\in S}w_{\Lambda,x}\Bigr|=0 .$
\end{itemize}
(E) is the content of Theorem~\ref{thm:cavity-asymptotic} on the charge-flow windows of Theorem~\ref{thm:two-copy-window}, for $g\ne0$ and graphs of maximum degree at most $\Delta$; the weight $w_{\Lambda,x}=Z_1Z_{\Lambda\setminus x}/Z_\Lambda$ is the ratio there. That theorem gives an explicit conservative $O(N^{-1/16})$ rescaled remainder. Outside those windows nothing in this section asserts (E).

\begin{proposition}[Cutoff comparison with cavity weights]\label{prop:cavity-cutoff}
Fix $\beta,\omega>0$, $g\ne0$, $t\in\mathbb R$ and an integer $s\ge1$, suppose that $\mathcal G$ contains a graph with at least $s$ vertices, and assume (E). Then $C_1\ge0$, and for every $\varepsilon>0$ there is $N_0$ such that for all $N\ge N_0$, all $\Lambda\in\mathcal G$ and all $S\subset\Lambda$ with $\abs S=s$,
\[
sC_1\frac{2}{2+\sinh^2(\sqrt\Delta\,u)}-\varepsilon\ \le\ sC_1-C_1\sum_{x\in S}(1-w_{\Lambda,x})-\varepsilon\ \le\ R_N^\Lambda(S)\ \le\ sC_1+\varepsilon,
\]
and $C_1\sum_{x\in S}(1-w_{\Lambda,x})\le\frac{C_1}2u^2\sum_{x\in S}d_x\le\frac{sC_1}2\Delta u^2$. In particular
\[
sC_1\max\Bigl\{\frac{2}{2+\sinh^2(\sqrt\Delta\,u)},\ 1-\frac{\Delta u^2}2\Bigr\}\le\liminf_{N\to\infty}\inf_{\Lambda,S}R_N^\Lambda(S)\le\limsup_{N\to\infty}\sup_{\Lambda,S}R_N^\Lambda(S)\le sC_1,
\]
uniformly in the volume. If (E) holds for one fixed pair $(\Lambda,S)$ and for all $t\ne0$ with $\abs t$ small, then $\rho_t=\lim_{N\to\infty}R_N^\Lambda(S)$ exists, and the iterated limit \textup{(}$N\to\infty$ first, then $t\to0$\textup{)}
\[
\lim_{t\to0}\frac{sC_1-\rho_t}{(\beta t)^2}=C_1\,c_{\rm cav}(b,\gamma)\sum_{x\in S}d_x
\]
exists.
\end{proposition}
The proof of Proposition~\ref{prop:cavity-cutoff} is in Appendix~\ref{app:cw-cutoff-proof}.

For a sequence of finite graphs, assume convergence of the full local states
and, for each fixed $N\ge N_{\rm b}$, of the cutoff local states, including the marked singleton restrictions;
write $d_x^-=\liminf_\Lambda\deg_\Lambda(x)$. On the charge-flow
window for the relevant degree cap, the corresponding paired-limit
rescaled error obeys
\[
 sC_1-\frac{C_1u^2}{2}\sum_{x\in S}d_x^-
 \le\liminf_{N\to\infty}R_N^\infty(S)
 \le\limsup_{N\to\infty}R_N^\infty(S)\le sC_1 .
\]
Indeed Theorem~\ref{thm:cavity-asymptotic}, applied to each singleton,
gives convergence of each $w_{\Lambda,x}$ along the sequence. Taking a
degree-liminf subsequence separately for each $x$ in the bound
$1-w_{\Lambda,x}\le\deg_\Lambda(x)u^2/2$ gives the stated degree-sensitive
estimate, while its uniform remainder passes through the paired limits.
No existence of those limits is asserted.

\paragraph{Scope of the consequence.}
The volume-uniform statements in Proposition~\ref{prop:cavity-cutoff} use only parts (a) and (b) of Proposition~\ref{prop:cavity-weights}, whose bounds depend on $d_x\le\Delta$ and $u$ alone. The iterated limit in the last statement is a limit at a fixed finite graph with $N$ taken to infinity first; it is not exchanged with the volume, because the remainder in~\eqref{eq:cw-remainder} depends on $\abs E$, and the limit of $R_N^\Lambda(S)$ and the limit $t\to0$ are paired only where (E) provides the first limit. Part (e) shows that the pointwise second-order coefficient cannot replace the envelope of part (b): at the parameters of (e), $w_x<1-\frac{13}{50}<1-c_{\rm cav}d_xu^2$, so $1-c_{\rm cav}d_xu^2$ is not a lower bound for $w_x$ at every $u$, whereas $2/(2+\sinh^2\varsigma_x)$ is. We make no claim about $R_N^\Lambda(S)$ outside the window of (E), about optimal all-$u$ coefficients at given $(b,\gamma)$, or about phases or long-range order.

\section{All-hopping bounds and fixed-graph cavity asymptotics}\label{sec:all-hopping-fg}

\begin{proposition}[Diagonal tails have a smaller coefficient]
\label{prop:diagonal-tail}
Under the assumptions of Theorem~\ref{thm:all-hopping}, let
$Q_{z,N}=\mathbf1_{\{n_z>N\}}$ and
\[
 T_{\rm h}=\frac{4\ee^{\beta(B_{\rm h}+I_{\rm h})+S_{\rm h}}}
 {Z_1(1-\ee^{-b/2})}.
\]
For $N+1\ge4a/b^2$, uniformly in finite volume and local limits,
\[
 \langle Q_{z,N}\rangle\le
 T_{\rm h}\ee^{-b(N+1)+2\sqrt{a(N+1)}}.
\]
Since $2\sqrt a<h$, no fixed polynomial loss makes this diagonal
tail attain the lower coefficient $h$; the theorem's witness is
off diagonal.
\end{proposition}

\begin{proposition}[Finite-volume all-hopping upper bound]
\label{prop:finite-volume-power}
Under the assumptions of Theorem~\ref{thm:all-hopping}, let
$W_{\rm b},N_{\rm b}$ be defined in Theorem~\ref{thm:sqrt-correction}.
For every $N\ge N_{\rm b}$ and every allowed finite volume $\Lambda$,
\[
 D_N(S)\le\min\left\{2,\,
 |\Lambda|\,2\ee^{\beta(B_{\rm h}+I_{\rm h})}W_{\rm b}
 N^{-1/8}\ee^{-bN+h\sqrt N}\right\}.
\]
Combined with Theorem~\ref{thm:all-hopping}, this gives the exact
two-sided power $-1/8$ for each fixed finite volume at every real $t$.
The upper bound is not uniform in volume and does not pass to an
infinite-volume limit. It does not establish a volume-uniform upper
bound outside the hopping window.
\end{proposition}

\begin{proposition}[Endpoint obstruction]\label{prop:endpoint}
Fix $\beta,\omega>0$, $g\ne0$ and any real $t$. In every allowed
finite volume and every paired local limit, no finite $C>0$ and real
$m$ satisfy $D_N(S)\le C(N+1)^m\ee^{-bN}$ for all $N\ge0$, for
any nonempty finite $S$. The same holds for the onsite supremum.
\end{proposition}

\subsection{Exact cavity asymptotics on a fixed graph at arbitrary hopping}\label{sec:fg-asymptotic}

\begin{remark}
Theorem~\ref{thm:cavity-asymptotic} holds on its charge-flow windows
uniformly at fixed degree bound and support size, also for the stated
paired limits. Theorem~\ref{thm:fg-asymptotic} removes the restriction on
$\beta|t|$ at the cost of constants depending also on the graph's
vertex count, edge count and maximum degree. It has the same explicit
leading-order exponent and the same positive relative correction, but
no volume uniformity or paired-limit
conclusion. The explicit rate compares the rescaled error to its leading
coefficient, not to the expansion including the correction.
\end{remark}

The proof sums the single-copy words with and without a hop at the site
being cut. A surviving occupation chain of an incident word has a neutral
interval, which gains a power of $N$ after averaging over the gaps. At
fixed graph the factorial series preserves this gain at all orders. The
nonincident words factor into the one-site heat defect and the cavity heat
operator, producing the partition ratio after normalization. Orthogonal
blocks with exactly one high support-site oscillator separate the site
contributions in trace norm at both displayed orders. The proof is in
Appendix~\ref{app:fg-proof}.

\section{Products of centered onsite observables}\label{sec:products}

We use the original-frame Holstein Hamiltonian and bare oscillator Galerkin
cutoff, on a finite simple even periodic $d$-torus with $d\geq 2$,
$\beta,\omega>0$, real $g,t$, and $X=2(g/\omega)^2\geq 2$. The trace is
 grand canonical on the entire spinful electron Fock space, with no chemical

\paragraph{Detailed estimates and theorem statements.}
Write $\rho_x$ and $\sigma_{x,N}$ for the normalized onsite full Gibbs density and the zero-extended normalized onsite bare-cutoff density. Put
\[
 t_3=\frac1{4\beta(144G+1)},\qquad
 t_6=\frac1{4\beta(4096G+1)}.
\]
The product results, including their exact hypotheses and proofs, are given in Appendices~\ref{sec:products} and~\ref{sec:clustering}.

The interacting cutoff expectation $\langle\cdot\rangle_N^{\mathrm{bare}}$
is the expectation $\langle\cdot\rangle_N$ defined above: it uses the
compression of the observable and the Gibbs density of the compressed
Hamiltonian, not a projection of the full Gibbs density. All observables
below may be non-self-adjoint.

\begin{theorem}\label{thm:products}
Let $S$ consist of $k\geq 1$ distinct sites. At each $x\in S$ choose a
bounded even onsite operator $A_x$ that changes sign under interchange of the
two electron spin modes, with the oscillator unchanged. Put
$B=\prod_{x\in S}A_x$. For every $N\geq 0$, every allowed volume and
$|t|\leq t_3$,
\[
 \bigl|\langle B\rangle_N^{\mathrm{bare}}-\langle B\rangle\bigr|
 \leq \frac{512}{15}\sqrt{k}\,\|B\|\sqrt{r_N}
 \leq \frac{512}{15}k\,\|B\|\sqrt{r_N}.
\]
The sites need not be separated, and $\|B\|=\prod_{x\in S}\|A_x\|$.
\end{theorem}

\begin{theorem}\label{thm:centered}
Let $S$ and $B$ be as above, but replace spin antisymmetry by the hypotheses
that each $A_x$ is bounded, onsite and even, and that
\begin{equation}\label{eq:prod-two-means}
 \operatorname{Tr}(\rho_x A_x)=\operatorname{Tr}(\sigma_{x,N}A_x)=0
 \qquad (x\in S).
\end{equation}
Then for every $N$ for which these hypotheses hold, every allowed volume
and $|t|\leq t_3$,
\[
 \bigl|\langle B\rangle_N^{\mathrm{bare}}-\langle B\rangle\bigr|
 \leq \frac{512}{15}\,\|B\|r_N.
\]
The factors may depend on $N$. Along any sequence satisfying the hypotheses,
$\|B\|r_N\to 0$ suffices for the difference to tend to zero.
\end{theorem}

\paragraph{Examples and scope.}
Theorem~\ref{thm:centered} contains the spin-odd class, and also includes
products of the spin-even charges $n_{x,\uparrow}+n_{x,\downarrow}-1$.
The onsite charges $+1$ and $-1$ have equal electronic scalar weights and
oscillator Hamiltonians related by phonon parity, which commutes with
$p_N$. They have opposite contributions to the mean, and the charge-zero
sector contributes zero. Thus the charge factors obey
\eqref{eq:prod-two-means} for every $N$.

For adjacent $x,y$, the product of their spin densities
$n_{x,\uparrow}-n_{x,\downarrow}$ and $n_{y,\uparrow}-n_{y,\downarrow}$
is not symmetry-forced to vanish. Its full-state numerator has zero
constant and first-order Taylor coefficients at $t=0$. A traced
second-order term must return to the original electronic configuration;
the second hop must reverse the first on the same bond and for the same
spin. On any bond other than $xy$ one marked site remains untouched and
gives zero. The diagonal product is nonzero only if $x$ and $y$ are both
singly occupied. Parallel spins cannot hop, whereas each opposite-spin
configuration allows two hops, to an empty and a doubly occupied site.
The return gives a positive squared hopping matrix element times the
original spin-density value $-1$. In the interior of the ordered time
simplex, cyclicity combines the initial and final oscillator heats in
the original electronic sector. The oscillator trace then has the form
$\operatorname{Tr}(UV)$ for two positive faithful heat operators $U,V$;
it is strictly positive by positivity of $U^{1/2}VU^{1/2}$ and its trace.
The numerator's second-order coefficient is therefore strictly negative.
Since the zeroth-order denominator is positive, the expectation has a
strictly negative $t^2$ coefficient as well.

For arbitrary even factors the two onsite means need not agree, and this
argument does not give a size-independent comparison for uncentered
products. General-observable clustering is established separately in
Theorem~\ref{thm:general-clustering}. In particular, the
small onsite trace distance cannot be replaced by a small bounded
relative defect. For a single site write $\rho=\rho_x$ and
$\sigma_N=\sigma_{x,N}$. If a bounded $D_N$ satisfies
$\sigma_N-\rho=\rho^{1/2}D_N\rho^{1/2}$, choose a unit $\phi$ in the
discarded subspace. Faithfulness of $\rho$ implies that
$\psi=\rho^{1/2}\phi/\|\rho^{1/2}\phi\|$ is defined, and
$\langle\psi,D_N\psi\rangle=-1$ by $\sigma_N\phi=0$. Thus
$\|D_N\|\geq1$ for every finite $N$ even though
$\|\sigma_N-\rho\|_1\to0$. This obstructs a small bounded-defect estimate,
not a comparison that uses cancellations or trace-norm data directly.

\section{Weakly biased products and clustering}\label{sec:clustering}

\begin{theorem}\label{thm:biased}
In the original-frame grand-canonical model above, take a finite simple even
$d$-torus with $d\ge2$, $\beta,\omega>0$, real $g,t$ and $X=2(g/\omega)^2\ge2$.
Fix a bare Galerkin cutoff $N\ge0$ and a set $S$ of $k\ge1$ distinct sites.
Let $B=\prod_{x\in S}A_x$, where each $A_x$ is a bounded, even onsite operator,
not necessarily self-adjoint. Suppose that, for all $x\in S$,
\begin{equation}\label{eq:bias-hypothesis}
 \abs{\Tr(\rho_x A_x)}\le \frac{\norm{A_x}}{64},\qquad
 \abs{\Tr(\sigma_{x,N}A_x)}\le \frac{\norm{A_x}}{64}.
\end{equation}
The two means need not agree. If $|t|\le t_3$, then
\[
 \abs{\langle B\rangle_N-\langle B\rangle}
 \le \frac{65536}{15}\norm B\,r_N.
\]
The constant does not depend on $N$, the torus, $d$ or $k$. The factors may
vary with $N$; in particular, the difference tends to zero along sequences
for which \eqref{eq:bias-hypothesis} holds and the product norms stay bounded.
\end{theorem}

The weak-bias condition contains the simultaneously centered class of
Theorem~\ref{thm:centered}, including the spin-antisymmetric factors of
Theorem~\ref{thm:products}. It also allows genuinely different means. To see
this, let $q_x=n_{x\uparrow}+n_{x\downarrow}-1$. The two sectors $q_x=\pm1$
have equal scalar terms, and their oscillator Hamiltonians are exchanged
by oscillator parity $b_x\mapsto-b_x$, which commutes with $p_{N,x}$.
Their full and compressed onsite heat traces are therefore equal; the
$q_x=0$ sectors contribute zero to the trace with $q_x$. Both onsite means
of $q_x$ vanish. For real $0<|c|\le1/64$, the even factor $q_x+c\mathbf1$
has both means $c$ and norm $1+|c|$, and satisfies
\eqref{eq:bias-hypothesis}. For unequal means take $A_x=q_x+p_{N,x}/128$.
The commuting factors have joint eigenvalues giving $\norm{A_x}=129/128$.
Writing $\mu_N=\Tr(\rho_xp_{N,x})$, faithfulness and the nonzero range and
complement of $p_{N,x}$ give $0<\mu_N<1$. The means are respectively
$\mu_N/128$ and $1/128$, both at most $\norm{A_x}/64$. They are different,
so this factor cannot be written as a scalar plus a simultaneously
centered factor.

\begin{theorem}\label{thm:clustering}
Use the same original-frame model and parameter restrictions as in
Theorem~\ref{thm:biased}. Let $\langle\cdot\rangle_*$ denote either the full
Gibbs expectation or the bare cutoff expectation at any $N\ge0$, and let
$\tau_x$ be the corresponding onsite reference density ($\rho_x$ or
$\sigma_{x,N}$). Let $S_1,S_2$ be nonempty disjoint site sets, with graph
distance $D=\operatorname{dist}_\Lambda(S_1,S_2)$, and set
$B_i=\prod_{x\in S_i} A_x$ with bounded, even onsite factors. Assume
$\abs{\Tr(\tau_x A_x)}\le\norm{A_x}/64$ on $S_1\cup S_2$. If $|t|\le t_6$,
then the equal-time correlation satisfies
\[
 \abs{\langle B_1B_2\rangle_*-
           \langle B_1\rangle_*\langle B_2\rangle_*}
 \le 10000\norm{B_1}\norm{B_2}\,2^{-D}.
\]
The constant is independent of cutoff, torus, dimension and support
sizes. Only the means in the chosen ensemble are constrained; the factors
may depend on $N$. For fixed model parameters, a fixed choice of ensemble
(full or cutoff, with $N$ fixed in the cutoff case), and fixed local
operators $A_x$ on fixed finite lattice supports $S_1,S_2$, the connected
correlation converges along tori whose periods all tend to infinity.
More generally, for fixed supports the estimate passes to any existing
limit under the uniform hypotheses, using uniform bounds on the product
norms if the operators vary. This does not assert convergence for
arbitrarily $N$-dependent operators along growing tori.
\end{theorem}

The cutoff comparison above does not cover arbitrary uncentered products.
Theorem~\ref{thm:general-clustering} gives minimum-boundary clustering
for general bounded even observables, without weak-bias assumptions.

\section{Obstructions and open questions}\label{sec:obstructions}
A global comparison can fail to be useful even when local marginals converge. At zero hopping and $g/\omega=1$, the oscillator ground state in the vacuum-electron sector is a coherent state. Its one-site retained probability is $p=\ee^{-1}\sum_{j=0}^{N}1/j!<1$; for $v$ sites the pure-state trace distance from its normalized product projection is $2\sqrt{1-p^v}\to2$ at fixed $N$. This does not contradict a local theorem.

\begin{proposition}[Obstruction to a generic absolute source sum]\label{prop:obstruction}
There are finite commuting spin systems with a single onsite swap and a norm-one source on $k+1$ sites for which the absolute normalized connected-source sum is at least $|\varepsilon|\theta^r(1+q^2)^{k/2}/\sqrt3$, where $r\ge1$ and $q,\theta\in(0,1)$ are fixed. This is not a counterexample to the Holstein local bound.
\end{proposition}
\begin{proof}
Take a path from $y$ to $x_0$ of length $r$ and $k$ disjoint edges $(x_i,z_i)$. Use Ising spins, product reference means zero except $\mathbb E z_i=m\in(0,1)$, and interaction $-h s_vs_w$ on the displayed edges. Set $\theta=\tanh(\beta h)$ and $q=m\theta$, and change the mean at $y$ from zero to $\varepsilon$, where $|\varepsilon|\le1$. For $B=s_{x_0}f(s_{x_1},\ldots,s_{x_k})$ with $f$ a sign function, define the Fourier coefficients
\[
 \widehat f(A)=2^{-k}\sum_{s\in\{-1,1\}^k}f(s)\chi_A(s),
 \qquad \chi_A(s)=\prod_{i\in A}s_i.
\]
Exact normalization gives $x_0$ mean $\varepsilon\theta^r$ and each $x_i$ mean $q$, independently across the disconnected components. Thus the difference of normalized expectations is
\[
 \Delta_y\langle B\rangle
 =\varepsilon\theta^r\sum_{A\subseteq[k]}q^{|A|}\widehat f(A).
\]
This is the normalized marked-source expansion: the common source mark joins $x_0$ and all $x_i$, the path joins the defect at $y$ to that mark, and the selected spectator edges are indexed by $A$. Its terms after exact denominator cancellation are precisely $\varepsilon\theta^r q^{|A|}\widehat f(A)$. In contrast, the signed physical response obeys $|\Delta_y\langle B\rangle|\le|\varepsilon|\theta^r$ because $|f|\le1$.

Choose independent random signs $a_A$ and put $P_a(s)=\sum_Aa_Aq^{|A|}\chi_A(s)$. Then $\mathbb E_aP_a^2=(1+q^2)^k$ and $\mathbb E_aP_a^4\le3(\mathbb E_aP_a^2)^2$. Hölder interpolation gives $\mathbb E_a|P_a|\ge(1+q^2)^{k/2}/\sqrt3$. Some choice of signs has the same lower bound after averaging over $s$. Setting $f=\operatorname{sign}P_a$, with $\operatorname{sign}0=1$, gives the duality
\[
 \sum_A q^{|A|}|\widehat f(A)|
 \ge\sum_Aa_Aq^{|A|}\widehat f(A)
 =2^{-k}\sum_s|P_a(s)|
 \ge \frac{(1+q^2)^{k/2}}{\sqrt3}.
\]
Consequently the termwise absolute sum grows exponentially in $k$, while the signed physical response remains bounded by $|\varepsilon|\theta^r$. Cancellations are essential for this expansion; the example is not a counterexample to a model-specific bound.
\end{proof}

\paragraph{A relative-density obstruction.}
Let $\rho$ be the faithful single-site full Gibbs density and $\sigma_N$ its zero-extended bare-cutoff density, with $Q_N=I-P_N$. Even though $\|\rho-\sigma_N\|_1\to0$, any bounded $D_N$ satisfying $\sigma_N-\rho=\rho^{1/2}D_N\rho^{1/2}$ obeys $\|D_N\|\ge1$. Indeed, for a unit vector $\phi\in Q_N\mathcal H$, faithfulness gives $\psi=\rho^{1/2}\phi/\|\rho^{1/2}\phi\|$, and the cutoff support gives $\langle\psi,D_N\psi\rangle=-1$. Hence the relative defect cannot be bounded by a cutoff-independent constant times the vanishing trace distance. This blocks that bounded-defect argument, not every possible trace-norm response method.

\section{Onsite and polymer estimates}\label{sec:machinery}
The proofs use the following tools. Schatten Hölder gives $\norm{A_1\cdots A_m}_1\le\prod_i\norm{A_i}_{p_i}$ when $\sum_i1/p_i=1$. For positive trace-class $A,B$ and $0<u<1$, the fractional-power estimate, proved in Appendix~\ref{sec:product-proofs}, is
\[
 \norm{A^u-B^u}_{1/u}\le\norm{A-B}_1^u.
\]
For a faithful Gibbs density $\rho$ and a finite-rank density $\sigma$ with finite energy and relative entropy, the quantum Pinsker inequality $\norm{\rho-\sigma}_1^2\le2D(\sigma\Vert\rho)$ is proved in Appendix~\ref{sec:entropy-appendix}, with natural logarithms. We use the hard-core polymer criterion and rooted absolute log-cluster bound in the form proved in Appendix~\ref{sec:kp-appendix}; see \cite{kp,ueltschi} for context. For a finite gas with activities $z_\gamma$, symmetric reflexive incompatibility and $a_\gamma>0$, assume $\sum_{\gamma'\not\sim\gamma}|z_{\gamma'}|\ee^{a_{\gamma'}}\le a_\gamma$. Then the log expansion converges absolutely, and a fixed root $R$ of activity $r$ has total absolute rooted cluster weight at most $|r|\exp(\sum_{\gamma\not\sim R}|z_\gamma|\ee^{a_\gamma})$. Cluster occurrences are labeled and polymer types may repeat. The same estimates apply uniformly to convergent infinite-volume limits.

\begin{lemma}[Onsite trace comparison]\label{lem:onsite}
The densities $\rho_x,\sigma_{x,N}$ satisfy $\norm{\rho_x-\sigma_{x,N}}_1\le v_N$ and $v_N\to0$.
\end{lemma}
\begin{proof}
In each charge sector, write $\mathfrak a$ for the generic one-mode annihilator. The oscillator Hamiltonian is $\omega(\mathfrak a+a)^*(\mathfrak a+a)$ up to its sector scalar, with $a=(g/\omega)q$ and $q\in\{-1,0,1\}$. Let $\psi_j$ be its displaced number eigenvectors. On the span of $\psi_0,\ldots,\psi_j$, $j<m$, the number operator satisfies $\norm{n\psi}\le K\norm\psi$; this follows from Weyl conjugation and $\norm{(\mathfrak a+\mathfrak a^*)\phi}\le2\sqrt{j+1}\norm\phi$ on the first $j+1$ number states. Spectral Markov gives $\norm{(1-p_N)\psi}\le(K/M)\norm\psi$, and $[\mathfrak a,p_N]=-\sqrt M\,|N\rangle\langle M|$ gives $\norm{(\mathfrak a+a)p_N\psi}\le(\sqrt j+K/\sqrt M)\norm\psi$. If $D_N>0$, $p_N$ is injective on this span; the min-max principle bounds the $j$th cutoff eigenvalue by $\omega(\sqrt j+K/\sqrt M)^2/D_N$ above its sector scalar. Its excess over $\omega j$ is at most $\omega z_N$ for $j<m$. Summing these $m$ levels, and then the positive electronic sector weights, gives $Z_N/Z\ge\ee^{-bz_N}(1-\ee^{-bm})$. The cutoff density has relative entropy $\log(Z/Z_N)$ against the full density because the compressed quadratic-form energy agrees on the retained space. Pinsker yields the asserted bound, capped at $2$. Finally $m=O(M^{1/4})$, $K=O(M^{1/4})$, and $z_N=O(M^{-1/8})$, so $v_N\to0$.
\end{proof}

\begin{lemma}[Polymer counting and analytic comparison]\label{lem:polymer}
Let $x=2\beta|t|$, $\delta=\ee^x-1$ and $\delta_2=\ee^{2x}-1$. In either bare or LF frame, the normalized Dyson expansion is a hard-core gas of connected nonempty edge sets $\gamma$, with $|\rho(\gamma)|\le\delta^{|\gamma|}$. A source on $k$ sites and a marked edge set $F$ has activity at most $\norm B\delta^{|F|}$. If $G\ee^2\delta_2\le1/16$, the ordinary activities bounded by $\delta_2^{|\gamma|}$ satisfy the KP condition with size $|V(\gamma)|$, and the one-site KP sum is at most $1/15$.

For the bare comparison on the branch $0<v_N<1$, the ordinary and marked activity differences are bounded by $\eta_{N,k}\delta_2^n$ and $\eta_{N,k}\norm B\delta_2^n$, respectively, for $n$ edges. On $\eta_{N,k}\le1/8$, their affine interpolation has a rooted expansion analytic for $|w|\le1/(4\eta_{N,k})$ and bounded by
\[
 \frac{32}{15}\ee^{19k/60}\norm B.
\]
\end{lemma}
\begin{proof}
Expand in hopping letters. Every ordered word decomposes into vertex-disjoint connected occupied-edge components; even operators on disjoint sites commute, onsite heat traces factorize, and the shuffle decomposition of time simplices gives the exact polymer product. For $n$ distinct edges the surjection count obeys $\sum_m\operatorname{surj}(m,n)x^m/m!=(\ee^x-1)^n$, proving the activity bound. A marked source connects all edge components touching its support and is treated as one root. The source may be inserted by differentiating $\Tr\ee^{-\beta H+zB}$ at $z=0$; cyclicity identifies the derivative with the expectation. Odd observables have zero expectation by fermion parity, and the even part has no larger norm.

A deterministic breadth-first encoding uses at most $\Delta(k+2n)$ binary incidence decisions for a marked $n$-edge set. For one root vertex the count is at most $G^n$; therefore $\sum_{\gamma\ni v}|z_\gamma|\ee^{|V(\gamma)|}\le\sum_{n\ge1}(G\ee^2\delta_2)^n\le1/15$. The KP criterion follows by summing over the root support. For marked sets the number is at most
\[
 \binom{\Delta(k+2n)}n\le(1+u)^{\Delta k}\left(\frac{(1+u)^{2\Delta}}u\right)^n,
 \quad u=\frac1{4\Delta}.
\]
The rooted KP attachment is at most $\exp[(k+2n)/15]$. On the interpolation disk, root activities are at most $2\norm B\delta_2^n$, giving the geometric ratio $Q=\ee^{2/15}(1+u)^{2\Delta}\delta_2/u\le1/16$ and the claimed bound because $(1+u)^{\Delta k}\le\ee^{k/4}$.

For the bare activity comparison, BKS and tensor telescoping yield $\norm{\rho_S^s-\sigma_S^s}_{1/s}\le |S|v_N^s$ for $0<s<1$. An order-$m$ source word has $m+2$ heat gaps; after telescoping and simplex integration their total contribution is at most $(m+1)(m+2)/L_N\le4\cdot2^m/L_N$. Ordinary words have the smaller factor $m(m+1)/L_N$. For $n\le\ell_N$ the word support has at most $k+2n$ sites, so summing surjections bounds the activity difference by $4(k+2\ell_N+2)\delta_2^n/L_N$. For $n>\ell_N$ the two separate endpoint bounds and $\delta_2\ge2\delta$ give $2^{1-\ell_N}\delta_2^n$. These estimates also cover the empty marked root. On $|w|\le1/(4\eta_{N,k})$, the ordinary activities remain within $\delta_2^n$, while all marked activities are bounded by twice their root majorant. Absolute convergence supplies analyticity and the stated bound.
\end{proof}

\begin{proof}[Proof of Theorem~\ref{thm:local}]
The definition of $t_1$ gives $G\ee^2\delta_2\le1/16$. On the small-$\eta$ branch, Cauchy's estimate on the comparison disk and the segment from $0$ to $1$ gives an error at most
\[
 8\eta_{N,k}(32/15)\ee^{19k/60}\norm B,
\]
which is covered by $C_k\norm B\eta_{N,k}$. Otherwise the error is at most $2\norm B\le C_k\norm B$. For the $r_N$ bound, $\eta_{N,k}$ is at most $k$ times the uncapped expression defining $r_N$. If the small-$\eta$ branch holds this gives the result directly; otherwise either that expression is at least $1$ or $8kr_N>1$, and positivity supplies the conclusion. The limit follows from Lemma~\ref{lem:onsite} and $\ell_N/L_N\to0$.
\end{proof}

\begin{proof}[Proof of Theorem~\ref{thm:lf}]
The same expansion applies to the transformed onsite product and transformed edge letters. For a word supported on $S$, the discarded onsite product mass is $a_S=1-(1-h)^{|S|}\le|S|h$. Telescoping normalized heat factors and integrating an order-$m$ source word gives the relative allowance $a_S+(m+1)(m+2)/\log(1/a_S)$; the normalization change contributes $a_S$. If $n\le\ell$, $|S|\le k+2n$ and the logarithmic assumption gives $\log(1/a_S)\ge\beta\omega M/2$. The bound $(m+1)(m+2)\le4\cdot2^m$ and the surjection identity then give activity difference at most $[(k+2\ell+2)h+8/(\beta\omega M)]\delta_2^n$, with an additional $\norm A$ for roots. For $n>\ell$, use the two endpoint bounds and $\delta_2\ge2\delta$, contributing $2^{1-\ell}\delta_2^n$. The coarser source count $2^{\Delta k+1}G^n$ and the $1/15$ KP sum give the analytic majorant $2\ee^k(1+2^{\Delta k+1}/15)\norm A$. Cauchy's estimate as above gives the stated coefficient on the small-$\eta$ branch; on the complementary branch use $2\norm A$. Each term of the stated rate tends to zero.
\end{proof}

\section{Proofs of the product comparisons}\label{sec:product-proofs}
\subsection*{Onsite comparison and activity differences}
The onsite trace-distance bound used in the rate $r_N$ will be denoted by
$v$. To give the estimate explicitly, put $M=N+1$,
$m=\lfloor M^{1/4}\rfloor$, $K=(\sqrt m+|g|/\omega)^2+1$ and
$D=1-(K/M)^2$. If $D\leq 0$, take $v=2$. Otherwise the auxiliaries are
\[
 z=\frac{(\sqrt{m-1}+K/\sqrt M)^2}{D}-(m-1),\qquad
 a=\beta\omega z-\log(1-e^{-\beta\omega m}),\qquad
 v=\min(2,\sqrt{2a}).
\]
Indeed, write $\mathfrak a$ for a generic one-mode annihilator.
In an electronic charge sector the oscillator term, up to its
sector scalar, is $\omega(\mathfrak a+\zeta)^*(\mathfrak a+\zeta)$, with
$\zeta=(g/\omega)(n_\uparrow+n_\downarrow-1)$. On the span of its first
$j+1$ displaced number states, $j<m$, a unit vector $\psi$ satisfies
\[
 \|(\mathfrak a+\zeta)\psi\|\leq\sqrt j,\qquad
 \|\mathfrak a^*\mathfrak a\psi\|\leq j+2|\zeta|\sqrt{j+1}+\zeta^2\leq K.
\]
The bound $\|\mathfrak a^*\mathfrak a\psi\|\leq
j+2|\zeta|\sqrt{j+1}+\zeta^2\leq K$ follows by conjugating
$\mathfrak a^*\mathfrak a$ by the displacement and using
$\|(\mathfrak a+\mathfrak a^*)\varphi\|\leq 2\sqrt{j+1}\|\varphi\|$ on the undisplaced
span. 
With $p_N$ the one-oscillator cutoff projection, the number bound
implies $\|(1-p_N)\psi\|\leq K/M$. The commutator
$[\mathfrak a,p_N]=-\sqrt M\,|N\rangle\langle M|$ gives
$\|(\mathfrak a+\zeta)p_N\psi\|\leq\sqrt j+K/\sqrt M$. For $D>0$ the projection
is injective on the trial span. The min-max principle bounds the $j$th
Galerkin energy, after subtracting the scalar, by
$\omega(\sqrt j+K/\sqrt M)^2/D\leq\omega(j+z)$: the increment over $j$
is nondecreasing in $j$. Summing these first $m$ weights gives a ratio
of Galerkin to full partition functions at least
$e^{-\beta\omega z}(1-e^{-\beta\omega m})$ in each charge sector, and hence
after summing the same positive electronic scalar weights. The energy
expectation of $\sigma_{x,N}$ for the full onsite term equals its
Galerkin energy expectation. Consequently its relative entropy with
respect to $\rho_x$ equals the logarithm of the ratio of the full to the
Galerkin onsite partition function. The Pinsker inequality proved in
Appendix~\ref{sec:entropy-appendix} gives $\|\rho_x-\sigma_{x,N}\|_1\leq v$.
Here $K=O(M^{1/4})$ and expanding the numerator of $z$ gives
$z=O(M^{-1/8})$; hence $v\to 0$. On $v<1$ we use the rate auxiliaries
$L=\log(1/v)$, $\ell=\lfloor\sqrt L\rfloor$, and
\begin{equation}\label{eq:prod-allowance}
 a_N=4(2\ell+3)/L+2^{1-\ell},\qquad
 \eta=4(k+2\ell+2)/L+2^{1-\ell},\qquad a_N\leq\eta\leq k a_N.
\end{equation}
Thus $r_N=\min(1,a_N)$ on this branch and $r_N=1$ for $v\geq1$, as in the
shared rate. For finite $N$, the formula for $v$ is strictly positive;
as $N\to\infty$, $L\to\infty$ and $\ell/L\to0$, so $r_N\to0$.

We record the fractional-power estimate, whose matrix form is attributed
to Birman, Koplienko and Solomyak \cite{bks}. For positive trace-class
$A,C$ and $0<s<1$, with $p=1/s$,
\[
 \|A^s-C^s\|_p\leq\|A-C\|_1^s.
\]
First take $n\times n$ matrices and set $J=C+(A-C)_+=A+(C-A)_+$.
For $x\geq0$ one has
$x^s=c_s\int_0^\infty r^{s-1}x/(x+r)\,dr$, where
$c_s^{-1}=\int_0^\infty u^{s-1}/(1+u)\,du$; this follows by scaling for
$x>0$ and holds directly at $x=0$. For $0<U\leq V$, conjugating by
$U^{-1/2}$ gives a matrix at least $I$, whose inverse is at most $I$ by
diagonalization. Conjugating back gives $V^{-1}\leq U^{-1}$. Therefore
$X(X+rI)^{-1}=I-r(X+rI)^{-1}$ increases in matrix order, and the integral
applied to the eigenvalues gives $A^s\leq J^s$ and $C^s\leq J^s$. In particular
$A^s-C^s\leq J^s-C^s$. The $k$th largest eigenvalue of the left matrix
is at most that of the right: the span of the first $k$ eigenvectors on
the left intersects the span of the last $n-k+1$ on the right,
and a unit vector in that intersection compares the two Rayleigh
quotients. Since $J^s-C^s\geq0$, this gives
\[
 \operatorname{Tr}\bigl((A^s-C^s)_+\bigr)^p
 \leq \operatorname{Tr}(J^s-C^s)^p .
\]
For positive matrices $Y,Z$ and $p\geq1$,
$\operatorname{Tr}(Y+Z)^p\geq\operatorname{Tr}Y^p+\operatorname{Tr}Z^p$.
Indeed $R=(\sqrt Y,\sqrt Z)$ has $RR^*=Y+Z$, while $R^*R$ has diagonal
blocks $Y,Z$. For each positive eigenvalue the maps $R$ and
$R^*/\lambda$ identify the two $\lambda$-eigenspaces. In the combined
eigenbases of the diagonal blocks, scalar Jensen on the spectral
weights of $R^*R$ bounds each diagonal entry of $(R^*R)^p$ below by
the $p$th power of the corresponding diagonal entry of $R^*R$.
Summing proves the trace inequality. Apply it to $Y=C^s$ and
$Z=J^s-C^s$ to bound $\operatorname{Tr}(J^s-C^s)^p$ by
$\operatorname{Tr}(J-C)$. Exchanging $A,C$ bounds the corresponding
negative-part trace by $\operatorname{Tr}(J-A)$. Adding the two gives
$\|A^s-C^s\|_p^p\leq\operatorname{Tr}|A-C|$.

For general $A,C$, let $A_n,C_n$ be their own finite-rank spectral
truncations to the first $n$ positive eigenvalues (or all of them if
there are fewer). Apply the matrix estimate on the common finite
span of their ranges. The trace-norm tails
$\|A-A_n\|_1=\operatorname{Tr}(A-A_n)$ and $\|C-C_n\|_1$ tend to zero.
Also $\|A^s-A_n^s\|_p^p=\operatorname{Tr}(A-A_n)$ by the eigenvalue
expansion and $sp=1$, and the same holds for $C$. Thus both sides
converge by the respective norm triangle inequalities, proving the
estimate in infinite dimension. At $s=1$ it is an equality. In particular,
for any finite set $Y$ of sites, tensor telescoping and the unit Schatten
$1/s$ norms of normalized heat powers give
\begin{equation}\label{eq:prod-heat}
 \|\rho_Y^s-\sigma_{Y,N}^s\|_{1/s}\leq |Y|v^s,
\end{equation}
where the densities are the products over $Y$. These products and the
factorizations below hold in the graded electron algebra: the densities,
hopping letters, and sources used here are even. In particular disjoint
even onsite factors commute and act as tensor factors after ordering the
sites, which gives the stated product norm.

Write $x_*=2\beta|t|$, $\delta=e^{x_*}-1$, and
$\delta_2=e^{2x_*}-1$. Each edge hopping term is even and has norm at most
$2|t|$, since each of its two spin hoppings has norm $|t|$. It commutes
with the oscillator cutoff. The onsite heat is trace class (each
oscillator is displaced in a fixed electronic sector); at finite volume
the Dyson expansion with bounded hopping converges absolutely in trace
norm. In fact, after division by the product onsite partition function,
Schatten H\"older bounds each traced word by the product of the bounded
letter norms, using heat powers with gap lengths summing to one. The
same H\"older estimate before tracing gives trace-norm convergence.

For a nonempty connected bond set $\gamma$, let $z_\gamma$ be the sum of
normalized integrated Dyson words occupying exactly $\gamma$. For a
bounded even source $B$ supported on $S$, introduce one marked insertion
by differentiating the exponential with exponent $-\beta H+\xi B$ at
$\xi=0$. Let $b_B(F)$ be the activity of the marked component, for a bond
set $F$ whose every connected component touches $S$, including $F=\varnothing$.
A word with $j$ hopping letters has ordered simplex volume $1/j!$ after
summing the $j+1$ mark positions; the source has no factor of $\beta$.
If $n$ distinct bonds are occupied, the sum over onto assignments of $j$
letters to them, with weights $x_*^j/j!$, is $(e^{x_*}-1)^n$: group the
assignments by their positive multiplicities on the $n$ bonds. It follows
that at both endpoints
\begin{equation}\label{eq:prod-activity-size}
 |z_\gamma|\leq\delta^{|\gamma|},\qquad
 |b_B(F)|\leq\|B\|\delta^{|F|}.
\end{equation}
For an empty set the zeroth power is one, including at $t=0$.
In a cutoff word the projections needed to compress the source are
already supplied by adjacent positive powers of $\sigma_{Y,N}$, and the
hopping acts unchanged on retained vectors. No identification of a
compressed full heat kernel with a Galerkin heat kernel is used.

For $v<1$, replace the $j+2$ normalized heat factors of a marked word
one by one and use \eqref{eq:prod-heat} with H\"older. The error is at
most $|Y|\sum_i v^{s_i}$ times the product of the letter norms, where
$Y$ contains the source and all bond endpoints and the gaps $s_i$ sum
to one. Under the uniform ordered simplex each such gap has density
$(j+1)(1-s)^j$ on $[0,1]$, by the volume of the remaining simplex. The
mean of the sum is therefore at most $(j+1)(j+2)/L\leq 4\,2^j/L$.
An unmarked word with $j\geq1$ has $j+1$ gaps and obeys the same bound
with $j(j+1)/L$ in place of $(j+1)(j+2)/L$. The exponential bound
follows from the cases $j=0,1$ and the ratio $(j+3)/(j+1)\leq 2$ for
$j\geq1$. Zero gaps have measure zero. For $n\leq\ell$ the support has
at most $k+2\ell$ sites and summing the words with the extra $2^j$
replaces $\delta^n$ by $\delta_2^n$. For $n>\ell$ use the sum of the
individual activity bounds and $2\delta\leq\delta_2$. Thus, writing a
superscript $N$ for the cutoff activity, one has
\begin{equation}\label{eq:prod-activity-diff}
 |z_\gamma^N-z_\gamma|\leq\eta\delta_2^{|\gamma|},\qquad
 |b_B^N(F)-b_B(F)|\leq\eta\|B\|\delta_2^{|F|}.
\end{equation}
This includes the empty marked set; there is no empty unmarked polymer.

\subsection*{Normalization and marked-root bounds}
For a vertex set $W$, let $Z(W)$ denote the sum over families of
pairwise vertex-disjoint ordinary polymers with vertex sets contained in
$W$, weighted by products of their activities. At the physical endpoints,
$Z(\Lambda)$ is the partition function divided by its onsite value.
In fact, each occupied edge set splits uniquely into its connected
components. Disjoint components factor under the even onsite trace, and
the sum over interleavings of ordered times is the shuffle partition of
the product of the component simplices. With one mark, all components
touching $S$ are joined through that mark and factor from the others by
the same argument. If $R(F)=S\cup V(F)$, where $V(F)$ is the set of bond
endpoints, the normalized marked sum consequently has the form
\begin{equation}\label{eq:prod-normalized-root}
 f=\sum_F b_B(F)\,\frac{Z(\Lambda\setminus R(F))}{Z(\Lambda)}.
\end{equation}
At the endpoints this equals the respective expectation by Duhamel's
formula and trace cyclicity. The expression also defines the normalized
sum at complex activities whenever its denominator is nonzero.

Set $\Delta=2d$. To count $n$-bond roots, explore from all sites in $S$
in a fixed breadth-first order, examining each bond at most once. Record
a one for a selected bond and a zero otherwise, adding its endpoints to
the exploration if selected. At most $k+2n$ vertices are reached, so
padding to $\Delta(k+2n)$ bits gives an injective encoding with $n$ ones.
For $u=1/(4\Delta)$, the binomial theorem gives the bound
\begin{equation}\label{eq:prod-root-count}
 \binom{\Delta(k+2n)}{n}
 \leq (1+u)^{\Delta k}\left(\frac{(1+u)^{2\Delta}}{u}\right)^n.
\end{equation}
For ordinary connected sets of $n\geq1$ bonds through a fixed vertex the
same encoding gives at most $2^{\Delta(1+2n)}\leq G^n$ possibilities.
Because $4\beta|t|\leq 1/(144G+1)$ and $e^s\leq(1-s)^{-1}$ for
$0\leq s<1$, $\delta_2\leq1/(144G)$. Thus on the polydisc
$|z_\gamma|\leq\delta_2^{|\gamma|}$ the one-site sum is bounded by
\begin{equation}\label{eq:prod-one-site-sum}
 \sup_v\sum_{\gamma:\,v\in V(\gamma)}|z_\gamma|e^{|V(\gamma)|}
 \leq \sum_{n\geq1}(G e^2\delta_2)^n\leq \frac1{15},
\end{equation}
using $e<3$ and $|V(\gamma)|\leq2|\gamma|$.

Here the needed normalization bound can be shown directly from
\eqref{eq:prod-one-site-sum}. Induct on $|W|$ to prove nonvanishing and
$|Z(W\setminus\{v\})/Z(W)|\leq e^{1/15}$ for $v\in W$, starting with
$Z(\varnothing)=1$. Partitioning the sum according to the unique polymer
covering $v$, if any, gives
\[
 \frac{Z(W)}{Z(W\setminus\{v\})}
 =1+\sum_{\substack{\gamma:\,v\in V(\gamma)\\ V(\gamma)\subset W}}
      z_\gamma\frac{Z(W\setminus V(\gamma))}{Z(W\setminus\{v\})}.
\]
By successive single-site deletions in smaller sets the correction is
bounded in modulus by
\[
 \sum_{\gamma:\,v\in V(\gamma)}|z_\gamma|
 e^{(|V(\gamma)|-1)/15}\leq e^{-1/15}/15.
\]
The ratio is therefore at least $e^{-1/15}$ in modulus, since
$e^{1/15}\geq1+1/15$.
This closes the induction. The ratio for deleting $R(F)$ is consequently
at most $e^{|R(F)|/15}\leq e^{(k+2|F|)/15}$, the needed marked-root
attachment bound. This argument applies to complex activities and does
not require that they come from Gibbs densities.

Put $E=19/60$ and
\[
 q=e^{2/15}(1+u)^{2\Delta}\delta_2/u.
\]
The factor $1/u$ is required by \eqref{eq:prod-root-count}. The bounds
$e^{2/15}\leq15/13$ and $(1+u)^{2\Delta}\leq e^{1/2}\leq2$ give
$q\leq 5\Delta/(78G)\leq 5/(78\cdot4096)<1/16$. The middle inequality
uses $\Delta\geq4$ and the decrease of $\Delta/2^{3\Delta+2}$, whose
successive ratio is $(\Delta+1)/(8\Delta)$. Suppose the root activities
have modulus at most $2\|B\|\delta_2^n$ and vanish for $n<h$.
Using \eqref{eq:prod-root-count}, $|R(F)|\leq k+2n$, and
$(1+u)^{\Delta k}\leq e^{k/4}$, the sum in
\eqref{eq:prod-normalized-root} is bounded by
\begin{equation}\label{eq:prod-root-majorant}
 2\|B\|e^{Ek}\sum_{n\geq h}q^n
 \leq \frac{32}{15}\|B\|e^{Ek}q^h.
\end{equation}
For $h=0$ the last power is one. In particular the root bound holds
separately for each physical endpoint by \eqref{eq:prod-activity-size}.

If $v<1$ and $\eta\leq1/8$, interpolate all ordinary and marked activities
affinely in $w$, taking $w=0$ full and $w=1$ cutoff. On
$|w|\leq R=1/(4\eta)$, an ordinary activity is at most
$(1/2+1/4)\delta_2^n$ by \eqref{eq:prod-activity-size} and
\eqref{eq:prod-activity-diff}. A marked activity is at most
$2\|B\|\delta_2^n$, including $n=0$. The function $f(w)$ given by
\eqref{eq:prod-normalized-root} is analytic on this disk, with the
physical expectations at its endpoints. If its modulus is bounded by
$D_B$ on the disk, Cauchy's derivative bound integrated along $[0,1]$
gives $|f(1)-f(0)|\leq D_B/(R-1)\leq 8\eta D_B$, since $R\geq2$.
Taking $h=0$ in \eqref{eq:prod-root-majorant} proves the unrestricted
auxiliary bound
\begin{equation}\label{eq:prod-general-comparison}
 |\langle B\rangle_N^{\mathrm{bare}}-\langle B\rangle|
 \leq \frac{4096}{15}k e^{Ek}\|B\|r_N.
\end{equation}
Indeed, on the disk branch $a_N\leq\eta\leq1/8$, so $r_N=a_N$ and
$8\eta(32/15)\leq(512/15)k r_N$. On the other branch, $8k r_N\geq 1$:
this is immediate if $v\geq1$ or $a_N\geq1$, and otherwise follows from
$1/8<\eta\leq k a_N$. The bound $2\|B\|$ for a difference of normalized
positive-state expectations then implies \eqref{eq:prod-general-comparison}.

\subsection*{The root-size gap and the two comparisons}
Under \eqref{eq:prod-two-means}, if a marked set fails to touch some
$x\in S$, the trace at $x$ in each word factors as the trace of $A_x$
against the onsite density. The powers on the two sides of $A_x$ can be
combined by cyclicity and have total exponent one. The trace is zero at
both endpoints, regardless of hopping multiplicities or mark time. A
bond touches at most two source sites. Hence $b_B(F)=b_B^N(F)=0$ for
$|F|<h=\lceil k/2\rceil$, and the same exact zeros persist on any affine
activity disk. This discards zero activities before bounding the sum; it
does not assume cancellation of an absolute majorant.

\begin{proof}[Proof of Theorem~\ref{thm:products}]
Spin interchange is implemented onsite by the second quantization of the
spin-mode swap, acting trivially on the oscillator. It preserves the
onsite Hamiltonian and the bare projection, so conjugation and trace
invariance imply \eqref{eq:prod-two-means} for a spin-odd $A_x$.
Apply \eqref{eq:prod-root-majorant} with $h=\lceil k/2\rceil$ at the two
physical endpoints. Since $q\leq1/16$, their difference is bounded by
$(64/15)\|B\|(e^E/4)^k$. It is also bounded by
\eqref{eq:prod-general-comparison}. The geometric mean gives
\[
 |\langle B\rangle_N^{\mathrm{bare}}-\langle B\rangle|
 \leq \frac{512}{15}\sqrt{k r_N}\,\|B\|(e^E/2)^k.
\]
Here $e^E\leq (1-E)^{-1}=60/41<3/2$, so the last power is at most one.
Finally $\sqrt{k}\leq k$ for $k\geq1$.
\end{proof}

\begin{proof}[Proof of Theorem~\ref{thm:centered}]
On the disk branch, the exact root-size gap gives
$D_B=(32/15)\|B\|e^{Ek}q^{\lceil k/2\rceil}$. Applying Cauchy's bound
before dropping the size gap and using $\eta\leq k r_N$ gives
\[
 |f(1)-f(0)|\leq \frac{256}{15}\|B\| k r_N e^{Ek}q^{\lceil k/2\rceil}.
\]
On the complementary branch, use the same size gap at the two physical
endpoints only. Their difference is at most
$(64/15)\|B\|e^{Ek}q^{\lceil k/2\rceil}$, which is at most
$(512/15)\|B\|k r_N e^{Ek}q^{\lceil k/2\rceil}$ since $8k r_N\geq1$.
Finally $e^{Ek}q^{\lceil k/2\rceil}\leq (15/41)^k$ and
$k(15/41)^k\leq k/2^k\leq1$, using $k\leq2^k$ by induction for $k\geq1$.
This proves the stated bound without interpolating between numerical
bounds. It is uniform with respect to the choice of factors, so it also
gives the assertion for $N$-dependent products.
\end{proof}

\section{Proofs for weakly biased products}\label{sec:bias-proofs}
\begin{proof}[Proof of Theorem~\ref{thm:biased}]
If a factor is zero the conclusion is immediate. Otherwise
$\norm B=\prod_x\norm{A_x}$ by tensor-product norm factorization for even
operators at distinct sites. Put $a=1/64$, $\xi=2\beta|t|$,
$\delta=\ee^{\xi}-1$, and $\delta_2=\ee^{2\xi}-1\ge2\delta$.

\paragraph{Words and counting.}
In either ensemble, divide the hopping expansion by the product of the
onsite partition functions. A dimensionless hopping letter on an edge has
norm at most $\xi$: each spin term has norm $\beta|t|$, and the cutoff
commutes with the hopping. A full or cutoff normalized heat gap on a site
set $V$ is a power $\rho_V^s$ or $\sigma_{V,N}^s$ of the corresponding
product density. Its Schatten $1/s$ norm is one for $s>0$, so H\"older, with
the gap fractions summing to one, bounds a normalized word by the product of
its letter norms. The same bound on the trace norm before taking the trace
justifies summability of the bounded-perturbation Dyson expansion in finite
volume. In the cutoff words the positive gaps already supply the retaining
projections, so the same bounded letters may be used with zero-extended
cutoff heat factors. Zero gaps have measure zero.

Insert one source by differentiating $\Tr\exp(-\beta H+zB)$ at $z=0$ (using
the compressed operators at the cutoff). Cyclicity in the Duhamel derivative
identifies its normalized value, after dividing by the interacting
partition function, with the Gibbs expectation of $B$. Each hopping word
splits into components of its occupied edge set, with all components meeting
$S$ collected into one marked root $F$, possibly empty. The root occupies
$S\cup V(F)$, where $V(F)$ is the set of endpoints of its edges. The other
components are ordinary polymers, each a nonempty connected edge set.
Evenness gives factorization over disjoint supports. The interleavings of
separately ordered time lists partition the product of their simplices, so
summing the words gives the hard-core gas with intersection of site
supports as incompatibility. Writing $\operatorname{surj}(j,n)$ for the
number of onto assignments of $j$ ordered letters to $n$ distinct edges,
\begin{equation}\label{eq:bias-surjections}
 \sum_{j\ge0}\operatorname{surj}(j,n)\frac{\xi^j}{j!}=\delta^n.
\end{equation}
Indeed each edge has positive multiplicity and contributes one factor
$\sum_{l\ge1}\xi^l/l!$. For a source word the $j+1$ positions of the marked
letter have total simplex volume $(j+1)/(j+1)!=1/j!$. In particular the
ordinary $n$-edge activity is at most $\delta^n$ in modulus.

For a given $S$ and $n$, explore from the sites of $S$ in a fixed
breadth-first order, testing each candidate edge only at its first
encounter and enqueuing any new endpoint of a selected edge. There are at
most $\Delta(k+2n)$ decisions and exactly $n$ affirmative decisions. Padding
with zeros to this length is still injective, since the queue and the
selected edges are recovered from the decisions up to the deterministic
termination of the exploration. With $u=1/(4\Delta)$, the number of
admissible roots is at most
\begin{equation}\label{eq:bias-root-count}
 \binom{\Delta(k+2n)}n\le
 (1+u)^{\Delta k}\left(\frac{(1+u)^{2\Delta}}{u}\right)^n,
\end{equation}
by the binomial theorem. For ordinary polymers containing a specified site,
the same exploration from one vertex gives at most
$2^{\Delta(1+2n)}\le G^n$ choices for $n\ge1$.

\paragraph{Damping under comparison.}
Write $h=|S\setminus V(F)|$ for the untouched source sites, so that
$h\ge\max(k-2n,0)$ when $n=|F|$. At each untouched site the heat factors and
the single $A_x$ give its onsite mean by cyclicity. Applying H\"older on the
remaining sites, then \eqref{eq:bias-surjections}, shows that at each
physical endpoint the root activity $r(F)$ satisfies
\begin{equation}\label{eq:bias-root-endpoint}
 |r(F)|\le \norm B\,a^h\delta^n.
\end{equation}
This treats the product as one source, even if its support is disconnected.

For $0<v_N<1$, abbreviate $L=L_N$, $\ell=\ell_N$ and $\eta=\eta_{N,k}$.
The onsite trace comparison gives $\norm{\rho_x-\sigma_{x,N}}_1\le v_N$.
For $0<s<1$ the fractional-power inequality and telescoping over the sites
of $V$ give
\[
 \norm{\rho_V^s-\sigma_{V,N}^s}_{1/s}\le |V|v_N^s,
\]
since every unchanged tensor factor has norm one in this Schatten class.
In a word with $j$ hoppings and one integrated source, telescoping the
$j+2$ gaps and applying H\"older thus contributes at most $|V|$ times the
simplex average of $\sum_i v_N^{s_i}$, relative to the letter norms.
A gap has density $(j+1)(1-s)^j$ on $[0,1]$, giving
\[
 \mathbb E\sum_i v_N^{s_i}
 \le (j+2)(j+1)\int_0^1\ee^{-Ls}\,ds
 \le \frac{(j+1)(j+2)}{L}\le\frac{4\cdot2^j}{L}.
\]
For ordinary words with $j\ge1$ the density is $j(1-s)^{j-1}$ and the
numerator is $j(j+1)$, so the same bound holds.

For $n\le\ell$ split a marked word into the touched-site trace and the $h$
untouched means before taking its difference. The normalized touched-site
trace difference, integrated and divided by the corresponding simplex
volume, costs at most $[4(k+2\ell+2)/L]2^j$ times the touched letter norms;
the touched site set has at most $k+2\ell+2$ sites. The product of the
unchanged means contributes $a^h$ times their factor norms. In the other
term, telescope the product of the means. Each changed mean is at most
$v_N\norm{A_x}$ in modulus, so the cost is at most $h v_Na^{h-1}$ times
those factor norms (zero for $h=0$), while the unchanged touched trace is
bounded by its letter norms. Since $v_N=\ee^{-L}\le1/L$ and $h\le k$,
\[
 \frac{4(k+2\ell+2)}{L}2^j a^h + h v_Na^{h-1}
 \le 64\,\frac{4(k+2\ell+2)}{L}2^j a^h.
\]
In fact $4(k+2\ell+2)+64h\le64\cdot4(k+2\ell+2)$. The factor $2^j$ in the
word sum replaces $\xi$ by $2\xi$ in \eqref{eq:bias-surjections}. For
$n>\ell$, \eqref{eq:bias-root-endpoint} at the two endpoints bounds the
activity difference by $\norm B a^h 2\delta^n\le
\norm B a^h 2^{1-\ell}\delta_2^n$. Denote cutoff activities by the subscript
$N$ and ordinary activities by $z_\gamma$. The resulting bounds, also
covering the empty root, are
\begin{equation}\label{eq:bias-root-difference}
 |r_N(F)-r(F)|\le64\eta\norm B\,a^h\delta_2^n,
 \qquad |z_{\gamma,N}-z_\gamma|\le\eta\delta_2^{|\gamma|}.
\end{equation}
Here $r_N(F)$ denotes a root activity, distinct from the scalar rate $r_N$
in the theorem. For the ordinary inequality there are no means to change;
use the ordinary gap estimate for $n\le\ell$ and the two ordinary endpoint
bounds for $n>\ell$.

\paragraph{Analytic disk and rooted majorant.}
For $|t|\le t_3$, $\delta_2\le1/(144G)$, by
$4\beta|t|\le1/(144G+1)$ and $\ee^s-1\le s/(1-s)$ for $0\le s<1$. Since
$\ee^2<9$, $G\ee^2\delta_2\le1/16$. Thus ordinary activities of modulus at
most $\delta_2^n$ obey the Koteck\'y-Preiss (KP) criterion of
Appendix~\ref{sec:kp-appendix} with polymer size $|V(\gamma)|$: the one-site
sum of activity magnitudes times $\exp(|V(\gamma)|)$ is at most
$\sum_{n\ge1}(G\ee^2\delta_2)^n\le1/15$. For a fixed marked root with at most
$k+2n$ sites, the incompatible sum over ordinary polymers is at most
$(k+2n)/15$. The rooted bound of the appendix therefore bounds the
absolute sum with that marked root by $\exp[(k+2n)/15]$ times its activity
magnitude.

On the branch $\eta\le1/512$, interpolate all activities affinely,
with full and cutoff coefficients at $w=0,1$. On the disk
$|w|\le R=1/(256\eta)$ each ordinary activity, with $n\ge1$, is bounded
by $(1/2+1/256)\delta_2^n$. By \eqref{eq:bias-root-endpoint} and
\eqref{eq:bias-root-difference}, each marked activity is at most
$(1+64/256)\norm B\,a^h\delta_2^n\le2\norm B\,a^h\delta_2^n$,
including $n=0$. The one-root cluster series defines an analytic function
$f(w)$ with $f(0)=\langle B\rangle$, $f(1)=\langle B\rangle_N$; the
endpoints follow by taking the coefficient of the source in the log gas.
No interpolating Gibbs density is required. The same activity majorants
apply independently at the two physical endpoints for all $N$.

Combining \eqref{eq:bias-root-count} with the attachment estimate and
$(1+u)^{\Delta k}\le\exp(k/4)$ gives
\begin{equation}\label{eq:bias-majorant}
 |f(w)|\le 2\norm B\,\ee^{E_0 k}
       \sum_{n\ge0}Q^n a^{\max(k-2n,0)},\qquad
 E_0=\frac{19}{60},\quad
 Q=\frac{\ee^{2/15}(1+u)^{2\Delta}\delta_2}{u}.
\end{equation}
Here $E_0=1/15+1/4$. Using $\ee^{2/15}\le15/13$,
$(1+u)^{2\Delta}\le\ee^{1/2}\le2$, and $1/u=4\Delta$ gives
\[
 Q\le \frac{5\Delta}{78G}\le\frac{5}{78\cdot4096}<\frac1{256}.
\]
The second inequality holds because $\Delta/G$ equals $1/4096$ at
$\Delta=4$ and decreases, with successive ratio $(\Delta+1)/(8\Delta)$.
For $n<k/4$, the damping in \eqref{eq:bias-majorant} is at most $8^{-k}$.
For $n\ge k/4$, the geometric tail is at most $4^{-k}/(1-Q)$ since
$Q^{\lceil k/4\rceil}\le4^{-k}$. Hence the series is bounded by
$(8^{-k}+4^{-k})/(1-Q)$. With $\ee^{E_0}\le60/41$ and
$1/(1-Q)\le16/15$, we obtain
\begin{equation}\label{eq:bias-small-root}
 |f(w)|\le \frac{64}{15}\norm B\left(\frac{15}{41}\right)^k.
\end{equation}
This also bounds each physical expectation separately, using the endpoint
majorants in place of the interpolation disk.

\paragraph{Cutoff rate.}
For $0<v_N<1$, let $b_N=4(2\ell+3)/L+2^{1-\ell}$, the uncapped expression
for the rate. Then $b_N\le\eta\le k b_N$. On the disk branch $R\ge2$ and
$r_N=b_N$, so Cauchy's derivative estimate along $[0,1]$, at distance at
least $R-1$ from the boundary, gives
\[
 \abs{f(1)-f(0)}\le512\eta\,\frac{64}{15}\norm B
       \left(\frac{15}{41}\right)^k
 \le \frac{32768}{15}\norm B\,r_N.
\]
Here $(R-1)^{-1}\le2/R$ and $k(15/41)^k\le k/2^k\le1$.
If $v_N\ge1$ or $0<v_N<1$ with $\eta>1/512$, one has $512 k r_N\ge1$:
this follows either from $r_N=1$ or from $k b_N\ge\eta$ and $r_N=b_N$.
The two endpoint bounds \eqref{eq:bias-small-root} then give
\[
 \abs{\langle B\rangle_N-\langle B\rangle}
 \le \frac{128}{15}\norm B\left(\frac{15}{41}\right)^k
 \le \frac{65536}{15}\norm B\,r_N.
\]
If $v_N=0$, the onsite densities and hence all normalized words coincide.
The limit assertion follows from $r_N\to0$.
\end{proof}
\begin{proof}[Proof of Theorem~\ref{thm:clustering}]
If a factor vanishes the claim is immediate. Otherwise normalize both
product norms to one; tensor-product norm factorization gives the product
of the onsite norms in each case. Use the same $a$, $\xi$, $\delta$ and $u$
as in the preceding proof.

\paragraph{Two sources at a fixed time.}
Expand the normalized trace
\[
 Z(z_1,z_2)=Z_{\rm os}^{-1}\Tr\!\left[
     \ee^{-\beta H_*}(1+z_1 B_1)(1+z_2 B_2)\right],
\]
where $H_*$ and $Z_{\rm os}$ are the Hamiltonian and the zero-hopping
partition function of the chosen ensemble, and observables in the cutoff
trace are compressed. The two source insertions are fixed at the same
imaginary-time boundary, not integrated as perturbations of $H_*$. The
operators are even on disjoint supports and commute; their compressions
multiply to the compression of $B_1 B_2$. Since $Z(0,0)>0$,
extraction of the $z_1z_2$ coefficient of $\log Z$ gives exactly
$\langle B_1B_2\rangle_* - \langle B_1\rangle_*\langle B_2\rangle_*$,
by expanding the logarithm of $Z/Z(0,0)$. This is valid for complex
sources and non-self-adjoint factors.

For any word insert a source vertex for each label present, adjacent to
all sites of its support. Decompose the augmented graph into connected
components. Components without source vertices are the ordinary polymers;
a marked polymer has label set $J=\{1\}$, $\{2\}$ or $\{1,2\}$. Its site
support consists of all source sites of its labels and all endpoints of
its occupied hopping edges. The components have disjoint site supports.
Factorization of even words gives the product of their local traces, and
summing time shuffles gives the product of their hopping-time integrals.
The boundary source letters do not participate in those shuffles. A polymer
with label set $J$ has activity equal to a coefficient independent of the
sources times $z_J=\prod_{i\in J}z_i$. Two polymers sharing a label are
incompatible, since both contain that label's nonempty support. Conversely,
a collection of pairwise compatible polymers and a shuffle of their
underlying words reconstruct the occupied components of a word. This
identifies $Z$ with the hard-core gas through bidegree $(1,1)$, which is
all that is needed for the coefficient of its logarithm.

A marked polymer with $n$ occupied edges and $k=|\bigcup_{i\in J}S_i|$
source sites has at least $\max(k-2n,0)$ untouched source sites. Each gives
an onsite mean, and the remaining normalized trace satisfies the same
H\"older bound as before. With both sources fixed at the boundary the
hopping simplex of order $j$ has volume $1/j!$, so
\eqref{eq:bias-surjections} bounds the marked activity by
$|z_J|a^{\max(k-2n,0)}\delta^n$. The ordinary bound is $\delta^n$.

\paragraph{Weighted KP estimate.}
For every polymer $\gamma$, multiply its activity by $2^{n(\gamma)}$ where
$n(\gamma)$ is its number of occupied hopping edges, and use the KP size
$A(\gamma)=|V(\gamma)|$, now including all source sites of a marked
polymer. Each occupied component of the hopping edges of a marked polymer
meets its total source support. The exploration bound
\eqref{eq:bias-root-count} therefore applies. Allow the overcount $3^n$ for
assigning edges to either single-label component or their joint component;
for a given marked polymer this is unnecessary but only increases the
bound. With $A(\gamma)\le k+2n$, the sum of weighted marked magnitudes,
times $\exp(A(\gamma))$, over the whole torus for a fixed label set is at
most
\begin{equation}\label{eq:cluster-weighted-sum}
 |z_J|\,\ee^k(1+u)^{\Delta k}
     \sum_{n\ge0} Q_*^n a^{\max(k-2n,0)},\qquad
 Q_*=\frac{6\ee^2(1+u)^{2\Delta}\delta}{u}.
\end{equation}
The factor $6$ is the distance weight $2$ times the overcount $3$.
For $n=0$ only the single-label cases occur, but retaining that term also
in the two-label upper bound is harmless.

Put $z_*=4\beta t_6=1/(4096G+1)$. Because $\xi\le z_*/2$,
\[
 \delta\le\frac{z_*/2}{1-z_*/2}=\frac1{8192G+1}<\frac1{8192G}.
\]
The positive exponential series gives $\ee\le 5/2+(1/6)/(1-1/4)<11/4$,
so $\ee^2<8$. Also $(1+u)^{2\Delta}\le\ee^{1/2}<2$. It follows that
\[
 Q_*<\frac{3\Delta}{64G}\le\frac{3}{64\cdot4096}<\frac1{4096}.
\]
Since $\ee^{1/4}\le4/3$, the prefactor in \eqref{eq:cluster-weighted-sum}
without $|z_J|$ is at most $\ee^{5k/4}<(11/3)^k$. For $n<k/4$ the damping
is at most $8^{-k}$, and for $n\ge k/4$ the tail of the geometric sum is
at most $8^{-k}/(1-Q_*)$, using $Q_*^{\lceil k/4\rceil}\le8^{-k}$. The
bound in \eqref{eq:cluster-weighted-sum} thus simplifies to
\[
 |z_J|\frac{2}{1-Q_*}\left(\frac{11}{24}\right)^k<3|z_J|
 \quad\text{when } |z_J|>0,
\]
and it is zero when $z_J=0$.

For the ordinary polymers the weighted one-site KP sum is at most $1/15$:
using the ordinary count, it is bounded by
$\sum_{n\ge1}(G\ee^2\,2\delta)^n$, with $G\ee^2\,2\delta<1/512$.
On $|z_i|\le1/100$, the sum of weighted marked magnitudes times
$\exp(A(\gamma))$ is at most
\begin{equation}\label{eq:cluster-marked-sum}
 3\left(\frac1{100}+\frac1{100}+\frac1{10000}\right)=\frac{603}{10000}.
\end{equation}
This is a global sum, not a per-site estimate. At each site the sum for all
weighted polymers is consequently at most $1/15+603/10000<1$. Summing
this over any test polymer's support gives the criterion of
Appendix~\ref{sec:kp-appendix} with size $A(\gamma)$ for the weighted gas.
It also holds for the unweighted gas.

Use the absolute log expansion of Appendix~\ref{sec:kp-appendix}. Counting
each term once per marked occurrence can only increase the absolute sum.
In the ordered-tuple log formula with factor $1/m!$, symmetry makes the
sum over the $m$ distinguished positions equal to $m$ times the sum with
a marked first entry. This gives the rooted factor $1/(m-1)!$.
The remaining entries may repeat types, including the type of the root:
the sum is over occurrences, not compatible sets. In the incompatibility
graph of the tuple, distinct occurrences of the same type are adjacent
by self-incompatibility. For a root of type $\gamma$, its weighted
incompatible sum is at most $A(\gamma)$, so the appendix bounds its
rooted sum by its weighted activity magnitude times $\exp(A(\gamma))$.
Summing the resulting root bounds and using
\eqref{eq:cluster-marked-sum} shows that the weighted absolute log sum
containing marks is at most $603/10000$ throughout the source polydisc.

\paragraph{Coefficient and distance.}
The cluster terms are monomials in the sources. The $z_1z_2$ terms contain
either a joint marked polymer or two single-label marked polymers.
Termwise Cauchy extraction on $|z_i|=1/100$ bounds the sum of absolute
weighted coefficients by $100^2(603/10000)=603$. Equivalently, each such
coefficient is its term's value in modulus on these circles divided by
$(1/100)^2$, while the absolute bound also includes other marked terms.

In each contributing cluster, the union of the augmented polymers is
connected: each augmented polymer is connected and every incompatibility
is an overlap at a site. A simple path in that union between the two
source vertices uses no source vertex in its interior, since these are
the only two labels and each occurs just once in this coefficient.
After removing the first and last source links, this gives a hopping path
between $S_1$ and $S_2$. This argument covers both a joint marked polymer
and two separate marked polymers in one connected cluster. Thus the
cluster's total hopping edge count, including multiplicities across
polymers, is at least $D$. Undoing the weight multiplies each coefficient
by $2^{-\sum_\gamma n(\gamma)}\le2^{-D}$. The unweighted absolute sum is
therefore at most $603\cdot2^{-D}$. Restoring the product norms and using
$603\le10000$ gives the stated bound.

Fix the model parameters, the ensemble (full or cutoff), and $N$ in the
cutoff case. Embed the fixed finite lattice supports into the tori, carrying
the same actual local factors $A_x$ to each torus. For each fixed $M_0$,
the contribution to the connected coefficient from clusters of total
hopping edge count at most $M_0$ stabilizes as all torus periods grow:
all sites in such a contributing cluster lie within hopping distance
$M_0$ of the source union by connectivity. This finite neighborhood
eventually agrees with the corresponding lattice neighborhood, and the
activities there are given by the same local words. There are at most
$M_0$ ordinary polymer occurrences and at most two marked ones, so this
truncated coefficient is a finite sum. The absolute unweighted tail is
at most $603\cdot2^{-M_0}$ by the weighted estimate, uniformly in volume.
Together these facts give convergence of the connected correlation. The
one-source coefficients of $\log Z$ have the same argument independently,
with one Cauchy factor $100$ in place of $100^2$, and the expectation of
$B_1B_2$ converges as the connected correlation plus the product of the
one-source expectations.

The fixed-support distance is eventually equal to the infinite-lattice
distance. Thus the finite-torus estimate passes to this limit and to any
existing limit for fixed supports under the uniform hypotheses, with
uniform bounds on the product norms if the operators vary. No
stabilization or convergence is inferred from the estimate for arbitrary
sequences with varying cutoffs and cutoff-dependent factors. No comparison
of full and cutoff onsite means is used here.
\end{proof}

\section{Proof of minimum-boundary clustering}\label{sec:general-clustering-proof}
\begin{proof}[Proof of Theorem~\ref{thm:general-clustering}]
Fix $N$, suppress it in the notation, and set
$Z=\operatorname{Tr}(e^{-\beta H})$ and $q=4\beta|t|$.
On the two fermionic modes of a single spin at the endpoints of an edge,
$c_{x,\sigma}^*c_{y,\sigma}+c_{y,\sigma}^*c_{x,\sigma}$ exchanges the
one-particle basis states and vanishes on the empty and doubly occupied
states. Its norm is one, so $\norm{V_e}\le 2|t|$ with any oscillator cutoff.

\paragraph{A uniform partition ratio.}
For $U\subseteq\Lambda$, put $C=\Lambda\setminus U$, write
$H_0(U)=\sum_{x\in U}h_x$, and let $H(C)$ retain the onsite terms in $C$ and
the hopping edges with both endpoints in $C$. Let $Z_0(U)$ and $Z_C$ be the
respective partition functions on the indicated spaces; on an empty region
the partition function is one. In a fixed local electronic charge sector with
$q_x=a$, the full oscillator Hamiltonian is
\[
  \omega(b_x+ga/\omega)^*(b_x+ga/\omega)-g^2a^2/\omega.
\]
The oscillator displacement is unitary, so this sector has spectrum
$\omega m-g^2a^2/\omega$, $m=0,1,\ldots$. The electronic factor is finite.
Thus the onsite sums are self-adjoint, bounded below, and have compact
resolvent and trace-class heat operators at all positive times. These
properties hold trivially for the finite compressions. In the full space,
adding the bounded hopping preserves self-adjointness on the onsite domain,
lower boundedness and compact resolvent (by the resolvent identity).
By min-max, each eigenvalue of the sum is within the perturbation norm of
the corresponding onsite eigenvalue, with multiplicities counted. Thus heat
operators of the perturbed sums are also trace class at all positive times.

Deleting all edges incident to $U$, including those internal to $U$, changes
$H$ to $H_{\mathrm{dec}}=H_0(U)+H(C)$ by a bounded perturbation $B$ with
$\norm{B}\le 2|t|\Delta|U|$. The two terms in $H_{\mathrm{dec}}$ act on
separate factors: in a fermionic Fock ordering by regions, every even
operator on a region acts without a fermionic parity string on the other
regions. This follows because each fermionic generator contributes the
parity of the preceding regions and an even monomial contributes an even
number of these factors. It applies to general bounded even operators as
well, by expanding their fermionic part in a finite matrix basis with
operator coefficients on the oscillator factors. Consequently
$\operatorname{Tr}(e^{-\beta H_{\mathrm{dec}}})=Z_0(U)Z_C$. Since
$\lambda_j(H)\le\lambda_j(H_{\mathrm{dec}})+\norm{B}$, exponentiating and
summing gives $Z\ge e^{-\beta\norm{B}}Z_0(U)Z_C$. In particular,
\begin{equation}
  \left(\frac{Z_0(U)Z_C}{Z}\right)^2
  \le e^{q\Delta|U|}\le e^{2|U|/15}.
\label{eq:gc-partition}
\end{equation}
Indeed, $2^\Delta\ge\Delta$ for positive integer $\Delta$ by induction, so
$\Delta^2\le G$. Hence $q\Delta\le\Delta/(256G+1)\le 1/256<2/15$.

\paragraph{Trace-class expansion.}
On two replicas let $\rho=e^{-\beta H}/Z$, $D_i=O_i^{(1)}-O_i^{(2)}$,
$A_0=H_0^{(1)}+H_0^{(2)}$ and $W_e=V_e^{(1)}+V_e^{(2)}$.
Superscripts denote the copy on which an operator acts. Even copy operators
act on the usual Hilbert tensor factors in the ordering by copies. Direct
expansion gives, also for non-self-adjoint observables,
\begin{equation}
  \langle O_1O_2\rangle-\langle O_1\rangle\langle O_2\rangle
  =\tfrac12\operatorname{Tr}\big[(\rho\otimes\rho)D_1D_2\big].
\label{eq:gc-replica}
\end{equation}
The same edge letter $W_e$ accounts for either copy and satisfies
$\norm{W_e}\le 4|t|$.

For clarity, for an onsite sum $A$ with $\operatorname{Tr}e^{-\beta A}=Z_A$,
and a finite collection of bounded edge letters on its space, the Duhamel
series for $e^{-\beta(A+\sum_e W_e)}$ integrates the signed products
\[
  (-1)^r e^{-(\beta-s_r)A} W_{e_r} e^{-(s_r-s_{r-1})A}
  \cdots W_{e_1}e^{-s_1 A},\qquad 0<s_1<\cdots<s_r<\beta,
\]
over this simplex and sums over all words $(e_1,\ldots,e_r)$ and $r\ge 0$;
for $r=0$ the term is $e^{-\beta A}$. To see the identity, differentiate
$e^{-(\beta-s)A}e^{-s(A+W)}$, where $W=\sum_e W_e$, on the common operator
domain and integrate, extending by boundedness to the whole space. Iteration
of the resulting integral identity gives the series in operator norm: after
shifting $A$ by a scalar to make it nonnegative, the remainder after order
$r$ is bounded by $e^{\beta\norm{W}}(\beta\norm{W})^{r+1}/(r+1)!$.
For each product, if $\tau_j$ are the lengths of the heat intervals, use
Schatten H\"older with exponent $\beta/\tau_j$ on each heat segment and
exponent $\infty$ on each letter. Since $\sum_j\tau_j=\beta$, the trace norm
is at most
\begin{equation}
  Z_A\prod_{j=1}^r\norm{W_{e_j}}.
\label{eq:gc-word}
\end{equation}
Here $\norm{e^{-\tau_j A}}_{\beta/\tau_j}=Z_A^{\tau_j/\beta}$ for positive
intervals, and the zero-length heat segments are identities of norm one.
The simplex volume is $\beta^r/r!$, so the integrals sum absolutely in trace
norm, bounded in total by $Z_A\exp(\beta\sum_e\norm{W_e})$. This also
justifies regrouping with a bounded insertion under the trace.

\paragraph{Cancellation before selecting families.}
Apply the expansion with $A=A_0$. An edge is occupied in a word if it occurs
at least once. The occupied graph has those edges and their endpoints as
vertices. If no occupied component meets both $S_1$ and $S_2$, let $K$ be
$S_1$ together with all vertices of the occupied components touching $S_1$.
Then $K$ misses $S_2$ and no occupied edge has just one endpoint in $K$.
Implement the exchange of replicas on $K$ by the second quantization of the
permutation of the fermionic mode labels on $K$, together with the ordinary
oscillator swaps there. This unitary fixes $A_0$ and every $W_e$ used in the
word, since both endpoints are swapped or neither is. It takes the whole
$O_1^{(1)}$ to $O_1^{(2)}$ and vice versa, and fixes the two copies of $O_2$.
These actions follow from the generator permutation on the local algebras,
so do not require the observables to factor over sites. Thus conjugation
preserves the heat and hopping product and changes $D_1D_2$ to $-D_1D_2$.
By invariance of the trace the word contributes zero to \eqref{eq:gc-replica}.

\paragraph{Exact family expansion and complementary shuffles.}
For any word let $m$ be the number of its occupied components meeting both
supports. In the remaining sum insert
\[
  \boldsymbol{1}_{\{m\ge1\}}
    =\sum_{\emptyset\ne I\subseteq\{1,\ldots,m\}}(-1)^{|I|+1},
\]
by the binomial theorem, with the empty sum equal to zero. After regrouping,
a family $F=\{\gamma_1,\ldots,\gamma_k\}$ consists of $k\ge1$ nonempty
connected edge sets, each meeting both supports, with disjoint vertex sets
$V(\gamma_i)$. Write $U=\bigcup_i V(\gamma_i)$ and $C=\Lambda\setminus U$.
The sign is $(-1)^{k+1}$, and the words for this family are precisely those
in which every edge of each $\gamma_i$ occurs and every other used edge has
both endpoints in $C$. This condition makes each selected edge set an exact
occupied component. In particular, the complement is unrestricted and may
contain additional components that meet both supports. The inclusion-exclusion
identity accounts for those components, rather than omitting them. The
regrouping is justified by trace-norm convergence and finiteness of the
number of possible families at fixed volume.

In the Fock ordering by the selected vertex sets and $C$, group the heat and
edge factors of such a word by regions. Even factors on different regions
commute. On each region the heat intervals separated only by letters from
other regions combine by the semigroup law, leaving just the internal
ordered times. For fixed internal words, summing over every shuffle of the
internal orders partitions the product of their simplices up to the null
sets of coincident times. The sign $(-1)^r$ is the product of the signs on
the internal words. Hence the family sum of heat and hopping products,
prior to insertion of $D_1D_2$, is exactly
\begin{equation}
  \bigotimes_{i=1}^k K_{\gamma_i}\ \otimes\
       e^{-\beta(H(C)^{(1)}+H(C)^{(2)})},
\label{eq:gc-family}
\end{equation}
where $K_\gamma$ sums the signed Duhamel integrals on the two copies of
$V(\gamma)$ with letters from $\gamma$ and with every edge of $\gamma$ used
at least once. The complementary factor is the full heat operator by the
unrestricted Duhamel sum in $C$. Equation \eqref{eq:gc-family} does not
factor the source, which is kept as one bounded insertion.

\paragraph{Family activity bound.}
In $K_\gamma$, for a multiplicity vector $(m_e)_{e\in\gamma}$ with $m_e\ge1$
and $r=\sum_{e\in\gamma}m_e$, there are $r!/\prod_{e\in\gamma}m_e!$ words.
By \eqref{eq:gc-word}, integrating and summing their trace norms bounds
$\norm{K_\gamma}_1$ by
\begin{equation}
  Z_0(V(\gamma))^2
  \prod_{e\in\gamma}\left(\sum_{m_e\ge1}\frac{q^{m_e}}{m_e!}\right)
  =Z_0(V(\gamma))^2\big(e^q-1\big)^{|\gamma|},
\label{eq:gc-activity}
\end{equation}
where $|\gamma|$ counts edges. The trace norm of a tensor product of
trace-class factors is the product of their trace norms, by its singular
values, and the complementary heat is positive with trace $Z_C^2$.
Apply trace-class H\"older to the trace of \eqref{eq:gc-family} times the
whole insertion using $\norm{D_1D_2}\le 4\norm{O_1}\norm{O_2}$.
Including the factor $1/(2Z^2)$ in \eqref{eq:gc-replica}, the absolute
family contribution is bounded by
\[
  2\norm{O_1}\norm{O_2}\left(\frac{Z_0(U)Z_C}{Z}\right)^2
    \prod_{i=1}^k(e^q-1)^{|\gamma_i|}.
\]
Here the onsite partition function on $U$ factorizes over the selected
vertex sets. Since a connected set of $n$ edges has at most $n+1$ vertices,
\eqref{eq:gc-partition} bounds the family contribution by
$2\norm{O_1}\norm{O_2}\prod_i w(\gamma_i)$ with
\[
  w(\gamma)=e^{2(|\gamma|+1)/15}(e^q-1)^{|\gamma|}.
\]
Let $M=\sum_\gamma w(\gamma)$ over nonempty connected edge sets meeting
both supports. The sum of weights of unordered families of size $k$ is at
most $M^k/k!$: each admissible family has $k!$ orders, and allowing all
ordered $k$-tuples only increases the nonnegative sum. Thus
\begin{equation}
  \big|\langle O_1O_2\rangle-\langle O_1\rangle\langle O_2\rangle\big|
  \le 2\norm{O_1}\norm{O_2}(e^M-1).
\label{eq:gc-expm}
\end{equation}

\paragraph{Root count and the linear bound.}
Put $d_{12}=\operatorname{dist}(S_1,S_2)$ and
$b_\partial=\min\{|\partial S_1|,|\partial S_2|\}$. A connected edge set
meeting both supports contains a path from one to the other, so has at least
$d_{12}$ edges. A path leaves each support at a vertex in its exterior
boundary, by following the path from that support to the other. Thus the
edge set contains a vertex of each exterior boundary. For a fixed vertex
$v$ the number of connected $n$-edge sets containing $v$ is at most
$\Delta^{2n}$. To see this, double the edges of each connected set to get an
Euler tour of length $2n$ starting at $v$. Choose one tour deterministically
using fixed orders on incident edges. Its walk is encoded by the choices of
original incident edges at its $2n$ steps, each with at most $\Delta$
possibilities. The walk recovers the original edge set, proving injectivity.
Rooting on the smaller exterior boundary and allowing overcounting therefore
gives an upper bound of $b_\partial\Delta^{2n}$ for the crossing sets of
size $n$.

For $0\le x<1$, the power series gives $e^x\le (1-x)^{-1}$. In particular,
$q\le 1/2$ gives $e^q-1\le 2q$, and the bounds for $e^{2/15}$ and $e^{4/15}$
are $15/13$ and $15/11$, respectively. With
$a_*:=\Delta^2(15/11)2q$, the threshold and $\Delta^2\le G$ give
$a_*\le (30/11)/256<1/2$. For $n\ge1$ we have
$e^{2(n+1)/15}\le(15/13)(15/11)^n$. Hence
\begin{equation}
  M\le b_\partial\frac{15}{13}\sum_{n\ge d_{12}}a_*^n
     \le b_\partial\frac{30}{13}2^{-d_{12}}
     \le 3 b_\partial 2^{-d_{12}}.
\label{eq:gc-mass}
\end{equation}
If $M\le1$, convexity gives $e^M-1\le (e-1)M\le2M$.
Indeed, $m!\ge 2^{m-1}$ for $m\ge2$, with strict inequality at $m=3$,
so $e=\sum_{m\ge0}1/m!<3$. In this case \eqref{eq:gc-expm} bounds the
covariance by $4\norm{O_1}\norm{O_2}M$. If $M\ge1$, the state bound on each
of the two terms of the covariance gives at most
$2\norm{O_1}\norm{O_2}\le 2\norm{O_1}\norm{O_2}M$. In either case the bound
$4\norm{O_1}\norm{O_2}M$ and \eqref{eq:gc-mass} give \eqref{eq:gc-bound}.
All constants are independent of the oscillator cutoff and the volume.
\end{proof}

\section{Proofs for the thermodynamic limit}\label{sec:thermodynamic-proofs}

\subsection{Thermodynamic limit}\label{sec:thermodynamic}

We first extend the replica estimate of Theorem~\ref{thm:general-clustering}
to sources at two imaginary times. The extension is needed because the
response to cutting a hopping edge is an imaginary-time covariance, not an
equal-time covariance with a local second source.

\begin{lemma}[Two-time covariance]\label{lem:two-time}
Let \(\Gamma\) be a finite simple graph of maximum degree at most
\(\Delta\ge 1\). Fix \(\beta,\omega>0\), \(g,t\in\mathbb R\), and
\(N\in\mathbb Z_{\ge 0}\cup\{\infty\}\). Use the grand-canonical trace
without chemical potential for the onsite terms
\(h_x=\omega b_x^*b_x+g q_x(b_x+b_x^*)\), where
\(q_x=n_{x,\uparrow}+n_{x,\downarrow}-1\), and the hopping terms
\[
 V_e=-t_e\sum_{\sigma=\uparrow,\downarrow}
 (c_{x,\sigma}^*c_{y,\sigma}+c_{y,\sigma}^*c_{x,\sigma}),
 \qquad e=\{x,y\},\qquad t_e\in\mathbb R,\quad |t_e|\le |t|.
\]
At finite \(N\) compress to bare oscillator occupations \(0,\ldots,N\)
before exponentiation. Write \(H\) for the resulting Hamiltonian,
\(Z=\operatorname{Tr}\ee^{-\beta H}\), and \(\langle\cdot\rangle\) for its
Gibbs expectation. Let \(X,Y\) be bounded even observables on disjoint
nonempty vertex sets \(A,B\). For \(0\le s\le\beta\) set
\[
 K_s(X,Y)=Z^{-1}\operatorname{Tr}(\ee^{-(\beta-s)H}X\ee^{-sH}Y)
             -\langle X\rangle\langle Y\rangle.
\]
Write \(\partial_\Gamma A\) for the exterior vertex boundary and
\(r=\operatorname{dist}_\Gamma(A,B)\) for the graph distance. Set
\(G=2^{3\Delta+2}\) and \(t_*=1/[4\beta(256G+1)]\). If \(|t|\le t_*\), then
\begin{equation}\label{eq:thermo-two-time}
 |K_s(X,Y)|\le 12\min\{|\partial_\Gamma A|,|\partial_\Gamma B|\}
                    \norm{X}\norm{Y}\,2^{-r}.
\end{equation}
Distances and boundaries use \(\Gamma\), even if some couplings vanish.
If there is no path between the supports, take \(2^{-r}=0\); if either
support is empty, the covariance vanishes. The estimate is uniform in
\(N\) and does not require self-adjoint sources.
\end{lemma}

\begin{lemma}[Boundary shell count]\label{lem:boundary-shell}
Let \(d\ge 1\) and let \(\mathbb T_l^d=(\mathbb Z/l\mathbb Z)^d\) be the
simple nearest-neighbour torus with \(l\ge 3\). Let \(S\subset\mathbb Z^d\)
be finite and nonempty with injective image in the torus, and let
\(\partial S\) be its lattice exterior nearest-neighbour vertex boundary.
For a torus edge \(e\), \(\operatorname{dist}(S,e)\) is the minimum of the
endpoint distances to the image of \(S\). For \(k\ge 1\), the number of
edges with \(\operatorname{dist}(S,e)=k\) is at most
\(\Delta|\partial S|(2k-1)^d\), where \(\Delta=2d\).
\end{lemma}

\paragraph{Obstruction in global trace norm.}
The fixed-volume trace-norm argument cannot be made uniform in volume.
At \(t=g=0\) with fixed \(\beta,\omega>0\), the full Gibbs state is a
product of onsite states. On one site the event of bare boson occupation
at most \(N\) has probability \(p_N=1-\ee^{-\beta\omega(N+1)}\).
On a torus of \(v\) sites let \(E\) project onto this event at every site.
The full density \(\rho_\infty\) assigns \(E\) probability \(p_N^v\),
whereas the zero-extended cutoff density \(\rho_N\) assigns probability
one. Since \(2E-I\) has norm one and the two densities both have trace one,
\[
 \norm{\rho_N-\rho_\infty}_1\ge 2(1-p_N^v).
\]
For every finite \(N\) the right side tends to two along even tori. The
obstruction is to cutoff convergence in global trace norm uniformly in
volume; it does not obstruct a bound for fixed local observables.

\begin{proof}[Proof of Lemma~\ref{lem:two-time}]
In the full oscillator space, in each sector of the electron occupation
\(q_x\) the onsite term is unitarily equivalent to an oscillator shifted in
energy by \(-g^2q_x^2/\omega\), by completing the square in \(b_x\).
Consequently the onsite sum has compact resolvent and trace-class heat at
all positive times. Each single-spin edge hopping without its coefficient
acts as a swap in the one-particle sector of the two modes and is zero in
the zero- and two-particle sectors. Thus \(\norm{V_e}\le 2|t|\). Bounded
hopping preserves compact resolvent (by the resolvent identity) and
trace-class heat (by eigenvalue comparison). At finite cutoff the same
heat-trace properties follow from finite dimensionality.

Write \(H_0\) for the onsite sum. For a vertex set \(U\), let \(W=U^c\),
\(Z_0(U)=\operatorname{Tr}\ee^{-\beta H_0(U)}\), and
\(Z(W)=\operatorname{Tr}\ee^{-\beta H(W)}\), where \(H(W)\) has just the
onsite and internal hopping terms on \(W\). The norm of the hopping terms
deleted in passing from \(H\) to \(H_0(U)+H(W)\) is at most
\(2|t|\Delta |U|\). Min-max comparison and factorization of the decoupled
trace give, with \(p=4\beta |t|\),
\begin{equation}\label{eq:thermo-partition-ratio}
 \left(\frac{Z_0(U)Z(W)}{Z}\right)^2
 \le \ee^{p\Delta |U|}\le \ee^{2|U|/15}.
\end{equation}
Here \(\Delta^2\le G\) follows from \(\Delta\le 2^\Delta\), and
\(p\Delta\le\Delta/(256G+1)\le 1/256<2/15\).

In two replicas write \(\mathcal H=H^{(1)}+H^{(2)}\),
\(\mathcal H_0=H_0^{(1)}+H_0^{(2)}\), and
\(D_X=X^{(1)}-X^{(2)}\), \(D_Y=Y^{(1)}-Y^{(2)}\). Direct expansion yields
\begin{equation}\label{eq:thermo-replica}
 K_s(X,Y)=\frac{1}{2Z^2}\operatorname{Tr}
       (\ee^{-(\beta-s)\mathcal H}D_X\ee^{-s\mathcal H}D_Y).
\end{equation}
Disjoint even factors commute in the graded tensor product. The sitewise
replica exchange is implemented by permuting the fermion modes between
copies and exchanging the corresponding boson factors. Expand only
hopping about \(\mathcal H_0\) in each of the two heat intervals, with edge
letter \(F_e=V_e^{(1)}+V_e^{(2)}\) of norm at most \(4|t|\). The expansions
are absolutely summable under the trace: for a word on an interval of
length \(\ell>0\), Schatten H\"older with exponent \(\beta/u\) for each onsite
heat segment of length \(u\) and exponent \(\infty\) for each letter bounds
its integrand in Schatten \(\beta/\ell\) norm by the product of letter
norms times \((\operatorname{Tr}\ee^{-\beta\mathcal H_0})^{\ell/\beta}\).
Zero-length heat segments use exponent \(\infty\). The simplex volumes give
an exponential majorant for each finite graph, and the two interval
exponents have reciprocals summing to one.

Call an edge occupied if it occurs in either interval. If no component of
the occupied graph meets both supports, exchange copies on \(A\) and every
occupied component meeting \(A\). This set misses \(B\); each letter has
both endpoints exchanged or neither. Both time-ordered words and all
onsite heat factors are invariant, whereas \(D_X\) changes sign and \(D_Y\)
does not. Thus the trace vanishes for such a pair of words, at any source
times. For a pair with \(m\) components meeting both supports, use
\[
 \mathbf 1_{\{m\ge 1\}}=
 \sum_{\varnothing\ne I\subseteq\{1,\ldots,m\}}(-1)^{|I|+1}.
\]
For a selected family of crossing components \(\gamma_1,\ldots,\gamma_k\),
let \(U\) be the union of their disjoint vertex sets. Each edge of each
\(\gamma_i\) must occur at least once across the two intervals; no other
letter incident on \(U\) occurs. Letters wholly in \(W=U^c\) are
unrestricted, including those in any further crossing component. The
alternating sum is exact before taking norms.

To bound a selected family, in each interval fix an internal ordered word
on each \(\gamma_i\). Within that interval, sum over the shuffles of these
words and the complementary word. The corresponding ordered regions
partition the product of the internal simplices, and even operators on
separate factors commute. Thus each interval kernel is the tensor product
of the integrated word kernels on the selected components and, after
summing the unrestricted complementary word, the complementary heat
\(\ee^{-\ell(H(W)^{(1)}+H(W)^{(2)})}\). The two interval kernels remain
separated by \(D_X\) in \eqref{eq:thermo-replica}; neither source is
split over the factors. The norm of the complementary kernel in Schatten
\(\beta/\ell\) is \(Z(W)^{2\ell/\beta}\). If a word on \(\gamma\) has \(j\)
letters, its integrated kernel has Schatten \(\beta/\ell\) norm at most
\[
 Z_0(V(\gamma))^{2\ell/\beta}\frac{(4|t|\ell)^j}{j!}
\]
by the same H\"older estimate. At \(\ell=0\) only the empty word remains,
with operator norm one. By multiplicativity of these norms on tensor
products and H\"older across the two intervals, the whole sources cost at
most \(\norm{D_X}\norm{D_Y}\le 4\norm{X}\norm{Y}\).

For any named edge of a selected component, write \(a,b\) for its
multiplicities in the intervals of lengths \(\beta-s,s\), respectively.
Counting internal orders cancels the word factorials in favor of the
individual edge factorials. The sum for one edge, subject to \(a+b\ge 1\),
is therefore
\[
 \sum_{a+b\ge 1}
 \frac{(4|t|(\beta-s))^a(4|t|s)^b}{a!b!}=\ee^p-1.
\]
The onsite norm factors from the two intervals multiply to
\(Z_0(U)^2\), and the complementary factors to \(Z(W)^2\).
Using \eqref{eq:thermo-partition-ratio} and
\(|U|\le\sum_i(|\gamma_i|+1)\), where \(|\gamma_i|\) counts edges,
the family contribution is bounded by
\(2\norm{X}\norm{Y}\prod_i w(\gamma_i)\), with
\[
 w(\gamma)=\ee^{2(|\gamma|+1)/15}(\ee^p-1)^{|\gamma|}.
\]
If \(M\) is the sum of \(w(\gamma)\) over all connected edge sets meeting
both supports, the sum over unordered \(k\)-element families is at most
\(M^k/k!\). In particular,
\( |K_s(X,Y)|\le 2\norm{X}\norm{Y}(\ee^M-1)\).

Every such edge set has at least \(r\) edges and touches the exterior
boundary of each support. The number of \(n\)-edge connected sets through a
fixed vertex is at most \(\Delta^{2n}\): double each edge, choose a
canonical Euler tour from that vertex, and record the \(2n\) successive
choices of incident edge. The walk determines the edge set. With
\(b_0=\min\{|\partial_\Gamma A|,|\partial_\Gamma B|\}\), root on the
smaller boundary. Since \(\ee^x\le (1-x)^{-1}\) for \(0\le x<1\), we have
\(\ee^p-1\le 2p\), \(\ee^{4/15}\le15/11\), and \(\ee^{2/15}\le 15/13\).
Thus \(\alpha=\Delta^2(15/11)2p\le 30/(11\cdot 256)<1/2\), giving for finite
\(r\ge 1\)
\[
 M\le b_0(15/13)\sum_{n\ge r}\alpha^n\le 3b_0\,2^{-r}.
\]
If \(M\le 1\), convexity gives \(\ee^M-1\le 2M\); if \(M\ge 1\), the
single-copy Schatten H\"older bound on the two-time trace and the product
of expectations give \(|K_s(X,Y)|\le 2\norm{X}\norm{Y}\le
2M\norm{X}\norm{Y}\). Hence in both cases \(|K_s|\le 4M\norm{X}\norm{Y}\),
which proves \eqref{eq:thermo-two-time}. When no connecting path exists,
there are no crossing components. A scalar source gives zero directly
by cyclicity of the trace.
\end{proof}
\begin{proof}[Proof of Lemma~\ref{lem:boundary-shell}]
For each such edge choose one nearest endpoint \(y\) and a shortest path
of length \(k\) from the image of \(S\) to \(y\). The first step leaves the
image of \(S\), for otherwise the remaining path would be shorter. Its
first exterior vertex \(z\) belongs to the torus exterior boundary, and
\(y\) lies in the radius-\((k-1)\) torus ball about \(z\). Every vertex of
that ball is the reduction of a lattice displacement with coordinates
in \([-(k-1),k-1]\), by lifting a path from \(z\). The ball therefore has
at most \((2k-1)^d\) vertices, independently of wrapping. Each torus
exterior boundary vertex is the reduction of an exterior neighbour of a
site of \(S\): lift one incident edge starting at that site, and note that
the lifted endpoint cannot lie in \(S\) since its image is outside.
Thus the torus exterior boundary has size at most \(|\partial S|\).
Counting at most \(\Delta\) incident edges per possible \(y\) proves the
bound, without a connectivity or shape assumption on \(S\).
\end{proof}
\begin{proof}[Proof of Theorem~\ref{thm:volume-limit}]
Put \(m=\lfloor L/4\rfloor\) and \(Q=[-m,m]^d\cap\mathbb Z^d\).
This box embeds in either torus with precisely its lattice internal edges:
coordinate differences within \(Q\) are at most \(2m<L-1\). On each torus
interpolate the hopping across every edge with exactly one endpoint in
\(Q\) by multiplying the corresponding \(V_e\) by \(\lambda\in[0,1]\).
Both endpoints of such an edge have representatives in
\([-m-1,m+1]^d\), and in a coordinate crossing a face their absolute
coordinates are \(m\) and \(m+1\). Against any site of \(S\), the difference
in that coordinate is at least \(m-a\) and at most \(m+1+a<L/2\). Thus
wrapping cannot shorten this coordinate distance in either torus, and
each cut edge has distance at least \(R\ge 1\) from \(S\).

The normalized Duhamel derivative on either torus is
\[
 \frac{d}{d\lambda}\langle O\rangle_\lambda
 =-\sum_{e\,\mathrm{cut}}\int_0^\beta K_{s,\lambda}(O,V_e)\,ds.
\]
Indeed differentiating the heat operator gives the insertion of \(-V_e\)
while the partition function derivative subtracts the disconnected term.
Cyclicity and changing \(s\) to \(\beta-s\) put the sources in the displayed
order. The derivative in full Fock space is justified by the bounded
perturbation expansion about the interpolated Hamiltonian at the given
\(\lambda\): Schatten H\"older with reciprocal exponents equal to the heat
interval lengths divided by \(\beta\) makes the series trace-norm summable
and bounds all terms of degree at least two by a constant times the square
of the perturbation parameter. Each interpolated coupling remains bounded
by \(|t|\), so Lemma~\ref{lem:two-time} applies on the fixed torus graph.
The exterior boundary of the edge support has size at most \(2\Delta\).
With \(\norm{V_e}\le 2|t|\), its integrated contribution is bounded by
\(48\beta |t|\Delta\norm{O}\,2^{-\operatorname{dist}(S,e)}\).

At \(\lambda=0\) the Hamiltonian splits into even parts on \(Q\) and its
complement. In the graded tensor decomposition the normalized expectation
of \(O\) is exactly that in the same free-boundary box \(Q\) at the same
cutoff and parameters in either torus. Integrate the derivative from zero
to one. Using Lemma~\ref{lem:boundary-shell} and the weaker bound
\((2k+1)^d\) in place of \((2k-1)^d\), each torus-to-box difference is at most
\[
 48\beta |t|\Delta^2 |\partial S|\norm{O}
                    \sum_{k\ge R}(2k+1)^d 2^{-k}.
\]
For \(k\ge R\), \((2k+1)^d\le3^d(k+1)^d\) and
\(2^{-k}\le 2^{-R/2}2^{-k/2}\). Also
\((k+1)^d\le d!\binom{k+d}{d}\) and \(2^{-1/2}<3/4\). The binomial series
\(\sum_{k\ge0}\binom{k+d}{d}(3/4)^k=4^{d+1}\) bounds the sum by
\(3^d d!4^{d+1}2^{-R/2}\). Adding the two torus-to-box errors and using
\(\beta |t|\le1/4\) proves \eqref{eq:thermo-volume-cauchy}.

At each fixed cutoff the Cauchy bound gives a limit on every even local
operator. Positivity, normalization, and the norm bound pass to the
limit. Isometric inclusions of local algebras by tensoring with the
identity are compatible with these limits, so norm continuity defines a
state on their even quasi-local closure. Translation invariance follows
from the torus states and the consistent embeddings of any fixed finite
support and its translate. For fixed disjoint supports, torus distances
and exterior boundaries stabilize to their lattice values: when the two
supports lie in a fixed box, a sufficiently large side makes all their
coordinate differences less than half the side and embeds the nearest
neighbours without identifications. Taking limits for both observables
and their product proves the asserted clustering. At finite cutoff one
can also evaluate the state on the full local algebra by compression:
compression to the bare occupations on a support is a positive unital
map into the cutoff algebra, is compatible with the local inclusions,
and is multiplicative on products of even operators of disjoint support.
Thus the same clustering applies to such compressed sources, whose
norms are no larger than the original norms.

It remains to justify the cutoff limit at fixed finite volume. Write
\(\mathcal N=\sum_x b_x^*b_x\) on this volume, \(P_N\) for the projection
onto occupations at most \(N\) at every site, and \(H_N\) for the form
compression of the full Hamiltonian \(H\) to \(\operatorname{ran}P_N\).
If \(v\) is the number of sites, the displacement form on
\(D(\mathcal N^{1/2})\) obeys, for any \(\eta>0\),
\[
 \left|\left\langle\psi, g\sum_x q_x(b_x+b_x^*)\psi\right\rangle\right|
 \le 2|g|\sqrt{v}\,\norm{\psi}\norm{\mathcal N^{1/2}\psi}
 \le \eta\norm{\mathcal N^{1/2}\psi}^2+\frac{g^2v}{\eta}\norm{\psi}^2.
\]
The first inequality uses \(\norm{q_x}\le 1\) and the adjoint relation
in the form. Hopping is bounded at this volume. With \(\eta=\omega/2\),
a common scalar shift \(\kappa\) makes the Hamiltonian form coercive with
form norm equivalent to that of \((\mathcal N+1)^{1/2}\), and gives
\(H+\kappa\ge 1\) and \(H_N+\kappa\ge 1\). In particular the form is closed.
The number-basis truncations \(P_N\psi\) converge in the number form norm
for every \(\psi\) in the form domain, since the squared coefficient sum
weighted by total occupation plus one has vanishing tails. The nested
ranges therefore have dense union in the shifted Hamiltonian form norm.

For \(f\) in the full Hilbert space, \((H_N+\kappa)^{-1}P_N f\) is the
orthogonal projection of \((H+\kappa)^{-1}f\) in the shifted form inner
product onto \(\operatorname{ran}P_N\): both solve the same form equation
against that finite-dimensional subspace. Thus the extended resolvents
converge strongly by form density. They are positive contractions;
polynomial approximation of the continuous function equal to
\(\ee^{\beta\kappa-\beta/u}\) for \(0<u\le 1\) and zero at \(u=0\)
shows that \(A_N=\ee^{-\beta H_N}P_N\) converges strongly to
\(A=\ee^{-\beta H}\). The extensions here are by zero, not by a heat
operator on the excluded occupation space.

The number form domain embeds compactly in the finite-volume Hilbert
space because there are only finitely many configurations below each
total occupation. Hence \(H\) has compact resolvent. Its form bound by
\((\omega/2)\mathcal N\) minus a constant gives, by min-max comparison, a
summable heat eigenvalue sequence: the number heat trace is
\(4^v(1-\ee^{-\beta\omega/2})^{-v}\). In increasing order with
multiplicities, the cutoff eigenvalues \(\lambda_j^{(N)}\) decrease to the
full eigenvalues \(\lambda_j\). In fact the min-max quotients are minimized
over nested subspaces, and approximating the span of the first \(j\)
full eigenvectors by their \(P_N\) images gives convergence of both the
form and the Hilbert Gram matrices on that span. Assigning missing
cutoff eigenvalues \(+\infty\), we have
\(\ee^{-\beta\lambda_j^{(N)}}\le\ee^{-\beta\lambda_j}\); dominated summation
gives \(\operatorname{Tr}A_N\to\operatorname{Tr}A\).

For completeness, positivity upgrades this strong convergence with
trace convergence to trace-norm convergence. For any finite-rank
projection \(P\) and positive trace-class \(B\), the diagonal tail
\(\delta=\operatorname{Tr}((1-P)B)\) bounds the trace norm of the tail
diagonal block by \(\delta\), and each off-diagonal block has trace norm
at most \(\sqrt{\delta\operatorname{Tr} B}\) by factoring through
\(B^{1/2}\) and using Schatten H\"older. Choose \(P\) to make the tail of
\(A\) arbitrarily small. The \(P\) blocks converge in trace norm by finite
dimensionality, and the traces of the tails converge by the trace
convergence just proved. This shows \(\norm{A_N-A}_1\to0\), and
normalizing the traces gives trace-norm convergence of the densities.
Consequently the fixed-volume cutoff expectations converge for every
fixed bounded operator, with its compression used at finite cutoff.

For a fixed even local \(O\), let \(L'\) tend to infinity in
\eqref{eq:thermo-volume-cauchy}, using for each \(N\) the same compression
of \(O\) in each volume. The resulting tail is bounded by the right-hand
side with the full \(\norm{O}\), independently of \(N\). Fixing a large
\(L\), the difference \(|\omega_N(O)-\omega_\infty(O)|\) is bounded by
two such tails and the fixed-volume cutoff difference, which tends to
zero. Since the tails can be made arbitrarily small, this proves
both stated iterated limits. The finite-volume states commute with
fermion parity and so annihilate odd operators, which proves the parity
extension in the statement.
\end{proof}

\section{Proof of the local bare-cutoff modulus}\label{sec:local-modulus-proof}
\begin{proof}[Proof of Theorem~\ref{thm:local-modulus}]
\emph{A fixed-region tail estimate.}
Let $Q$ be an induced nonempty subgraph of $T$, with $q=|Q|$ and with
Hamiltonian $H_Q$ retaining only its internal edges. Connectivity of $Q$
is not needed. Define
\[
 P=\prod_{x\in Q}\mathbf 1_{\{n_x\le N\}},\qquad
 T_x=\mathbf 1_{\{n_x\in\{N,N+1\}\}},\qquad
 W_x=g\sqrt{N+1}\,q_x
   (|N\rangle\langle N+1|+|N+1\rangle\langle N|)_x.
\]
Set $W=\sum_{x\in Q}W_x$, $H_z=H_Q-(1-z)W$ for $0\le z\le1$, and
$\rho_z=\ee^{-\beta H_z}/\Tr\ee^{-\beta H_z}$. Thus
$W_x=T_xW_xT_x$ and $\norm{W_x}\le |g|\sqrt{N+1}$ since $\norm{q_x}=1$.
At $z=0$ the oscillator links crossing $N$ are absent, so $P$ reduces
$H_0$, and the restriction of $H_0$ to the range of $P$ is the bare-cutoff
Hamiltonian.

Use electron occupation and oscillator number bases. Let $J$ be the
nonnegative electronic matrix obtained by summing the entrywise absolute
values of the hopping terms. Its matrix is symmetric. For each edge,
there are two spin labels and two directed monomials, each with at most
one transition of modulus $|t|$ from a given configuration. Consequently
its row sums, and hence its operator norm, are at most
$4|t||E(Q)|\le2|t|\Delta q$. The oscillator off-diagonal matrix elements
of $H_z$ are bounded in modulus by $|g|\sqrt{j+1}$ on the $j$ to $j+1$
link, including the modified link. Its diagonal is
$D=\omega\sum_{x\in Q}n_x$. On compressing each oscillator to $n_x\le K$,
expand the heat operator about $D$ in time-ordered insertions of the
negative off-diagonal part. Each matrix-entry sum has diagonal heat
factors with nonnegative entries. Taking absolute values term by term
bounds a diagonal entry by the corresponding entry of the heat operator
of the compressed comparison Hamiltonian. Write $\mathfrak a$ for
a generic one-mode annihilator and $n=\mathfrak a^*\mathfrak a$:
\[
 H_{\mathrm{cmp}}=\sum_{x\in Q}h_{*,x}-J,\qquad
 h_* = \omega n-|g|(\mathfrak a+\mathfrak a^*).
\]
Indeed, the negative off-diagonal part of this comparison Hamiltonian
has nonnegative entries and dominates every entry used in the absolute
sum, with the same diagonal heat factors.

For clarity, this comparison passes to the full spaces as follows.
The oscillator-linear terms are infinitesimally number-form-bounded:
$\norm{\mathfrak a\psi}^2=\langle\psi,n\psi\rangle$, so their expectations are
bounded by a constant times $\norm\psi\norm{n^{1/2}\psi}$, and the
inequality $2uv\le\eta u^2+v^2/\eta$ applies for each $\eta>0$.
Hopping, $J$, and $W$ are bounded on the fixed finite region. The closed
forms of both Hamiltonians, after a sufficiently large shift $c$, thus
have norms equivalent to the form norm of $1+\sum_x n_x$ and are bounded
below by $(\omega/2)\sum_x n_x$ minus a finite constant before shifting.
The lower bound by $(\omega/2)\sum_x n_x$ minus a finite constant implies compact resolvent and summability of their
heat eigenvalues by the min-max principle. Finite occupation projections
approximate every vector in the form norm. For $H=H_z$ or $H_{\mathrm{cmp}}$,
with $H+c\ge1$, the compressed resolvent at $-c$, extended by zero,
is the form-orthogonal projection of $(H+c)^{-1}$ onto the compressed
space for each input vector, by the variational resolvent equation.
It therefore converges strongly to $(H+c)^{-1}$. Approximating the
continuous function $x\mapsto\exp[-\beta(x^{-1}-c)]$ on $[0,1]$,
with value zero at $0$, by polynomials vanishing at $0$ gives strong
convergence of the zero-extended heat operators. This proves the
full-space diagonal inequality without using a cutoff-dependent norm
bound on the oscillator part.

The electron and oscillator factors in $H_{\mathrm{cmp}}$ commute,
and the electron trace is at most $4^q\ee^{2\beta|t|\Delta q}$.
Summing the diagonal inequality gives
\begin{equation}
 \Tr(\mathbf 1_{\{n_x\ge N\}}\ee^{-\beta H_z})
 \le 4^q\ee^{2\beta|t|\Delta q}
     \bigl(\Tr\ee^{-\beta h_*}\bigr)^{q-1}
     \Tr(\mathbf 1_{\{n\ge N\}}\ee^{-\beta h_*}).
 \label{eq:local-modulus-comparison}
\end{equation}
For the lower trace bound, Jensen's inequality in the spectral measure
of each basis vector gives a diagonal heat entry at least
$\ee^{-\beta\langle H_z\rangle_{\mathrm{basis}}}$. The diagonal energies
are precisely those of $D$. With $Z_{\mathrm{osc}}=(1-\ee^{-\beta\omega})^{-1}$,
this gives $\Tr\ee^{-\beta H_z}\ge(4Z_{\mathrm{osc}})^q$; in particular,
it is at least $\ee^{-2\beta|t|\Delta q}(4Z_{\mathrm{osc}})^q$.

\emph{The displaced oscillator.}
Put $q_0=\ee^{-\beta\omega}$ and $\gamma=|g|/\omega$. The displacement
$D(\gamma)=\exp[\gamma(\mathfrak a^*-\mathfrak a)]$ satisfies
$D(\gamma)^*\mathfrak aD(\gamma)=\mathfrak a+\gamma$. Completing the square gives
$h_*=\omega D(\gamma)nD(\gamma)^*-g^2/\omega$ and
$\Tr\ee^{-\beta h_*}=\ee^{\beta g^2/\omega}Z_{\mathrm{osc}}$.
To obtain its number tail, let $\bar n=q_0/(1-q_0)$ and use normalized
coherent vectors
$|w\rangle=\ee^{-|w|^2/2}\sum_{j\ge0}w^j|j\rangle/\sqrt{j!}$.
The mixture of $|w\rangle\langle w|$ against
$(\pi\bar n)^{-1}\ee^{-|w|^2/\bar n}\,d^2w$ is the normalized thermal
state: angular integration kills the off-diagonal entries, and the
$j$th diagonal entry by radial integration is
$\bar n^j/(1+\bar n)^{j+1}=(1-q_0)q_0^j$.
Displacement sends $|w\rangle$ to $|\gamma+w\rangle$ up to phase. The
coherent vector of amplitude $v$ has number generating function
$\ee^{(\zeta-1)|v|^2}$. For $\zeta\ge1$ with $q_0\zeta<1$, completing the
square in the Gaussian integral therefore gives
\begin{align*}
 \frac{\Tr(\zeta^n\ee^{-\beta h_*})}{Z_{\mathrm{osc}}}
 &=\ee^{\beta g^2/\omega}\int_{\mathbb C}
     \frac{\ee^{-|w|^2/\bar n+(\zeta-1)|\gamma+w|^2}}{\pi\bar n}\,d^2w\\
 &=\ee^{\beta g^2/\omega}\frac{1-q_0}{1-q_0\zeta}
     \exp\!\left[\alpha^2(\zeta-1)\frac{1-q_0}{1-q_0\zeta}\right].
\end{align*}
Here the trace with $\zeta^n$ means its nonnegative weighted diagonal
sum. The coefficient of $-|w|^2$ after expanding the exponent is
$\bar n^{-1}-(\zeta-1)>0$, which is exactly the convergence condition
used in the integral. At $\zeta=\ee^h$ one has $q_0\zeta=\ee^{-h}$ and
$(1-q_0)/(1-q_0\zeta)=1+\ee^{-h}$. Thus
\[
 \frac{\Tr(\ee^{hn}\ee^{-\beta h_*})}{Z_{\mathrm{osc}}}
 =\ee^{\beta g^2/\omega}(1+\ee^{-h})
      \exp[\alpha^2(\ee^h-\ee^{-h})].
\]
On the diagonal number distribution, the indicator of $n\ge N$ is
bounded by $\ee^{-hN}\ee^{hn}$. Inserting this in
\eqref{eq:local-modulus-comparison} and using the lower trace bound gives
\[
 \Tr(\rho_z\mathbf 1_{\{n_x\ge N\}})
 \le (1+\ee^{-h})\exp[\alpha^2(\ee^h-\ee^{-h})]
     \exp[(4\beta|t|\Delta+\beta g^2/\omega)q]\,\ee^{-hN}.
\]
For nonnegative $u$ one has $\ee^u\le 2^{2u}$, while
$1+\ee^{-h}\le2$ and $h\kappa\ge2>\log 2$. With the integer ceilings
in the statement, this proves
\begin{equation}
 \Tr(\rho_z\mathbf 1_{\{n_x\ge N\}})
 \le \tau_q:=\min\{1,2^{a+B_1q-\lfloor N/\kappa\rfloor}\}.
 \label{eq:local-modulus-tail}
\end{equation}
In particular it bounds both $\Tr(\rho_z T_x)$ and
$\Tr(\rho_0\mathbf 1_{\{n_x>N\}})$.

\emph{Cutting the oscillator links.}
Since $W$ is bounded, the Duhamel expansion in a change of $z$ converges
in trace norm: Schatten H\"older bounds an order-$j$ integrand by
$\Tr(\ee^{-\beta H_z})\norm W^j$ when its heat gaps sum to $\beta$.
Differentiating the normalized state and tracing the normalization term
then gives
\[
 \frac{d\rho_z}{dz}=-\beta\int_0^1
   \bigl(\rho_z^{1-u}W\rho_z^u-\rho_z\Tr(\rho_zW)\bigr)\,du.
\]
For $0\le u\le1/2$, write $\rho=\rho_z$. By $W_x=T_xW_xT_x$ and
Schatten H\"older,
\begin{align*}
 \norm{\rho^{1-u}W_x\rho^u}_1
 &\le\norm{W_x}\norm{\rho^{1-u}T_x}_{1/(1-u)}
                     \norm{T_x\rho^u}_{1/u}\\
 &\le \norm{W_x}\norm{\rho^{1/2-u}}_{1/(1/2-u)}
                 \norm{\rho^{1/2}T_x}_2\norm{\rho^u}_{1/u}
 =\norm{W_x}\sqrt{\Tr(\rho T_x)}.
\end{align*}
A zero denominator in a Schatten exponent means the operator norm.
For $u\ge1/2$ apply the same estimate to the adjoint with $1-u$ in place
of $u$. Also $|\Tr(\rho W_x)|\le\norm{W_x}\Tr(\rho T_x)$. Summing the
sitewise bounds and integrating yields, since $\tau_q\le1$,
\[
 \norm{\rho_1-\rho_0}_1\le 2\beta q|g|\sqrt{N+1}\sqrt{\tau_q}.
\]
The cutoff Gibbs state $\sigma_N$, extended by zero to the full region,
is the normalized $P$ block of $\rho_0$. The distance between $\rho_0$
and this state is twice the complementary block mass, because the two
blocks have orthogonal ranges. The commuting site projections give
$1-P\le\sum_{x\in Q}\mathbf 1_{\{n_x>N\}}$, so
\begin{equation}
 \norm{\rho_1-\sigma_N}_1
 \le 2\beta q|g|\sqrt{N+1}\sqrt{\tau_q}+2q\tau_q.
 \label{eq:local-modulus-fixed}
\end{equation}
This also bounds the difference of the two $Q$ expectations after
multiplication by $\norm O$, since testing against $O$ with the
zero-extended state implements the required bare compression.

\emph{Localizing to a common region.}
In both cutoff conventions, take the same induced $Q$ to be the torus
radius-$r$ neighborhood of $S$. Each torus ball has at most $(2r+1)^d$
vertices by lifting paths to lattice displacements, so $q\le M$. Every
edge with exactly one endpoint in $Q$ is at distance at least $r$ from
$S$, where the distance to an edge is the minimum of its endpoint
distances. Scale all such edges by a common parameter in $[0,1]$. At
zero the Hamiltonian splits into its $Q$ and complement parts. These
are even, and the decoupled Gibbs expectation of $O$ is the $Q$
expectation, by factorization of the trace on the two factors.

For each cut edge the derivative contribution is, up to sign, the
integral from $0$ to $\beta$ of the two-time covariance with $V_e$.
Lemma~\ref{lem:two-time} applies along the interpolation, for finite
cutoffs and full Fock, since the edge magnitudes stay at most $|t|$.
The exterior boundary of the two endpoints has cardinality at most
$2\Delta$. Each one-spin hopping operator has norm at most $|t|$:
without the factor $t$ it exchanges the two single-occupation states
of its two modes and is zero on the empty and doubly occupied states.
Thus $\norm{V_e}\le2|t|$. With the covariance coefficient $12$, the
contribution is bounded by
\[
 48\beta|t|\Delta\norm O\,2^{-\operatorname{dist}_T(S,e)}.
\]
By Lemma~\ref{lem:boundary-shell}, the number of edges at any distance
$k\ge r\ge1$ is at most $\Delta|\partial S|(2k+1)^d$. Indeed a nearest
endpoint is reached from $S$ by a shortest path whose first exterior
vertex is a reduction of a lattice exterior neighbor. The remaining
path has length $k-1$, so the endpoint lies in a ball of size at most
$(2k-1)^d$ about that exterior vertex, and has at most $\Delta$ incident
edges. This count allows wraparound and does not require $S$ to be
connected. For $D_d=3^d d!4^{d+1}$, the shell sum satisfies
\begin{align*}
 \sum_{k\ge r}(2k+1)^d2^{-k}
 &\le 3^d d!\,2^{-r/2}
           \sum_{k\ge0}\binom{k+d}{d}(3/4)^k
 =D_d\,2^{-r/2}.
\end{align*}
Here $(2k+1)^d\le3^d(k+1)^d$, $(k+1)^d\le d!\binom{k+d}{d}$, and
$2^{-1/2}<3/4$. Integrating the edge scaling over $[0,1]$, each of the
two torus-to-$Q$ errors is at most
$48\beta|t|\Delta^2|\partial S|D_d\,2^{-r/2}\norm O$. If $Q=T$ these
errors are zero. Since $\beta|t|\le1/4$, their sum is at most
$C_d|\partial S|2^{-\lfloor r/2\rfloor}\norm O$.

In \eqref{eq:local-modulus-tail}, $q\le M$ gives $\tau_q\le2^{-m}$.
In \eqref{eq:local-modulus-fixed}, use $\beta|g|\le B$,
$\sqrt{N+1}\le N+1$, and $2^{-m/2}\le2^{-\lfloor m/2\rfloor}$.
The triangle inequality with the two localization errors now gives
the three terms of \eqref{eq:local-modulus-epsilon}. Alternatively,
the normalized expectations differ by at most $2\norm O$. Taking the
minimum proves \eqref{eq:local-modulus-finite}.

\emph{Rate and limit.}
For fixed $S$ one has $M\le s3^d\sqrt N$ and
$m=N/\kappa+O(\sqrt N)$ as $N\to\infty$. In particular for sufficiently
large $N$, $m\ge N/(2\kappa)$, and the box terms are
$O(N^{3/2}2^{-N/(4\kappa)})$ at fixed parameters. The localization term
is at most $2C_d|\partial S|2^{-N^{1/(2d)}/2}$ since
$\lfloor r/2\rfloor\ge N^{1/(2d)}/2-1$. Thus the displayed modulus
vanishes at the stated rate. For each fixed $N$, take the even-torus
limit of both expectations in \eqref{eq:local-modulus-finite}; the same
observable embeds in all sufficiently large tori and the right side is
unchanged. This gives the asserted bound for the limit states and,
since the modulus vanishes, convergence of $\omega_N(O)$ to
$\omega_\infty(O)$.
\end{proof}

\section{Proof of the exponential bare-cutoff modulus}\label{sec:exp-modulus-proof}
\begin{proof}[Proof of Theorem~\ref{thm:exp-modulus}]
We use the constants of the theorem throughout, with $s=|S|$. All
onsite paths below are in the original oscillator-number frame. The
cutoff is imposed on the Hamiltonian before exponentiation, and the
observable is compressed only at the physical endpoint.

\paragraph{Domination of an onsite path.}
For a fixed site $x$ and electronic occupation put
\[
 h_q=\omega n+gq(b_x+b_x^*),\qquad q\in\{-1,0,1\},\qquad
 h_*=\omega n-|g|(b_x+b_x^*).
\]
Let $K(v,u)$ be the time-ordered product of the heat evolutions for a
piecewise constant occupation $q(\tau)$ on $[u,v]$. Let $K_0(v,u)$
be the corresponding product after severing the oscillator link between
$N$ and $N+1$ in every $h_q$. For either path, matrix entries in the
number basis satisfy
\begin{equation}\label{eq:exp-domination}
 |K(v,u)_{ij}|,\ |K_0(v,u)_{ij}|
 \le (\ee^{-(v-u)h_*})_{ij}.
\end{equation}
To prove this, first compress all number operators to a finite initial
segment. Expanding each heat factor about $\omega n$, its diagonal
heat factors are nonnegative, and the absolute value of each
oscillator off-diagonal insertion is bounded entrywise by the
corresponding nonnegative insertion for $h_*$. The same holds when the
single link is removed. Multiplying the resulting inequalities and
using the semigroup property gives \eqref{eq:exp-domination} in finite
dimension. The number-form approximation and strong heat convergence
proved in the fixed-region argument in Appendix~\ref{sec:local-modulus-proof}
pass the entries to the limit. In particular, the right side is
entrywise nonnegative. Completing the square gives
$h_q\ge-g^2/\omega$; its two compressions after severing a link obey
the same lower bound. Hence both paths have operator norm at most
$\ee^\gamma$ on every interval of length at most $\beta$.

For $u\in[\beta/2,\beta]$, let $T$ be either
$\mathbf 1_{\{n=N,N+1\}}$ or $\mathbf 1_{\{n>N\}}$. Splitting a path
into two equal-time pieces, the Hilbert-Schmidt product inequality and
\eqref{eq:exp-domination} give
\begin{equation}\label{eq:exp-path-tail}
 \norm{T K(u,0)}_1,\ \norm{K(u,0)T}_1
 \le\sqrt{\Tr(T\ee^{-u h_*})\Tr(\ee^{-u h_*})}
 \le\sqrt{DF}\,\ee^{-bN/8}.
\end{equation}
The first inequality follows by summing squared matrix entries of the
two pieces; symmetry of $\ee^{-u h_*/2}$ identifies the sums with the
indicated diagonal traces. It also holds for $K_0$. The unweighted
trace is at most $F$, since
$\Tr\ee^{-u h_*}=\ee^{u g^2/\omega}/(1-\ee^{-u\omega})$.
For the weighted trace set $z=\ee^{b/4}$. The number-basis Markov
inequality gives
\[
 \Tr(T\ee^{-u h_*})\le z^{-N}\Tr(z^n\ee^{-u h_*}).
\]
Put $u_0=\beta/2$. Since
$\ee^{-(u-u_0)h_*}\le\ee^\gamma I$, positive trace pairing after
splitting the remaining heat factor symmetrically gives
$\Tr(z^n\ee^{-u h_*})\le\ee^\gamma
 \Tr(z^n\ee^{-u_0 h_*})$.
The displaced-oscillator generating function derived in
Appendix~\ref{sec:local-modulus-proof}, at $u_0$ and $z$, equals
\[
 \ee^{\gamma/2}Z_{1/2}(1+\ee^{-b/4})
 \exp[\alpha^2(\ee^{b/4}-\ee^{-b/4})].
\]
It is at most $D\ee^{-bN/4}$ after the Markov factor, establishing
\eqref{eq:exp-path-tail}. This argument also applies to the two-point
projection $T$ because it is bounded by $z^{n-N}$ on its range.

\paragraph{Cutting one link.}
Let $P=\mathbf 1_{\{n\le N\}}$ and
$W_q=gq\sqrt{N+1}(|N\rangle\langle N+1|+|N+1\rangle\langle N|)$.
Telescoping Duhamel's formula over the occupation intervals gives a
single integral over their union:
\[
 K(\beta,0)-K_0(\beta,0)
 =-\int_0^\beta K(\beta,u)W_{q(u)}K_0(u,0)\,du.
\]
Here $\norm{W_q}\le |g|\sqrt{N+1}$ and $W_q=T W_q T$ for
$T=\mathbf 1_{\{n=N,N+1\}}$. Of the two arcs in the integrand, one
has length at least $\beta/2$; use \eqref{eq:exp-path-tail} on that
arc and the operator-norm bound $\ee^\gamma$ on the other. Also $K_0$
commutes with $P$, so the discarded block is bounded by
\eqref{eq:exp-path-tail} with $T=1-P$. Thus, uniformly in the number
and positions of occupation changes,
\begin{align}
 \norm{K(\beta,0)-P K_0(\beta,0)P}_1
 &\le E_N:=B[1+\beta|g|\sqrt{N+1}]\ee^{-bN/8},\label{eq:exp-path-diff}\\
 \norm{K(\beta,0)}_1,\ \norm{P K_0(\beta,0)P}_1&\le F.
 \label{eq:exp-path-size}
\end{align}
The second line follows by the same Hilbert-Schmidt split without $T$.
The integral has total length $\beta$, independent of the number of
occupation intervals. Bounded-perturbation Duhamel on each interval
justifies the identity; the inserted link itself is bounded.

Let $Z_1,Z_{1,N}$ be the one-site full and bare-cutoff partition
functions. Both are at least $4$: for each of the four electron basis
states, Jensen's inequality applied to the oscillator vacuum gives a
diagonal heat entry at least one. The four fixed-occupation cases of
\eqref{eq:exp-path-diff} give $|Z_1-Z_{1,N}|\le4E_N$. Consequently,
for each path, normalizing the full and retained operators by their
respective one-site partition functions gives trace norms at most $F/4$
and a trace-norm difference at most $(1+F)E_N/4$. Define
\[
 \delta_N=A_0\ee^{-bN/16}.
\]
The difference is at most $\delta_N/4$: indeed
$\sqrt{N+1}\le N+1$ and
$(N+1)\ee^{-bN/16}\le1+16/b$, by $\ee^x\ge1+x$.
These are bounds on complete paths, not on individual heat gaps.

\paragraph{Common polymers and activity differences.}
Use the occupied-edge representation and the shuffle and surjection
identities proved in Appendix~\ref{sec:product-proofs}. The two models
have the same ordinary connected edge-set types and the same marked
edge sets $F$ for $O$; the edge letters act only on fermions and thus
preserve the oscillator projection. The onsite factors are the
original-frame paths just bounded, not displaced heat factors. Divide
by the corresponding one-site partition function at every site. Sites
outside the word and source support cancel their spectator partition
factors exactly, separately at each endpoint.

For a fixed word on $v$ sites, expand each hopping into its four
spin-directed monomials, of magnitude $|t|$. Once the initial electron
basis configuration and the monomials are fixed, the electron paths
and their fermion signs are fixed. There are at most $4^v$ initial
configurations. For a marked word, the electron block of $O$ is a
single operator $O_{\rm block}$ on all source oscillator sites, with
$\norm{O_{\rm block}}\le\norm O$; it is not factored into onsite
operators. Cut the whole trace at the source seam. Cyclicity moves the
pre-seam factors past the trace boundary, giving a trace of
$O_{\rm block}$ against the tensor product of the complete cyclically
ordered onsite paths. Each local path remains a piecewise-occupation
path of total length $\beta$, so the preceding trace-norm bounds apply.
Trace duality for the whole source tensor product and tensor
telescoping then give the absolute marked-word majorants
\[
 \text{either endpoint: }\norm O\,C_0^v,\qquad
 \text{endpoint difference: }\norm O\,v\delta_N C_0^v.
\]
For an unmarked word the same bounds hold with the factor $\norm O$
omitted. The estimates include the triangle inequality over paths.
For example, the factor $4^v$ from electronic configurations is
absorbed by $C_0=4(1+F)$, and the $v$ possible replacements include the
normalization changes. The zero-extension of the cutoff paths implements
the compressed source even when it acts on several sites at once.

Put
\[
 x=4\beta|t|,\qquad L=16C_0^2(\ee^x-1),\qquad
 \eta=2(s+1)C_0^s\delta_N.
\]
For a root with $n$ occupied edges, $v\le s+2n$; for an ordinary
connected polymer, $v\le2n$. The simplex volume and surjection sum give
$(\ee^x-1)^n$ after summing the words using all $n$ edges. Since
$s+2n\le2(s+1)2^n$ for $n\ge0$, the endpoint activities $z,z_N$
and marked activities $r,r_N$ satisfy
\begin{align}
 |z|,|z_N|&\le (L/16)^n,& |z_N-z|&\le\eta L^n
 &&(n\ge1),\label{eq:exp-polymer-bound}\\
 |r|,|r_N|&\le C_0^s\norm O(L/16)^n,&
 |r_N-r|&\le\eta\norm O L^n
 &&(n\ge0).\label{eq:exp-root-bound}
\end{align}
The $n=0$ root is included; there is no empty ordinary polymer. These
are absolute activity bounds, not relative estimates on an activity
that may cancel.

\paragraph{Rooted analytic comparison.}
The threshold gives
\[
 y:=G\ee^2L\le\frac1{16}.
\]
The counting argument in Appendix~\ref{sec:product-proofs} works also
for $\Delta=2$: there are at most $G^n$ ordinary $n$-edge polymers
through a specified vertex, and at most $2^{\Delta s+1}G^n$ marked
$n$-edge roots for $n\ge1$, obtained by padding the deterministic
edge-exploration encoding. For complex ordinary activities bounded by
$L^n$, assigning $a(\gamma)=|V(\gamma)|\le2n$ gives the one-site sum
\[
 \sup_v\sum_{\gamma\ni v}|z_\gamma|\ee^{a(\gamma)}
 \le\sum_{n\ge1}y^n\le\frac1{15}.
\]
Thus the criterion \eqref{eq:kp-criterion} holds, and the rooted
estimate \eqref{eq:kp-root-bound} gives a factor at most
$\exp(|S\cup V(F)|/15)$ for the gas attached to a root. In particular,
if marked activities are bounded by $2C_0^s\norm O L^n$, summing the
empty root separately and the nonempty roots with
$|S\cup V(F)|\le s+2n$ yields
\begin{equation}\label{eq:exp-root-sum}
 |f|\le D_s\norm O,\qquad
 D_s=2C_0^s\ee^s\left(1+\frac{2^{\Delta s+1}}{15}\right).
\end{equation}
Here $f$ is the normalized marked sum. The rooted identity
\eqref{eq:kp-mark-ratio} and its absolute locally uniform convergence
also establish this bound for complex activities and identify the
physical endpoints without any thermodynamic partition-function ratio.

If $\eta\le1/8$, interpolate every ordinary and marked activity
affinely as $z(w)=z+w(z_N-z)$ and $r(w)=r+w(r_N-r)$, and set
$R=1/(4\eta)\ge2$. On $|w|\le R$,
\eqref{eq:exp-polymer-bound} bounds each ordinary activity by
$(1/16+1/4)L^n\le L^n$. Equation \eqref{eq:exp-root-bound} bounds
each marked activity by $2C_0^s\norm O L^n$, including $n=0$.
The finite-volume marked sum is analytic on this disk, with the two
physical expectations at $w=0,1$, and satisfies
\eqref{eq:exp-root-sum}. Cauchy's derivative estimate at points of
$[0,1]$, integrated along the segment, gives
\[
 |f(1)-f(0)|\le\frac{D_s\norm O}{R-1}
 \le8D_s\eta\norm O
 =K(s,d)\norm O\,\ee^{-bN/16}.
\]
This proves the interpolated rooted Cauchy estimate used here. If
$\eta>1/8$, the difference of two normalized positive-state
expectations is at most $2\norm O$, while
$8D_s\eta\norm O>D_s\norm O\ge2\norm O$, so the same bound holds.
At $t=0$ the positive-edge activities vanish and the same argument
applies with the empty root alone.

The finite-volume estimate is uniform in the torus. Theorem~\ref{thm:volume-limit}
constructs the even-torus limit at each finite cutoff and in full Fock
space on the larger $t_*$ window. Since $t_9\le t_*$, taking those
limits with fixed $O$ preserves the bound. A scalar observable on empty
support has identical expectations. This completes the proof.
\end{proof}

\section{Proof of the two-sided cutoff bounds}\label{sec:two-sided-proof}
\begin{proof}[Proof of Lemma~\ref{thm:two-sided}]
We retain the notation of Appendix~\ref{sec:exp-modulus-proof}, including
$h_*$, the normalized onsite paths, $L$ and $y$. In particular
$y=G\ee^2L\le1/16$ throughout the stated hopping window. The proof
below first sharpens the upper estimate, then proves the separate
number-tail lower bound.

\paragraph{A sharper long-arc estimate.}
Set $u_0=\beta/2$, $r=\ee^{-b/2}$ and $z=\ee^{3b/8}$, so that
$rz=\ee^{-b/8}<1$. The general displaced-oscillator generating identity
proved in Appendix~\ref{sec:local-modulus-proof}, applied at time $u_0$,
gives
\begin{equation}\label{eq:two-sided-generating}
 \Tr(z^n\ee^{-u_0h_*})=
 \frac{\ee^{\gamma/2}}{1-rz}
 \exp\!\left(\alpha^2\frac{(z-1)(1-r)}{1-rz}\right).
\end{equation}
For $u\in[u_0,\beta]$ and either
$T=\mathbf1_{\{n=N,N+1\}}$ or $T=\mathbf1_{\{n>N\}}$, the diagonal
Markov inequality and the same positive trace pairing as in
\eqref{eq:exp-path-tail} yield
\[
 \Tr(T\ee^{-uh_*})\le z^{-N}\ee^{\gamma/2}
 \Tr(z^n\ee^{-u_0h_*})
 \le D_3\ee^{-3bN/8}.
\]
Here $\ee^{-(u-u_0)h_*}\le\ee^{\gamma/2}I$; $D_3$ is allowed to
be larger than the displayed product by a factor $\ee^\gamma$.
The unweighted trace is at most $F$. Splitting any piecewise-occupation
path into two equal-time parts and using entrywise domination as in
\eqref{eq:exp-domination} and the Hilbert-Schmidt inequality gives,
for both the full and link-severed paths,
\[
 \norm{T K(u,0)}_1,\ \norm{K(u,0)T}_1
 \le\sqrt{D_3F}\,\ee^{-3bN/16}.
\]
The same estimate applies with $K_0$ in place of $K$. The single-link
Duhamel formula and the discarded-block estimate in
\eqref{eq:exp-path-diff} therefore give, uniformly over all occupation
paths,
\[
 \norm{K(\beta,0)-P K_0(\beta,0)P}_1
 \le E_N^{(3)}:=B_3(1+\beta|g|\sqrt{N+1})\ee^{-3bN/16}.
\]
The unweighted path norms remain bounded by $F$. The normalization
argument following \eqref{eq:exp-path-size} is unchanged, so the
normalized path difference is at most $(1+F)E_N^{(3)}/4$. Since
\[
 (1+\beta|g|\sqrt{N+1})\ee^{-3bN/16}
 \le(1+\beta|g|)(1+16/b)\ee^{-bN/8},
\]
this is bounded by $\delta_N^{(3)}/4$, where
$\delta_N^{(3)}=A_3\ee^{-bN/8}$. The inequality uses
$\sqrt{N+1}\le N+1$ and $(N+1)\ee^{-bN/16}\le1+16/b$.

The word estimate in Appendix~\ref{sec:exp-modulus-proof} now holds with
$\delta_N^{(3)}$ in place of $\delta_N$; in particular the marked
word retains the factor $\norm O$. Define
$\eta_3=2(s+1)C_0^s\delta_N^{(3)}$. The same simplex and surjection
sums, rooted KP bound and Cauchy interpolation there yield
\[
 |\langle O\rangle_{T,N}-\langle O\rangle_{T,\infty}|
 \le8D_s\eta_3\norm O
 =K_3(s,d)\norm O\,\ee^{-bN/8}.
\]
This includes the case $\eta_3>1/8$ by the same $2\norm O$ positivity
bound and the case $t=0$ by the empty root. No relative activity
comparison is used.

\paragraph{An inserted-site partition function.}
Fix a site $x$ and put $Q=Q_{x,N}$. Let
$h_q=\omega n+gq(b_x+b_x^*)$ and abbreviate
\[
 T_{\rm osc}=\Tr\ee^{-\beta h_*},\quad T_Q=\Tr(Q\ee^{-\beta h_*}),\quad
 Z_{\rm osc}=\frac1{1-\ee^{-b}}.
\]
Let $Z_1$ be the ordinary onsite partition function and $Z_Q$ the
onsite trace with $Q$ inserted. Oscillator parity conjugates the
$q=1$ and $q=-1$ Hamiltonians to each other and commutes with $Q$;
its variant with the appropriate sign of $g$ also conjugates each to
$h_*$. The two $q=0$ electron states contribute the free oscillator
trace. Thus
\[
 Z_Q=2T_Q+2\Tr(Q\ee^{-\beta\omega n})\ge2T_Q>0,
 \qquad Z_1=2T_{\rm osc}+2Z_{\rm osc}\ge4.
\]
The positivity of $T_Q$ follows for example from its strictly positive
number-basis diagonal heat entries.

Consider a hopping word and the piecewise-constant occupation path at
$x$, with arbitrarily many changes of $q$. The entrywise domination
\eqref{eq:exp-domination}, multiplication of the positive majorant
kernels and their semigroup property give
\[
 |\Tr(QK(\beta,0))|\le T_Q,\qquad
 \frac{|\Tr(QK(\beta,0))|}{Z_Q}\le\frac12.
\]
At an ordinary site the corresponding normalized path trace has
absolute value at most $F/4$, by \eqref{eq:exp-path-size}. After at
most four initial electron-state choices per site, both kinds of sites
have the common absolute majorant $\max\{2,F\}\le C_0$. This argument
bounds individual signed fermionic words before their summation; it
does not assert a positive fermion path measure.

Let $\mathcal Z_Q(t)=\Tr(Q\ee^{-\beta H})$ and
$\mathcal Z(t)=\Tr(\ee^{-\beta H})$. Normalize them respectively by
$Z_Q Z_1^{|T|-1}$ and $Z_1^{|T|}$, and expand into occupied-edge
polymers with the word shuffles of Appendix~\ref{sec:product-proofs}.
Every polymer not meeting $x$ has the same activity in both gases.
The common site majorant above and the surjection sum give, for either
family and an $n$-edge polymer,
\[
 |z_\gamma|\le[C_0^2(\ee^{4\beta|t|}-1)]^n=(L/16)^n.
\]
The ordinary counting bound and $|V(\gamma)|\le2n$ imply
\[
 \sum_{\gamma\ni x}|z_\gamma|\ee^{|V(\gamma)|}
 \le\sum_{n\ge1}(G\ee^2L)^n\le\frac1{15}.
\]
The KP criterion and the logarithm expansion in
Appendix~\ref{sec:kp-appendix} apply to both activity families. Its
rooted bound implies that the absolute sum of all logarithmic cluster
weights whose union contains $x$ is at most the last one-site sum:
assign each such cluster to an occurrence meeting $x$, which only
overcounts, and then apply \eqref{eq:kp-root-bound} to that occurrence.
This includes repeated types as separately labeled occurrences. All
clusters avoiding $x$ cancel term by term between the two logarithms.
Consequently
\begin{equation}\label{eq:two-sided-log-ratio}
 \left|\log\frac{\langle Q\rangle_{T,\infty,t}}
                       {\langle Q\rangle_{T,\infty,0}}\right|
 \le\frac2{15}.
\end{equation}
The logarithms are the analytic logarithms normalized at zero hopping.
For real hopping both partition functions are strictly positive; by
continuity and nonvanishing of the convergent expansions, these
logarithms are their real logarithms. This argument uses finite-volume
partition functions only.

At zero hopping the two $q=0$ states alone give
$2Z_{\rm osc}\ee^{-b(N+1)}$ to the inserted one-site trace, whereas
$Z_1=2Z_{\rm osc}(1+\ee^\gamma)$. Hence
\[
 \langle Q\rangle_{T,\infty,0}\ge
 \frac{\ee^{-b(N+1)}}{1+\ee^\gamma}.
\]
Combining this with \eqref{eq:two-sided-log-ratio} proves the stated
lower bound. For $O=I-Q$, compression to the bare cutoff is the
identity, so its cutoff/full expectation difference is exactly the
full expectation of $Q$. This $O$ is even, onsite and of norm one;
the upper bound with $s=1$ proves the other side of the supremum
estimate.

Finally, fix $N$ and pass each uniform finite-torus inequality to the
paired even-torus limits of Theorem~\ref{thm:volume-limit}; the same
fixed observable $Q$ is used in every volume. The constants do not
depend on $N$. The empty-support difference is zero.
\end{proof}

\section{Proof of the exact cutoff rate and endpoint obstruction}
\label{sec:exact-rate-proof}
\begin{proof}[Proof of Lemma~\ref{thm:exact-rate}]
We use the onsite paths $K$ and $K_0$, the projections $P$ and $Q=I-P$,
and the majorant $h_*$ of Appendix~\ref{sec:exp-modulus-proof}. Put
$T_M=\mathbf1_{\{n\ge M\}}$. For any interval of length $u>0$,
entrywise domination \eqref{eq:exp-domination}, symmetry of the
positive majorant kernel, and its semigroup property give
\begin{equation}\label{eq:exact-hs-first}
 \norm{K T_M}_2^2,\ \norm{T_M K}_2^2
 \le\Tr(T_M\ee^{-2u h_*}).
\end{equation}
The same bounds hold for $K_0$. Indeed, sum the squared dominated
matrix entries and use the semigroup identity; finite number
projections and monotone convergence justify the infinite sums. This
holds independently of the number and locations of occupation changes.

For $0<u\le\beta$, set $r=\ee^{-2\omega u}$ and
$z=\ee^{2(1-\delta)\omega u}$, so $rz<1$. The displaced-oscillator
identity derived in Appendix~\ref{sec:local-modulus-proof} gives
\[
 \Tr(z^n\ee^{-2u h_*})=
 \frac{\ee^{2u g^2/\omega}}{1-rz}
 \exp\!\left[\alpha^2\frac{(z-1)(1-r)}{1-rz}\right].
\]
Markov's inequality for the positive diagonal supplies $z^{-M}$.
Using $1-\ee^{-x}\ge x\ee^{-x}$ and $\ee^x-1\le x\ee^x$ yields
\[
 \frac1{1-rz}\le\frac{\ee^{2b}}{2\delta\omega u},\qquad
 \frac{(z-1)(1-r)}{1-rz}\le\frac{2b\ee^{4b}}{\delta},\qquad
 \ee^{2u g^2/\omega}\le\ee^{2\gamma}.
\]
Together with \eqref{eq:exact-hs-first}, this proves, for both path
types and either orientation,
\begin{equation}\label{eq:exact-hs}
 \norm{K T_M}_2,\ \norm{T_M K}_2
 \le\sqrt{H/u}\,\ee^{-(1-\delta)\omega u M}.
\end{equation}
For $M=0$ it also bounds the unprojected path norm.

Let $T=\mathbf1_{\{n=N,N+1\}}\le T_N$. The Duhamel identity in
Appendix~\ref{sec:exp-modulus-proof} has $W_q=TW_qT$ and
$\norm{W_q}\le |g|\sqrt{N+1}$. Applying the Schatten product inequality
and \eqref{eq:exact-hs} to both arcs of lengths $u$ and $\beta-u$
gives
\[
 \norm{K(\beta,u)W_{q(u)}K_0(u,0)}_1
 \le \frac{|g|\sqrt{N+1}H}{\sqrt{u(\beta-u)}}
       \ee^{-(1-\delta)bN}.
\]
The two projected arc lengths add to $\beta$ and the singularity is
integrable, with $\int_0^\beta du/\sqrt{u(\beta-u)}=\pi$.
Thus this is also a trace-norm integrable domination of the Duhamel
integrand.

For the discarded block, $K_0$ commutes with $Q$. Split the path into
arcs of lengths $(1-\delta)\beta$ and $\delta\beta$; place $Q$ at the
outer end of the first arc. Applying \eqref{eq:exact-hs} with $M=N$ to
that arc and with $M=0$ to the other gives
\[
 \norm{QK_0(\beta,0)}_1\le
 \frac{H}{\beta\sqrt{\delta(1-\delta)}}
 \ee^{-(1-\delta)^2bN}.
\]
As $K_0-PK_0P=QK_0$, the two estimates combine. Here
$(1-\delta)^2-(1-\varepsilon)=\varepsilon/2+\varepsilon^2/16$ and
$1-\delta\ge(1-\delta)^2$. With $h=\varepsilon b/2$,
$\sqrt{N+1}\ee^{-hN}\le(N+1)\ee^{-hN}\le1+1/h$ by
$\ee^{hN}\ge1+hN$. Consequently
\begin{equation}\label{eq:exact-path-difference}
 \norm{K(\beta,0)-PK_0(\beta,0)P}_1
 \le E\ee^{-(1-\varepsilon)bN}.
\end{equation}
No actual path has been commuted with oscillator number, and the
compressed heat kernel has not been identified with a compression of
the full heat kernel.

The unweighted path norms are bounded by $F$ and both one-site
partition functions are at least $4$, as proved in
Appendix~\ref{sec:exp-modulus-proof}. Applying
\eqref{eq:exact-path-difference} to each of the four fixed-electron
onsite sectors bounds their partition-function difference by
$4E\ee^{-(1-\varepsilon)bN}$. Hence the normalized path difference is
at most $(A/4)\ee^{-(1-\varepsilon)bN}$. Repeating the tensor
replacement and source-seam argument there with
$\delta_N=A\ee^{-(1-\varepsilon)bN}$, and using its edge-word shuffles,
surjection sums, rooted KP estimate and interpolation, gives the
stated $K_\varepsilon$. The large-interpolation-parameter case follows
from the same $2\norm O$ positivity bound. In particular, the KP
smallness condition depends on $C_0$ and $t_9$, not on $E$, $A$,
$\varepsilon$, or $N$; the positivity alternative handles arbitrarily
large activity-difference constants. Thus one may choose
$\varepsilon$ separately for each $N$ without shrinking the window.
The source is a single bounded even operator on its whole support,
not a product assumption. Fixed-$N$ passage to paired limits
preserves the bound; the empty-support difference is zero.

Choose $x\in S$. The norm-one even observable $I-Q_{x,N}$ has cutoff
expectation one and full expectation $1-\langle Q_{x,N}\rangle$.
Lemma~\ref{thm:two-sided} therefore gives the uniform lower bound
\[
 D_N(S)\ge\frac{\ee^{-b-2/15}}{1+\ee^\gamma}\ee^{-bN}.
\]
The upper bound gives $\liminf[-\log D_N(S)]/N\ge(1-\varepsilon)b$
for every $\varepsilon>0$; the lower bound gives the corresponding
limsup at most $b$. Thus the limit is $b$. The bounds are uniform in
volume, site and allowed hopping, so the same argument applies to the
stated volume supremum and paired limits.
\end{proof}

\begin{proof}[Proof of Proposition~\ref{prop:endpoint}]
For any fixed real $t$, Theorem~\ref{thm:all-hopping} gives
\[
 \frac{D_N(S)}{(N+1)^m\ee^{-bN}}\ge
 L_{\rm all}(t)(N+1)^{-m-1/8}\ee^{h\sqrt N}\longrightarrow\infty,
\]
since $h>0$. This applies to each finite volume and paired local
limit. Its witness is supported on one site of $S$, so the same
argument applies to the onsite supremum.
\end{proof}

\section{Proof of the square-root correction}\label{sec:cmp-proof}

This section proves the two-sided bound and the region statement of
Theorem~\ref{thm:sqrt-correction} for $g\ne0$; the zero-coupling identity is
proved with the statement and is not used. Lemma~\ref{lem:onsite-construction}
supplies the finite-volume operators, their trace estimates and the Dyson
expansion, Lemma~\ref{lem:rank-two-path} the one-site gain, and
Theorem~\ref{thm:all-hopping} the lower bound. Everything else is proved here.
Lemma~\ref{lem:cmp-resolved} is also the input of
Appendix~\ref{app:cmp-two-copy-window}.

\subsection*{Conventions}
Fix $\beta,\omega>0$, $g\ne0$ and $t\in\mathbb R$, and use the notation of
Theorem~\ref{thm:sqrt-correction}; thus $h=2|\alpha|\sinh b>0$ and $u=\beta|t|$.
The one-oscillator operators $h_{gq}$, $q\in\{-1,0,1\}$, are the $h_\kappa$ of
Lemma~\ref{lem:onsite-construction} with $\kappa=gq$ (called $h_q$ in
Lemma~\ref{lem:rank-two-path}); they are not the number $h$. Put
\[
 \varepsilon_N=W_{\rm b}N^{-1/8}\ee^{-bN+h\sqrt N},\quad
 \xi=\ee^{4\Delta u},\quad
 \zeta=\ee^{8u}-1,\quad
 \varpi=\xi\zeta,\quad
 A_\Delta=\Bigl(\frac{\Delta-1}{\Delta-2}\Bigr)^{\Delta}\ (\Delta\ge3),
\]
so that $q_{\rm new}=B_\Delta\varpi$ and $q_{\rm par}=q_{\rm new}/2=B_\Delta\xi\zeta/2$. The function $F_\Delta$ is
that of Theorem~\ref{thm:sqrt-correction}: $F_2(q)=(1+q)(1-q)^{-3}$ and $F_\Delta(q)=A_\Delta(1-q)^{-1}$ for $\Delta\ge3$.

Let $(X,E)$ be a finite simple graph with at most $\Delta\ge2$ edges at every
vertex. Every allowed finite volume is of this form with $\Delta=2d$, and
nothing else about it is used. Let $\mathfrak f=\mathbb C^{X\times\{\uparrow,\downarrow\}}$
with basis $e_{y\sigma}$, $\mathfrak F(\mathfrak f)$ its fermionic Fock space,
$c_{y\sigma}=c(e_{y\sigma})$, $\pi=(-1)^{\mathsf F}$ the fermion parity, and
$\mathcal B=(\ell^2)^{\otimes X}$ with oscillators $\mathfrak a_y$,
$\mathfrak n_y=\mathfrak a_y^*\mathfrak a_y$. Then $\mathcal H=\mathcal B\otimes\mathfrak F(\mathfrak f)$,
and an operator is \emph{even} if it commutes with $\pi$. For $Y\subset X$ let
$\mathfrak A_Y$ be the bounded operators $\sum_mB_m\,m$ (finite sums) with $B_m$ bounded
on $(\ell^2)^{\otimes Y}$ and $m$ monomials in $c_{y\sigma},c_{y\sigma}^*$, $y\in Y$;
$\mathfrak A_Y^{\rm ev}$ is its even part. A bounded even observable supported on $S$ is an
element of $\mathfrak A_S^{\rm ev}$. With $q_y=\sum_\sigma c^*_{y\sigma}c_{y\sigma}-1$ put
\[
 \mathfrak h_y=\omega\mathfrak n_y+gq_y(\mathfrak a_y+\mathfrak a_y^*),\qquad
 V_e=-t\sum_\sigma(c^*_{x\sigma}c_{y\sigma}+c^*_{y\sigma}c_{x\sigma})
 \ (e=\{x,y\}),\qquad V_F=\sum_{e\in F}V_e .
\]
Since $T=c^*_{x\sigma}c_{y\sigma}+c^*_{y\sigma}c_{x\sigma}$ satisfies
$T^2=(n_{x\sigma}-n_{y\sigma})^2\le1$, we have $\|V_e\|\le2|t|$.

Let $N\ge0$, $p_y=\mathbf 1_{\{\mathfrak n_y\le N\}}$ and, for $U\subset X$,
$P_U=\prod_{y\in U}p_y$, $\mathcal H_U=P_U\mathcal H$. The operator $V_F$ involves only
fermions, so it commutes with every $P_U$. Let $B_U$ be the operator of
Lemma~\ref{lem:onsite-construction}(vi) with $\Gamma=X$, $\mathcal K=\mathfrak F(\mathfrak f)$, the
commuting charges $q_y$, $\mathcal V=0$ and cutoff $N$ at the sites of $U$, and let
$H_U=B_U+V_E$ (the operator $H_U$ of that lemma for $\mathcal V=V_E$). By
Lemma~\ref{lem:onsite-construction}(vi)(a),(b), $H_U=P_UHP_U$ on finite vectors, $H_U$
is self-adjoint with compact resolvent, and $\ee^{-\beta'H_U}$ is trace class for every
$\beta'>0$. Put $Z_U=\Tr\ee^{-\beta H_U}$, extend $\ee^{-\beta H_U}$ by zero to
$\mathcal H_U^\perp$, and
\[
 \langle A\rangle_U=Z_U^{-1}\Tr[A\ee^{-\beta H_U}] .
\]
Then $U=\emptyset$ is the full Gibbs state and $U=X$ the cutoff state; compressing $A$ by $P_X$
changes nothing since $\ee^{-\beta H_X}=P_X\ee^{-\beta H_X}P_X$. So in a fixed finite volume
$D_N(S)=\sup|\langle A\rangle_\emptyset-\langle A\rangle_X|$ over $A\in\mathfrak A_S^{\rm ev}$,
$\|A\|\le1$.

By the construction in Lemma~\ref{lem:onsite-construction}(vi) the fermion space splits into the
occupation eigenspaces $\vec\eta\in\{0,1\}^{X\times\{\uparrow,\downarrow\}}$, on which $B_U$ is
the tensor sum over $y$ of $P_Nh_{gq(\eta_y)}P_N$ ($y\in U$) or $h_{gq(\eta_y)}$ ($y\notin U$),
$q(\eta)=\eta_\uparrow+\eta_\downarrow-1$. Hence
\begin{equation}\label{eq:cmp-ons}
 \Tr\ee^{-\beta B_U}=\prod_{y\in X}z_y^U,\qquad
 z_y^U=\sum_{\eta\in\{0,1\}^2}\Tr\ee^{-\beta P_Nh_{gq(\eta)}P_N}\ (y\in U),\quad
 z_y^U=\sum_\eta\Tr\ee^{-\beta h_{gq(\eta)}}\ (y\notin U),
\end{equation}
and the same holds for every vertex subset in place of $X$ (also for several copies, below). Since
$\langle0|h_{gq}|0\rangle=0$, Peierls' inequality gives $\Tr\ee^{-\beta P_Nh_{gq}P_N}\ge1$, so
\begin{equation}\label{eq:cmp-zcut}
 z_{\rm cut}:=z_y^U\ (y\in U)\ \ge4 .
\end{equation}
For $Y\subset X$ put $Z_{\rm ons}(Y;U)=\prod_{y\in Y}z_y^U$.

\subsection*{Duhamel words}
\begin{lemma}[Duhamel words]\label{lem:cmp-words}
Let $B$ be self-adjoint and bounded below with $\Tr\ee^{-\tau B}<\infty$ for all $\tau>0$. Let
$\mathcal L$ be a finite set with an involution $\lambda\mapsto\lambda^\dagger$ and let
$\Lambda_\lambda$ be contractions with $\Lambda_{\lambda^\dagger}=\Lambda_\lambda^*$. For a word
$w=(\lambda_1,\dots,\lambda_m)$ in $\mathcal L$ put $T_\emptyset=\ee^{-\beta B}$ and
\[
 T_w=t^m\int\ee^{-s_0B}\Lambda_{\lambda_1}\ee^{-s_1B}\cdots
 \Lambda_{\lambda_m}\ee^{-s_mB}\,ds_1\cdots ds_m,\qquad
 s_j\ge0,\ s_0+\dots+s_m=\beta .
\]
Then $\|T_w\|_1\le\dfrac{(\beta|t|)^m}{m!}\Tr\ee^{-\beta B}$. For every $\Xi\subset\mathcal L$ with
$\Xi^\dagger=\Xi$ and $\mathsf V_\Xi=-t\sum_{\lambda\in\Xi}\Lambda_\lambda$,
\[
 \ee^{-\beta(B+\mathsf V_\Xi)}=\sum_{m\ge0}\sum_{w\in\Xi^m}T_w,
\]
absolutely convergent in trace norm.
\end{lemma}
\begin{proof}
For $\tau>0$ and $p\ge1$, $\ee^{-\tau B}\in\mathcal S_p$ with $\|\ee^{-\tau B}\|_p=(\Tr\ee^{-p\tau B})^{1/p}$,
and $\tau\mapsto\ee^{-\tau B}\in\mathcal S_p$ is continuous on $(0,\infty)$ (dominated convergence in the
eigenvalue sum). If all $s_j>0$, H\"older's inequality with exponents $p_j=\beta/s_j$ gives
\[
 \bigl\|\ee^{-s_0B}\Lambda_{\lambda_1}\cdots\ee^{-s_mB}\bigr\|_1\le\prod_j\|\ee^{-s_jB}\|_{\beta/s_j}=\Tr\ee^{-\beta B}.
\]
The integrand, a product of $m+1$ factors continuous in $\mathcal S_{m+1}$ and of contractions, is
continuous into $\mathcal S_1$ on the open simplex, which has volume $\beta^m/m!$ and a null boundary.
This is the first claim.

By Lemma~\ref{lem:onsite-construction}(iv)(a) with $V=\mathsf V_\Xi$,
$\ee^{-\beta(B+\mathsf V_\Xi)}=\sum_m(-1)^mT_m(\beta;B,\mathsf V_\Xi)$ in operator norm, where
\[
 (-1)^mT_m=\int_{\Sigma_m(\beta)}\ee^{-\tau_mB}(-\mathsf V_\Xi)\ee^{-\tau_{m-1}B}\cdots(-\mathsf V_\Xi)\ee^{-\tau_0B}\,d\tau_1\cdots d\tau_m,
 \qquad-\mathsf V_\Xi=t\sum_{\lambda\in\Xi}\Lambda_\lambda .
\]
Expand each of the $m$ factors $-\mathsf V_\Xi$ separately and let $\lambda_k$ be the letter chosen in the $k$th
factor from the left. This gives
\[
 \sum_{w\in\Xi^m}t^m\int\ee^{-\tau_mB}\Lambda_{\lambda_1}
 \ee^{-\tau_{m-1}B}\cdots\Lambda_{\lambda_m}\ee^{-\tau_0B}\,d\tau.
\]
Substitute $s_j=\tau_{m-j}$, $0\le j\le m$. The exponentials become $\ee^{-s_0B}\Lambda_{\lambda_1}\ee^{-s_1B}\cdots\Lambda_{\lambda_m}\ee^{-s_mB}$
with $s_0+\dots+s_m=\beta$, and the map
$(\tau_1,\dots,\tau_m)\mapsto(s_1,\dots,s_m)=(\tau_{m-1},\dots,\tau_1,\beta-\sum_i\tau_i)$ is affine of determinant
modulus one and carries $\Sigma_m(\beta)$ onto $\{s_j\ge0,\ \sum_{j\ge1}s_j\le\beta\}$. Hence the
integral over $\Sigma_m(\beta)$ of the $w$-term is exactly $T_w$, and $(-1)^mT_m=\sum_{w\in\Xi^m}T_w$. Since
$\sum_m|\Xi|^m(\beta|t|)^m/m!<\infty$, the series converges in trace norm, and the two limits agree.
\end{proof}

\subsection*{Two copies, exchange, rotations}
Let $\mathcal D=\mathcal B\otimes\mathcal B\otimes\mathfrak F(\mathfrak f\oplus\mathfrak f)$, with oscillators
$\mathfrak a^{(i)}_y$ on the $y$th site of the $i$th factor $\mathcal B$, basis $e^{(i)}_{y\sigma}$ of
$\mathfrak f\oplus\mathfrak f$, and $c^{(i)}_{y\sigma}=c(e^{(i)}_{y\sigma})$, $i\in\{1,2\}$, $\bar1=2$, $\bar2=1$.

\begin{lemma}[Two copies]\label{lem:cmp-copies}
\begin{enumerate}
\item[(a)] There is a unitary $\Theta:\mathcal H\otimes\mathcal H\to\mathcal D$ with
$\Theta(\mathfrak a_y\otimes1)\Theta^{-1}=\mathfrak a_y^{(1)}$, $\Theta(1\otimes\mathfrak a_y)\Theta^{-1}=\mathfrak a_y^{(2)}$,
$\Theta(c_{y\sigma}\otimes1)\Theta^{-1}=c^{(1)}_{y\sigma}$ and $\Theta(\pi\otimes c_{y\sigma})\Theta^{-1}=c^{(2)}_{y\sigma}$.
For an even operator $O$ on $\mathcal H$ put $O^{(1)}=\Theta(O\otimes1)\Theta^{-1}$ and
$O^{(2)}=\Theta(1\otimes O)\Theta^{-1}$. If $O=\sum_mB_mm$ with even monomials $m$, then
$O^{(i)}=\sum_mB_m^{(i)}m^{(i)}$, the superscript replacing every $\mathfrak a_y,c_{y\sigma}$ by
$\mathfrak a^{(i)}_y,c^{(i)}_{y\sigma}$. For even trace-class $O,O'$,
$O^{(1)}O'^{(2)}=\Theta(O\otimes O')\Theta^{-1}$, hence $\Tr[O^{(1)}O'^{(2)}]=\Tr O\,\Tr O'$ and
$\|O^{(1)}O'^{(2)}\|_1=\|O\|_1\|O'\|_1$.
\item[(b)] For $Y\subset X$ let $R_Y=J_Y\otimes\Gamma(\mathsf T_Y)$, where $J_Y$ exchanges the oscillator
factors $(y,1)$ and $(y,2)$ for $y\in Y$ and $\mathsf T_Y$ exchanges $e^{(1)}_{y\sigma}$ and
$e^{(2)}_{y\sigma}$ for $y\in Y$ and fixes the other basis vectors. Then $R_Y$ is a unitary involution,
$R_Y\mathfrak a_y^{(i)}R_Y^{-1}=\mathfrak a_y^{(\bar i)}$ and $R_Yc^{(i)}_{y\sigma}R_Y^{-1}=c^{(\bar i)}_{y\sigma}$
for $y\in Y$, and all generators at sites outside $Y$ are fixed. Consequently $R_Y$ relabels copies inside
any expression built from the generators, and $R_YO^{(1)}R_Y^{-1}=O^{(2)}$, $R_YO^{(2)}R_Y^{-1}=O^{(1)}$ for
$O\in\mathfrak A_Y^{\rm ev}$.
\item[(c)] For $Y\subset X$ and $Y^c=X\setminus Y$ there are unitaries $\mathcal D\cong\mathbb D_Y\otimes\mathbb D_{Y^c}$
and $\mathcal H\cong\mathbb K_Y\otimes\mathbb K_{Y^c}$ (the oscillators and Fock spaces of the modes at $Y$ and
$Y^c$) under which every even operator generated by the modes at $Y$ becomes $\tilde O\otimes1$ and every even
operator generated by the modes at $Y^c$ becomes $1\otimes\tilde O'$. In particular such operators commute,
exponentials of sums factor, and $\|\tilde O\otimes\tilde O'\|_1=\|\tilde O\|_1\|\tilde O'\|_1$.
\item[(d)] For $\theta\in\mathbb R^{X\times\{\uparrow,\downarrow\}}$ let
$\phi(\theta)=\exp\bigl(\mathrm i\sum_{y,\sigma}\theta_{y\sigma}c^*_{y\sigma}c_{y\sigma}\bigr)$, an even unitary on
$\mathcal H$ commuting with every $\mathfrak a_y$, $P_U$ and $B_U$, and put $\phi^{(j)}(\theta)=\phi(\theta)^{(j)}$.
Then $\phi^{(j)}(\theta)$ commutes with $P_U^{(1)}P_W^{(2)}$, with $B_U^{(1)}+B_W^{(2)}$ and with $O^{(\bar j)}$
for every bounded even $O$;
$\phi^{(j)}(\theta)c^{(j)}_{y\sigma}\phi^{(j)}(\theta)^{-1}=\ee^{-\mathrm i\theta_{y\sigma}}c^{(j)}_{y\sigma}$ and
$\phi^{(j)}(\theta)c^{(\bar j)}_{y\sigma}\phi^{(j)}(\theta)^{-1}=c^{(\bar j)}_{y\sigma}$; and
$\phi^{(j)}(\theta)O^{(j)}\phi^{(j)}(\theta)^{-1}=(\phi(\theta)O\phi(\theta)^{-1})^{(j)}$ for even $O$.
\end{enumerate}
\end{lemma}
\begin{proof}
(a) Take $\Theta=\mathrm{id}\otimes\theta$ after reordering factors, where
$\theta:\mathfrak F(\mathfrak f)\otimes\mathfrak F(\mathfrak f)\to\mathfrak F(\mathfrak f\oplus\mathfrak f)$ is the standard unitary of the
exponential law, $\theta(c(\xi)\otimes1)\theta^{-1}=c(\xi\oplus0)$, $\theta(\pi\otimes c(\xi))\theta^{-1}=c(0\oplus\xi)$.
For an even monomial $m=c^\#_1\cdots c^\#_{2k}$ we have $1\otimes m=\prod_j(\pi\otimes c^\#_j)$ because
$\pi^2=1$, which gives the formula for $O^{(2)}$; the case $i=1$ is immediate. The rest concerns $O\otimes O'$.

(b) $\Gamma(\mathsf T_Y)c(\xi)\Gamma(\mathsf T_Y)^{-1}=c(\mathsf T_Y\xi)$, and $J_Y$ exchanges the two oscillator
factors at each $y\in Y$, so $J_YB^{(1)}J_Y^{-1}=B^{(2)}$ for bounded $B$ on $(\ell^2)^{\otimes Y}$. The identities
for generators, and then for $O=\sum B_mm$, follow from (a).

(c) This is the exponential law $\mathfrak F(\mathfrak g_1\oplus\mathfrak g_2)\cong\mathfrak F(\mathfrak g_1)\otimes\mathfrak F(\mathfrak g_2)$,
$c(\xi_1\oplus0)\mapsto c(\xi_1)\otimes1$, $c(0\oplus\xi_2)\mapsto\pi\otimes c(\xi_2)$, together with the product
structure of the oscillator factors; an even product of operators $\pi\otimes c$ equals $1\otimes$(the product of
the $c$).

(d) $\phi(\theta)$ is a function of the occupation numbers, so it commutes with the oscillators, with $P_U$ and
with $B_U$ (which is diagonal in the occupation eigenspaces, Lemma~\ref{lem:onsite-construction}(vi)), and it
commutes with $\pi$. Now $\phi^{(1)}=\Theta(\phi\otimes1)\Theta^{-1}$ and $\phi^{(2)}=\Theta(1\otimes\phi)\Theta^{-1}$; by
(a), conjugating $c^{(1)}=\Theta(c\otimes1)\Theta^{-1}$ by $\phi^{(1)}$ gives $\Theta(\phi c\phi^{-1}\otimes1)\Theta^{-1}
=\ee^{-\mathrm i\theta}c^{(1)}$, and conjugating $c^{(2)}=\Theta(\pi\otimes c)\Theta^{-1}$ by $\phi^{(1)}$ gives
$\Theta(\phi\pi\phi^{-1}\otimes c)\Theta^{-1}=c^{(2)}$. The case of $\phi^{(2)}$ is symmetric
($\phi^{(2)}c^{(2)}\phi^{(2)-1}=\Theta(\pi\otimes\phi c\phi^{-1})\Theta^{-1}$), and the remaining claims follow from the
tensor structure in (a).
\end{proof}

\subsection*{Clusters, parity and counting}
A \emph{cluster} is a pair $\varkappa=(V,C)$ where $C\subset E$ is a nonempty connected set of edges and $V$ its
set of endpoints, or $C=\emptyset$ and $V=\{v\}$ for a vertex $v$. Write $v=|V|$ and $n=|C|$; then $v\le n+1$. Let
$E^{\rm out}_\varkappa$ be the set of edges with both endpoints outside $V$; every other edge meets $V$. The number
$L(\varkappa)$ of edges meeting $V$ satisfies
\begin{equation}\label{eq:cmp-edges}
 L(\varkappa)\le\Delta v-n,
\end{equation}
since the degree sum over $V$ is at most $\Delta v$ and counts each of the at least $n$ edges inside $V$ twice. For $x\in X$ and
$S\subset X$ let $\mathcal C(x,S)$ be the set of clusters with $x\in V$ and $V\cap S\ne\emptyset$.

For a cluster put $\partial:\{0,1\}^C\to\{0,1\}^V$, $(\partial\nu)(z)=\sum_{e\in\nu,\,e\ni z}1\pmod2$, where $\nu\subset C$ is
identified with its indicator, and $Z(C)=\ker\partial$ (the cycle space of $(V,C)$).

\begin{lemma}[Parity]\label{lem:cmp-parity}
Let $\varkappa=(V,C)$ be a cluster.
\begin{enumerate}
\item[(a)] The image of $\partial$ is the set of even-weight vectors of $\{0,1\}^V$, so $|Z(C)|=2^{n-v+1}$, and every
nonempty fibre of $\partial$ is a coset of $Z(C)$ of that size.
\item[(b)] No bridge of $(V,C)$ belongs to an element of $Z(C)$.
\end{enumerate}
\end{lemma}
\begin{proof}
(a) Each edge contributes weight $2$, so $\operatorname{im}\partial$ consists of even-weight vectors. For $y,y'\in V$ the
set of edges of a path in $C$ from $y$ to $y'$ has boundary $e_y+e_{y'}$, and these vectors span the even-weight
vectors, of dimension $v-1$ (also for $v=1$, $n=0$). So $\operatorname{rank}\partial=v-1$ and $|\ker\partial|=2^{n-v+1}$.
(b) If $e$ is a bridge, removing it splits $V=V_1\sqcup V_2$ with $e$ the only edge between them. For $\nu\in Z(C)$ summing the
equations $(\partial\nu)(z)=0$ over $z\in V_1$ counts every edge of $\nu$ inside $V_1$ twice and $e$ once if $e\in\nu$,
so $[e\in\nu]\equiv0$.
\end{proof}

\begin{lemma}[Rooted sums]\label{lem:cmp-count}
Let $y\in X$ and let $\mu(\varkappa)=2^{1-v}\xi^v\zeta^n$ for a cluster $\varkappa$ with $v=|V|$, $n=|C|$.
\begin{enumerate}
\item[(a)] For every graph with degrees at most $\Delta$ and every $0<p<1$, $\ell=1-p$,
\[
 \sum_{\varkappa:\,y\in V}p^{n}\ell^{\Delta v-2n}\le1 .
\]
\item[(b)] Let $\Delta\le2$. For every $n\ge0$ there are at most $n+1$ clusters with $y\in V$ and $|C|=n$, all of them with
$v=n+1$, unless $y$ lies in a cycle component of length $n\ge3$; then there is exactly one such cluster (the whole
cycle, $v=n$), and no other cluster through $y$ has $n$ edges.
\item[(c)] If $q_{\rm par}<1$, then $\sum_{\varkappa:\,y\in V}|V|\,\mu(\varkappa)\le\xi F_\Delta(q_{\rm par})$.
\end{enumerate}
\end{lemma}
\begin{proof}
(a) Declare every edge independently open with probability $p$ and closed with probability $\ell$. For a cluster
$\varkappa$ with $y\in V$ let $\mathsf E_\varkappa$ be the event that the open component of $y$ has vertex set $V$ and edge set $C$. It holds iff
the edges of $C$ are open and all other edges meeting $V$ are closed; its probability is $p^n\ell^{L-n}$, and by
\eqref{eq:cmp-edges}, $L-n\le\Delta v-2n$, so $P(\mathsf E_\varkappa)\ge p^n\ell^{\Delta v-2n}$. The events are disjoint.

(b) The components are isolated vertices, paths, and cycles of length $L\ge3$. A cluster through $y$ with $n\ge1$ edges lies in
the component of $y$. In a path it is a window of $n+1$ consecutive vertices containing $y$, so there are at most $n+1$. In a cycle
with $n\le L-1$ it is an arc of $n$ consecutive edges, determined by its first vertex, which is one of the $n+1$ vertices at or before
$y$ within distance $n$; for $n=L$ it is the whole cycle, which is then the only cluster with $n$ edges, and for $n>L$ there is none.
For $n=0$ there is one cluster.

(c) Let $\Delta=2$ and $q=q_{\rm par}=\xi\zeta/2$ ($B_2=1$). By (b) a path-type cluster has $\mu=2^{-n}\xi^{n+1}\zeta^n=\xi q^n$ and
$v=n+1$, so these clusters contribute at most $(n+1)^2\xi q^n$ for each $n$; a cycle has $\mu=2^{1-n}\xi^n\zeta^n=2q^n$ and
contributes $2nq^n\le(n+1)^2\xi q^n$, and at each $n$ only one of the two kinds occurs. Hence the sum is at most
$\xi\sum_{n\ge0}(n+1)^2q^n=\xi(1+q)(1-q)^{-3}$.

Let $\Delta\ge3$, $\delta=1/(\Delta-1)$, $\bar\delta=1-\delta=(\Delta-2)/(\Delta-1)$; then $A_\Delta=\bar\delta^{-\Delta}$,
$B_\Delta=(\delta\bar\delta^{\Delta-2})^{-1}$, and $A_\Delta>2$ since $A_\Delta>(1+\tfrac1{\Delta-2})^{\Delta-2}\ge2$. By (a) with $p=\delta$ it suffices to
bound $\mu/(\delta^n\bar\delta^{\Delta v-2n})$. Put $H=\xi/(2\bar\delta^\Delta)=\xi A_\Delta/2>1$. Then
\[
 \frac{\mu}{\delta^n\bar\delta^{\Delta v-2n}}=2H^v\Bigl(\frac{\zeta\bar\delta^2}{\delta}\Bigr)^n\le2H^{n+1}\Bigl(\frac{\zeta\bar\delta^2}{\delta}\Bigr)^n
 =\xi A_\Delta\Bigl(\frac{\xi\zeta}{2\delta\bar\delta^{\Delta-2}}\Bigr)^n=\xi A_\Delta q_{\rm par}^n,
\]
using $v\le n+1$ and $H>1$. With $v\le n+1$ and $(n+1)q^n\le\sum_{j\le n}q^j\le(1-q)^{-1}$, multiplying by $v\,P(\mathsf E_\varkappa)$ and summing
over the disjoint events of (a) gives $\sum|V|\mu\le\xi A_\Delta(1-q_{\rm par})^{-1}$.
\end{proof}

\subsection*{Two-copy expansion}
Let $U\subset X$, $x\in X\setminus U$ and $W=U\cup\{x\}$. Put $A^-=A^{(1)}-A^{(2)}$ for $A\in\mathfrak A^{\rm ev}_S$, so $\|A^-\|\le2\|A\|$, and
$\mathsf M_{U,W}=\ee^{-\beta H_U^{(1)}}\ee^{-\beta H_W^{(2)}}=\Theta(\ee^{-\beta H_U}\otimes\ee^{-\beta H_W})\Theta^{-1}$.
By Lemma~\ref{lem:cmp-copies}(a),
\begin{equation}\label{eq:cmp-two-copy}
 \langle A\rangle_U-\langle A\rangle_W=\frac{\Tr[A^-\mathsf M_{U,W}]}{Z_UZ_W}.
\end{equation}
For $U'\in\{U,W\}$ work on the projected two-copy space
$\mathcal D_{U,U'}=P_U^{(1)}P_{U'}^{(2)}\mathcal D$, with
$\mathsf B=B_U^{(1)}+B_{U'}^{(2)}$ the self-adjoint tensor sum of Lemma~\ref{lem:onsite-construction}(vi).
Each copy has oscillator factor $P_N\ell^2$ at its cut sites and $\ell^2$ at the other sites.
Only after exponentiation are heat and word operators extended by zero to $\mathcal D$.
The corresponding traces and trace norms are taken on $\mathcal D_{U,U'}$ before this extension, which preserves them.
In particular $\Tr\ee^{-\tau\mathsf B}=\Tr\ee^{-\tau B_U}\Tr\ee^{-\tau B_{U'}}<\infty$ by Lemma~\ref{lem:cmp-copies}(a). A
\emph{letter} is $\lambda=(i,z,z',\sigma)$ with $\{z,z'\}\in E$, with $\Lambda_\lambda=c^{(i)*}_{z\sigma}c^{(i)}_{z'\sigma}$
(a contraction commuting with the cutoff projections; it moves a particle from $z'$ to $z$), $\lambda^\dagger=(i,z',z,\sigma)$
and $e(\lambda)=\{z,z'\}$; there are eight letters per edge, and $V_F^{(1)}+V_F^{(2)}=-t\sum_{e(\lambda)\in F}\Lambda_\lambda$.
For a word $w$ let $E(w)$ be its set of edges and $T_w^{U,W}$ its word operator of Lemma~\ref{lem:cmp-words} with $B=\mathsf B$. Since
$H_U^{(1)}+H_W^{(2)}=\mathsf B+V_E^{(1)}+V_E^{(2)}$, Lemma~\ref{lem:cmp-words} gives, in trace norm,
\[
 \mathsf M_{U,W}=\sum_wT_w^{U,W},\qquad\mathsf M_{U,U}=\sum_wT_w^{U,U},
\]
the second with $\mathsf B=B_U^{(1)}+B_U^{(2)}$ on $\mathcal D_{U,U}\supset\mathcal D_{U,W}$.

For a word $w$ let $\mathcal G(w)=(X,E(w))$ and let $\varkappa(w)=(V,C)$ be the cluster of the component of $x$ in
$\mathcal G(w)$ ($C=\emptyset$ and $V=\{x\}$ if $x$ is isolated). Then $\varkappa(w)=(V,C)$ iff
$C\subset E(w)\subset C\cup E^{\rm out}_\varkappa$. Put $G_\varkappa^{U,W}=\sum_{\varkappa(w)=\varkappa}T_w^{U,W}$, and likewise
$G^{U,U}_\varkappa$; then $\mathsf M_{U,W}=\sum_{\varkappa\ni x}G_\varkappa^{U,W}$, and the same for $(U,U)$.

\subsection*{Resolved clusters}
Fix $U$, $x$, $W$ as above and a cluster $\varkappa=(V,C)$ with $x\in V$. Orient every edge $e\in C$ as $e=(e^-\to e^+)$ and
let $\mathsf{Ch}=C\times\{1,2\}\times\{\uparrow,\downarrow\}$ (the \emph{channels}). For a word $w$ with $E(w)\subset C\cup E^{\rm out}_\varkappa$ define its
\emph{flow} $f(w)\in\mathbb Z^{\mathsf{Ch}}$ by
\[
 f_{j\sigma e}(w)=\#\{\text{letters }(j,e^+,e^-,\sigma)\text{ in }w\}-\#\{\text{letters }(j,e^-,e^+,\sigma)\text{ in }w\},
\]
and for $f\in\mathbb Z^{\mathsf{Ch}}$ the divergences
$(\operatorname{div}f_{j\sigma})(z)=\sum_{e:\,e^+=z}f_{j\sigma e}-\sum_{e:\,e^-=z}f_{j\sigma e}$, $z\in V$. Thus
$\operatorname{div}f_{j\sigma}(z)$ is the net number of copy-$j$, spin-$\sigma$ particles that the word moves into $z$. The
\emph{parity pattern} of $w$ is $\nu(w)=(\nu_1,\nu_2)$, $\nu_j\subset C$ the set of edges carrying an odd number of copy-$j$ letters;
since the number of letters on $e$ in a channel has the parity of its signed count, $\nu_j\ni e$ iff $\sum_\sigma f_{j\sigma e}$ is odd.
Let $\mathcal W_C$ be the set of words in the letters of the edges of $C$ with $E(w)=C$ and put $\omega(f)=\sum_{w\in\mathcal W_C,\,f(w)=f}u^{|w|}/|w|!$.
For $\mathfrak F\subset\mathbb Z^{\mathsf{Ch}}$ put $\omega(\mathfrak F)=\sum_{f\in\mathfrak F}\omega(f)$, and
\[
 G_\varkappa^{\mathfrak F;U,W}=\sum_{\varkappa(w)=\varkappa,\ f(w)\in\mathfrak F}T_w^{U,W},\qquad
 \Phi^{\mathfrak F;U,W}=\sum_{w\in\mathcal W_C,\ f(w)\in\mathfrak F}T_w^{V;U,W},
\]
where $T^{V;U,W}_w$ is built with $\mathsf B^V$ below; likewise for $(U,U)$, and $D^{\mathfrak F}_\varkappa=G^{\mathfrak F;U,W}_\varkappa-G^{\mathfrak F;U,U}_\varkappa$,
$D^f_\varkappa=D^{\{f\}}_\varkappa$.

\begin{lemma}[Resolved clusters]\label{lem:cmp-resolved}
Let $g\ne0$, $N\ge N_{\rm b}$, and fix $\varkappa=(V,C)\ni x$, $v=|V|$, $\mathfrak F\subset\mathbb Z^{\mathsf{Ch}}$. Then $\mathcal D\cong\mathbb D_V\otimes\mathbb D_{V^c}$ as in
Lemma~\ref{lem:cmp-copies}(c), and:
\begin{enumerate}
\item[(i)] (Factorisation.) For $Y=V,V^c$ define
$\mathbb D_Y^{U,U'}=P_{U\cap Y}^{(1)}P_{U'\cap Y}^{(2)}\mathbb D_Y$.
On $\mathbb D_V^{U,U'}\otimes\mathbb D_{V^c}^{U,U'}$,
$\mathsf B=\mathsf B^V\otimes1+1\otimes\mathsf B^{\rm out}$ is a tensor sum of generators, with the same outside projected space and $\mathsf B^{\rm out}$ for $(U,W)$ and $(U,U)$.
The heat and word operators below are extended by zero only after they are formed on their projected spaces, and
$G_\varkappa^{\mathfrak F;U,W}=\Phi^{\mathfrak F;U,W}\otimes\mathcal E$ and $G_\varkappa^{\mathfrak F;U,U}=\Phi^{\mathfrak F;U,U}\otimes\mathcal E$, where
$\mathcal E=\ee^{-\beta H^{\rm out(1)}}\ee^{-\beta H^{\rm out(2)}}$ and $H^{\rm out}$ is the operator $H_{U\setminus V}$ of the graph $(X\setminus V,E^{\rm out}_\varkappa)$. Hence
$\|\mathcal E\|_1=(Z^{\rm out})^2$, $Z^{\rm out}=\Tr\ee^{-\beta H^{\rm out}}$, and
\begin{equation}\label{eq:cmp-factor}
 \|D^{\mathfrak F}_\varkappa\|_1=\|\Phi^{\mathfrak F;U,W}-\Phi^{\mathfrak F;U,U}\|_1\,(Z^{\rm out})^2 .
\end{equation}
\item[(ii)] (Gain.) $\|\Phi^{\mathfrak F;U,W}-\Phi^{\mathfrak F;U,U}\|_1\le\varepsilon_N\,\omega(\mathfrak F)\,Z_{\rm ons}(V;U)Z_{\rm ons}(V;W)$.
\item[(iii)] (Partition comparison.) $Z_{\rm ons}(V;U)Z_{\rm ons}(V;W)(Z^{\rm out})^2\le\xi^{v}Z_UZ_W$. Consequently
\begin{equation}\label{eq:cmp-cluster}
 \|D^{\mathfrak F}_\varkappa\|_1\le\varepsilon_N\,\xi^{v}\,\omega(\mathfrak F)\,Z_UZ_W .
\end{equation}
\item[(iv)] (Number rotations.) Let $O$ be a bounded even operator, $i\in\{1,2\}$ and $f\in\mathbb Z^{\mathsf{Ch}}$.
(a) If $\Tr[O^{(i)}D^f_\varkappa]\ne0$, then $\operatorname{div}f_{\bar i\sigma}=0$ for $\sigma=\uparrow,\downarrow$.
(b) If $q\in\mathbb Z^{V\times\{\uparrow,\downarrow\}}$ and $\phi(\theta)O\phi(\theta)^{-1}=\ee^{\mathrm i\langle\theta,q\rangle}O$ for all
$\theta\in\mathbb R^{V\times\{\uparrow,\downarrow\}}$ (extended by $0$ to $X$), and $\Tr[O^{(i)}D^f_\varkappa]\ne0$, then
$\operatorname{div}f_{i\sigma}(z)=-q_{z\sigma}$ for all $z\in V$, $\sigma$.
\end{enumerate}
\end{lemma}
\begin{proof}
(i) Every edge of $C$ lies in $V$, every edge of $E^{\rm out}_\varkappa$ in $V^c$, and $U\setminus V=W\setminus V$ because $x\in V$; so the cutoff projections and $\mathsf B$ split
as stated. For $\varphi\in\mathbb T^{\mathsf{Ch}}$, $\mathbb T=\mathbb R/2\pi\mathbb Z$, define the twisted letters $\Lambda^\varphi_\lambda=\ee^{\mathrm i\,s\,\varphi_{j\sigma e}}\Lambda_\lambda$ for a letter
$\lambda$ of copy $j$, spin $\sigma$ on $e\in C$, with $s=+1$ if $\lambda=(j,e^+,e^-,\sigma)$ and $s=-1$ otherwise, and $\Lambda^\varphi_\lambda=\Lambda_\lambda$ on $E^{\rm out}_\varkappa$. They are
contractions with $\Lambda^\varphi_{\lambda^\dagger}=(\Lambda^\varphi_\lambda)^*$, and the corresponding word operators are $T^\varphi_w=\ee^{\mathrm i\langle\varphi,f(w)\rangle}T_w$. For $C'\subset C$,
Lemma~\ref{lem:cmp-words} with $\Xi$ the letters of $C'\cup E^{\rm out}_\varkappa$ gives
\[
 \sum_{E(w)\subset C'\cup E^{\rm out}_\varkappa}T^\varphi_w=\ee^{-\beta(\mathsf B+\mathbb V^\varphi_{C'}+\mathbb V_{E^{\rm out}_\varkappa})}
 =\ee^{-\beta(\mathsf B^V+\mathbb V^\varphi_{C'})}\otimes\ee^{-\beta(\mathsf B^{\rm out}+\mathbb V_{E^{\rm out}_\varkappa})},
\]
where $\mathbb V_F=V_F^{(1)}+V_F^{(2)}$ and $\mathbb V^\varphi$ is its twisted version, by Lemma~\ref{lem:cmp-copies}(c). Since
$\varkappa(w)=\varkappa$ iff $C\subset E(w)\subset C\cup E^{\rm out}_\varkappa$, inclusion-exclusion over the edges of $C$ gives
\[
 \sum_{\varkappa(w)=\varkappa}\ee^{\mathrm i\langle\varphi,f(w)\rangle}T_w=\Bigl[\sum_{C'\subset C}(-1)^{|C\setminus C'|}\ee^{-\beta(\mathsf B^V+\mathbb V^\varphi_{C'})}\Bigr]\otimes\mathcal E
 =\Bigl[\sum_{w\in\mathcal W_C}\ee^{\mathrm i\langle\varphi,f(w)\rangle}T^V_w\Bigr]\otimes\mathcal E,
\]
the second equality being the same inclusion-exclusion on $\mathbb D_V^{U,U'}$; only the resulting heat and word operators are extended by zero to the ambient $\mathbb D_V$ (Lemma~\ref{lem:cmp-words} with $B=\mathsf B^V$). Both series converge absolutely in trace norm,
uniformly in $\varphi$, so multiplying by $\ee^{-\mathrm i\langle\varphi,f\rangle}$ and integrating over $\mathbb T^{\mathsf{Ch}}$ (normalised Haar measure) gives
$G^{f;U,W}_\varkappa=\Phi^{f;U,W}\otimes\mathcal E$; summing over $f\in\mathfrak F$ gives the claim, and the same for $(U,U)$. Finally $\|\mathcal E\|_1=(Z^{\rm out})^2$ by Lemma~\ref{lem:cmp-copies}(a),
and \eqref{eq:cmp-factor} follows from the tensor-product norm identity.

(ii) Let $w=(\lambda_1,\dots,\lambda_m)\in\mathcal W_C$. Write the ambient
$\mathbb D_V=\ell^2\otimes\mathbb D'$, where $\ell^2$ carries $\mathfrak a^{(2)}_x$.
The common projected remaining space is
$\mathbb D'_\star=P_{U\cap V}^{(1)}P_{U\cap(V\setminus\{x\})}^{(2)}\mathbb D'$,
where the second projection acts only on the remaining oscillator factors.
Thus $\mathbb D_V^{U,U}=\ell^2\otimes\mathbb D'_\star$ and
$\mathbb D_V^{U,W}=P_N\ell^2\otimes\mathbb D'_\star$.
Let $\Pi_\eta$, $\eta\in\{0,1\}^2$, project onto the occupations of
$c^{(2)}_{x\uparrow},c^{(2)}_{x\downarrow}$ on $\mathbb D'_\star$. Then, on these respective projected spaces,
\[
 \mathsf B^V=\sum_\eta h_{gq(\eta)}\otimes\Pi_\eta+1\otimes\mathsf B'\quad\text{for }(U,U),
\]
and for $(U,W)$ the same with $h_{gq}$ replaced by $P_Nh_{gq}P_N$ acting on $P_N\ell^2$. The common self-adjoint $\mathsf B'$ acts on $\mathbb D'_\star$ and commutes with $\Pi_\eta$; neither generator is extended by zero. Heat and word operators are formed on these spaces, with trace norms taken there, and only then extended by zero to the ambient space. Every letter acts on $\mathbb D'_\star$ and satisfies
$\Lambda\Pi_\eta=\Pi_{\eta'}\Lambda\Pi_\eta$ with $\eta'$ determined by $(\Lambda,\eta)$ (or $\Lambda\Pi_\eta=0$). Given
$\eta$ put $\eta^m=\eta$ and define $\eta^{j-1}$ by $\Lambda_{\lambda_j}\Pi_{\eta^j}=\Pi_{\eta^{j-1}}\Lambda_{\lambda_j}\Pi_{\eta^j}$; the
terms for which the chain breaks vanish. Inserting $1=\sum_\eta\Pi_\eta$ at the right of the word integrand gives
\[
 \ee^{-s_0\mathsf B^V}\Lambda_{\lambda_1}\cdots\Lambda_{\lambda_m}\ee^{-s_m\mathsf B^V}=\sum_\eta\Omega_\eta(s)\otimes R_\eta(s),
\]
\[
 \Omega_\eta=\ee^{-s_0h_{gq(\eta^0)}}\cdots\ee^{-s_mh_{gq(\eta^m)}},\qquad R_\eta=\ee^{-s_0\mathsf B'}\Pi_{\eta^0}\Lambda_{\lambda_1}\Pi_{\eta^1}\ee^{-s_1\mathsf B'}\Pi_{\eta^1}\cdots
 \Lambda_{\lambda_m}\Pi_{\eta^m}\ee^{-s_m\mathsf B'}\Pi_{\eta^m},
\]
and for $(U,W)$ the same with $\Omega_\eta$ replaced by $\Omega_\eta^{\rm cut}$, each $\ee^{-s_jh_{gq}}$ replaced by
$\ee^{-s_jP_Nh_{gq}P_N}P_N$. For all $s_j>0$, $\Omega_\eta$ is the ordered product of the oscillator path with charge
$q(\eta^{m-j+1})$ on an interval of length $s_{m-j+1}$ (later times to the left, neighbouring pieces of equal charge
merged), of total duration $\beta$; by Lemma~\ref{lem:onsite-construction}(i), $\Omega_\eta^{\rm cut}=P\Omega^{(0)}_\eta P$ with $P=P_N$, where $\Omega^{(0)}_\eta$ is the same path product with the generators $h^{(N)}_{gq}$ (the product $K_0$ of Lemma~\ref{lem:rank-two-path}, and $\Omega_\eta$ is its product $K$). Since
$N\ge N_{\rm b}$ and $g\ne0$, Lemma~\ref{lem:rank-two-path} gives
\[
 \|\Omega_\eta^{\rm cut}-\Omega_\eta\|_1\le\varepsilon_N\quad\text{for every such path}.
\]
The operator $\ee^{-\tau\mathsf B'}\Pi_\eta$ equals $|\eta\rangle\langle\eta|\otimes\ee^{-\tau\mathsf B''}$, where $\mathsf B''$ is
$\mathsf B'$ on the modes other than those of $(x,2)$, so $\|\ee^{-\tau\mathsf B'}\Pi_\eta\|_p=(\Tr\ee^{-p\tau\mathsf B''})^{1/p}$.
H\"older's inequality with exponents $\beta/s_j$ and $\|\Lambda\|\le1$ gives, by \eqref{eq:cmp-ons},
\[
 \|R_\eta(s)\|_1\le\Tr\ee^{-\beta\mathsf B''}=Z_{\rm ons}(V;U)Z_{\rm ons}(V\setminus\{x\};W),
\]
because $W\setminus\{x\}=U$. At most four $\eta$ occur, and $4\le z_{\rm cut}=z_x^W$ by \eqref{eq:cmp-zcut}. With the
volume $\beta^m/m!$ of the simplex, for every $w\in\mathcal W_C$,
\[
 \|T_w^{V;U,W}-T_w^{V;U,U}\|_1\le\frac{u^m}{m!}\,\varepsilon_N\,Z_{\rm ons}(V;U)Z_{\rm ons}(V;W).
\]
Summing over the words with $f(w)\in\mathfrak F$ gives (ii).

(iii) By Lemma~\ref{lem:cmp-copies}(c) for $\mathcal H$ and \eqref{eq:cmp-ons},
$Z_{\rm ons}(V;U)Z^{\rm out}=\Tr\ee^{-\beta(B_U+V_{E^{\rm out}_\varkappa})}$. Now
$B_U+V_{E^{\rm out}_\varkappa}=H_U-V_{E\setminus E^{\rm out}_\varkappa}$ and
$\|V_{E\setminus E^{\rm out}_\varkappa}\|\le2|t|\Delta v$ (there are at most $\Delta v$ such edges), so Lemma~\ref{lem:onsite-construction}(iv)(b) gives
$Z_{\rm ons}(V;U)Z^{\rm out}\le\ee^{2\Delta uv}Z_U$. The same for $W$, with the same $Z^{\rm out}$ because
$W\setminus V=U\setminus V$, gives $Z_{\rm ons}(V;W)Z^{\rm out}\le\ee^{2\Delta uv}Z_W$. Multiplying gives the first claim, and
\eqref{eq:cmp-cluster} follows from \eqref{eq:cmp-factor} and (ii).

(iv) Let $\theta\in\mathbb R^{V\times\{\uparrow,\downarrow\}}$, extended by $0$ to $X$, and $j\in\{1,2\}$. By Lemma~\ref{lem:cmp-copies}(d), $\phi^{(j)}(\theta)$ commutes with $\mathsf B$ and with the
cutoff projections, and conjugation multiplies a letter $\lambda=(j,z,z',\sigma)$ by $\ee^{\mathrm i(\theta_{z\sigma}-\theta_{z'\sigma})}$ and a letter of the other copy by $1$. A letter on an edge of $E^{\rm out}_\varkappa$ has
$\theta=0$ at both endpoints. Summing over the letters of a word $w$ with $\varkappa(w)=\varkappa$ and regrouping by edges, the phase of $\phi^{(j)}(\theta)T_w\phi^{(j)}(\theta)^{-1}$ is
$\exp\bigl(\mathrm i\sum_{\sigma,e}f_{j\sigma e}(w)(\theta_{e^+\sigma}-\theta_{e^-\sigma})\bigr)=\ee^{\mathrm i\langle\theta,\operatorname{div}f_j(w)\rangle}$, where
$\langle\theta,\operatorname{div}f_j\rangle=\sum_{\sigma,z}\theta_{z\sigma}\operatorname{div}f_{j\sigma}(z)$. Hence
$\phi^{(j)}(\theta)D^f_\varkappa\phi^{(j)}(\theta)^{-1}=\ee^{\mathrm i\langle\theta,\operatorname{div}f_j\rangle}D^f_\varkappa$ (for both $(U,W)$ and $(U,U)$), and by the invariance of the trace
\[
 \Tr[O^{(i)}D^f_\varkappa]=\ee^{\mathrm i\langle\theta,\operatorname{div}f_j\rangle}\Tr\bigl[\phi^{(j)}(\theta)O^{(i)}\phi^{(j)}(\theta)^{-1}D^f_\varkappa\bigr].
\]
For $j=\bar i$ the operator $\phi^{(j)}(\theta)$ commutes with $O^{(i)}$, so $(1-\ee^{\mathrm i\langle\theta,\operatorname{div}f_{\bar i}\rangle})\Tr[O^{(i)}D^f_\varkappa]=0$ for every real $\theta$, which forces
$\operatorname{div}f_{\bar i\sigma}=0$ if the trace is nonzero. For $j=i$ under the hypothesis of (b), $\phi^{(i)}(\theta)O^{(i)}\phi^{(i)}(\theta)^{-1}=\ee^{\mathrm i\langle\theta,q\rangle}O^{(i)}$, so the trace vanishes unless
$\ee^{\mathrm i\langle\theta,q+\operatorname{div}f_i\rangle}=1$ for all real $\theta$, i.e.\ $q+\operatorname{div}f_i=0$.
\end{proof}

\subsection*{One-site comparison}
\begin{proposition}[One-site comparison]\label{prop:cmp-one-site}
Let $g\ne0$, $N\ge N_{\rm b}$, $U\subset X$, $x\in X\setminus U$, $W=U\cup\{x\}$, $S\subset X$ and
$A\in\mathfrak A^{\rm ev}_S$. Then
\[
 \bigl|\langle A\rangle_U-\langle A\rangle_W\bigr|
 \le2\|A\|\,\varepsilon_N\sum_{\varkappa\in\mathcal C(x,S)}
 2^{1-|V_\varkappa|}\,\xi^{|V_\varkappa|}\,\zeta^{|C_\varkappa|}.
\]
\end{proposition}
\begin{proof}
\emph{Step 1: marked cancellation.} First, $\Tr[A^-G_\varkappa^{U,U}]=0$ for every $\varkappa$: $R_X$ commutes with $\mathsf B=B_U^{(1)}+B_U^{(2)}$, maps
$T^{U,U}_w$ to $T^{U,U}_{\bar w}$ with the copy label of every letter exchanged, which changes neither $E(w)$ nor
$\varkappa(w)$, and $R_XA^-R_X^{-1}=-A^-$. So $\Tr[A^-G]=-\Tr[A^-G]$.

Second, let $V\cap S=\emptyset$. For $w$ with $\varkappa(w)=(V,C)$ let $Y(w)$ be the union of the components of
$\mathcal G(w)$ that meet $S$. Then $S\subset Y(w)$, $x\notin Y(w)$ (the component of $x$ has vertex set $V$), and every
edge of $E(w)$ lies inside $Y(w)$ or is disjoint from it. Let $w^Y$ exchange the copy label of every letter whose edge
lies in $Y=Y(w)$. Then $\mathcal G(w^Y)=\mathcal G(w)$, so $Y(w^Y)=Y$ and $\varkappa(w^Y)=\varkappa(w)$, and
$w\mapsto w^Y$ is an involution on the words with cluster $\varkappa$. Since $x\notin Y$, $U\cap Y=W\cap Y$, so $R_Y$
fixes $P_U^{(1)}P_W^{(2)}$ and $\mathsf B$ (the onsite term of each $y\in Y$ has the same cutoff status in both copies),
and $R_YT_w^{U,W}R_Y^{-1}=T_{w^Y}^{U,W}$ by Lemma~\ref{lem:cmp-copies}(b). As $R_YA^-R_Y^{-1}=-A^-$ (here $S\subset Y$),
$\Tr[A^-T_w^{U,W}]=-\Tr[A^-T_{w^Y}^{U,W}]$, and summing over the words with cluster $\varkappa$ gives
$\Tr[A^-G_\varkappa^{U,W}]=0$. By \eqref{eq:cmp-two-copy} and trace-norm convergence,
\begin{equation}\label{eq:cmp-diff}
 \langle A\rangle_U-\langle A\rangle_W=\frac1{Z_UZ_W}\sum_{\varkappa\in\mathcal C(x,S)}\Tr\bigl[A^-\bigl(G_\varkappa^{U,W}-G_\varkappa^{U,U}\bigr)\bigr].
\end{equation}

\emph{Step 2: parity classes.} Fix $\varkappa=(V,C)\in\mathcal C(x,S)$, $v=|V|$, $n=|C|$. For $\nu=(\nu_1,\nu_2)$ with $\nu_j\subset C$ let
$\mathfrak F_\nu\subset\mathbb Z^{\mathsf{Ch}}$ be the set of flows with $\sum_\sigma f_{j\sigma e}\equiv[e\in\nu_j]\pmod2$ for all $j,e$ (the words with $\nu(w)=\nu$), and $D^\nu=D^{\mathfrak F_\nu}_\varkappa$.
These $2^{2n}$ sets partition $\mathbb Z^{\mathsf{Ch}}$, so $G^{U,W}_\varkappa-G^{U,U}_\varkappa=\sum_\nu D^\nu$ in trace norm, and
\[
 \Tr[A^-D_\varkappa]=\sum_{i=1,2}(-1)^{i+1}\sum_\nu\Tr[A^{(i)}D^\nu],\qquad D_\varkappa=G^{U,W}_\varkappa-G^{U,U}_\varkappa .
\]
\emph{Vanishing.} If $\partial\nu_{\bar i}\ne0$, then $\Tr[A^{(i)}D^\nu]=0$. Indeed, every $f\in\mathfrak F_\nu$ has $\operatorname{div}f_{\bar i\uparrow}(z)+\operatorname{div}f_{\bar i\downarrow}(z)\equiv\sum_{e\ni z}\sum_\sigma f_{\bar i\sigma e}\equiv(\partial\nu_{\bar i})(z)\pmod2$, so
some divergence is nonzero and $\Tr[A^{(i)}D^f_\varkappa]=0$ by Lemma~\ref{lem:cmp-resolved}(iv)(a) ($A$ is bounded and even); sum over $f\in\mathfrak F_\nu$. The odd-multiplicity edge set of the spectator copy is therefore
in the cycle space $Z(C)$, and it contains no bridge (Lemma~\ref{lem:cmp-parity}(b)).

\emph{Counting.} A word in $\mathcal W_C$ with $m_{je}$ copy-$j$ letters on the edge $e$ has $4^{m_{je}}$ choices of letters for the copy-$j$ positions, so with $a_e=[e\in\nu_1]$, $b_e=[e\in\nu_2]$ and $x_0=4u$
(the weights of the interleavings give $u^m/m!$ per word, i.e.\ $\prod_{e,j}x_0^{m_{je}}/m_{je}!$),
\[
 \omega(\mathfrak F_\nu)=\prod_{e\in C}\Bigl[S_{a_e}S_{b_e}-\mathbf 1_{\{a_e=b_e=0\}}\Bigr],\qquad S_0=\cosh x_0,\ S_1=\sinh x_0,
\]
where the subtraction removes the configuration without letters on $e$, which is excluded by $E(w)=C$. So the edge factor is $f_{00}=f_{11}=\sinh^2(4u)$ and $f_{01}=f_{10}=\sinh(4u)\cosh(4u)$, whence for every $b\in\{0,1\}$
$f_{0b}+f_{1b}=\ee^{4u}\sinh(4u)=\zeta/2$. Summing first over $\nu_i$ (unrestricted) and then over $\nu_{\bar i}\in Z(C)$, Lemma~\ref{lem:cmp-parity}(a) gives
\[
 \sum_{\nu:\ \partial\nu_{\bar i}=0}\omega(\mathfrak F_\nu)=|Z(C)|\,(\zeta/2)^n=2^{n-v+1}(\zeta/2)^n=2^{1-v}\zeta^n .
\]
By \eqref{eq:cmp-cluster}, \[|\Tr[A^{(i)}D^\nu]|\le\|A\|\,\|D^\nu\|_1\le\|A\|\varepsilon_N\xi^v\omega(\mathfrak F_\nu)Z_UZ_W.\] Hence
$|\Tr[A^-D_\varkappa]|\le2\|A\|\varepsilon_N\,2^{1-v}\xi^v\zeta^n\,Z_UZ_W$, and \eqref{eq:cmp-diff} proves the claim.
\end{proof}

\subsection*{Regions}
\begin{lemma}[Comparison of regions]\label{lem:cmp-regions}
Let $\Delta\ge2$. Then $B_\Delta<\Delta^2$, and the functions $q_{\rm new},q_{\rm par}$ are continuous and strictly increasing in $u\ge0$, vanish at $u=0$ and tend to $\infty$.
For $B>0$ and $c>0$ the set $\{u\ge0:B\varpi(u)<c\}$ is an interval $[0,u_{B,c})$, $u_{B,c}$ strictly decreasing in $B$ and strictly increasing in $c$; hence
\[
 \{q_{\rm par}<1\}=\{q_{\rm new}<2\}\supsetneq\{q_{\rm new}<1\}\supsetneq\{\Delta^2\varpi<1\}.
\]
If $u\le1/(64\Delta^2)$ then $q_{\rm new}\le\Delta^2\varpi\le1/2$ and $q_{\rm par}\le1/4$.
\end{lemma}
\begin{proof}
$B_2=1<4$. For $\Delta\ge3$, $B_\Delta=(\Delta-1)(1+\frac1{\Delta-2})^{\Delta-2}<\ee(\Delta-1)<3(\Delta-1)\le\Delta^2$,
since $\Delta^2-3\Delta+3>0$. The function $\varpi=\ee^{4\Delta u}(\ee^{8u}-1)$ is continuous and strictly increasing with $\varpi(0)=0$ and
$\varpi\to\infty$, so $u_{B,c}=\varpi^{-1}(c/B)$ has the stated monotonicity; this gives the chain of inclusions since $c=2$ versus $c=1$, and $B_\Delta<\Delta^2$ with $c=1$. Let
$u\le1/(64\Delta^2)$. Then $8u\le1/32$ and $4\Delta u\le1/(16\Delta)\le1/32$; for $0\le s\le1/2$ we have $\ee^s\le2$ and
$\ee^s-1\le2s$, so $\varpi\le2\cdot16u=32u$ and $\Delta^2\varpi\le32\Delta^2u\le1/2$.
\end{proof}

\subsection*{Proof of the theorem}
\begin{proof}[Proof of Theorem~\ref{thm:sqrt-correction}]

If $g=0$, bosons decouple from the electronic Gibbs state. On $S$ the
cutoff boson distribution is the product thermal distribution conditioned
on all occupations being at most $N$. Its retained mass is
$(1-r^{N+1})^s$, so the trace-norm distance from the full distribution is
$2[1-(1-r^{N+1})^s]$. The electronic marginal is identical in both
states. Trace duality gives this as an upper bound, and the even sign
observable of the difference, depending only on boson numbers in $S$,
attains it. The same identity holds in paired limits.

For $g\ne0$, the region statements are
Lemma~\ref{lem:cmp-regions}. Assume $q_{\rm par}<1$.

\emph{Finite volume, $N\ge N_{\rm b}$.} Let $(X,E)$ be an allowed finite volume, $S\subset X$ with $|S|=s$, and
$A\in\mathfrak A_S^{\rm ev}$, $\|A\|\le1$. Enumerate $X=\{x_1,\dots,x_{|X|}\}$ and put $U_k=\{x_1,\dots,x_k\}$. By
Proposition~\ref{prop:cmp-one-site} for $U=U_{k-1}$, $x=x_k$, and the telescoping sum,
\[
 |\langle A\rangle_\emptyset-\langle A\rangle_X|\le2\varepsilon_N\sum_k\sum_{\varkappa\in\mathcal C(x_k,S)}\mu(\varkappa),\qquad
 \mu(\varkappa)=2^{1-|V_\varkappa|}\xi^{|V_\varkappa|}\zeta^{|C_\varkappa|}.
\]
A cluster $\varkappa$ with $V_\varkappa\cap S\ne\emptyset$ occurs for the $|V_\varkappa|$ indices $k$ with $x_k\in V_\varkappa$, and
it contains some $y\in S$. By Lemma~\ref{lem:cmp-count}(c),
\[
 |\langle A\rangle_\emptyset-\langle A\rangle_X|\le2\varepsilon_N\sum_{y\in S}\ \sum_{\varkappa:\,y\in V_\varkappa}|V_\varkappa|\mu(\varkappa)
 \le2s\,\xi\,F_\Delta(q_{\rm par})\,\varepsilon_N .
\]
Taking the supremum over $A$, and using that two states differ by at most $2$ on observables of norm at most one,
\[
 D_N(S)\le\min\bigl\{2,\;2s\,\ee^{4\Delta u}F_\Delta(q_{\rm par})W_{\rm b}N^{-1/8}\ee^{-bN+h\sqrt N}\bigr\}\qquad(N\ge N_{\rm b}),
\]
with a constant independent of the volume.

\emph{Paired limits.} Fix $N$ and $A\in\mathfrak A^{\rm ev}_S$ with $\|A\|\le1$. In a paired limit the two expectations are
limits, along a common sequence of allowed tori into which $S$ is injectively reduced, of the expectations of the
transported observable in finite volume, and the bound above holds in each, uniformly in the volume; hence it holds for
the difference of the limits, whenever the limits exist. The supremum over $A$ gives the bound for the paired limit states.

\emph{Envelope for all $N$.} For $N\ge N_{\rm b}\ge1$, $N^{-1/8}\le2^{1/8}(N+1)^{-1/8}$, so the bound above is at most
$2^{9/8}s\ee^{4\Delta u}F_\Delta(q_{\rm par}) W_{\rm b}(N+1)^{-1/8}\ee^{-bN+h\sqrt N}$. For $0\le N<N_{\rm b}$ use $D_N(S)\le2$: since
$N+1\le N_{\rm b}+1$, $b>0$ and $h>0$,
\[
 2\le2(N_{\rm b}+1)^{1/8}\ee^{bN_{\rm b}}(N+1)^{-1/8}\ee^{-bN+h\sqrt N}.
\]
Both cases are at most $K_{\rm all}(N+1)^{-1/8}\ee^{-bN+h\sqrt N}$, with
$K_{\rm all}=\max\{2^{9/8}s\,\ee^{4\Delta u}F_\Delta(q_{\rm par})W_{\rm b},\,2(N_{\rm b}+1)^{1/8}\ee^{bN_{\rm b}}\}$.

\emph{Lower bound.} Theorem~\ref{thm:all-hopping} gives the stated lower
bound uniformly in finite volumes and paired limits. With the upper bound,
\[
 \log D_N(S)=-bN+h\sqrt N-\tfrac18\log(N+1)+O(1)
 \quad\text{on }\{q_{\rm par}<1\}.
\]
Thus $h$ is the exact square-root coefficient and $-1/8$ the exact power.
\end{proof}

\section{Proof of the two-copy window}\label{app:cmp-two-copy-window}

This appendix proves Theorem~\ref{thm:two-copy-window}. It uses the notation of Appendix~\ref{sec:cmp-proof} (in particular $b$, $h$, $u=\beta|t|$, $\zeta=\ee^{8u}-1$, $\varepsilon_N$, $W_{\rm b}$, $N_{\rm b}$, $s=|S|$) and
Lemma~\ref{lem:cmp-resolved}, but not the parity counting, and no hypothesis $q_{\rm par}<1$ is used. This appendix proves the stated upper bound; the separate exact limit with graph-dependent cavity weights is Theorem~\ref{thm:cavity-asymptotic}.
Throughout $g\ne0$ and $N\ge N_{\rm b}$, and $u>0$. (For $u=0$ only the clusters $(\{y\},\emptyset)$ occur, with weight $1$, so the sum over the clusters through $y$ is $1$ and every constant $\mathsf F^\flat\ge1$ works; the quantities below then take the values $\mathsf Q=0$, $\varrho_\Delta=8^{-1/\Delta}$, $\mathsf q_\Delta=0$, $\mathsf F^\flat_\Delta=8$, which are the limits as $u\to0^+$ because $\mathsf Q/\zeta\to1/8$, and $\mathsf F^\flat_{\le2}=2$.) For $m\ge0$ put
\[
 \mathrm I_m(2u)=\sum_{j\ge0}\frac{u^{2j+m}}{j!\,(j+m)!},\qquad\mathrm I_{-m}=\mathrm I_m,\qquad
 \mathsf Q=\max\bigl\{\mathrm I_0(2u)^4-1,\ \mathrm I_1(2u)\,\mathrm I_0(2u)^3\bigr\},
\]
and, for $\Delta\ge3$,
\[
 \varrho_\Delta=\Bigl(\frac{\mathsf Q}{\zeta}\Bigr)^{1/\Delta},\qquad
 \mathsf q_\Delta=\frac{\zeta\varrho_\Delta^2}{1-\varrho_\Delta},\qquad
 \mathsf F^\flat_\Delta=\frac{\zeta/\mathsf Q}{1-\mathsf q_\Delta},\qquad
 \mathsf F^\flat_{\le2}=\frac{1+\mathsf Q}{(1-\mathsf Q)^3}+\frac{\ee^{8u}}{(1-\mathsf Q)^2}.
\]
The windows are $\mathsf Q<1$ for graphs of maximum degree at most $2$ and $\max\{2u,\mathsf q_\Delta\}<1$ for maximum degree at most $\Delta\ge3$. The claim is that in the window, for every finite graph $(X,E)$ of maximum degree at most $\Delta$ (at most $2$ in the first case), every nonempty
$S\subset X$ with $|S|=s$ and $N\ge N_{\rm b}$,
\begin{equation}\label{eq:cmp-window}
 D_N(S)\le\min\bigl\{2,\;2s\,9^{s-1}\,\mathsf F^\flat\,\varepsilon_N\bigr\},\qquad
 \mathsf F^\flat=\mathsf F^\flat_{\le2}\text{ resp.\ }\mathsf F^\flat_\Delta,
\end{equation}
and for all $N\ge0$ the error is at most $K^\flat(N+1)^{-1/8}\ee^{-bN+h\sqrt N}$ with
\[K^\flat=\max\{2^{9/8}s\,9^{s-1}\mathsf F^\flat W_{\rm b},\,2(N_{\rm b}+1)^{1/8}\ee^{bN_{\rm b}}\}.\] This is the content of the proof below.

\subsection*{A scalar cavity comparison}
\begin{lemma}[Cavity comparison]\label{lem:cmp-cavity}
Let $U,V\subset X$ and let $E^{\rm out}_V$ be the set of edges with no endpoint in $V$. Then
$\Tr\ee^{-\beta(B_U+V_{E^{\rm out}_V})}\le Z_U$. Consequently, in Lemma~\ref{lem:cmp-resolved}, $Z_{\rm ons}(V;U)Z_{\rm ons}(V;W)(Z^{\rm out})^2\le Z_UZ_W$, and
\begin{equation}\label{eq:cmp-cluster-cavity}
 \|D^{\mathfrak F}_\varkappa\|_1\le\varepsilon_N\,\omega(\mathfrak F)\,Z_UZ_W .
\end{equation}
\end{lemma}
\begin{proof}
Let $F\subset E$, $x\in X$, $F_x\subset F$ the edges of $F$ at $x$, $H'=B_U+V_{F\setminus F_x}$ and $H=H'+V_{F_x}$ on $\mathcal H_U$. Both are self-adjoint with $D(H')=D(H)=D(B_U)$,
compact resolvent and trace-class semigroups (Lemma~\ref{lem:onsite-construction}(iv)(b)). The operator $\pi_x=(-1)^{n_{x\uparrow}+n_{x\downarrow}}$ commutes with $B_U$, $P_U$ and $V_{F\setminus F_x}$, and
anticommutes with every term $c^*_{x\sigma}c_{y\sigma}+c^*_{y\sigma}c_{x\sigma}$ of $V_{F_x}$. Hence $H'$ has an orthonormal eigenbasis $\{\psi_k\}$ of $\mathcal H_U$ consisting of eigenvectors of $\pi_x$, with eigenvalues $E'_k$, and
$\langle\psi_k|V_{F_x}\psi_k\rangle=\langle\pi_x\psi_k|V_{F_x}\pi_x\psi_k\rangle=-\langle\psi_k|V_{F_x}\psi_k\rangle=0$. Since $\psi_k\in D(H)$, the spectral measure $\mu_k$ of $H$ at $\psi_k$ is a probability measure with finite first moment
$\langle\psi_k|H\psi_k\rangle=E'_k$, and Jensen's inequality gives $\langle\psi_k|\ee^{-\beta H}\psi_k\rangle=\int\ee^{-\beta\lambda}d\mu_k(\lambda)\ge\ee^{-\beta E'_k}$. Summing over $k$,
$\Tr\ee^{-\beta H}\ge\Tr\ee^{-\beta H'}$. This is a scalar comparison; no operator monotonicity is involved. Now remove the edges at the vertices of $V=\{x_1,\dots,x_r\}$ one vertex at a time, starting from $F=E$ and ending at $E^{\rm out}_V$; each step does not increase the trace, which gives the first claim. By
\eqref{eq:cmp-ons} and Lemma~\ref{lem:cmp-copies}(c), $\Tr\ee^{-\beta(B_U+V_{E^{\rm out}_V})}=Z_{\rm ons}(V;U)Z^{\rm out}$, and the same for $W$ (with the same $Z^{\rm out}$ and the cutoff set $W$). Then
\eqref{eq:cmp-factor} and Lemma~\ref{lem:cmp-resolved}(ii) give \eqref{eq:cmp-cluster-cavity}.
\end{proof}

\subsection*{Edge weights}
\begin{lemma}[Bessel edge weights]\label{lem:cmp-bessel}
Let $0<u<1$. For $j=(j_1,\dots,j_4)\in\mathbb Z^4$ put $\mathsf w(j)=\prod_{a=1}^4\mathrm I_{j_a}(2u)-\mathbf 1_{\{j=0\}}$.
\begin{enumerate}
\item[(a)] $\sum_{j\in\mathbb Z}\mathrm I_j(2u)z^j=\ee^{u(z+1/z)}$ for $z\ne0$; in particular $\mathrm I_j>0$ and $\sum_j\mathrm I_j(2u)=\ee^{2u}$. Hence $\sum_{j\in\mathbb Z^4}\mathsf w(j)=\ee^{8u}-1=\zeta$ and $\mathsf w\ge0$.
\item[(b)] For a cluster $\varkappa=(V,C)$ and $f\in\mathbb Z^{\mathsf{Ch}}$, $\omega(f)=\prod_{e\in C}\mathsf w(f_e)$, with $f_e=(f_{j\sigma e})_{j,\sigma}\in\mathbb Z^4$.
\item[(c)] $\mathrm I_{m+1}(2u)\le\frac{u}{m+1}\mathrm I_m(2u)\le\mathrm I_m(2u)$ for $m\ge0$, and $0\le\mathsf w(j)\le\mathsf Q$ for all $j\in\mathbb Z^4$. Moreover $0<\mathsf Q<\zeta$.
\end{enumerate}
\end{lemma}
\begin{proof}
(a) Expanding $\ee^{uz}\ee^{u/z}$, the coefficient of $z^j$ is $\sum_{a-b=j}u^{a+b}/(a!b!)=\mathrm I_j(2u)$ (take $b=k$, $a=k+j$ for $j\ge0$). At $z=1$ we get $\sum_j\mathrm I_j=\ee^{2u}$, and then
$\sum_{j\in\mathbb Z^4}\prod_a\mathrm I_{j_a}=\ee^{8u}$; the indicator subtracts $1$.

(b) A word in $\mathcal W_C$ has, for each edge $e$, channel $(j,\sigma)$ and direction, a number $m^\pm_{j\sigma e}$ of letters, with $f_{j\sigma e}=m^+-m^-$, and there are $|w|!/\prod m^\pm!$ words with prescribed
numbers, so these words have total weight $\prod u^{m^\pm}/m^\pm!$. Summing over $m^+-m^-=f_{j\sigma e}$ gives $\mathrm I_{f_{j\sigma e}}(2u)$ for each channel, by (a). The condition $E(w)=C$ excludes, for each edge, only
the configuration with no letter on that edge, which has weight $1$ and all flows $0$. This gives $\prod_e\mathsf w(f_e)$.

(c) Termwise, $\frac{u^{2j+m+1}}{j!(j+m+1)!}=\frac{u}{j+m+1}\cdot\frac{u^{2j+m}}{j!(j+m)!}\le\frac u{m+1}\frac{u^{2j+m}}{j!(j+m)!}$, and $u<1$. So $\mathrm I_0\ge\mathrm I_1\ge\cdots$ and $\mathrm I_j\le\mathrm I_1$ for $j\ne0$. If all $j_a=0$, $\mathsf w=\mathrm I_0^4-1\le\mathsf Q$; otherwise some $|j_a|\ge1$ and
$\mathsf w=\prod\mathrm I_{j_a}\le\mathrm I_1\mathrm I_0^3\le\mathsf Q$. Finally $\zeta=\sum\mathsf w\ge\mathsf w(0)+\mathsf w(e_1)+\mathsf w(-e_1)>\mathsf Q$, as $\mathsf w(\pm e_1)=\mathrm I_1\mathrm I_0^3>0$ and $\mathsf w(0)>0$.
\end{proof}

\subsection*{Component weights}
\begin{lemma}[Component bound]\label{lem:cmp-component}
Let $0<u<1$, $g\ne0$, $N\ge N_{\rm b}$, $A\in\mathfrak A^{\rm ev}_S$, $\|A\|\le1$, and let $\varkappa=(V,C)\in\mathcal C(x,S)$ with $v=|V|$, $n=|C|$, $m=|V\cap S|\ge1$. Then
\[
 \Bigl|\Tr\bigl[A^-\bigl(G_\varkappa^{U,W}-G_\varkappa^{U,U}\bigr)\bigr]\Bigr|\le2\cdot9^{m-1}\,\varepsilon_N\,Z_UZ_W\,\mathsf Q^{\,v-1}\zeta^{\,n-v+1}.
\]
\end{lemma}
\begin{proof}
\emph{Source charges.} Let $\Sigma=(V\cap S)\times\{\uparrow,\downarrow\}$. For $q\in\{-1,0,1\}^\Sigma$ put \[A_q=3^{-2m}\sum_{r\in\mathbb Z_3^\Sigma}\ee^{-2\pi\mathrm i\langle r,q\rangle/3}\phi(2\pi r/3)A\phi(2\pi r/3)^{-1}.\] Here $r$ is extended by zero outside $\Sigma$. Each $n_{z\sigma}$ has spectrum
$\{0,1\}$, so writing $A=\sum P_aAP_{a'}$ with $P_a$ the spectral projections of $(n_{z\sigma})_{\Sigma}$, the operator $P_aAP_{a'}$ picks up $\ee^{\mathrm i\langle\theta,a-a'\rangle}$ under $\phi(\theta)$, and $a-a'\in\{-1,0,1\}^\Sigma$ are distinct modulo $3$. Hence $A=\sum_qA_q$,
$\phi(\theta)A_q\phi(\theta)^{-1}=\ee^{\mathrm i\langle\theta,q\rangle}A_q$ for every $\theta\in\mathbb R^{V\times\{\uparrow,\downarrow\}}$, with $q$ extended by zero on $(V\setminus S)\times\{\uparrow,\downarrow\}$: rotations there commute with $A$ and with the rotations defining $A_q$. Also $A_q$ is bounded and even (conjugation by the even unitary
$\phi$ preserves evenness), and $\|A_q\|\le\|A\|\le1$, being an average of unitary conjugates of $A$ with unimodular weights. Note that $A_q$ need not factor across $V$ and $V^c$.

\emph{Admissible flows.} By Lemma~\ref{lem:cmp-resolved}(iv)(a),(b) and the splitting $D_\varkappa=\sum_{f\in\mathbb Z^{\mathsf{Ch}}}D^f_\varkappa$ in trace norm, $\Tr[A^{(i)}_qD_\varkappa]=\sum_f\Tr[A^{(i)}_qD^f_\varkappa]$ and only the \emph{admissible} $f$ contribute: those with
$\operatorname{div}f_{\bar i\sigma}=0$ and $\operatorname{div}f_{i\sigma}(z)=-q_{z\sigma}$ ($0$ for $z\in V\setminus S$) for $\sigma=\uparrow,\downarrow$. Since $\sum_{z\in V}\operatorname{div}f_{i\sigma}(z)=0$ for every flow (each edge contributes $+f-f$), an admissible $f$ exists only if
$\sum_{z\in V\cap S}q_{z\sigma}=0$ for both spins; choosing $q_{z\sigma}$ arbitrarily at all but the last site of $V\cap S$ leaves at most one value for the last, so at most $3^{m-1}$ vectors per spin and at most $9^{m-1}$ vectors $q$ occur. By
\eqref{eq:cmp-cluster-cavity},
\[
 |\Tr[A^{(i)}_qD_\varkappa]|\le\|A_q\|\sum_{f\ \mathrm{adm}}\|D^f_\varkappa\|_1\le\varepsilon_NZ_UZ_W\sum_{f\ \mathrm{adm}}\omega(f).
\]
\emph{Summing the flows.} Fix a spanning tree $T\subset C$ of $(V,C)$. For a channel $(j,\sigma)$ and prescribed divergences, a flow vanishing on $C\setminus T$ with zero divergence vanishes: a leaf edge carries the divergence at its leaf, and one removes leaves
inductively. So an admissible $f$ is determined by its restriction to $C\setminus T$, an element of $(\mathbb Z^4)^{C\setminus T}$. By Lemma~\ref{lem:cmp-bessel}(b),(c) and (a),
\[
 \sum_{f\ \mathrm{adm}}\omega(f)\le\sum_{(f_e)_{e\notin T}}\ \prod_{e\in T}\mathsf Q\prod_{e\notin T}\mathsf w(f_e)=\mathsf Q^{\,v-1}\prod_{e\in C\setminus T}\ \sum_{f_e\in\mathbb Z^4}\mathsf w(f_e)=\mathsf Q^{\,v-1}\zeta^{\,n-v+1}.
\]
This bounds all $4(n-v+1)$ independent integer winding currents of the four channels. Summing over the at most $9^{m-1}$ vectors $q$ and over $i=1,2$ (recall $A^-=A^{(1)}-A^{(2)}$ and $A=\sum_qA_q$) gives the claim.
\end{proof}

\subsection*{Conclusion}
\begin{proof}[Proof of Theorem~\ref{thm:two-copy-window}]
Let $(X,E)$, $S$, $A\in\mathfrak A_S^{\rm ev}$, $\|A\|\le1$, $N\ge N_{\rm b}$. In the window, $u<1/2$: for $\Delta\le2$ because $\mathrm I_0(2u)\ge1+u^2$ gives $4u^2\le(1+u^2)^4-1\le\mathrm I_0^4-1\le\mathsf Q<1$; for $\Delta\ge3$ by definition. So
Lemma~\ref{lem:cmp-bessel} applies, with $0<\mathsf Q<\zeta$. By \eqref{eq:cmp-diff}, Lemma~\ref{lem:cmp-component} and $9^{m-1}\le9^{s-1}$, for $U\subset X$, $x\notin U$, $W=U\cup\{x\}$,
\[
 |\langle A\rangle_U-\langle A\rangle_W|\le2\cdot9^{s-1}\varepsilon_N\sum_{\varkappa\in\mathcal C(x,S)}\mathsf W(\varkappa),\qquad\mathsf W(\varkappa)=\mathsf Q^{|V|-1}\zeta^{|C|-|V|+1}.
\]
Telescoping over $U_k=\{x_1,\dots,x_k\}$ as before, a cluster $\varkappa$ with $V\cap S\ne\emptyset$ is counted $|V|$ times and contains some $y\in S$, so
\begin{equation}\label{eq:cmp-flow-sum}
 |\langle A\rangle_\emptyset-\langle A\rangle_X|\le2s\,9^{s-1}\varepsilon_N\ \max_{y\in X}\sum_{\varkappa:\,y\in V}|V|\,\mathsf W(\varkappa).
\end{equation}
\emph{Maximum degree at most $2$.} A cluster is a path window or arc ($n=v-1$, weight $\mathsf Q^n$) or a whole cycle of length $n=v\ge3$ (weight $\zeta\mathsf Q^{n-1}$). By Lemma~\ref{lem:cmp-count}(b), using $\zeta<\ee^{8u}$ and $\sum_{n\ge3}n\mathsf Q^{n-1}\le(1-\mathsf Q)^{-2}$,
\[
 \sum_{\varkappa:\,y\in V}|V|\mathsf W(\varkappa)\le\sum_{n\ge0}(n+1)^2\mathsf Q^n+\ee^{8u}\sum_{n\ge3}n\mathsf Q^{n-1}\le\mathsf F^\flat_{\le2}.
\]
\emph{Maximum degree at most $\Delta\ge3$.} Here $\max\{2u,\mathsf q_\Delta\}<1$, so $0<\varrho_\Delta<1$, $\varrho_\Delta^\Delta=\mathsf Q/\zeta$ and $\mathsf q_\Delta<1$. Apply Lemma~\ref{lem:cmp-count}(a) with $\ell=\varrho_\Delta$, $p=1-\varrho_\Delta$: for a cluster through $y$, with $v=|V|$, $n=|C|$,
\[
 \frac{\mathsf W(\varkappa)}{p^n\ell^{\Delta v-2n}}=\frac{\mathsf Q^{v-1}\zeta^{n-v+1}}{p^n\ell^{\Delta v-2n}}=\frac{\zeta}{\mathsf Q}\Bigl(\frac{\mathsf Q}{\zeta\ell^{\Delta}}\Bigr)^{v}\Bigl(\frac{\zeta\ell^2}{p}\Bigr)^n=\frac\zeta{\mathsf Q}\,\mathsf q_\Delta^{\,n}.
\]
With $v\le n+1$ and $(n+1)\mathsf q_\Delta^n\le(1-\mathsf q_\Delta)^{-1}$, multiplying by $v\,p^n\ell^{\Delta v-2n}$ and summing gives $\sum_{\varkappa:\,y\in V}|V|\mathsf W(\varkappa)\le\mathsf F^\flat_\Delta$ by Lemma~\ref{lem:cmp-count}(a).

In both cases \eqref{eq:cmp-flow-sum} and the supremum over $A$ give $D_N(S)\le2s\,9^{s-1}\mathsf F^\flat\varepsilon_N$, and $D_N(S)\le2$ always; this is \eqref{eq:cmp-window}, with a constant independent of the volume, of the graph and of the position of $S$. Paired limits (when they exist, $N$ fixed first) inherit the bound, and the envelope
for all $N\ge0$ follows exactly as in the proof of Theorem~\ref{thm:sqrt-correction}, using $N^{-1/8}\le2^{1/8}(N+1)^{-1/8}$ for $N\ge N_{\rm b}$ and the trivial bound $2$ for $N<N_{\rm b}$. The lower bound of Theorem~\ref{thm:all-hopping} is not used, and no claim is made outside the windows.
\end{proof}

\subsection*{Comparison of the windows}
\begin{lemma}[Windows]\label{lem:cmp-windows}
Let $0<u\le1/8$. Then $\mathsf Q\le16u/15$, $\zeta\ge8u$ and $\mathsf Q/\zeta\le2/15$. Moreover:
\begin{enumerate}
\item[(a)] ($\Delta=2$.) $\{q_{\rm par}<1\}\subsetneq\{u:\mathsf Q<1\}$.
\item[(b)] ($\Delta\ge3$.) $\mathsf q_\Delta<q_{\rm par}/2$ on $(0,1/8]$, and $\{q_{\rm par}<1\}\subsetneq\{u:\max\{2u,\mathsf q_\Delta\}<1\}$.
\end{enumerate}
\end{lemma}
\begin{proof}
Termwise, $\mathrm I_0(2u)\le\sum u^{2j}/j!=\ee^{u^2}$ and $\mathrm I_1(2u)\le u\ee^{u^2}$. With $x=4u^2\le1/16$, $\ee^x\le(1-x)^{-1}$ gives $\mathrm I_0^4-1\le x/(1-x)\le u/(1-x)$ (as $4u^2\le u$) and $\mathrm I_1\mathrm I_0^3\le u/(1-x)$, so
$\mathsf Q\le u/(1-4u^2)\le16u/15$; also $\zeta\ge8u$, so $\mathsf Q/\zeta\le2/15$.

(a) Here $q_{\rm par}=(1+\zeta)\zeta/2<1$ forces $\zeta<1$ (otherwise $(1+\zeta)\zeta\ge2$), i.e.\ $u<\tfrac18\log2<1/8$, and then $\mathsf Q\le2/15<1$ by the first part. At $u=1/8$: $\mathsf Q\le2/15<1$ while $q_{\rm par}=\ee(\ee-1)/2>1$.

(b) First, $\ee^2<\frac{331}{45}+\frac{32}{945}=\frac{6983}{945}<\frac{15}2$ (the first seven terms of the series, plus a geometric bound $\tfrac43\cdot\tfrac{2^7}{7!}$ on the tail), so $\mathsf Q/\zeta\le2/15<\ee^{-2}$ and
$\varrho_\Delta<\ee^{-a}$ with $a=2/\Delta$. Since $r\mapsto r^2/(1-r)$ increases on $(0,1)$, and $\ee^{2a}-\ee^a\ge a+\tfrac32a^2$,
\[
 \frac{\varrho_\Delta^2}{1-\varrho_\Delta}<\frac1{\ee^{2a}-\ee^a}\le\frac1{a+3a^2/2}=\frac{\Delta^2}{2\Delta+6}\le\frac{\Delta-1}2\le\frac{B_\Delta}4,
\]
where $\Delta^2\le(\Delta-1)(\Delta+3)$ and $B_\Delta\ge2(\Delta-1)$ (Bernoulli: $(1+\frac1{\Delta-2})^{\Delta-2}\ge2$). Hence $\mathsf q_\Delta<B_\Delta\zeta/4\le q_{\rm par}/2$ (as $\xi\ge1$). For the inclusion, $B_\Delta\ge4$ and $\zeta(1/8)=\ee-1>1.7$ give $q_{\rm par}\ge2\zeta>1$ for $u\ge1/8$,
so $\{q_{\rm par}<1\}=[0,u_{\rm par})$ with $u_{\rm par}<1/8$ (Lemma~\ref{lem:cmp-regions}). On $(0,u_{\rm par}]$ we have $2u<1/4$ and $\mathsf q_\Delta<1/2$. Since $\mathsf q_\Delta$ is continuous in $u>0$, the inequality $\max\{2u,\mathsf q_\Delta\}<1$ persists on a neighbourhood of $u_{\rm par}$, so the inclusion is strict.
\end{proof}

\begin{remark}[Certificates]
At $u=2/5$, $v=u^2=4/25$: the ratios of successive terms are $v/(j+1)^2\le v/4$ for $\mathrm I_0(4/5)$ with $j\ge1$, and $v/[(j+1)(j+2)]\le v/2$ for $\mathrm I_1(4/5)$ with $j\ge0$, so $\mathrm I_0\le1+\frac v{1-v/4}=\frac76$ and $\mathrm I_1\le\frac u{1-v/2}=\frac{10}{23}$, whence
$\mathsf Q(2/5)\le\max\{\frac{1105}{1296},\frac{1715}{2484}\}=\frac{1105}{1296}<1$, while $q_{\rm par}(2/5)\ge(1+\tfrac{16}5)\tfrac{16}5\cdot\tfrac12>1$ for $\Delta=2$. For $\Delta\ge3$ and
$(\Delta,u)=(3,\tfrac1{12}),(4,\tfrac1{16}),(6,\tfrac1{30})$, use $\mathsf Q/\zeta\le\tfrac2{15}<\hat\varrho^{\Delta}$ with $\hat\varrho=\tfrac35,\tfrac58,\tfrac34$ (so $\varrho_\Delta<\hat\varrho$), monotonicity of $r^2/(1-r)$ and $\zeta<(1-2u)^{-4}-1$ (from $\ee^{2u}<(1-2u)^{-1}$):
$\mathsf q_\Delta<\frac{6039}{6250},\frac{14125}{19208},\frac{109881}{153664}$, all below $1$, while $q_{\rm par}\ge B_\Delta(1+4\Delta u)\,4u$ ($\zeta\ge8u$, $\xi\ge1+4\Delta u$) equals at least $\frac83,\frac{27}8,\frac{375}{128}>1$.
\end{remark}

\medskip\noindent\textbf{Setting and notation.}
Throughout $\omega>0$, $g\in\mathbb R\setminus\{0\}$, $\ell^2=\ell^2(\{0,1,2,\dots\})$ with basis $(|j\rangle)_{j\ge0}$,
$\mathfrak a|j\rangle=\sqrt j\,|j-1\rangle$, $\mathfrak n=\mathfrak a^*\mathfrak a$ on
$D(\mathfrak n)=\{\psi:\sum_jj^2|\psi_j|^2<\infty\}$, $\mathcal F$ the finite vectors, $P_M=\mathbf 1_{\{\mathfrak n\le M\}}$,
$Q_M=1-P_M$, $\mathbf 1_J$ the projection onto $\overline{\operatorname{span}}\{|j\rangle:j\in J\}$, and
$X_{ij}=\langle i|X|j\rangle$ for bounded $X$. For real $\kappa$ and an integer $N\ge0$ put on $D(\mathfrak n)$
\[
 h_\kappa=\omega\mathfrak n+\kappa(\mathfrak a+\mathfrak a^*),\qquad
 \mathfrak c_N=\sqrt{N+1}\,(|N\rangle\langle N+1|+|N+1\rangle\langle N|),\qquad
 h_\kappa^{(N)}=h_\kappa-\kappa\mathfrak c_N ,
\]
so $h^{(N)}_\kappa$ is $h_\kappa$ with the link between the number states $N$ and $N+1$ removed. Write
$h_*=h_{-|g|}=\omega\mathfrak n-|g|(\mathfrak a+\mathfrak a^*)$ and $c(\tau)=\ee^{2\tau g^2/\omega}/(1-\ee^{-\tau\omega/2})$.
A \emph{segment} is $\ee^{-\tau h_\kappa}$ or $\ee^{-\tau h^{(N)}_\kappa}$ ($\tau\ge0$, $|\kappa|\le|g|$, $N\ge0$), of heat
time $\tau$, or a diagonal contraction $\Theta=\sum_j\theta_j|j\rangle\langle j|$, $|\theta_j|\le1$ (for example $1$,
$P_M$, $Q_M$, $\mathbf 1_J$), of heat time $0$. A \emph{word} is a product $L=L_p\cdots L_1$ of segments with
independent parameters (full, cut and projected segments may be mixed, with independent cutoffs); its heat time $T$
is the sum of those of its factors. Since $\ee^{-\tau h}$ is self-adjoint, $L^*$ is a word of heat time $T$. For a
piecewise constant charge path $q_k\in\{-1,0,1\}$, $\kappa_k=gq_k$, the ordered products $K(v,u)$ (generators
$h_{\kappa_k}$) and $K_0(v,u)$ (generators $h^{(N)}_{\kappa_k}$) are words of heat time $v-u$, and so are $PK_0P$,
$QK_0$, $K_0Q$ ($P=P_N$, $Q=Q_N$) and all their adjoints.

\begin{lemma}[Onsite construction and entrywise domination]\label{lem:onsite-construction}
Let $|\kappa|\le|g|$, $N\ge0$ an integer, and $H\in\{h_\kappa,h_\kappa^{(N)}\}$.
\begin{enumerate}
\item[(i)] $H$ is self-adjoint on $D(\mathfrak n)$ with core $\mathcal F$, and for $\psi\in D(\mathfrak n)$
$\langle\psi,H\psi\rangle\ge-\frac{g^2}\omega\|\psi\|^2$ and
$\langle\psi,H\psi\rangle\ge\frac\omega2\langle\psi,\mathfrak n\psi\rangle-\frac{2g^2}\omega\|\psi\|^2$. Moreover
$h^{(N)}_\kappa=P_Nh_\kappa P_N+Q_Nh_\kappa Q_N$; so $P_N$ commutes with $\ee^{-\tau h^{(N)}_\kappa}$, and
$\ee^{-\tau h^{(N)}_\kappa}P_N$ is the matrix exponential of $P_Nh_\kappa P_N$ on $P_N\ell^2$.
\item[(ii)] $H$ has compact resolvent, with eigenvalues $\lambda_j(H)\ge\omega j/2-2g^2/\omega$;
$\lambda_j(P_Nh_\kappa P_N)\ge\lambda_j(h_\kappa)$ for $j\le N$; $\|\ee^{-\tau H}\|\le\ee^{\tau g^2/\omega}$; and for
$\tau>0$, $\operatorname{Tr}\ee^{-\tau H}\le c(\tau)$ and $\operatorname{Tr}\ee^{-\tau P_Nh_\kappa P_N}\le c(\tau)$.
\item[(iii)] (Truncations.) $H_M=P_MHP_M+\omega\mathfrak nQ_M$ is
self-adjoint and bounded below by $-g^2/\omega$. For every $\tau\ge0$,
\[
 \ee^{-\tau H_M}=\ee^{-\tau P_MHP_M}\oplus\ee^{-\tau\omega\mathfrak n}Q_M
 \longrightarrow\ee^{-\tau H}\quad\text{strongly}.
\]
Thus $(\ee^{-\tau H})_{ij}$ is the limit of the entries
$(\ee^{-\tau P_MHP_M})_{ij}$ of finite matrix exponentials.
\item[(iv)] (Bounded perturbations.) Let $B\ge-c_B$ be self-adjoint, $V$ bounded self-adjoint, $A=B+V$,
$D(A)=D(B)$. Then:
\begin{enumerate}
\item[(a)] $A$ is self-adjoint and $A\ge-c_B-\|V\|$. For $\tau\ge0$,
the following strong integrals satisfy
\[
 \ee^{-\tau A}-\ee^{-\tau B}
 =-\int_0^\tau\ee^{-(\tau-s)A}V\ee^{-sB}ds
 =-\int_0^\tau\ee^{-(\tau-s)B}V\ee^{-sA}ds.
\]
Write $\Sigma_m(\tau)=\{(\tau_1,\dots,\tau_m):\tau_i\ge0,\
\sum_{i=1}^m\tau_i\le\tau\}$ and $\tau_0=\tau-\sum_{i=1}^m\tau_i$. Put
\[
 T_m(\tau;B,V)=\int_{\Sigma_m(\tau)}
 \ee^{-\tau_mB}V\ee^{-\tau_{m-1}B}V\cdots V\ee^{-\tau_0B}
 d\tau_1\cdots d\tau_m.
\]
Then $\|T_m\|\le\ee^{c_B\tau}(\tau\|V\|)^m/m!$ and
$\ee^{-\tau A}=\sum_{m\ge0}(-1)^mT_m(\tau;B,V)$ in norm.
\item[(b)] If $B$ has compact resolvent so has $A$, $|\lambda_j(A)-\lambda_j(B)|\le\|V\|$, and for $\beta>0$
$\ee^{-\beta\|V\|}\operatorname{Tr}\ee^{-\beta B}\le\operatorname{Tr}\ee^{-\beta A}\le
\ee^{\beta\|V\|}\operatorname{Tr}\ee^{-\beta B}$.
\item[(c)] (Link cutting.) With $|\kappa_k|\le|g|$ set
$A_k=\ee^{-\tau_kh_{\kappa_k}}$ and $B_k=\ee^{-\tau_kh^{(N)}_{\kappa_k}}$.
Then
\[
 A_p\cdots A_1-B_p\cdots B_1
 =-\sum_k A_p\cdots A_{k+1}
 \Bigl[\int_0^{\tau_k}\ee^{-(\tau_k-s)h_{\kappa_k}}
 \kappa_k\mathfrak c_N\ee^{-sh^{(N)}_{\kappa_k}}ds\Bigr]
 B_{k-1}\cdots B_1.
\]
Apart from $\kappa_k\mathfrak c_N$, whose norm is
$|\kappa_k|\sqrt{N+1}$, every factor in the integrand is a segment.
\end{enumerate}
\item[(v)] (Entrywise domination.) $(\ee^{-Th_*})_{ij}=(\ee^{-Th_*})_{ji}\ge0$, and every word $L$ of heat time $T$
satisfies $|L_{ij}|\le(\ee^{-Th_*})_{ij}$ and $|(L^*)_{ij}|\le(\ee^{-Th_*})_{ij}$ for all $i,j$. Hence
$\|L|m\rangle\|^2,\|L^*|m\rangle\|^2\le(\ee^{-2Th_*})_{mm}$ and, for every $J$,
$\|L\mathbf 1_J\|_2^2,\|\mathbf 1_JL\|_2^2\le\sum_{m\in J}(\ee^{-2Th_*})_{mm}\le\operatorname{Tr}\ee^{-2Th_*}\le c(2T)$
($T>0$). In particular $K$, $K_0$, $PK_0P$, $QK_0$, $K_0Q$ and their adjoints are entrywise dominated by
$\ee^{-(v-u)h_*}$; this is \eqref{eq:exp-domination}.
\item[(vi)] (Many oscillators.) Let $\Gamma$ be finite, $\mathcal K$ finite dimensional, $(q_x)_{x\in\Gamma}$ commuting
self-adjoint operators on $\mathcal K$ with spectrum in $\{-1,0,1\}$, $\mathcal V$ self-adjoint on $\mathcal K$,
$\mathcal H=\mathcal K\otimes\bigotimes_x\ell^2_x$, $h_x=\omega\mathfrak n_x+gq_x(\mathfrak a_x+\mathfrak a_x^*)$,
$H=\sum_xh_x+\mathcal V$ on finite vectors. For $U\subset\Gamma$, integers $N_x$ ($x\in U$), $\Pi_U=\prod_{x\in U}P^{(x)}_{N_x}$,
$\mathcal H_U=\Pi_U\mathcal H$, $\mathcal F_U$ its finite vectors, $h^{[U]}_x=P_{N_x}h_xP_{N_x}$ ($x\in U$),
$h^{[U]}_x=h_x$ ($x\notin U$), let $B_U$ be the closure of $\sum_xh^{[U]}_x$ on $\mathcal F_U$, and $H_U=B_U+\mathcal V$.
\begin{enumerate}
\item[(a)] $B_U$, $H_U$ are self-adjoint, bounded below, with common domain and core $\mathcal F_U$; $H_U=\Pi_UH\Pi_U$
on $\mathcal F_U$; $H_\emptyset$ is the closure of $H$.
\item[(b)] $B_U$, $H_U$ have compact resolvent, $\operatorname{Tr}\ee^{-\beta B_U}\le\dim\mathcal K\,c(\beta)^{|\Gamma|}$, and
$\ee^{-\beta\|\mathcal V\|}\operatorname{Tr}\ee^{-\beta B_U}\le\operatorname{Tr}\ee^{-\beta H_U}\le
\ee^{\beta\|\mathcal V\|}\operatorname{Tr}\ee^{-\beta B_U}$.
\item[(c)] (Decoupling.) Let $x\in\Gamma$, $\Gamma'=\Gamma\setminus\{x\}$, $U'=U\setminus\{x\}$, $\mathcal K=\mathcal K^\circ\otimes\mathcal K'$,
$q_x=q^\circ\otimes1$, $q_y=1\otimes q'_y$ ($y\in\Gamma'$), $\mathcal V=\mathcal V_x+1\otimes\mathcal V'$ with $\mathcal V_x$
self-adjoint on $\mathcal K$. Let $\tilde h_x$ be the operator $B_{U\cap\{x\}}$ for the single site $x$ with data
$(\mathcal K^\circ,q^\circ,\mathcal V=0,N_x)$ and $H'_{U'}$ the operator $H_{U'}$ for $(\Gamma',\mathcal K',q',\mathcal V',N)$. Then
$H_U-\mathcal V_x=\tilde h_x\otimes1+1\otimes H'_{U'}$ and for $\beta>0$
$\operatorname{Tr}\ee^{-\beta H_U}\ge\ee^{-\beta\|\mathcal V_x\|}\operatorname{Tr}\ee^{-\beta\tilde h_x}\operatorname{Tr}\ee^{-\beta H'_{U'}}$,
all traces finite.
\end{enumerate}
\end{enumerate}
\end{lemma}

\begin{proof}
\emph{(i), (ii).} From $\sum_j(j+1)|\psi_j|^2\le\varepsilon^2\|\mathfrak n\psi\|^2+(1+\frac1{4\varepsilon^2})\|\psi\|^2$ and
$\|(\mathfrak a+\mathfrak a^*)\psi\|\le2(\sum_j(j+1)|\psi_j|^2)^{1/2}$, the symmetric operator $\kappa(\mathfrak a+\mathfrak a^*)$ is
$\mathfrak n$-bounded with relative bound $0$, and $\kappa\mathfrak c_N$ is bounded. By Kato-Rellich, $H$ is self-adjoint on
$D(\mathfrak n)$ and every core of $\mathfrak n$ is a core of $H$; $\mathcal F$ is one ($P_M\psi\to\psi$, $\mathfrak nP_M\psi\to\mathfrak n\psi$).
For $\psi\in D(\mathfrak n)$, $\langle\psi,h_\kappa\psi\rangle=\omega\|\mathfrak a\psi\|^2+2\kappa\operatorname{Re}\langle\mathfrak a\psi,\psi\rangle
=\omega\|(\mathfrak a+\kappa/\omega)\psi\|^2-\frac{\kappa^2}\omega\|\psi\|^2\ge-\frac{g^2}\omega\|\psi\|^2$, and
$2|\kappa||\langle\mathfrak a\psi,\psi\rangle|\le\frac\omega2\|\mathfrak a\psi\|^2+\frac{2\kappa^2}\omega\|\psi\|^2$ gives the second
bound for $h_\kappa$. The only matrix elements of $\mathfrak a+\mathfrak a^*$ between $\{0,\dots,N\}$ and $\{N+1,\dots\}$ are
$(N,N+1)$, $(N+1,N)$, equal to $\sqrt{N+1}$; so $\mathfrak a+\mathfrak a^*=P_N(\mathfrak a+\mathfrak a^*)P_N+Q_N(\mathfrak a+\mathfrak a^*)Q_N+\mathfrak c_N$.
As $\mathfrak n$ commutes with $P_N,Q_N$ this is the splitting of $h^{(N)}_\kappa$, whence
$\langle\psi,h^{(N)}_\kappa\psi\rangle=\langle P_N\psi,h_\kappa P_N\psi\rangle+\langle Q_N\psi,h_\kappa Q_N\psi\rangle$; adding the
two form bounds for $P_N\psi$, $Q_N\psi$ gives them for $h^{(N)}_\kappa$. $P_N$ preserves $D(\mathfrak n)$ and commutes with
$h^{(N)}_\kappa$, hence with its resolvent and its functions; on $P_N\ell^2$, $h^{(N)}_\kappa=P_Nh_\kappa P_N$. This is (i). For
(ii) let $\mu_j(H)$ be the min-max values over $(j+1)$-dimensional subspaces of $D(\mathfrak n)$. Each such subspace contains a unit
$\psi\perp|0\rangle,\dots,|j-1\rangle$, with $\langle\psi,\mathfrak n\psi\rangle\ge j$, so (i) gives
$\mu_j(H)\ge\omega j/2-2g^2/\omega\to\infty$; by the min-max principle $H$ has compact resolvent and $\lambda_j=\mu_j$. The
eigenvalues of $P_Nh_\kappa P_N$ are min-max values over a subfamily of subspaces ($\subset\mathcal F$), so are $\ge\lambda_j(h_\kappa)$.
Finally $\|\ee^{-\tau H}\|\le\ee^{\tau g^2/\omega}$ by (i), and $\operatorname{Tr}\ee^{-\tau H}\le\sum_j\ee^{-\tau(\omega j/2-2g^2/\omega)}=c(\tau)$;
likewise $\operatorname{Tr}\ee^{-\tau P_Nh_\kappa P_N}\le\sum_{j\le N}\ee^{-\tau\lambda_j(h_\kappa)}\le c(\tau)$.

\emph{(iii).} $P_MHP_M$ is a Hermitian matrix on $P_M\ell^2$ with $P_MHP_M\ge-g^2/\omega$ by (i), which gives the first three
assertions. $H\psi\in\operatorname{span}\{|0\rangle,\dots,|m+1\rangle\}$ for $\psi\in\operatorname{span}\{|0\rangle,\dots,|m\rangle\}$, so
$H_M\psi=H\psi$ for $M\ge m+1$; $\mathcal F\subset D(H_M)$ is a common core on which $H_M\to H$ strongly, hence $H_M\to H$ in the strong
resolvent sense. All spectra lie in $[-g^2/\omega,\infty)$, where $\lambda\mapsto\ee^{-\tau\lambda}$ is the restriction of a bounded
continuous function, so $\ee^{-\tau H_M}\to\ee^{-\tau H}$ strongly. Matrix entries converge, and for $M\ge\max\{i,j\}$ the entry of
$\ee^{-\tau H_M}$ is that of $\ee^{-\tau P_MHP_M}$.

\emph{(iv).} (a): $A$ is self-adjoint by Kato-Rellich and $A\ge-c_B-\|V\|$. For $\psi\in D(B)$ let $\Phi(s)=\ee^{-(\tau-s)A}\ee^{-sB}\psi$;
it is $C^1$ with $\Phi'(s)=\ee^{-(\tau-s)A}(A-B)\ee^{-sB}\psi=\ee^{-(\tau-s)A}V\ee^{-sB}\psi$; integrating over $[0,\tau]$ and using density
of $D(B)$ gives the first identity, and $(A,B,V)\to(B,A,-V)$ the second.
Repeated insertion of Duhamel's identity (Dyson expansion) gives
\[
 \ee^{-\tau A}=\sum_{m\le K}(-1)^mT_m
 +(-1)^{K+1}\int_{\Sigma_{K+1}(\tau)}
 \ee^{-\tau_{K+1}B}V\cdots V\ee^{-\tau_1B}V\ee^{-\tau_0A}.
\]
The remainder has norm at most
$\ee^{(c_B+\|V\|)\tau}(\tau\|V\|)^{K+1}/(K+1)!\to0$.
The simplex volume $\tau^m/m!$ gives the bound on $T_m$.
For (b), $|\langle\psi,A\psi\rangle-\langle\psi,B\psi\rangle|\le\|V\|\|\psi\|^2$
gives $|\mu_j(A)-\mu_j(B)|\le\|V\|$ for the min-max values, and compact resolvent is equivalent to $\mu_j\to\infty$; the trace bounds are termwise.
(c): $h_\kappa=h^{(N)}_\kappa+\kappa\mathfrak c_N$ by (i); apply the first identity of (a) with $B=h^{(N)}_{\kappa_k}$, $V=\kappa_k\mathfrak c_N$, and
the telescoping identity $A_p\cdots A_1-B_p\cdots B_1=\sum_kA_p\cdots A_{k+1}(A_k-B_k)B_{k-1}\cdots B_1$.

\emph{(v).} Let $D=\operatorname{diag}(d_0,\dots,d_M)\ge0$ and $V,W$ real symmetric with $|V_{ij}|\le W_{ij}$. By (iv)(a) with $B=D$, for $V$ and
for $-W$ (note $T_m(\tau;D,-W)=(-1)^mT_m(\tau;D,W)$), $\ee^{-\tau(D+V)}=\sum_m(-1)^mT_m(\tau;D,V)$ and $\ee^{-\tau(D-W)}=\sum_mT_m(\tau;D,W)$.
The $(i,j)$ entry of the integrand of $T_m(\tau;D,V)$ is a sum over index paths $j=k_0,\dots,k_m=i$ of
$\ee^{-\tau_md_{k_m}}V_{k_mk_{m-1}}\cdots V_{k_1k_0}\ee^{-\tau_0d_{k_0}}$, whose modulus is at most the same path sum with $W$, which is $\ge0$.
Hence $|(\ee^{-\tau(D+V)})_{ij}|\le(\ee^{-\tau(D-W)})_{ij}$ and $(\ee^{-\tau(D-W)})_{ij}\ge0$ (Claim A).
Now let $H\in\{h_\kappa,h^{(N)}_\kappa\}$ and $A_M=P_M(\mathfrak a+\mathfrak a^*)P_M$, real symmetric tridiagonal with entries $\sqrt{k+1}\ge0$. Then
$P_MHP_M=D_M+V$, $D_M=\omega\operatorname{diag}(0,\dots,M)$, $V=\kappa A_M$ or $V=\kappa(A_M-P_M\mathfrak c_NP_M)$, so $|V_{ij}|\le|g|(A_M)_{ij}=:W_{ij}$,
and $D_M-W=P_Mh_*P_M$. By Claim A, $|(\ee^{-\tau P_MHP_M})_{ij}|\le(\ee^{-\tau P_Mh_*P_M})_{ij}$, and $(\ee^{-\tau P_Mh_*P_M})_{ij}\ge0$. Letting
$M\to\infty$ by (iii) (for $H$ and for $h_*=h_{-|g|}$) gives Claim B: $|(\ee^{-\tau H})_{ij}|\le(\ee^{-\tau h_*})_{ij}$, with $(\ee^{-\tau h_*})_{ij}\ge0$;
the real symmetric operator $\ee^{-\tau h_*}$ has symmetric entries. For words put $E_t=\ee^{-th_*}$, so $E_sE_t=E_{s+t}$. For bounded
$X,Y$, $(XY)_{ij}=\sum_kX_{ik}Y_{kj}$ converges absolutely ($\le\|X^*|i\rangle\|\|Y|j\rangle\|$), so $|X_{ik}|\le\hat X_{ik}$, $|Y_{kj}|\le\hat Y_{kj}$ for
all $k$ and bounded $\hat X,\hat Y$ give $|(XY)_{ij}|\le(\hat X\hat Y)_{ij}$. Induct on $p$: for $p=1$ use Claim B, or $|\Theta_{ij}|\le\delta_{ij}=(E_0)_{ij}$; for
$L=L_pL'$, apply the product bound with $\hat X=E_{\tau_p}$, $\hat Y=E_{T'}$ to get $|L_{ij}|\le(E_{\tau_p}E_{T'})_{ij}=(E_T)_{ij}$; $L^*$ is a word of the same
heat time. Then $\|L|m\rangle\|^2=\sum_i|L_{im}|^2\le\sum_i(E_T)_{im}^2=(E_T^2)_{mm}$, same for $L^*$, $\|L\mathbf 1_J\|_2^2=\sum_{m\in J}\|L|m\rangle\|^2$,
$\|\mathbf 1_JL\|_2=\|L^*\mathbf 1_J\|_2$, and the sum of the diagonal entries of the positive trace-class $E_{2T}$ is its trace, $\le c(2T)$ by (ii). The
last sentence of (v) lists words.

\emph{(vi).} Let $\mathcal K=\bigoplus_\eta\mathcal K_\eta$ be the joint eigenspace decomposition, $q_x=\eta_x$ on $\mathcal K_\eta$, $\mathcal G=\bigotimes_x\mathcal G_x$,
$\mathcal G_x=P_{N_x}\ell^2$ ($x\in U$), $\ell^2$ otherwise. On $\mathcal K_\eta\otimes\mathcal G$, $\sum_xh^{[U]}_x$ acts on $\mathcal F_U$ as the tensor sum of
$b^\eta_x=P_{N_x}h_{g\eta_x}P_{N_x}$ ($x\in U$), $h_{g\eta_x}$ ($x\notin U$). By (i), (ii) (with $\kappa=g\eta_x$, $|\kappa|\le|g|$) each $b^\eta_x$ is self-adjoint,
bounded below, with compact resolvent and core the finite vectors. The tensor sum $\mathsf B_\eta$ is the self-adjoint operator diagonal in the product eigenbasis with
eigenvalues $\sum_x\lambda^x_{a_x}$; it has compact resolvent since $\lambda^x_a\to\infty$ and each $b^\eta_x$ is bounded below; $\ee^{-t\mathsf B_\eta}=\bigotimes_x\ee^{-tb^\eta_x}$,
so traces multiply; and by the standard theorem on tensor sums (Reed-Simon I, Thm.~VIII.33) the span of elementary tensors of cores is a core, on which $\mathsf B_\eta$ equals
$\sum_xb_x^\eta$. Hence $B_U=\bigoplus_\eta1_{\mathcal K_\eta}\otimes\mathsf B_\eta$,
$\operatorname{Tr}\ee^{-\beta B_U}=\sum_\eta\dim\mathcal K_\eta\prod_x\operatorname{Tr}\ee^{-\beta b^\eta_x}
\le\dim\mathcal K\,c(\beta)^{|\Gamma|}$
by (ii), and (iv)(a), (b) with $V=\mathcal V$ give the self-adjointness of $H_U$, the common core ($\mathcal V$ is bounded, graph norms are equivalent), compact resolvent and the
trace comparison. For $\Phi\in\mathcal F_U$: $h_x$ changes only the level of oscillator $x$, so $\Pi_Uh_x\Phi=h_x\Phi$ for
$x\notin U$ and $\Pi_Uh_x\Phi=P^{(x)}_{N_x}h_xP^{(x)}_{N_x}\Phi$ for $x\in U$,
and $\mathcal V$ acts on $\mathcal K$ only; thus $\Pi_UH\Phi=H_U\Phi$; $U=\emptyset$ gives the closure of $H$. For (c), $\mathcal F_U=\mathcal F^\circ\otimes_{\rm alg}\mathcal F'$ for the finite
vectors of $\mathcal K^\circ\otimes\mathcal G_x$ and $\mathcal K'\otimes\bigotimes_{y\in\Gamma'}\mathcal G_y$; by (a), (b) for the two data,
$\tilde h_x$ and $H'_{U'}$ are self-adjoint with compact resolvent and
cores $\mathcal F^\circ$, $\mathcal F'$. The tensor sum $\mathsf S=\tilde h_x\otimes1+1\otimes H'_{U'}$ is self-adjoint with core $\mathcal F_U$ (same theorem), and on $\varphi\otimes\varphi'$ equals
$H_U-\mathcal V_x=B_U+1\otimes\mathcal V'$ since $h^{[U]}_x$ acts as $\tilde h_x$ and $h^{[U]}_y$ ($y\in\Gamma'$) as the corresponding operator of $\Gamma'$. Two self-adjoint operators
agreeing on a common core coincide; so $\ee^{-\beta(H_U-\mathcal V_x)}=\ee^{-\beta\tilde h_x}\otimes\ee^{-\beta H'_{U'}}$ and the trace factorizes. Finally (iv)(b) with $B=H_U-\mathcal V_x$,
$V=\mathcal V_x$ gives the inequality.
\end{proof}

\begin{lemma}[Arbitrary charge-path estimate]\label{lem:rank-two-path}
Let $\beta,\omega>0$ and $g\ne0$. Put
\begin{align*}
 b&=\beta\omega,& r&=\ee^{-b},\\
 \alpha&=g/\omega,& \gamma&=\beta g^2/\omega,\\
 c_0&=|\alpha|(1-r),& a&=c_0^2/r,\\
 v&=\alpha^2(1-r)/r,& h&=2|\alpha|\sinh b,\\
 \delta_{\rm sh}&=h-2\sqrt a,&
 \lambda_0&=2\delta_{\rm sh}/\beta,\\
 A_{\min}&=4\alpha^2\sinh^2(b/2),&
 E_{\rm sh}&=\frac{\pi^{1/4}}2 A_{\min}^{-1/8},\\
 T_b&=\frac{\ee^{\gamma+a-v}r\ee^{2\sqrt a}}{1-\ee^{-b/2}},&
 J_b&=(4\ee\delta_{\rm sh})^{-1/4},\\
 W_b&=\frac{4\sqrt2|g|E_{\rm sh}\ee^{\gamma+h^2+h}}{\lambda_0}
      +J_bT_b,&
 N_b&=\max\{1,\lceil4a/b^2\rceil-1\}.
\end{align*}
These constants are finite and $\delta_{\rm sh},\lambda_0>0$.
Let $N\ge N_b$ be an integer, $P=p_N$, and $Q=1-P$. For an arbitrary
piecewise-constant charge path $q:[0,\beta]\to\{-1,0,1\}$ with finitely
many pieces, let $K(v,u)$ be the ordered product generated by
$h_q=\omega\mathfrak a^*\mathfrak a+gq(\mathfrak a+\mathfrak a^*)$ on
$[u,v]$. Let $K_0(v,u)$ be the corresponding product with the link between
number states $N$ and $N+1$ removed from each generator. Then
\[
 \|K(\beta,0)-P K_0(\beta,0)P\|_1
 \le W_b N^{-1/8}\ee^{-bN+h\sqrt N}.
\]
The bound is uniform in the number, durations, and values of the charge
intervals.
\end{lemma}

\begin{proof}
Write $h_*=\omega\mathfrak a^*\mathfrak a-|g|(\mathfrak a+\mathfrak a^*)$.
By the entrywise domination \eqref{eq:exp-domination}, applied on each
interval and composed using positivity, both $K(v,u)$ and $K_0(v,u)$ are
entrywise dominated in absolute value by $\ee^{-(v-u)h_*}$. The same holds
for their adjoints, since the majorant is real and symmetric. Set
\[
 G_m(u)^2=\langle m|\ee^{-2u h_*}|m\rangle.
\]
Consequently the column and row $\ell^2$ norms of either ordered product
at a number state $m$ are at most $G_m(v-u)$. This holds without assuming
the ordered product is self-adjoint.

On each charge interval, Duhamel's identity for the bounded link
$gq(s)\sqrt{N+1}(|N\rangle\langle N+1|+|N+1\rangle\langle N|)$,
followed by telescoping over the intervals, gives both directed rank-one
terms. Using $\||u\rangle\langle v|\|_1=\|u\|\,\|v\|$ yields
\begin{align*}
 \|K(\beta,0)-K_0(\beta,0)\|_1
 &\le |g|\sqrt{N+1}\int_0^\beta
 \bigl[G_N(\beta-s)G_{N+1}(s)\\
 &\hspace{38mm}+G_{N+1}(\beta-s)G_N(s)\bigr]\,ds.
\end{align*}
Each cut factor commutes with $P$ and $Q$, so
$K_0-PK_0P=QK_0Q$. Even though this block is generally non-selfadjoint,
the half-time split and Schatten Cauchy-Schwarz give
\begin{align*}
 \|QK_0(\beta,0)Q\|_1
 &\le \|QK_0(\beta,\beta/2)\|_2
       \|K_0(\beta/2,0)Q\|_2\\
 &\le \operatorname{Tr}\bigl(Q\ee^{-\beta h_*}\bigr).
\end{align*}
Indeed each squared Hilbert-Schmidt norm is bounded by the sum over
$m>N$ of $\langle m|\ee^{-\beta h_*}|m\rangle$, using respectively
row and column square sums of the symmetric majorant.

For $0<u\le\beta$ set $R_u=\ee^{-2\omega u}$,
$A_u=4\alpha^2\sinh^2(\omega u)$ and
$v_u=\alpha^2(1-R_u)/R_u$. Completing the oscillator square and normal
ordering give
\[
 \ee^{-2u h_*}=\ee^{2u g^2/\omega+A_u-v_u}
 \ee^{c_u\mathfrak a^*}R_u^{\mathfrak a^*\mathfrak a}
 \ee^{c_u\mathfrak a},\qquad c_u=|\alpha|(1-R_u),
\]
and hence
\[
 G_m(u)^2=\ee^{2u g^2/\omega+A_u-v_u}R_u^m
 \sum_{j=0}^m\binom mj\frac{A_u^j}{j!}.
\]
Here $A_u=c_u^2/R_u$ and $A_u-v_u=-\alpha^2(1-R_u)$.
The binomial bound $\binom mj\le m^j/j!$ reduces the sum to
\[
 I(z):=\sum_{j\ge0}\frac{z^j}{(j!)^2}
 =\frac1\pi\int_0^\pi\ee^{2\sqrt z\cos\theta}\,d\theta,
 \qquad z\ge0.
\]
The identity follows by taking the constant Fourier coefficient of
$\exp(\sqrt z(\ee^{i\theta}+\ee^{-i\theta}))$. Thus
$I(z)\le\ee^{2\sqrt z}$; moreover, for $z>0$, using
$1-\cos\theta\ge2\theta^2/\pi^2$ and extending the Gaussian integral,
\[
 I(z)\le\frac{\sqrt\pi}{4z^{1/4}}\ee^{2\sqrt z}.
\]
Since $v_u\ge0$, it follows that
\[
 G_m(u)\le\ee^{-\omega um+\sqrt{A_um}+u g^2/\omega+A_u/2},
\]
and, when $u\ge\beta/2$ and $m\ge1$, the same right side is multiplied
by $E_{\rm sh}m^{-1/8}$, because $A_u\ge A_{\min}$.
The first estimate also holds at $u=0$ by continuity.

In each product under the link integral one time is at least $\beta/2$.
Use the improved estimate there and the first estimate on the other
factor. The linear terms are at most $-bN$, and the positive constant
terms at most $\gamma+h^2$. With
\[
 f(s)=2|\alpha|\bigl[\sinh(\omega s)+\sinh(\omega(\beta-s))\bigr],
\]
the square-root terms are at most $f(s)\sqrt{N+1}$. The function
$h-f$ is concave and symmetric, vanishes at the endpoints, and has value
$\delta_{\rm sh}$ at $\beta/2$. Its chords therefore give
$h-f(s)\ge\lambda_0\min(s,\beta-s)$. In particular,
\[
 f(s)\sqrt{N+1}\le h\sqrt N+h
 -\lambda_0\sqrt N\min(s,\beta-s).
\]
Integrating the last exponential is bounded by
$2/(\lambda_0\sqrt N)$, and $\sqrt{N+1}/\sqrt N\le\sqrt2$.
The two directed link terms together are consequently at most
\[
 \frac{4\sqrt2|g|E_{\rm sh}\ee^{\gamma+h^2+h}}{\lambda_0}
 N^{-1/8}\ee^{-bN+h\sqrt N}.
\]

For the discarded block, the same diagonal formula at time $\beta$
and the first Fourier bound give
\[
 \langle m|\ee^{-\beta h_*}|m\rangle
 \le\ee^{\gamma+a-v}r^m\ee^{2\sqrt{am}}.
\]
Put $M=N+1$. The hypothesis implies $M\ge4a/b^2$. For $m\ge M$,
$\sqrt m\le\sqrt M+(m-M)/(2\sqrt M)$, so the successive geometric
majorant has ratio at most $\ee^{-b/2}$. Using
$\sqrt{N+1}\le\sqrt N+1$ gives
\[
 \operatorname{Tr}(Q\ee^{-\beta h_*})
 \le T_b\ee^{-bN+2\sqrt a\sqrt N}.
\]
Finally $h=c_0(1+r)/r$ and $\sqrt a=c_0/\sqrt r$, so
$\delta_{\rm sh}=c_0(1-\sqrt r)^2/r>0$. Maximizing
$x^{1/4}\ee^{-\delta_{\rm sh}x}$ over $x>0$ yields
$N^{1/8}\ee^{-\delta_{\rm sh}\sqrt N}\le J_b$. Adding the link and
discarded-block bounds proves the lemma.
\end{proof}

\begin{proof}[Proof of Proposition~\ref{prop:finite-volume-power}]
Set
\[
 \varepsilon_N=W_bN^{-1/8}\ee^{-bN+h\sqrt N},\qquad
 B_h=2\Delta|t|,\quad I_h=4\Delta|t|.
\]
For a set $U\subset\Lambda$ of sites already cut, work on the subspace
with the oscillator cutoffs at $U$, embedded by zero in the original
volume Hilbert space. Denote its Hamiltonian by $H_U$; it is the
compression of the full original-volume Hamiltonian before taking the
exponential. Fix $x\notin U$. Write
$H_U=H_{\rm dec}+V$, where $H_{\rm dec}=h_x+H_{\rm env}$ consists of
the full onsite Hamiltonian at $x$ and the mixed-cut Hamiltonian on
$\Lambda\setminus\{x\}$ including all its internal hopping. The operator
$V$ contains precisely the hopping incident on $x$. In a fixed graded
tensor representation $H_{\rm dec}$ is a tensor sum, and every directed
spin hopping letter is a product of a local and an environment
contraction, with any fermionic parity included in those letters. There
are at most $4\Delta$ such letters, each of coefficient magnitude $|t|$;
thus their absolute coefficient sum is at most $I_h$. Grouping the two
directions of each spin on each incident edge gives $\|V\|\le B_h$.
The same statements apply after the additional compression at $x$.

The onsite partition function is
\[
 Z_1=\operatorname{Tr}\ee^{-\beta h_x}
 =\frac{2(1+\ee^\gamma)}{1-r}\ge4,
 \qquad Z_{\rm env}=\operatorname{Tr}\ee^{-\beta H_{\rm env}}.
\]
All these heat operators are trace class: the displaced onsite
oscillators have compact resolvent and are bounded below, while
finite-volume hopping is bounded. By min-max eigenvalue comparison,
not by operator monotonicity of the exponential,
\[
 Z_U:=\operatorname{Tr}\ee^{-\beta H_U}
 \ge\ee^{-\beta B_h}Z_1Z_{\rm env}.
\]

Expand only $V$ in the ordered Dyson series about $H_{\rm dec}$, once
with the full oscillator at $x$ and once with that oscillator compressed
before exponentiation. The same hopping words, time simplices, and
environment factors occur in both expansions. For any fixed word and
initial local electronic occupation, the local fermionic letters either
annihilate it or determine every subsequent occupation and one final
occupation. Thus the local oscillator factors are respectively an
arbitrary charge-path product $K$ and $PK_0P$: local hops do not change
oscillator number, and the cut generator preserves $P$. There are four
initial electronic occupations. Each term in the difference is a tensor
product of a local electron matrix unit, the oscillator difference, and
an environment product of heat factors and contraction letters; parity
signs have no effect on its norm.

For heat intervals $u_j\ge0$ summing to $\beta$, Schatten Holder with
exponents $\beta/u_j$, using exponent $\infty$ for a zero interval, bounds
the environment product in trace norm by $Z_{\rm env}$. The lemma, the
absolute letter sum $I_h$, and the simplex volume $\beta^m/m!$ give
\[
 \bigl\|\ee^{-\beta H_U}-\operatorname{emb}
 \ee^{-\beta H_{U\cup\{x\}}}\bigr\|_1
 \le 4Z_{\rm env}\ee^{\beta I_h}\varepsilon_N.
\]
Here the embedding is by zero into the $U$-cut space, and hence into the
original volume. The Dyson expansions converge in trace norm: the same
Holder argument, together with the half-time Hilbert-Schmidt bound and
entrywise domination without $Q$, bounds each local path by
$\operatorname{Tr}\ee^{-\beta h_*}$, giving a summable exponential
majorant. Bounded-perturbation Duhamel iteration identifies these sums
with the respective heat operators.

For positive trace-class $A,A'$ with traces $Z,Z'>0$, the triangle
inequality and $|Z-Z'|\le\|A-A'\|_1$ give
\[
 \left\|\frac A Z-\frac{A'}{Z'}\right\|_1
 \le\frac{2\|A-A'\|_1}{Z}.
\]
Using the preceding two estimates and $Z_1\ge4$, a single replacement
therefore changes the normalized Gibbs operator by at most
$2\ee^{\beta(B_h+I_h)}\varepsilon_N$ in trace norm.

Order all vertices and telescope these replacements. The first operator
is the full original-volume Gibbs density; the last is the normalized
Gibbs operator of $P_NHP_N$ on $P_N\mathcal H$, embedded by zero. In
particular it is not $P_N\ee^{-\beta H}P_N$. Trace duality for each
supported contraction, followed by the supremum defining $D_N(S)$, gives
\[
 D_N(S)\le\min\left\{2,\ |\Lambda|\,2\ee^{\beta(B_h+I_h)}
 W_bN^{-1/8}\ee^{-bN+h\sqrt N}\right\}.
\]
The alternative bound $2$ is the distance bound for normalized states.
The factor $|\Lambda|$ comes from replacing every site, including sites
outside $S$. This volume-dependent upper bound does not pass to infinite
volume; it supplies no volume-uniform all-hopping estimate.
\end{proof}

\section{Proof of the zero-hopping limit}\label{app:zero-order-proof}

\begin{proof}
Throughout, $N\to\infty$ through the integers, $M=N+1$,
$\varphi_N=N^{-1/8}\ee^{-bN+h\sqrt N}$, and $C,c>0$ are constants depending
only on $\beta,\omega,g$. Vectors are real. For vectors $x,y$ let $xy^{\mathsf T}$
be the operator $z\mapsto\langle y,z\rangle x$, so $\norm{xy^{\mathsf T}}_1=\norm x\norm y$.
The operator $xy^{\mathsf T}+yx^{\mathsf T}$ has eigenvalues $\langle x,y\rangle\pm\norm x\norm y$ on
$\operatorname{span}\{x,y\}$ and vanishes off it, so
\begin{equation}\label{eq:zl-sym}
 \norm{xy^{\mathsf T}+yx^{\mathsf T}}_1=2\norm x\norm y .
\end{equation}

\medskip\noindent\textbf{Part 1. Reduction to one site.}
At $t=0$ the Hamiltonian and its compression to $\{n_x\le N\ \text{for all }x\}$
are sums of commuting one-site terms. Hence both Gibbs states are product
states, with the one-site factors $\rho=\ee^{-\beta h_x}/Z_1$,
$Z_1=\Tr\ee^{-\beta h_x}$, and $\sigma_N=\ee^{-\beta Ph_xP}/\Tr\ee^{-\beta Ph_xP}$
($P=\mathbf 1_{\{n_x\le N\}}$, the exponential taken on $\operatorname{ran}P$), the same in every
allowed finite volume containing $S$ and in the paired limits. Both factors are
block diagonal in the electronic occupation, so $\rho^{\otimes s}-\sigma_N^{\otimes s}$
and its sign are even, and $\sigma_N=P\sigma_NP$ makes the compression of the
observable immaterial. Trace duality gives
\begin{equation}\label{eq:zl-D}
 D_N(S)=\norm{\rho^{\otimes s}-\sigma_N^{\otimes s}}_1 .
\end{equation}
The electronic states have $q_x=-1,0,0,1$, so $h_x$ is $\omega n$ on two neutral
blocks and $\omega n\pm g(\mathsf a+\mathsf a^*)$ on the charged ones, $\mathsf a=b_x$.
Conjugation by $(-1)^n$ flips the sign of $\mathsf a+\mathsf a^*$ and commutes with $P$ and $n$,
and the theorem depends on $g$ only through $\abs g$; so take $g>0$. Both charged
blocks are then unitarily equivalent to $H=\omega n-g(\mathsf a+\mathsf a^*)$ on
$\ell^2(\mathbb N_0)$.

Let $e_m$ be the number basis, $P=\mathbf 1_{\{n\le N\}}$, $Q=1-P$, $K(\tau)=\ee^{-\tau H}$,
$L=g\sqrt M\,(e_Me_N^{\mathsf T}+e_Ne_M^{\mathsf T})$, $H_0=H+L$ ($H$ with the link between
$N$ and $M$ removed; it commutes with $P$ and equals $PHP$ on $\operatorname{ran}P$),
$K_0(\tau)=\ee^{-\tau H_0}$ and $X_N=K(\beta)-PK_0(\beta)P$. Up to unitary equivalence
$\ee^{-\beta h_x}=r^n\oplus r^n\oplus K(\beta)\oplus K(\beta)$ and
$\ee^{-\beta Ph_xP}=Pr^n\oplus Pr^n\oplus PK_0(\beta)P\oplus PK_0(\beta)P$, so
\begin{equation}\label{eq:zl-blocks}
 \ee^{-\beta h_x}-\ee^{-\beta Ph_xP}\cong Qr^n\oplus Qr^n\oplus X_N\oplus X_N,\qquad
 \norm{Qr^n}_1=\frac{r^{M}}{1-r}=o(\varphi_N),
\end{equation}
the two copies of $X_N$ being related by parity conjugation, which commutes with every
$\mathbf 1_{\{n>B\}}$. By Duhamel's formula and the entrywise domination
\eqref{eq:exp-domination} (case $t=0$: expand both semigroups in the off-diagonal
part, which is entrywise nonnegative and entrywise smaller for $H_0$ than for $H$),
\begin{equation}\label{eq:zl-dom}
 K(\tau)-K_0(\tau)=\int_0^\tau K(\tau-\theta)\,L\,K_0(\theta)\,d\theta,\qquad
 0\le K_0(\tau)_{mm'}\le K(\tau)_{mm'},
\end{equation}
so $\norm{K_0(\tau)e_m}\le\nu_m(\tau):=\norm{K(\tau)e_m}$, and
$\nu_m(\tau)^2=\langle e_m,K(2\tau)e_m\rangle$.

\medskip\noindent\textbf{Part 2. Heat kernel and scalar bounds.}
For $\tau>0$ put $r_\tau=\ee^{-\omega\tau}$, $c_\tau=\alpha(1-r_\tau)$,
$h_\tau=2\alpha\sinh\omega\tau$ (so $h_\beta=h$) and
$\kappa_\tau=\exp\bigl(\tau g^2/\omega-\alpha^2(1-r_\tau)\bigr)$. Then
\begin{equation}\label{eq:zl-nf}
 K(\tau)=\kappa_\tau\,\ee^{c_\tau\mathsf a^*}\,r_\tau^{\,n}\,\ee^{c_\tau\mathsf a}.
\end{equation}
Both sides equal $1$ at $\tau=0$. With $c_\tau'=g\,r_\tau$, $\kappa_\tau'=g\,c_\tau\kappa_\tau$
and $r^n\mathsf a=r^{-1}\mathsf a\,r^n$, the $\tau$-derivative of the right side is
$\kappa\,\ee^{c\mathsf a^*}[gc+gr\,\mathsf a^*-\omega n+g\,\mathsf a]\,r^n\ee^{c\mathsf a}$. Since
$\mathsf a\,\ee^{c\mathsf a^*}=\ee^{c\mathsf a^*}(\mathsf a+c)$,
$n\,\ee^{c\mathsf a^*}=\ee^{c\mathsf a^*}(n+c\mathsf a^*)$ and $-\omega c+g=gr$, this is $-H$ times the
right side. Expanding the exponentials,
\begin{equation}\label{eq:zl-ent}
 \langle e_m,K(\tau)e_{m'}\rangle=\kappa_\tau\sqrt{m!\,m'!}\sum_{l=0}^{\min(m,m')}
 \frac{r_\tau^{\,l}\,c_\tau^{\,m+m'-2l}}{l!\,(m-l)!\,(m'-l)!}.
\end{equation}
For $m=m'$ and $j=m-l$ this is $\kappa_\tau r_\tau^m\Lambda_m(c_\tau^2/r_\tau)$ with
$\Lambda_m(y)=\sum_{j=0}^m\binom mj y^j/j!$. As $r_{2\tau}=r_\tau^2$ and
$c_{2\tau}^2/r_{2\tau}=\alpha^2(r_\tau^{-1}-r_\tau)^2=h_\tau^2$,
\begin{equation}\label{eq:zl-nu}
 \nu_m(\tau)^2=\kappa_{2\tau}\,r_\tau^{2m}\,\Lambda_m(h_\tau^2),\qquad
 \kappa_{2\tau}\le\ee^{2\tau g^2/\omega}.
\end{equation}
Also $c_{2\beta}=r\,h$, and $\Tr K(\beta)=\ee^\gamma/(1-r)$ (the spectrum of $H$ is
$\{\omega k-g^2/\omega\}_{k\ge0}$), which gives $Z_1$.

Let $I(z)=\sum_{j\ge0}z^j/(j!)^2=\frac1\pi\int_0^\pi\ee^{2\sqrt z\cos\phi}d\phi$. Since
$1-\cos\phi\ge2\phi^2/\pi^2$ on $[0,\pi]$, $I(z)\le\ee^{2\sqrt z}$ and
$I(z)\le\frac{\sqrt\pi}4z^{-1/4}\ee^{2\sqrt z}$. As $\binom mj\le m^j/j!$ we have
$\Lambda_m(y)\le I(ym)$, and \eqref{eq:zl-nu} gives, for $\tau\ge0$ and $m\ge0$,
\begin{equation}\label{eq:zl-B1}
 \nu_m(\tau)\le\ee^{\tau g^2/\omega}\,\ee^{-\omega\tau m+h_\tau\sqrt m},
\end{equation}
and, because $h_\tau\ge h_{\beta/2}$ for $\tau\ge\beta/2$, for $m\ge1$
\begin{equation}\label{eq:zl-B2}
 \nu_m(\tau)\le E_1\,\ee^{\tau g^2/\omega}\,m^{-1/8}\ee^{-\omega\tau m+h_\tau\sqrt m},
 \qquad E_1=\tfrac{\pi^{1/4}}2\bigl(2\alpha\sinh(b/2)\bigr)^{-1/4}.
\end{equation}

\begin{lemma}\label{lem:zl-saddle}
Let $m\to\infty$, $y_m\to y_0\in(0,\infty)$, $x_m=\sqrt{y_mm}$ and
$w_j=\binom mj y_m^j/(j!\,\Lambda_m(y_m))$. Then
\[
 \Lambda_m(y_m)=(1+o(1))\,\ee^{-y_0/2}\,
 \ee^{2x_m}/(2\sqrt\pi\,x_m^{1/2}),
\]
and for each $\epsilon>0$ there are $c_\epsilon>0$ and $C_\epsilon$ with
$\sum_{|j-x_m|>\epsilon x_m}w_j\le C_\epsilon\ee^{-c_\epsilon\sqrt m}$.
\end{lemma}
\begin{proof}
Put $z=x_m^2$ and $p_j=z^j/((j!)^2I(z))$. Laplace's method for
\[I(z)=\pi^{-1}\ee^{2x_m}\int_0^\pi\ee^{-2x_m(1-\cos\phi)}d\phi\] (the bound above controls
$\phi$ away from $0$) gives $I(z)=(1+o(1))\ee^{2x_m}/(2\sqrt{\pi x_m})$. For fixed real
$t$, $\mathbb E_p\ee^{tj}=I(z\ee^t)/I(z)$, so $x_m^{-1}\log\mathbb E_p\ee^{tj}\to2(\ee^{t/2}-1)$;
and $t(1\pm\epsilon)-2(\ee^{t/2}-1)>0$ for small $t$ with $\pm t>0$. Chernoff's bound gives
$\Pr_p(|j-x_m|>\epsilon x_m)\le2\ee^{-c_\epsilon x_m}$. Next,
$\binom mj=m^jd_j/j!$ with $d_j=\prod_{i<j}(1-i/m)\in[0,1]$, so
$\Lambda_m(y_m)=I(z)\,\mathbb E_pd_j$ and $w_j=p_jd_j/\mathbb E_pd_j$. For
$|j-x_m|\le\epsilon x_m$, $\log d_j=-j^2/(2m)+O(m^{-1/2})=-\tfrac12y_0(1+O(\epsilon))+o(1)$;
with $d_j\le1$ and the exponentially small $p$-mass outside the window,
$\mathbb E_pd_j=(1+o(1))\ee^{-y_0/2}$ after $\epsilon\to0$. This is the first claim, and the
second follows from $w_j\le p_j/\mathbb E_pd_j$.
\end{proof}

\medskip\noindent\textbf{Part 3. Column asymptotics, alignment, shift.}
By \eqref{eq:zl-nu} with $\tau=\beta$, $y_m=h^2$ and the lemma,
$\nu_m(\beta)=(1+o(1))\,C_{\rm col}\,m^{-1/8}\ee^{-bm+h\sqrt m}$ with
$C_{\rm col}=\kappa_{2\beta}^{1/2}\ee^{-h^2/4}(2\sqrt\pi\,h^{1/2})^{-1/2}$ and
$\kappa_{2\beta}^{1/2}=\exp(\gamma-\alpha^2(1-r^2)/2)$. Since $h^2=\alpha^2(1-r^2)^2/r^2$,
$-\alpha^2(1-r^2)/2-h^2/4=h^2/4-v_2/2$, so this is the constant of the theorem. Put
$A_N=\nu_M(\beta)=\norm{K(\beta)e_M}$. As $\ee^{-bM}=r\ee^{-bN}$ and $\sqrt M-\sqrt N\to0$,
\begin{equation}\label{eq:zl-AN}
 A_N/\varphi_N\to r\,C_{\rm col}>0,\qquad \nu_{M+k}(\beta)/A_N\to r^k\quad(k\ \text{fixed}),
\end{equation}
and by \eqref{eq:zl-B2}, since $\sqrt{M+k}-\sqrt M\le k/(2\sqrt M)$ and $h/(2\sqrt M)\le b/2$ for
large $N$,
\begin{equation}\label{eq:zl-colbound}
 \nu_{M+k}(\beta)/A_N\le C\,\ee^{-bk/2}\qquad(k\ge0,\ N\ \text{large}).
\end{equation}

\smallskip\noindent\emph{Alignment beyond the cut.} Fix $k\ge0$. By \eqref{eq:zl-ent} with
$\tau=2\beta$, $m=M$, $m'=M+k$, $j=M-l$ and $c_{2\beta}=rh$, the ratio of
$\langle e_M,K(2\beta)e_{M+k}\rangle$ to $A_N^2=\langle e_M,K(2\beta)e_M\rangle$ is
\[
 r^k\,\mathbb E_w\Bigl[h^k\sqrt{\tfrac{(M+k)!}{M!}}\,\tfrac{j!}{(j+k)!}\Bigr],
\]
with $w$ the weights of the lemma for $y_m=h^2$, $x_M=h\sqrt M$. By the lemma
$j/(h\sqrt M)\to1$ in $w$-probability, so the bracket tends to $1$; it is at most $2^{3k/2}$ if
$j\ge h\sqrt M/2$ and $M\ge k$, and at most $h^k(M+k)^{k/2}$ otherwise, an event of probability
$\le C\ee^{-c\sqrt M}$. Hence $\langle e_M,K(2\beta)e_{M+k}\rangle/A_N^2\to r^k$, and expanding
the squared norm with \eqref{eq:zl-AN},
\begin{equation}\label{eq:zl-align}
 \Bigl\|\frac{K(\beta)e_{M+k}}{A_N}-r^k\frac{K(\beta)e_M}{A_N}\Bigr\|^2
 =\frac{\nu_{M+k}(\beta)^2-2r^k\langle e_M,K(2\beta)e_{M+k}\rangle+r^{2k}A_N^2}{A_N^2}\to0 .
\end{equation}

\smallskip\noindent\emph{Short-time shift.} Put $\mu=\partial_\tau h_\tau|_{\tau=\beta}=2g\cosh b$, fix
$\xi\ge0$ and let $\theta=\xi/\sqrt N$. For $\eta\in\{1,\tfrac12\}$ and $\tau=\beta-\eta\theta$:
$\kappa_{2\tau}/\kappa_{2\beta}\to1$, $r_\tau^{2M}/r^{2M}=\ee^{2\eta\omega\theta M}$, and by the lemma with
$y_M=h_\tau^2\to h^2$, $\Lambda_M(h_\tau^2)/\Lambda_M(h^2)=(1+o(1))\ee^{2(h_\tau-h)\sqrt M}$ with
$(h_\tau-h)\sqrt M=-\eta\mu\xi+o(1)$. By \eqref{eq:zl-nu},
$\ee^{-2\omega\theta N}\nu_M(\beta-\theta)^2/A_N^2\to\ee^{-2\mu\xi}$ and
$\ee^{-\omega\theta N}\nu_M(\beta-\theta/2)^2/A_N^2\to\ee^{-\mu\xi}$. Since
$\langle K(\beta-\theta)e_M,K(\beta)e_M\rangle=\nu_M(\beta-\theta/2)^2$, expanding the squared norm gives
\begin{equation}\label{eq:zl-shift}
 \Bigl\|\ee^{-\omega\theta N}\frac{K(\beta-\theta)e_M}{A_N}
   -\ee^{-\mu\xi}\frac{K(\beta)e_M}{A_N}\Bigr\|\to0
 \qquad(\theta=\xi/\sqrt N,\ \xi\ \text{fixed}).
\end{equation}

\medskip\noindent\textbf{Part 4. Cut estimates and product localization.}
Put $h'=h_{\beta/2}$, \[\delta=h-2h'=4\alpha\sinh(b/2)(\cosh(b/2)-1)>0.\] Here $\lambda=2\delta/\beta$,
$U=K(\beta/2)$, $U_0=K_0(\beta/2)$, $V=U-U_0$ and $\Theta_N=\norm{U-PU_0P}_1$.
Lemma~\ref{lem:rank-two-path}, applied with $\beta/2$ in place of $\beta$ (so $b/2$ and $h'$ replace
$b$ and $h$) to the constant charge path $q\equiv-1$, gives for $N\ge N_{b/2}$
\[
 \Theta_N\le W_{b/2}\,N^{-1/8}\ee^{-bN/2+h'\sqrt N},\qquad
 \Theta_N^2\le W_{b/2}^2\,N^{-1/8}\ee^{-\delta\sqrt N}\varphi_N=o(\varphi_N).
\]
As $U_0$ commutes with $P$, $\Theta_N$ bounds the trace norms of $PUQ$, $QUP$, $QUQ$ and
$PVP=P(U-PU_0P)P$, and $QVP=QUP$. Because $U$ is symmetric and $\norm\cdot_2\le\norm\cdot_1$,
\begin{equation}\label{eq:zl-tail}
 \Tr(QK(\beta))=\norm{UQ}_2^2=\norm{PUQ}_2^2+\norm{QUQ}_2^2\le2\Theta_N^2,\qquad
 \norm{PV^2P}_1\le\norm{PVP}_1^2+\norm{QVP}_2^2\le2\Theta_N^2 ,
\end{equation}
both $o(\varphi_N)$ (here $PV^2P=(PVP)^2+(QVP)^{\mathsf T}(QVP)$).

\smallskip\noindent\emph{Product localization.} For $N\ge1$ and $0\le\theta\le\beta/2$,
\begin{equation}\label{eq:zl-prod}
 \nu_M(\beta-\theta)\,\nu_N(\theta)\le E_1\,\ee^{\gamma+h}\,\varphi_N\,\ee^{-\lambda\sqrt N\theta}.
\end{equation}
Indeed \eqref{eq:zl-B2} (for the first factor, $\beta-\theta\ge\beta/2$) and \eqref{eq:zl-B1} give the
exponent $-\omega(\beta-\theta)M-\omega\theta N=-bM+\omega\theta\le-bN$, the prefactor
$\ee^\gamma M^{-1/8}\le\ee^\gamma N^{-1/8}$, and
$h_{\beta-\theta}\sqrt M+h_\theta\sqrt N\le h+f(\theta)\sqrt N$, where
$f(\theta)=h_\theta+h_{\beta-\theta}=4\alpha\sinh(b/2)\cosh(\omega\theta-b/2)$. This $f$ is convex on
$[0,\beta/2]$ with $f(0)=h$ and $f(\beta/2)=h-\delta$, so $f(\theta)\le h-\lambda\theta$.

\medskip\noindent\textbf{Part 5. The charged block $X_N$.}
Put $u_N=PK(\beta)e_M/A_N$, $w_N^+=\sum_{k\ge0}r^ke_{M+k}$, $w_N^-=\sum_{j=0}^Nr^{j+1}e_{N-j}$ and
$w_N=w_N^-+w_N^+=\sum_{n\ge0}r^{|n-M|}e_n$. Then
$\norm{w_N^+}^2=(1-r^2)^{-1}$, $\norm{w_N^-}^2\to r^2(1-r^2)^{-1}$, and
\begin{equation}\label{eq:zl-wnorm}
 \norm{w_N}^2\to\frac{1+r^2}{1-r^2}.
\end{equation}

\smallskip\noindent\emph{Boundary vector.} Since $K(\beta)\ge0$ and $e_M=Qe_M$,
$\norm{QK(\beta)e_M}\le\norm{QK(\beta)Q}\le\Tr(QK(\beta))=o(A_N)$ by \eqref{eq:zl-tail}, so
$\norm{u_N}\to1$. Moreover
\begin{equation}\label{eq:zl-lowcoord}
 \langle e_{N-j},u_N\rangle\to0\quad(j\ \text{fixed}),\qquad
 \langle e_n,u_N\rangle\to0\quad(n\ \text{fixed}).
\end{equation}
For the first, by \eqref{eq:zl-B1},
\[
\langle e_{N-j},K(\beta)e_M\rangle
=\langle Ue_{N-j},Ue_M\rangle
\le\nu_{N-j}(\beta/2)\nu_M(\beta/2)
\le C_j\ee^{-bN+2h'\sqrt M}.
\]
Division by $A_N\ge c\varphi_N$ leaves $C_jN^{1/8}\ee^{-\delta\sqrt N+o(1)}\to0$. For the second,
\eqref{eq:zl-ent} with $m=n\le B$, $m'=M$ and $\sqrt{M!}/(M-l)!\le M^{l/2}/\sqrt{(M-l)!}$ gives
$\langle e_n,K(\beta)e_M\rangle\le C_B(1+c_\beta)^{M+B}M^{B/2}/\sqrt{(M-B)!}=\ee^{-(M/2)\log M+O(M)}=o(\varphi_N)$.
Since $\norm{u_N}\le2$ and $\sum_jr^{j+1}<\infty$, dominated convergence gives
\begin{equation}\label{eq:zl-uw}
 \langle u_N,w_N^+\rangle=0,\qquad \langle u_N,w_N^-\rangle\to0,\qquad
 \norm{\mathbf 1_{\{n\le B\}}u_N}\to0\ \ (B\ \text{fixed}).
\end{equation}

\smallskip\noindent\emph{Blocks of $X_N$.} As $K_0(\beta)$ commutes with $P$,
$X_N=P(K(\beta)-K_0(\beta))P+PK(\beta)Q+QK(\beta)P+QK(\beta)Q$, and
$\norm{QK(\beta)Q}_1=\Tr(QK(\beta))=o(A_N)$.

\smallskip\noindent\emph{Crossing block (profile above the cut).} We have
\[
 \frac{PK(\beta)Q}{A_N}-u_N(w_N^+)^{\mathsf T}
 =\sum_{k\ge0}\frac{P\bigl(K(\beta)e_{M+k}-r^kK(\beta)e_M\bigr)}
 {A_N}e_{M+k}^{\mathsf T},
\]
whose trace norm is at most the sum over $k$ of
$\norm{K(\beta)e_{M+k}/A_N-r^kK(\beta)e_M/A_N}$. Each term tends to
$0$ by \eqref{eq:zl-align}, and is at most $C\ee^{-bk/2}+\ee^{-bk}$ by \eqref{eq:zl-colbound}; so
\begin{equation}\label{eq:zl-cross}
 \bigl\|PK(\beta)Q/A_N-u_N(w_N^+)^{\mathsf T}\bigr\|_1\to0 .
\end{equation}

\smallskip\noindent\emph{Return block (profile below the cut).} By $U^2-U_0^2=UV+VU-V^2$,
\[
 P(K(\beta)-K_0(\beta))P=PUVP+PVUP-PV^2P,\qquad PVUP=(PUVP)^{\mathsf T},
\]
The last term is $o(A_N)$ in trace norm by \eqref{eq:zl-tail}. By
\eqref{eq:zl-dom}, $UV=\int_0^{\beta/2}K(\beta-\theta)LK_0(\theta)d\theta$.
Because $e_M^{\mathsf T}K_0(\theta)P=0$, only $e_Me_N^{\mathsf T}$
in $L$ contributes. Substituting $\theta=\xi/\sqrt N$,
\begin{equation}\label{eq:zl-ret}
 \frac{PUVP}{A_N}=g\sqrt{\tfrac MN}\int_0^{\beta\sqrt N/2}a_N(\xi)\,v_N(\xi)^{\mathsf T}d\xi,\quad
 a_N=\ee^{-\omega\theta N}\frac{PK(\beta-\theta)e_M}{A_N},\quad
 v_N=\ee^{\omega\theta N}K_0(\theta)e_N .
\end{equation}
\emph{Limit of $v_N$.} Index $\operatorname{ran}P$ by $j=N-n\in\{0,\dots,N\}$, and let
$\iota_N:\ell^2(\mathbb N_0)\to\operatorname{ran}P$, $\iota_Nx=\sum_{j\le N}x_je_{N-j}$ (a contraction). There
$PHP=\omega(N-j)-g\,\mathcal J_N$, with $\mathcal J_N$ the symmetric
tridiagonal matrix with $(\mathcal J_N)_{j,j+1}=\sqrt{N-j}$, so $v_N(\xi)=\exp(\xi\Gamma_N)e_0$,
$\Gamma_N=\omega\,\mathrm{diag}(j)/\sqrt N+gW_N$, $W_N=\mathcal J_N/\sqrt N$ with entries in $[0,1]$ and column sums
at most $2$. Expanding in $gW_N$ about the diagonal $\omega j/\sqrt N\ge0$, the $\ell$-th term is entrywise
nonnegative, moves the index by at most $\ell$, and has $\ell^1$-norm at most
$\ee^{\omega\xi\ell/\sqrt N}(2g\xi)^\ell/\ell!$. Each term converges to the corresponding term for the
adjacency matrix $J$ of the half-line $\mathbb N_0$, and the bounds are summable uniformly in $N\ge\xi^2$. Hence
\begin{equation}\label{eq:zl-vlim}
 \norm{v_N(\xi)-\iota_Nv(\xi)}\to0,\quad v(\xi)=\exp(g\xi J)e_0,\qquad \norm{v(\xi)}\le\ee^{2g\xi}\quad(\norm J\le2).
\end{equation}
By \eqref{eq:zl-shift}, $\norm{a_N(\xi)-\ee^{-\mu\xi}u_N}\to0$. So the integrand of \eqref{eq:zl-ret} differs from
$\ee^{-\mu\xi}u_N(\iota_Nv(\xi))^{\mathsf T}$ by a rank-one operator whose trace norm tends to $0$ for each $\xi$. It is dominated
by $C(\ee^{-\lambda\xi}+\ee^{-(\mu-2g)\xi})$: by \eqref{eq:zl-dom}, $\norm{a_N}\norm{v_N}\le\nu_M(\beta-\theta)\nu_N(\theta)/A_N\le C\ee^{-\lambda\xi}$
by \eqref{eq:zl-prod} and $A_N\ge c\varphi_N$, and $\norm{\ee^{-\mu\xi}u_N(\iota_Nv(\xi))^{\mathsf T}}_1\le2\ee^{-(\mu-2g)\xi}$, where
$\mu-2g=2g(\cosh b-1)>0$. Dominated convergence (the integrand extended by $0$ beyond $\beta\sqrt N/2$) and $\sqrt{M/N}\to1$ give
$\|PUVP/A_N-u_N(\iota_Nw^\infty)^{\mathsf T}\|_1\to0$ with $w^\infty=g\int_0^\infty\ee^{-\mu\xi}v(\xi)d\xi=g(\mu-gJ)^{-1}e_0$ (Neumann series,
$\norm{gJ}\le2g<\mu$). The vector $w_j=r^{j+1}$ is square summable and solves $(\mu-gJ)w=ge_0$, that is,
$\mu w_0-gw_1=g$ and $\mu w_j-g(w_{j-1}+w_{j+1})=0$ for $j\ge1$, because $\mu=g(r+r^{-1})$; so $w^\infty_j=r^{j+1}$ and
$\iota_Nw^\infty=\sum_{j\le N}r^{j+1}e_{N-j}=w_N^-$, whence
\begin{equation}\label{eq:zl-retfinal}
 \bigl\|PUVP/A_N-u_N(w_N^-)^{\mathsf T}\bigr\|_1\to0,\qquad
 \bigl\|PVUP/A_N-w_N^-u_N^{\mathsf T}\bigr\|_1\to0 .
\end{equation}

\smallskip\noindent\emph{Assembly.} By \eqref{eq:zl-cross}, \eqref{eq:zl-retfinal} and the block decomposition,
\begin{equation}\label{eq:zl-X}
 X_N/A_N=u_Nw_N^{\mathsf T}+w_Nu_N^{\mathsf T}+Y_N,\qquad \norm{Y_N}_1\to0 .
\end{equation}
By \eqref{eq:zl-sym}, $\norm{u_N}\to1$ and \eqref{eq:zl-wnorm}, $\norm{X_N}_1/A_N\to2\sqrt{(1+r^2)/(1-r^2)}$. By \eqref{eq:zl-uw},
$\Tr X_N/A_N=2\langle u_N,w_N\rangle+\Tr Y_N\to0$, so $\Tr X_N=o(A_N)$. For fixed $B$ let
$R=\mathbf 1_{\{n>B\}}$. Then $(1-R)u_N\to0$ by \eqref{eq:zl-uw}, $(1-R)w_N^+=0$ for $M>B$, and $(1-R)w_N^-\to0$ (its
coordinates $r^{N-n+1}$, $n\le B$, tend to $0$). Since $X-RXR=(1-R)X+RX(1-R)$ and the trace norms of
$(1-R)(xy^{\mathsf T}+yx^{\mathsf T})$ and $(xy^{\mathsf T}+yx^{\mathsf T})(1-R)$ are at most $\norm{(1-R)x}\norm y+\norm{(1-R)y}\norm x$,
\begin{equation}\label{eq:zl-pinch}
 \norm{X_N-RX_NR}_1=o(A_N).
\end{equation}

\medskip\noindent\textbf{Part 6. Normalization, one site, and the support $S$.}
Let $\Delta=\rho-\sigma_N$, $Z_N=\Tr\ee^{-\beta Ph_xP}$ and $\mathcal D=\ee^{-\beta h_x}-\ee^{-\beta Ph_xP}$. By
\eqref{eq:zl-blocks} and $\Tr X_N=o(A_N)$, $Z_1-Z_N=\Tr\mathcal D=o(A_N)$, and
\[
 \Delta=\frac{\mathcal D}{Z_1}+\ee^{-\beta Ph_xP}\Bigl(\frac1{Z_1}-\frac1{Z_N}\Bigr),\qquad
 \Bigl\|\ee^{-\beta Ph_xP}\Bigl(\frac1{Z_1}-\frac1{Z_N}\Bigr)\Bigr\|_1=\frac{|Z_1-Z_N|}{Z_1}=o(A_N).
\]
The blocks in \eqref{eq:zl-blocks} are orthogonal, so $\norm{\mathcal D}_1/A_N\to4\sqrt{(1+r^2)/(1-r^2)}$, and with
\eqref{eq:zl-AN}
\begin{equation}\label{eq:zl-onesite}
 \frac{\norm{\Delta}_1}{\varphi_N}\to\frac{4r\,C_{\rm col}}{Z_1}\sqrt{\frac{1+r^2}{1-r^2}}=\frac{C_\infty(s)}s .
\end{equation}
For fixed $B$ let $R_B=\mathbf 1_{\{n_x>B\}}$ (identity on the electronic space). By \eqref{eq:zl-blocks}, \eqref{eq:zl-pinch} and the
same argument for the normalization term (its pinching error is at most $2|Z_1-Z_N|/Z_1$),
\begin{equation}\label{eq:zl-pinchone}
 \norm{\Delta-R_B\Delta R_B}_1=o(A_N).
\end{equation}

\emph{Upper bound.} Telescoping, $\rho^{\otimes s}-\sigma_N^{\otimes s}=\sum_{x=1}^s\rho^{\otimes(x-1)}\otimes\Delta\otimes\sigma_N^{\otimes(s-x)}$,
so $D_N(S)\le s\norm{\Delta}_1$ by \eqref{eq:zl-D}.

\emph{Lower bound.} Put $T=\rho^{\otimes s}-\sigma_N^{\otimes s}$ and expand with $\sigma_N=\rho-\Delta$. The terms with $\Delta$
in exactly one factor give $Y=\sum_x\Delta_{(x)}\otimes\rho^{\otimes(s-1)}$ ($\Delta$ at position $x$). A term with
$\Delta$ in $k\ge2$ factors has trace norm at most $\norm{\Delta}_1^k\le2^{k-2}\norm\Delta_1^2$ (as $\norm\Delta_1\le2$), and there are
$\binom sk$ of them, so $\norm{T-Y}_1\le3^s\norm{\Delta}_1^2=O(\varphi_N^2)=o(\varphi_N)$ by \eqref{eq:zl-onesite}. Put
$\bar R_B=1-R_B$ and $p_B=\Tr(\bar R_B\rho)$. The projections $\Pi_x=R_B$ on site $x$ tensored with $\bar R_B$ on the other sites are
mutually orthogonal, so pinching gives $\norm T_1\ge\sum_x\norm{\Pi_xT\Pi_x}_1$, and
$\norm{\Pi_xT\Pi_x}_1\ge\norm{\Pi_xY\Pi_x}_1-\norm{T-Y}_1$. In $\Pi_xY\Pi_x$ the term with $\Delta$ at $x$ is $R_B\Delta R_B$ on site $x$
tensored with $\bar R_B\rho\bar R_B$ elsewhere, of trace norm $\norm{R_B\Delta R_B}_1\,p_B^{\,s-1}$. A term with $\Delta$ at another
site $x'$ has trace norm at most $\norm{\bar R_B\Delta\bar R_B}_1=\norm{\bar R_B(\Delta-R_B\Delta R_B)\bar R_B}_1=o(A_N)$ by
\eqref{eq:zl-pinchone}, the other factors $R_B\rho R_B$, $\bar R_B\rho\bar R_B$ having trace norm at most $1$. With
$\norm{R_B\Delta R_B}_1\ge\norm\Delta_1-o(A_N)$,
\[
 D_N(S)\ge s\,p_B^{\,s-1}\norm{\Delta}_1-o(\varphi_N).
\]
Dividing by $\varphi_N$ and using \eqref{eq:zl-onesite},
$p_B^{\,s-1}C_\infty(s)\le\liminf D_N(S)/\varphi_N\le\limsup D_N(S)/\varphi_N\le C_\infty(s)$. As $B\to\infty$, $p_B\to1$
because $\rho$ is a state, so $D_N(S)/\varphi_N\to C_\infty(s)$.
\end{proof}

\section{Proof of the zero-hopping rate}\label{app:zero-rate-proof}

\emph{Constants.} Take $g>0$ (everything depends on $|g|$ only). Write $r=e^{-b}$, $\alpha=g/\omega$, $c=\alpha(1-r)$, $a=c^2/r$, $h_-=2\alpha\sinh(b/2)=\sqrt a$, $h=2\alpha\sinh b$, $\delta=h-2h_-=4\alpha\sinh(b/2)(\cosh(b/2)-1)>0$, $\lambda=2\delta/\beta$, $Z=2(1+e^\gamma)/(1-r)$, $W=\sqrt{(1+r^2)/(1-r^2)}$, $C_d=e^{\gamma-\alpha^2(1-r)}$, $E=\frac{\pi^{1/4}}2h_-^{-1/4}$, $J_*=(4e\delta)^{-1/4}$, $M=N+1$ (so $m$ below is $M$). The constant $C_{\rm col}$ of Theorem~\ref{thm:zero-limit} equals $e^{\gamma-\alpha^2(1-r^2)/2-h^2/4}/(\sqrt2\pi^{1/4}h^{1/4})$, because $h^2=\alpha^2(r^{-1}-r)^2$. The constants of the theorem are
{\allowdisplaybreaks[1]
\begin{gather}
T_c=\frac{C_dre^{2\sqrt a}}{1-e^{-b/2}},\ \ T_n=\frac r{1-r},\ \ T=T_c+T_n,\notag\\ D=2W_b+2J_*T_n,\ \ C_{z,{\rm up}}=4\beta gC_d+2T,\ \ C_{z,{\rm lo}}=C_{z,{\rm up}}+\tfrac2{1-r},\notag\\[2pt]
d_0=2g\cosh b,\ \ d_*=2g\cosh\tfrac b2,\ \ d_s=\tfrac{2h_-}\beta,\notag\\ \eta_0=d_0-2g,\ \ \eta_1=d_0-d_s,\ \ \eta_2=d_*-d_s,\ \ H_2=h\omega^2,\notag\\[2pt]
B_{\rm up}=640h_-^{-3/2},\ \ S_0=\tfrac32h^2+\tfrac{16}3h^3+h,\ \ B_{\rm d}=e^{h^2/2}(S_0+B_{\rm up}),\notag\\ B_{\rm I}=\frac{1+\pi^5/512}{h_-},\ \ B=B_{\rm d}+B_{\rm I}+B_{\rm d}B_{\rm I},\notag\\[2pt]
B_J=2e^{h^2/2}B_{\rm up},\ \ B_A=B+\tfrac12(1+B)he^h,\notag\\ N_{\rm up}=\Big\lceil\max\Big\{1,4^{16},h_-^{-2},(4h)^2,(2B)^{16},(h/b)^2,\frac{4a}{b^2}\Big\}\Big\rceil,\notag\\[2pt]
\mathcal M=\omega+\tfrac{g^2}\omega+\tfrac{hd_0}2+\tfrac{d_0}{4h_-},\notag\\ L_*^2=12Be^{\beta\mathcal M}+4\beta(\mathcal Me^{\beta\mathcal M}+d_0)+\tfrac{3\sqrt2}2\beta^2H_2,\notag\\[2pt]
q_*=\tfrac{d_0+2g}2,\ \ \zeta=\tfrac{\eta_0}2,\ \ \varsigma=\min\Big\{\tfrac\beta2,\tfrac1\omega\log\tfrac{q_*}{2g}\Big\},\notag\\ C_{\rm sup}=e^{\gamma/2+h_-^2/2},\ \ K_+=\frac{\sqrt{4B+2B_J+h+2+2/h}}{(1-e^{-b/2})^2},\notag\\[2pt]
K_-=g\sqrt2L_*C_{\rm sup}\Big[\frac1{\eta_2}+\frac1{\beta\eta_2^2}\Big]\notag\\ +g\sqrt2\Big[\frac{2(q_*^2+\omega q_*)}{\zeta^3}+\frac{q_*}{\zeta^2}+\frac{C_{\rm sup}}{\varsigma\eta_1^2}+\frac1{\varsigma\eta_0^2}\Big]+\frac g{\eta_0}+\frac{2g}{\beta\eta_0^2},\notag\\[2pt]
\lambda_*=\frac{2(h_--2h_{\beta/4})}{\beta/2},\ \ h_{\beta/4}=2\alpha\sinh\tfrac b4,\ \ B_*=\frac{4\sqrt2g}{\lambda_*}\frac{\pi^{1/4}}{2h_{\beta/4}^{1/4}}e^{\gamma/2+h_-^2+h_-},\notag\\[2pt]
K_{\rm up}(s)=\frac sZ\Big[4WrC_{\rm col}B_A+4rC_{\rm col}(1+B_A)(K_++K_-)+2B_*^2+\frac{2T}\delta+\frac{2\sqrt2C_{z,{\rm up}}e^{2\sqrt a}}{\delta^2}\Big],\notag\\ H_z=\frac{C_{z,{\rm up}}}Z\sqrt2e^{\sqrt a}\Big(\frac{11}{8e\delta}\Big)^{11/8},\notag\\[2pt]
B_{\rm lo}=640h^{-3/2},\ \ B_1=2e^{4h^2}B_{\rm lo},\ \ A_0=\tfrac32h^2+\tfrac{16}3h^3+B_{\rm lo}+\tfrac1h,\notag\\ C_s=e^{\gamma/2+h^2/2},\ \ C_2=\frac{2h\omega^2}{\sinh^2(b/2)},\notag\\[2pt]
\varrho_0=4b,\ \ C_\varrho=C_d\frac2{1-r}\exp\Big[\frac{c^2(e^{-2\varrho_0}+e^{2\varrho_0})}{r(1-r)}\Big],\notag\\ C_Q=\frac{\max\{16T,\,8\sqrt{C_dT_c}\}}{C_{\rm col}\delta^2}+\frac{C_\varrho}{bC_{\rm col}},\notag\\[2pt]
C_G=\frac{2eEe^{\gamma+h^2/2}}{C_{\rm col}},\ \ C_t=\frac{2Ee^{\gamma+h^2/2+b/2}}{C_{\rm col}},\ \ C_{\rm out}=1+\tfrac1h+B_1+C_QC_G,\notag\\[2pt]
C_{\rm in}=\frac2{eb^2}+\frac{2gW}{\beta\eta_0^2}+\frac{4g^2W}{\eta_0^2}\notag\\ +gWC_s\Big[\frac{B_1}{\eta_1}+\frac{3d_0+g^2/\omega}{\eta_1^2}+\frac{2C_2}{\eta_1^3}\Big]+\frac{gWC_sC_QC_t}{\eta_2},\notag\\[2pt]
C_{\rm sum}=\frac{W^2}b+\frac{C_{\rm out}}{1-r^2}+C_{\rm in},\ \ C_{\rm zrel}=\frac{12e^bC_{z,{\rm lo}}}{C_{\rm col}\delta^3},\notag\\ C_{\rm local}=A_0+1+\frac{C_{\rm sum}}{W^2}+\frac{C_{\rm zrel}}{4W},\notag\\[2pt]
C_\rho=\frac{64Te^{2a/b+b}}{bZ},\ \ C_F=e^{h^2/(2b)},\notag\\ K_{\rm lo}(s)=sCC_{\rm local}+s(s-1)C_\rho(C+D)+\tfrac e2s^2D^2C_F,\qquad K_{\rm up}(s)\ \text{as above},\notag\\[2pt]
N_{\rm lo}(s)=\Big\lceil\max\Big\{4,h^{-2},(4h)^2,4^{16},(2B_{\rm lo})^4,(2A_0)^{16},\notag\\\Big(\frac{4b}\delta\Big)^{16/7},h^{16/7},16\Big[\Big\lceil\frac{4a}{b^2}\Big\rceil+2\Big],(sDC_F)^{16}\Big\}\Big\rceil .
\label{eq:zr-const}\end{gather}
}
Here $W_b$ is the constant of Lemma~\ref{lem:rank-two-path} (it equals $4\sqrt2gEe^{\gamma+h^2+h}/\lambda+J_*T_c$) and $K_{\rm up}(s)=sK_{\rm up}(1)$. Every constant is an upper bound of the quantity that it controls, and the proofs below use only the inequalities that are displayed; some are not sharp.

\medskip\noindent\textbf{Plan.} Parts 1 and 2 prove \eqref{eq:zr-Z-exp}, \eqref{eq:zr-Z}, \eqref{eq:zr-U} and $\|\Delta\|_1\le DF_N$; Part 3 proves \eqref{eq:zr-L}; Part 4 proves the expansions \eqref{eq:zr-sharp} and \eqref{eq:zr-sharp-loc}; Part 5 passes from one site to $s$ sites and proves the theorem. The column and diagonal bounds of Part 1 are used in all of them.

\medskip\noindent\textbf{Part 1. Bessel tilts, columns and the diagonal.}
Throughout, $K(\tau)=e^{-\tau H}$ with $H=\omega n-g(\mathsf a+\mathsf a^*)$ on $\ell^2(\mathbb N)$, $e_n$ is the number basis, $M=N+1$, $P=\mathbf 1_{n\le N}$, $Q=1-P$, and $\nu_n(\tau)=\|K(\tau)e_n\|$. The entries $K(\tau)_{nn'}$ are nonnegative by \eqref{eq:zl-ent}, and $h_\tau=2\alpha\sinh\omega\tau$ is increasing and convex, with $h_\beta=h$, $h_{\beta/2}=h_-$. Put $\mathcal I(x)=\sum_{j\ge0}x^{2j}/(j!)^2$ (this is $I(x^2)$ of Part~2 of the proof of Theorem~\ref{thm:zero-limit}); then $\mathcal I(x)\le e^{2x}$, and $\mathcal I(x)=\frac1\pi\int_0^\pi e^{2x\cos y}dy$.

\begin{lemma}[Bessel and tilts]\label{lem:zr-bessel}
\textup{(a)} $\mathcal I(x)\ge\frac{e^{2x}}{2\sqrt{\pi x}}(1-e^{-x})$, hence $\mathcal I(x)\ge e^{2x}/(10\sqrt x)$ for $x\ge1$. \textup{(b)} $\mathcal I(x)\le\frac{e^{2x}}{2\sqrt{\pi x}}(1+\frac{\pi^5}{512x})$. \textup{(c)} Let $x\ge1$, $0<\epsilon\le\frac14$, and let $J$ have law $\mathbb P_x(J=j)=x^{2j}/((j!)^2\mathcal I(x))$. Then $\mathbb P_x(|J-x|>\epsilon x)\le20\sqrt x\,e^{-\epsilon^2x/4}\le640\,x^{-3/2}\epsilon^{-4}$.
\end{lemma}
\begin{proof}
Write $\mathcal I(x)=\frac{e^{2x}}\pi\int_0^\pi e^{-2x(1-\cos y)}dy$. (a) Use $1-\cos y\le y^2/2$ and $\operatorname{erf}(w)\ge1-e^{-w^2}$: the integral is at least $\int_0^\pi e^{-xy^2}dy\ge\frac{\sqrt\pi}{2\sqrt x}(1-e^{-\pi^2x})$. For $x\ge1$, $(1-e^{-1})/(2\sqrt\pi)>\frac1{10}$. (b) On $[0,\pi]$ one has $0\le\tau(y):=y^2-2(1-\cos y)\le y^4/12$ and $1-\cos y\ge2y^2/\pi^2$. Since $e^{x\tau}-1\le x\tau e^{x\tau}$ and $e^{-xy^2}e^{x\tau}=e^{-2x(1-\cos y)}\le e^{-4xy^2/\pi^2}$, the integral is at most $\int_0^\infty e^{-xy^2}dy+\frac x{12}\int_0^\infty y^4e^{-4xy^2/\pi^2}dy=\frac{\sqrt\pi}{2\sqrt x}\big(1+\frac{\pi^5}{512x}\big)$, using $\int_0^\infty y^4e^{-\kappa y^2}dy=3\sqrt\pi/(8\kappa^{5/2})$. (c) $\mathbb E\,e^{tJ}=\mathcal I(xe^{t/2})/\mathcal I(x)\le10\sqrt x\,e^{2x(e^{t/2}-1)}$ by (a) and $\mathcal I\le e^{2\,\cdot}$. Chernoff at $e^{t/2}=1\pm\epsilon$ gives $\mathbb P(J\ge(1+\epsilon)x)\le10\sqrt x\,e^{-2x\int_0^\epsilon\log(1+u)du}\le10\sqrt x\,e^{-11\epsilon^2x/12}$, since $\log(1+u)\ge u-u^2/2$ and $\epsilon\le\frac14$, and $\mathbb P(J\le(1-\epsilon)x)\le10\sqrt x\,e^{-\epsilon^2x}$, since $(1-\epsilon)\log(1-\epsilon)+\epsilon\ge\epsilon^2/2$. Finally $e^{-y}\le2/y^2$ with $y=\epsilon^2x/4$.
\end{proof}

\begin{lemma}[Columns]\label{lem:zr-columns}
Let $n\ge N_{\rm up}$, $t\in[\beta/2,\beta]$, $\epsilon=n^{-1/8}$, $x=h_t\sqrt n$, $\phi(t)=2tg^2/\omega-\alpha^2(1-e^{-2\omega t})$. Then
\begin{equation}\label{eq:zr-col}
\nu_n(t)^2=C(t)^2\,n^{-1/4}e^{-2\omega tn+2h_t\sqrt n}\,(1+\theta_{n,t}),\qquad C(t)^2=\frac{e^{\phi(t)-h_t^2/2}}{2\sqrt\pi h_t^{1/2}},\qquad|\theta_{n,t}|\le B\epsilon\le\tfrac12n^{-1/16},
\end{equation}
and $C(\beta)=C_{\rm col}$. For $t=\beta$ and $n\ge\max\{4,h^{-2},(4h)^2,4^{16},(2B_{\rm lo})^4,(2A_0)^{16}\}$ one also has $\theta_{n,\beta}\ge-A_0\epsilon$.
Consequently, for $N\ge N_{\rm up}$ and $A_N=\nu_M(\beta)$,
\begin{equation}\label{eq:zr-AN}
A_N\le rC_{\rm col}F_N\,[1+B_AN^{-1/8}],
\end{equation}
and for $N\ge N_{\rm lo}(1)$ and $z=M^{-1/16}$,
\begin{equation}\label{eq:zr-ANlow}
A_N\ge rC_{\rm col}F_N\,[1-(A_0+1)z]\ \ge\ \tfrac14rC_{\rm col}F_N .
\end{equation}
Moreover, for every $\tau\ge\beta/4$ and $m\ge1$,
\begin{equation}\label{eq:zr-B14}
\nu_m(\tau)\le E_{1/4}e^{\tau g^2/\omega}m^{-1/8}e^{-\omega\tau m+h_\tau\sqrt m},\qquad E_{1/4}=\tfrac{\pi^{1/4}}2h_{\beta/4}^{-1/4}.
\end{equation}
\end{lemma}
\begin{proof}
By \eqref{eq:zl-nu}, $\nu_n(t)^2=e^{\phi(t)}e^{-2\omega tn}\Lambda_n(h_t^2)$, and $\Lambda_n(h_t^2)=\sum_j\frac{(h_t^2n)^j}{(j!)^2}d_j=\mathcal I(x)\,\mathbb E_xd_J$ with $d_j=\prod_{i<j}(1-i/n)\in[0,1]$. On $G=\{|j-x|\le\epsilon x\}$ one has $j/n\le\frac54h/\sqrt n\le\frac12$ (as $\sqrt n\ge4h$), so by $-y-y^2\le\log(1-y)\le-y$,
\[-\frac{j^2}{2n}-\frac{j^3}{3n^2}\le\log d_j\le-\frac{j^2}{2n}+\frac j{2n},\qquad\Big|\frac{j^2}{2n}-\frac{h_t^2}2\Big|\le\frac54h^2\epsilon,\quad\frac{j^3}{3n^2}\le\frac23h^3\epsilon,\quad\frac j{2n}\le h\epsilon ,\]
so $|\log d_j+h_t^2/2|\le S_0\epsilon$ on $G$ (note $\frac54h^2+\frac23h^3+h\le S_0$). Since $e^u$ is $1$-Lipschitz on $(-\infty,0]$, $d_j\in[0,1]$, and Lemma~\ref{lem:zr-bessel}(c) (with $h_t\ge h_-$, $\epsilon^{-4}=\sqrt n$) gives $\mathbb P_x(G^c)\le640h_-^{-3/2}n^{-1/4}\le B_{\rm up}\epsilon$, we get $|\mathbb E_xd_J-e^{-h_t^2/2}|\le(S_0+B_{\rm up})\epsilon$; multiplying by $e^{h_t^2/2}\le e^{h^2/2}$, $\mathbb E_xd_J=e^{-h_t^2/2}(1+\theta_{\rm d})$ with $|\theta_{\rm d}|\le B_{\rm d}\epsilon$. By Lemma~\ref{lem:zr-bessel}(a),(b) and $e^{-x}\le1/x$, $\mathcal I(x)=\frac{e^{2x}}{2\sqrt{\pi x}}(1+\theta_{\rm I})$ with $|\theta_{\rm I}|\le(1+\frac{\pi^5}{512})/x\le B_{\rm I}\epsilon$. Hence \eqref{eq:zr-col} with $|\theta|\le B\epsilon$, and $(2B)^{16}\le n$ gives $B\epsilon\le\frac12n^{-1/16}$. At $t=\beta$, $C(\beta)=C_{\rm col}$ because $\phi(\beta)-h^2/2=2\gamma-\alpha^2(1-r^2)-h^2/2$ and $h^2=\alpha^2(1-r^2)^2/r^2$ turn the formula for $C_{\rm col}^2$ in Theorem~\ref{thm:zero-limit} into this number. For the lower bound at $t=\beta$ only the left inequality for $\log d_j$ is needed: on $G$, $d_j\ge e^{-h^2/2}e^{-\lambda_1\epsilon}\ge e^{-h^2/2}(1-\lambda_1\epsilon)$ with $\lambda_1=\frac32h^2+\frac{16}3h^3$, while $\mathbb P_x(G^c)\le B_{\rm lo}\epsilon^2\le\frac12$ (Lemma~\ref{lem:zr-bessel}(c) with $h_t=h$ and $(2B_{\rm lo})^4\le n$). Hence $\mathbb E_xd_J\ge e^{-h^2/2}(1-\lambda_1\epsilon)(1-B_{\rm lo}\epsilon^2)\ge e^{-h^2/2}(1-(\lambda_1+B_{\rm lo})\epsilon)$. Also $\theta_{\rm I}\ge-e^{-x}\ge-\epsilon/h$, and $A_0\epsilon\le\frac12$ (from $(2A_0)^{16}\le n$), so $1+\theta_{n,\beta}\ge(1-\epsilon/h)(1-(\lambda_1+B_{\rm lo})\epsilon)\ge1-A_0\epsilon$.

For \eqref{eq:zr-AN}: $\sqrt{1+\theta}\le1+B\epsilon/2$ and $M^{-1/8}e^{-bM+h\sqrt M}=rF_N(N/M)^{1/8}e^{h(\sqrt M-\sqrt N)}\le rF_Ne^{h/(2\sqrt N)}$, $e^y\le1+ye^y$ and $N^{-1/2}\le N^{-1/8}$ give $B_A$. For \eqref{eq:zr-ANlow}: $(N/M)^{1/8}\ge1-1/M$, $e^{h(\sqrt M-\sqrt N)}\ge1$, $\epsilon=z^2\le z$, $1/M\le z$; the last inequality uses $(2A_0)^{16}\le N_{\rm lo}$, i.e. $A_0z\le\frac12$, and $z\le\frac14$ (from $4^{16}$). For \eqref{eq:zr-B14}: $\nu_m^2=\kappa_{2\tau}r_\tau^{2m}\Lambda_m(h_\tau^2)\le e^{2\tau g^2/\omega}e^{-2\omega\tau m}\mathcal I(h_\tau\sqrt m)$ and $\mathcal I(x)\le\frac{\sqrt\pi}4x^{-1/2}e^{2x}$, the bound on $I$ used for \eqref{eq:zl-B2}.
\end{proof}

\begin{lemma}[Diagonal]\label{lem:zr-diag}
$K(\beta)_{nn}\le C_dr^ne^{2\sqrt{an}}$ for all $n$, $K(\beta)_{nn'}^2\le K(\beta)_{nn}K(\beta)_{n'n'}$, and for every integer $n_0\ge4a/b^2$,
\begin{equation}\label{eq:zr-tail}
\sum_{n\ge n_0}K(\beta)_{nn}\le\frac{C_d\,r^{n_0}e^{2\sqrt{an_0}}}{1-e^{-b/2}}\quad\text{and}\quad\sum_{n\ge N-\ell+1}K(\beta)_{nn}\le T_c\,r^{N-\ell}e^{2\sqrt{aN}}\quad(N-\ell+1\ge4a/b^2,\ \ell\ge1).
\end{equation}
In particular $\Tr(QK(\beta))\le T_cr^Ne^{2\sqrt{aM}}$ for $N\ge4a/b^2$.
\end{lemma}
\begin{proof}
By \eqref{eq:zl-ent} with $m=m'=n$, $\tau=\beta$, and $j=n-l$: $K(\beta)_{nn}=C_dr^n\sum_j\binom nj\frac{a^j}{j!}\le C_dr^n\mathcal I(\sqrt{an})\le C_dr^ne^{2\sqrt{an}}$, since $\binom nj\le n^j/j!$ and $c^2/r=a$. The second statement is positive semidefiniteness of $K(\beta)$. The ratio of consecutive terms of $f(n)=C_dr^ne^{2\sqrt{an}}$ is $\le e^{-b}e^{\sqrt{a/n}}\le e^{-b/2}$ for $n\ge4a/b^2$; this gives the first claim. For the second take $n_0=N-\ell+1\le N$: $f(n_0)\le C_dr\,r^{N-\ell}e^{2\sqrt{aN}}$, and $C_dr/(1-e^{-b/2})=T_ce^{-2\sqrt a}\le T_c$. For the last claim take $n_0=M$ in the first form.
\end{proof}

\begin{lemma}[One-site upper bound]\label{lem:zr-D}
For $N\ge N_{\rm up}$ one has $\|\Delta\|_1\le(W_b+J_*T_n)F_N\le DF_N$.
\end{lemma}
\begin{proof}
Let $\mathcal D=e^{-\beta h_x}-e^{-\beta Ph_xP}\cong Qr^n\oplus Qr^n\oplus X_N\oplus X_N$ by \eqref{eq:zl-blocks}, so $Z-Z_N=\Tr\mathcal D\le\|\mathcal D\|_1$. Write $\Delta=\mathcal D/Z+e^{-\beta Ph_xP}(1/Z-1/Z_N)$; the second term has trace norm $(Z-Z_N)/Z\le\|\mathcal D\|_1/Z$. Hence $\|\Delta\|_1\le\frac4Z[\|Qr^n\|_1+\|X_N\|_1]$, and $4/Z<1$ because $Z>4$. Now $\|Qr^n\|_1=r^M/(1-r)=T_ne^{-bN}$, and $e^{-bN}=F_NN^{1/8}e^{-h\sqrt N}\le F_N\sup_{y>0}y^{1/4}e^{-\delta y}=J_*F_N$ (take $y=\sqrt N$, $h\ge\delta$). Finally $\|X_N\|_1\le W_bF_N$ by Lemma~\ref{lem:rank-two-path} applied with the constant charge path $q\equiv-1$, valid for $N\ge N_b$ and $N_b\le N_{\rm up}$.
\end{proof}

\medskip\noindent\textbf{Part 2. The upper bound.}
Let $N\ge N_{\rm up}$, $z=M^{-1/16}$ and $\epsilon=M^{-1/8}=z^2$. Then $N^{-1/2}\le\epsilon\le z\le N^{-1/16}$, $B\epsilon\le\frac12$ and $h\le b\sqrt M$. Let $L=g\sqrt M(e_Me_N^{\mathsf T}+e_Ne_M^{\mathsf T})$, $H_0=H+L$ (it cuts the link between $N$ and $M$, so $H_0$ commutes with $P$) and $K_0(\tau)=e^{-\tau H_0}$, as in \eqref{eq:zl-blocks} and \eqref{eq:zl-dom}. Thus $0\le K_0\le K$ entrywise, $\|K_0(\tau)e_m\|\le\nu_m(\tau)$, $K(\tau)-K_0(\tau)=\int_0^\tau K(\tau-\theta)LK_0(\theta)\,d\theta$, $X_N=K(\beta)-PK_0(\beta)P$, and $\mathcal D:=e^{-\beta h_x}-e^{-\beta Ph_xP}\cong Qr^n\oplus Qr^n\oplus X_N\oplus X_N$. Write $K=K(\beta)$, $U=K(\beta/2)$, $U_0=K_0(\beta/2)$ and $\Xi=U-U_0=\int_0^{\beta/2}K(\tfrac\beta2-\theta)LK_0(\theta)\,d\theta$. Put
\[
\begin{gathered}\Phi=Ke_M/A_N,\quad\Phi_d=Ke_{M+d}/A_N,\quad u=P\Phi,\\ w^+=\sum_{d\ge0}r^de_{M+d},\quad w^-=\sum_{j=0}^Nr^{j+1}e_{N-j},\quad w=w^++w^-.\end{gathered}
\]
Then $\|\Phi\|=\nu_M(\beta)/A_N=1$, $\|u\|\le1$, and since $w^\pm$ have disjoint supports, $\|w\|^2\le\frac1{1-r^2}+\frac{r^2}{1-r^2}=W^2$.

\emph{Reduction.} Since $U_0P=PU_0$, $K=U^2$ and $K_0(\beta)=U_0^2=(U-\Xi)^2$, we get $PK_0(\beta)P=PKP-PU\Xi P-P\Xi UP+P\Xi^2P$; with $K-PKP=PKQ+QKP+QKQ$ this reads
\begin{equation}\label{eq:zr-X}
X_N=Y+Y^{\mathsf T}-P\Xi^2P+QKQ,\qquad Y=PKQ+PU\Xi P .
\end{equation}

\begin{lemma}[Outward columns]\label{lem:zr-out}
For $d\ge0$, $\|\Phi_d-r^d\Phi\|\le c_+(1+d)e^{-bd/2}z$ with $c_+^2=4B+2B_J+h+2+2/h$. Hence $\|PKQ/A_N-u(w^+)^{\mathsf T}\|_1\le K_+z$.
\end{lemma}
\begin{proof}
(a) Apply \eqref{eq:zr-col} at $t=\beta$ to $n=M+d$ and $n=M$ (so $\epsilon_{M+d}\le\epsilon$ and $C(\beta)$ cancels). Using $(M/(M+d))^{1/4}\le1$, $\frac{1+y}{1-y}\le1+4y$ for $y\le\frac12$ and $\sqrt{M+d}-\sqrt M\le\frac d{2\sqrt M}$,
\[\|\Phi_d\|^2=\frac{\nu_{M+d}(\beta)^2}{\nu_M(\beta)^2}\le r^{2d}(1+4B\epsilon)e^{hd/\sqrt M}.\]
(b) By \eqref{eq:zl-ent} with $\tau=2\beta$ ($r_{2\beta}=r^2$, $c_{2\beta}=\alpha(1-r^2)=rh$), $m=M$, $m'=M+d$ and $j=M-l$,
\[\begin{gathered}\langle\Phi,\Phi_d\rangle=\frac{\langle e_M,K(2\beta)e_{M+d}\rangle}{\langle e_M,K(2\beta)e_M\rangle}=(rh)^d\sqrt{\tfrac{(M+d)!}{M!}}\;\mathbb E_w\Big[\frac{j!}{(j+d)!}\Big],\\\qquad \mathbb P_w(j)\propto\frac{h^{2j}}{(M-j)!\,(j!)^2}\propto\frac{x^{2j}}{(j!)^2}\,d_j,\end{gathered}\]
where $x=h\sqrt M$ and $d_j=\prod_{i<j}(1-i/M)\in[0,1]$. Let $G=\{|j-x|\le\epsilon x\}$. On $G$, $j\le(1+\epsilon)h\sqrt M$, so with $\sqrt{(M+d)!/M!}\ge M^{d/2}$ and $j!/(j+d)!\ge(j+d)^{-d}$ the integrand is at least $r^d[1+\epsilon+\frac d{h\sqrt M}]^{-d}\ge r^d[1-d\epsilon-\frac{d^2}{h\sqrt M}]$. Moreover $\mathbb P_w(G^c)\le\mathbb P_x(G^c)/\mathbb E_xd_J$, where $\mathbb E_xd_J\ge\frac12e^{-h^2/2}$ (proof of Lemma~\ref{lem:zr-columns}) and $\mathbb P_x(G^c)\le640h^{-3/2}M^{-1/4}$ (Lemma~\ref{lem:zr-bessel}(c)); so $\mathbb P_w(G^c)\le B_JM^{-1/4}$. As the integrand is nonnegative,
\[\langle\Phi,\Phi_d\rangle\ge r^d\Big[1-B_JM^{-1/4}-d\epsilon-\frac{d^2}{h\sqrt M}\Big]\]
(trivial if the bracket is negative). (c) Now $\|\Phi_d-r^d\Phi\|^2=\|\Phi_d\|^2-2r^d\langle\Phi,\Phi_d\rangle+r^{2d}$. Use $e^y-1\le ye^y$, $r^{2d}e^{hd/\sqrt M}\le e^{-bd}$ (as $h\le b\sqrt M$), $M^{-1/2}\le\epsilon$ and $M^{-1/4}\le\epsilon$: the square is at most
\[e^{-bd}\Big[\frac{hd}{\sqrt M}+4B\epsilon+\frac{2B_J}{M^{1/4}}+2d\epsilon+\frac{2d^2}{h\sqrt M}\Big]\le e^{-bd}\,\epsilon\,(4B+2B_J+h+2+2/h)(1+d)^2 .\]
Since $\sqrt\epsilon=z$ this is the first claim. Finally $PKQ/A_N=\sum_{d\ge0}P\Phi_de_{M+d}^{\mathsf T}$ and $u(w^+)^{\mathsf T}=\sum_dr^dP\Phi\,e_{M+d}^{\mathsf T}$, so the trace norm of the difference is at most $\sum_d\|\Phi_d-r^d\Phi\|\le c_+z\sum_d(1+d)e^{-bd/2}=c_+z(1-e^{-b/2})^{-2}=K_+z$.
\end{proof}

\begin{lemma}[The long column]\label{lem:zr-long}
Let $0\le\theta\le\beta/2$, $\xi=\theta\sqrt N$ and $a_\theta=e^{-\omega\theta N}PK(\beta-\theta)e_M/A_N$. Then $\|a_\theta-e^{-d_0\xi}u\|\le L_*(1+\xi/\beta)e^{-d_*\xi}z$.
\end{lemma}
\begin{proof}
Let $\tilde a=e^{-\omega\theta N}K(\beta-\theta)e_M/A_N$ and $t_\ell=\beta-\ell\theta/2\in[\beta/2,\beta]$ for $\ell=0,1,2$. By the semigroup property, $\|\tilde a\|^2=M_2$ and $\langle\tilde a,\Phi\rangle=M_1$, where $M_\ell=e^{-\ell\omega\theta N}\nu_M(t_\ell)^2/A_N^2$ ($M_0=1$); hence
\[\|\tilde a-e^{-d_0\xi}\Phi\|^2=(M_2-e^{-2d_0\xi})-2e^{-d_0\xi}(M_1-e^{-d_0\xi})\le|M_2-e^{-2d_0\xi}|+2e^{-d_0\xi}|M_1-e^{-d_0\xi}|,\]
and $\|a_\theta-e^{-d_0\xi}u\|\le\|\tilde a-e^{-d_0\xi}\Phi\|$. By \eqref{eq:zr-col} at $n=M$, the factor $e^{-\ell\omega\theta N}e^{2\omega(\beta-t_\ell)M}=e^{\ell\omega\theta}$ and the notation $\vartheta=\frac{1+\theta_{M,t_\ell}}{1+\theta_{M,\beta}}-1$, $|\vartheta|\le4B\epsilon$,
\[M_\ell=\Pi_\ell E_\ell(1+\vartheta),\qquad\Pi_\ell=\frac{C(t_\ell)^2}{C(\beta)^2}e^{\ell\omega\theta},\qquad E_\ell=e^{-2(h-h_{t_\ell})\sqrt M}.\]
\emph{The factor $\Pi_\ell$.} We have $\frac d{dt}\log C(t)^2=\phi'(t)-h_th_t'-\frac{h_t'}{2h_t}$ with $\phi'(t)=\frac{2g^2}\omega(1-e^{-2\omega t})\in[0,\frac{2g^2}\omega]$, $0<h_t'\le d_0$, $h_t\ge h_-$ and $h_t\le h$ on $[\beta/2,\beta]$. Hence $|\log\Pi_\ell|\le\ell\theta\mathcal M$ with $\mathcal M$ of \eqref{eq:zr-const}, and $|\Pi_\ell-1|\le\ell\mathcal M\theta e^{\beta\mathcal M}$, $\Pi_\ell\le e^{\beta\mathcal M}$ (as $\ell\theta\le\beta$).

\emph{The factor $E_\ell$.} Since $h_t'=2g\cosh\omega t\ge d_*$ on $[\beta/2,\beta]$, $E_\ell\le e^{-\ell d_*\theta\sqrt M}\le e^{-\ell d_*\xi}$. Taylor's formula at $t=\beta$, with $h_\beta'=d_0$ and $0\le h_t''=\omega^2h_t\le H_2$, gives $h-h_{t_\ell}=\frac{\ell\theta}2d_0-R_2$ with $0\le R_2\le\frac{H_2}8\ell^2\theta^2$. Therefore $\log E_\ell+\ell d_0\xi=\kappa$ with
\[\kappa=-d_0\ell\theta(\sqrt M-\sqrt N)+2R_2\sqrt M,\qquad|\kappa|\le\frac1{\sqrt N}\Big(\frac{\ell d_0\xi}2+\frac{\sqrt2}4H_2\ell^2\xi^2\Big),\]
using $\sqrt M-\sqrt N\le\frac1{2\sqrt N}$ and $\sqrt{M/N}\le\sqrt2$. As $e^{-\ell d_0\xi}\le e^{-\ell d_*\xi}$ and $E_\ell\le e^{-\ell d_*\xi}$, we get $|E_\ell-e^{-\ell d_0\xi}|=e^{-\ell d_0\xi}|e^\kappa-1|\le|\kappa|e^{-\ell d_*\xi}$ (for $\kappa\ge0$ use $e^\kappa-1\le\kappa e^\kappa$; for $\kappa<0$ use $1-e^\kappa\le|\kappa|$).

\emph{Conclusion.} From $M_\ell-e^{-\ell d_0\xi}=(\Pi_\ell-1)E_\ell+(E_\ell-e^{-\ell d_0\xi})+\Pi_\ell E_\ell\vartheta$, $\theta=\xi/\sqrt N$ and $\epsilon\le z^2$, $N^{-1/2}\le z^2$,
\[|M_\ell-e^{-\ell d_0\xi}|\le e^{-\ell d_*\xi}Q_\ell,\qquad Q_\ell=z^2\Big[4Be^{\beta\mathcal M}+\ell(\mathcal Me^{\beta\mathcal M}+d_0)\xi+\tfrac{\sqrt2}4H_2\ell^2\xi^2\Big].\]
Then $\|\tilde a-e^{-d_0\xi}\Phi\|^2\le e^{-2d_*\xi}(Q_2+2Q_1)$, and
\[Q_2+2Q_1=z^2\Big[12Be^{\beta\mathcal M}+4(\mathcal Me^{\beta\mathcal M}+d_0)\xi+\tfrac{3\sqrt2}2H_2\xi^2\Big]\le L_*^2(1+\xi/\beta)^2z^2,\]
because $1\le(1+\xi/\beta)^2$, $\xi\le\beta(1+\xi/\beta)^2$ and $\xi^2\le\beta^2(1+\xi/\beta)^2$.
\end{proof}

\begin{lemma}[The short column]\label{lem:zr-cut}
Let $\theta\ge0$, $\xi=\theta\sqrt N$ and $v_N=e^{\omega\theta N}K_0(\theta)e_N\in\operatorname{ran}P$. Let $\mathsf J$ be the adjacency operator of $\{0,1,2,\dots\}$, $v(\xi)=e^{g\xi\mathsf J}e_0$, and let $\iota e_j=e_{N-j}$ for $j\le N$, $\iota e_j=0$ for $j>N$. Then \textup{(i)} $\|v_N\|\le C_{\rm sup}e^{d_s\xi}$ if $\theta\le\beta/2$; \textup{(ii)} $\|v(\xi)\|\le e^{2g\xi}$; \textup{(iii)} with $x=2g\xi e^{\omega\xi/\sqrt N}$,
\[\|v_N-\iota v(\xi)\|\le e^x\Big[\frac{x^2+x}N+\frac{\omega\xi x}{\sqrt N}\Big].\]
In particular, for $\xi\le\varsigma\sqrt N$, $e^{-d_0\xi}\|v_N-\iota v\|\le N^{-1/2}e^{-\zeta\xi}[(q_*^2+\omega q_*)\xi^2+q_*\xi]$.
\end{lemma}
\begin{proof}
(i) $\|v_N\|\le e^{\omega\theta N}\nu_N(\theta)\le e^{\theta g^2/\omega+h_\theta\sqrt N}$ by \eqref{eq:zl-B1}. Convexity of $h_\cdot$ with $h_0=0$, $h_{\beta/2}=h_-$ gives $h_\theta\le2\theta h_-/\beta$, so $h_\theta\sqrt N\le d_s\xi$, and $\theta g^2/\omega\le\gamma/2$. (ii) $\|\mathsf J\|\le2$.

(iii) In the coordinate $j=N-n$, $\omega n=\omega N-\omega j$ and the matrix element of $\mathsf a+\mathsf a^*$ between $e_{N-j}$ and $e_{N-j-1}$ is $\sqrt{N-j}$, so $v_N=e^{\xi\Gamma_N}e_0$ with $\Gamma_N=\frac\omega{\sqrt N}\operatorname{diag}(j)+g\mathsf W_N$, $(\mathsf W_N)_{j,j+1}=(\mathsf W_N)_{j+1,j}=\sqrt{1-j/N}$ for $0\le j<N$. Expand in $g\mathsf W_N$ about the diagonal (Dyson series): $e^{\xi\Gamma_N}e_0$ is the sum over nearest-neighbour paths $0=j_0,j_1,\dots,j_\ell$ in $[0,N]$ of $e_{j_\ell}$ times $g^\ell y\int_{\Sigma_\ell(\xi)}\exp(\frac\omega{\sqrt N}\sum_is_ij_i)\,ds$, where $\Sigma_\ell(\xi)=\{s_i\ge0,\ \sum_{i=0}^\ell s_i=\xi\}$ has volume $\xi^\ell/\ell!$ and $y=\prod_{i<\ell}\sqrt{1-\min(j_i,j_{i+1})/N}$ is the product of the link weights. Exactly the same expansion of $e^{g\xi\mathsf J}e_0$ has $y=1$, no diagonal factor, and all paths in $\{0,1,\dots\}$. A path of $\ell$ links has $j_i\le\ell$ and $\min(j_i,j_{i+1})\le i$, so the diagonal factor lies in $[1,e^{\omega\ell\xi/\sqrt N}]$ and $1\ge y\ge1-\ell^2/N$; for $\ell>N$ a path may leave $[0,N]$, and then it is absent from $v_N$ and $1\le\ell^2/N$. Hence each of the at most $2^\ell$ paths contributes to $v_N-\iota v$ at most $g^\ell\frac{\xi^\ell}{\ell!}[\frac{\ell^2}N+e^{\omega\ell\xi/\sqrt N}-1]$ in norm, and with $x_0=2g\xi$, $x=x_0e^{\omega\xi/\sqrt N}$,
\[\|v_N-\iota v\|\le\sum_{\ell\ge0}\frac{x_0^\ell}{\ell!}\Big[\frac{\ell^2}N+e^{\omega\ell\xi/\sqrt N}-1\Big]=\frac{(x_0^2+x_0)e^{x_0}}N+e^x-e^{x_0}\le e^x\Big[\frac{x^2+x}N+\frac{\omega\xi x}{\sqrt N}\Big],\]
using $\sum\ell^2x_0^\ell/\ell!=(x_0^2+x_0)e^{x_0}$ and $e^x-e^{x_0}\le(x-x_0)e^x\le x\frac{\omega\xi}{\sqrt N}e^x$. For $\xi\le\varsigma\sqrt N$ one has $e^{\omega\xi/\sqrt N}\le q_*/2g$, so $x\le q_*\xi$; and $d_0-q_*=\zeta$, $N^{-1}\le N^{-1/2}$.
\end{proof}

\begin{lemma}[The inward vector]\label{lem:zr-in}
$\|PU\Xi P/A_N-u(w^-)^{\mathsf T}\|_1\le K_-z$.
\end{lemma}
\begin{proof}
Since $K_0(\theta)P=PK_0(\theta)$, $e_M^{\mathsf T}P=0$ and $UK(\frac\beta2-\theta)=K(\beta-\theta)$, we have $LK_0(\theta)P=g\sqrt M\,e_M(K_0(\theta)e_N)^{\mathsf T}$ and
\[\begin{gathered}PU\Xi P/A_N=g\sqrt M\int_0^{\beta/2}\frac{PK(\beta-\theta)e_M}{A_N}\,(K_0(\theta)e_N)^{\mathsf T}d\theta=G_0\int_0^{\Xi_N}a_\theta v_N^{\mathsf T}\,d\xi,\\\qquad G_0=g\sqrt{M/N}\le\sqrt2g,\ \ \Xi_N=\tfrac{\beta\sqrt N}2,\end{gathered}\]
with $\xi=\theta\sqrt N$ and the vectors of Lemmas~\ref{lem:zr-long} and~\ref{lem:zr-cut}. Next, $d_0>2g\ge\|g\mathsf J\|$, so $g\int_0^\infty e^{-d_0\xi}v(\xi)\,d\xi=g(d_0-g\mathsf J)^{-1}e_0=\sum_{j\ge0}r^{j+1}e_j$: indeed, as $d_0=g(r+r^{-1})$, the vector $\sum_jr^{j+1}e_j$ satisfies $(d_0-g\mathsf J)\sum_jr^{j+1}e_j=ge_0$ (the coefficient of $e_j$ is $r^{j+1}d_0-g(r^j+r^{j+2})=0$ for $j\ge1$ and $d_0r-gr^2=g$ for $j=0$). Thus $w^-=g\,\iota\int_0^\infty e^{-d_0\xi}v\,d\xi$, and
\[\begin{gathered}PU\Xi P/A_N-u(w^-)^{\mathsf T}=G_0\!\int_0^{\Xi_N}\!\!\big(a_\theta-e^{-d_0\xi}u\big)v_N^{\mathsf T}d\xi\\+G_0\!\int_0^{\Xi_N}\!\!e^{-d_0\xi}u\,(v_N-\iota v)^{\mathsf T}d\xi\\+u\Big[\Big(G_0\!\int_0^{\Xi_N}\!-g\!\int_0^\infty\Big)e^{-d_0\xi}\iota v\,d\xi\Big]^{\mathsf T}.\end{gathered}\]
Rank-one operators have trace norm equal to the product of the norms, and $\|u\|\le1$. We use $\eta_1>\eta_2>0$ (because $\sinh y/y<\cosh y$) and $\eta_0>0$.

\emph{First term.} By Lemmas~\ref{lem:zr-long} and~\ref{lem:zr-cut}(i), it is at most $\sqrt2gL_*C_{\rm sup}z\int_0^\infty(1+\xi/\beta)e^{-(d_*-d_s)\xi}d\xi=\sqrt2gL_*C_{\rm sup}z\big[\frac1{\eta_2}+\frac1{\beta\eta_2^2}\big]$.

\emph{Second term.} For $\xi\le\varsigma\sqrt N$ ($\varsigma\le\beta/2$, so $\xi\le\Xi_N$) Lemma~\ref{lem:zr-cut} gives the bound $\sqrt2gN^{-1/2}\allowbreak\int_0^\infty e^{-\zeta\xi}[(q_*^2+\omega q_*)\xi^2+q_*\xi]d\xi=\sqrt2gN^{-1/2}\big[\frac{2(q_*^2+\omega q_*)}{\zeta^3}+\frac{q_*}{\zeta^2}\big]$. For $\xi>\varsigma\sqrt N$ use $\|v_N-\iota v\|\le\|v_N\|+\|v\|\le C_{\rm sup}e^{d_s\xi}+e^{2g\xi}$ and $e^{-y}\le1/y$: the contribution is at most $\sqrt2g\big[C_{\rm sup}\frac{e^{-\eta_1\varsigma\sqrt N}}{\eta_1}+\frac{e^{-\eta_0\varsigma\sqrt N}}{\eta_0}\big]\le\sqrt2g\big[\frac{C_{\rm sup}}{\varsigma\eta_1^2}+\frac1{\varsigma\eta_0^2}\big]N^{-1/2}$.

\emph{Third term.} $G_0-g\le\frac g{2N}$ and $\int_0^\infty e^{-\eta_0\xi}d\xi=\eta_0^{-1}$ bound the first part by $\frac{g}{\eta_0}N^{-1}$ (here $\|\iota v\|\le e^{2g\xi}$); the tail $g\int_{\Xi_N}^\infty e^{-\eta_0\xi}d\xi\le\frac{2g}{\beta\eta_0^2\sqrt N}$.

Since $N^{-1/2}\le z$ and $N^{-1}\le N^{-1/2}$, the sum is at most $K_-z$.
\end{proof}

\begin{lemma}[The remainder $\Xi$]\label{lem:zr-xi}
$\|\Xi\|_1\le B_*N^{-1/8}e^{-bN/2+h_-\sqrt N}$. Consequently $\|P\Xi^2P\|_1\le B_*^2N^{-1/8}e^{-\delta\sqrt N}F_N\le B_*^2N^{-1/16}F_N$.
\end{lemma}
\begin{proof}
Both terms of $L$ contribute rank-one operators, and $\|K_0(\theta)e_m\|\le\nu_m(\theta)$; so, using the symmetry $\theta\mapsto\frac\beta2-\theta$ for the second term of $L$,
\[\|\Xi\|_1\le2g\sqrt M\int_0^{\beta/2}\nu_M(\tfrac\beta2-\theta)\,\nu_N(\theta)\,d\theta .\]
On $\theta\in[0,\beta/4]$ apply \eqref{eq:zr-B14} to $\nu_M(\frac\beta2-\theta)$ and \eqref{eq:zl-B1} to $\nu_N(\theta)$. The exponents $\theta g^2/\omega$ add to at most $\gamma/2$, and
\[-\omega(\tfrac\beta2-\theta)M-\omega\theta N=-\tfrac b2N-\tfrac b2+\omega\theta\le-\tfrac b2N,\qquad h_{\beta/2-\theta}\sqrt M\le h_{\beta/2-\theta}\sqrt N+h_-.\]
The function $f(\theta)=h_\theta+h_{\beta/2-\theta}$ is convex on $[0,\frac\beta4]$ with $f(0)=h_-$ and $f(\frac\beta4)=2h_{\beta/4}$, and $h_->2h_{\beta/4}$ because $\sinh\frac b2>2\sinh\frac b4$. So $f(\theta)\le h_--\lambda_*\theta$ with $\lambda_*>0$ of \eqref{eq:zr-const}, and
\[\begin{gathered}2g\sqrt M\int_0^{\beta/4}\nu_M(\tfrac\beta2-\theta)\nu_N(\theta)\,d\theta\\\le2g\sqrt MM^{-1/8}E_{1/4}e^{\gamma/2+h_-}e^{-bN/2+h_-\sqrt N}\int_0^\infty e^{-\lambda_*\sqrt N\theta}d\theta\\\le\frac{2\sqrt2g}{\lambda_*}E_{1/4}e^{\gamma/2+h_-}N^{-1/8}e^{-bN/2+h_-\sqrt N}.\end{gathered}\]
On $[\frac\beta4,\frac\beta2]$ substitute $\theta\mapsto\frac\beta2-\theta$ and use \eqref{eq:zl-B1} for $\nu_M$ and \eqref{eq:zr-B14} for $\nu_N$ in the same way: the bound is the same. Adding the two halves gives $\|\Xi\|_1\le\frac{4\sqrt2g}{\lambda_*}E_{1/4}e^{\gamma/2+h_-}N^{-1/8}e^{-bN/2+h_-\sqrt N}\le B_*N^{-1/8}e^{-bN/2+h_-\sqrt N}$. Finally $\|P\Xi^2P\|_1\le\|\Xi\|_1^2\le B_*^2N^{-1/4}e^{-bN+2h_-\sqrt N}=B_*^2N^{-1/8}e^{-\delta\sqrt N}F_N$ because $h-2h_-=\delta$, and $N^{-1/8}e^{-\delta\sqrt N}\le N^{-1/16}$.
\end{proof}

\begin{proof}[Proof of \eqref{eq:zr-Z-exp}, \eqref{eq:zr-Z} and \eqref{eq:zr-U}]
\emph{Partition function.} Only $N\ge4a/b^2$ is used in this paragraph. By \eqref{eq:zl-blocks}, $Z-Z_N=\Tr\mathcal D=2\Tr Qr^n+2\Tr X_N$, and $\Tr X_N=\Tr(K-K_0)+\Tr QK_0Q$ with both terms $\ge0$ because $K\ge K_0$ entrywise. By Duhamel and cyclicity, $\Tr(K-K_0)=g\sqrt M\int_0^\beta[(K_0(\theta)K(\beta-\theta))_{MN}+(K_0(\theta)K(\beta-\theta))_{NM}]d\theta\le2\beta g\sqrt MK_{NM}$, since $K_0(\theta)K(\beta-\theta)\le K(\theta)K(\beta-\theta)=K$ entrywise, and $K_{NM}\le\sqrt{K_{NN}K_{MM}}\le C_dr^Ne^{2\sqrt{aM}}$ by Lemma~\ref{lem:zr-diag}. Also $\Tr Qr^n=T_nr^N$ and $\Tr QK_0Q\le\Tr QK\le T_cr^Ne^{2\sqrt{aM}}$. Hence
\[0\le Z-Z_N\le(4\beta gC_d\sqrt M+2T)r^Ne^{2\sqrt{aM}}\le C_{z,{\rm up}}\sqrt M\,e^{-bN+2\sqrt{aM}},\]
which is \eqref{eq:zr-Z-exp} (it holds for $N\ge4a/b^2$; in particular, with $C_{z,{\rm up}}\le C_{z,{\rm lo}}$, for $N\ge N_{\rm lo}(1)$). Next, $\sqrt M\le\sqrt{2N}$, $2\sqrt{aM}\le2h_-\sqrt N+h_-$, $e^{-bN}=F_NN^{1/8}e^{-h\sqrt N}$ and $h-2h_-=\delta$ give $z_N\le\frac{C_{z,{\rm up}}}Z\sqrt2e^{\sqrt a}N^{5/8}e^{-\delta\sqrt N}F_N$. Now $N^{5/8}e^{-\delta\sqrt N}=N^{-1/16}\,y^{11/8}e^{-\delta y}$ with $y=\sqrt N$, and $\sup_{y>0}y^{11/8}e^{-\delta y}=(\frac{11}{8e\delta})^{11/8}$; this is \eqref{eq:zr-Z}. Alternatively, $e^{-y}\le2/y^2$ gives
\begin{equation}\label{eq:zr-zN}
z_N\le\frac{2\sqrt2\,C_{z,{\rm up}}e^{\sqrt a}}{Z\delta^2}N^{-3/8}F_N .
\end{equation}

\emph{The trace norm.} By Lemmas~\ref{lem:zr-out} and~\ref{lem:zr-in}, $Y=A_N(uw^{\mathsf T}+\mathcal R)$ with $\|\mathcal R\|_1\le(K_++K_-)z$. By \eqref{eq:zl-sym}, $\|u\|\le1$ and $\|w\|\le W$, $\|Y+Y^{\mathsf T}\|_1\le A_N[2W+2(K_++K_-)z]$, and by \eqref{eq:zr-X} and Lemma~\ref{lem:zr-xi},
\[\|X_N\|_1\le A_N[2W+2(K_++K_-)z]+B_*^2N^{-1/16}F_N+\Tr QKQ .\]
Moreover $\Tr QKQ\le T_ce^{-2\sqrt a}r^Ne^{2\sqrt{aM}}\le T_cr^Ne^{2\sqrt{aN}}$ (the proof of Lemma~\ref{lem:zr-diag} gives the factor $e^{-2\sqrt a}$ and $2\sqrt{aM}\le2\sqrt{aN}+\sqrt a$). Write $\Delta=\mathcal D/Z+e^{-\beta Ph_xP}(1/Z-1/Z_N)$, so $\|\Delta\|_1\le\|\mathcal D\|_1/Z+z_N$ and $\|\mathcal D\|_1=2T_nr^N+2\|X_N\|_1$. We collect:
\begin{itemize}
\item main term: $\frac{4WA_N}Z\le\frac{4WrC_{\rm col}}ZF_N[1+B_AN^{-1/8}]=CF_N[1+B_AN^{-1/8}]$, by \eqref{eq:zr-AN};
\item $\frac{4A_N(K_++K_-)z}Z\le\frac{4rC_{\rm col}(1+B_A)(K_++K_-)}ZN^{-1/16}F_N$ (as $A_N\le rC_{\rm col}(1+B_A)F_N$ and $z\le N^{-1/16}$);
\item $\frac2Z\|P\Xi^2P\|_1\le\frac{2B_*^2}ZN^{-1/16}F_N$;
\item $\frac2Z(T_nr^N+\Tr QKQ)\le\frac{2T}Zr^Ne^{2\sqrt{aN}}=\frac{2T}ZN^{1/8}e^{-\delta\sqrt N}F_N\le\frac{2T}{Z\delta}N^{-3/8}F_N$ (as $e^{-y}\le1/y$);
\item $z_N$ by \eqref{eq:zr-zN}, with $e^{\sqrt a}\le e^{2\sqrt a}$ and $N^{-3/8}\le N^{-1/16}$.
\end{itemize}
Their sum is $\le F_N[C+K_{\rm up}(1)N^{-1/16}]$, which is \eqref{eq:zr-U}.
\end{proof}

\medskip\noindent\textbf{Part 3. The lower bound.}
Let $N\ge N_{\rm lo}(1)$, $z=M^{-1/16}$, $\epsilon=z^2$, $\ell=\lfloor1/z\rfloor$, $N_\flat=\lfloor N/8\rfloor$. Only the column bounds at $t=\beta$ are used, so the constants $B,B_J,B_{\rm d}$ do not occur. The choice of $N_{\rm lo}(1)$ gives: $z\le\frac14$; $\ell\ge\frac1{2z}$ and $\ell\epsilon\le z$; $N^{-1/2}\le\epsilon$; $\sqrt M\ge4h$; $h\sqrt M\ge1$; $B_{\rm lo}M^{-1/4}\le\frac12$; $A_0z\le\frac12$; $\ell^2/(h\sqrt M)\le z/h$; $h\ell\le\sqrt M$ (from $M\ge h^{16/7}$); $b(\ell+1)\le\frac12\delta\sqrt M$ (from $M\ge(4b/\delta)^{16/7}$ and $\ell+1\le2M^{1/16}$); $N-\ell+1\ge4a/b^2$; $\ell\le N/2$ and $\ell/N\le z$. Since $\theta_{M,\beta}\ge-A_0\epsilon\ge-\frac12$ in \eqref{eq:zr-col},
\begin{equation}\label{eq:zr-Alow}
A_N\ge\tfrac12C_{\rm col}M^{-1/8}e^{-bM+h\sqrt M},\qquad A_N\ge rC_{\rm col}F_N[1-(A_0+1)z]\ge\tfrac14rC_{\rm col}F_N,
\end{equation}
the second form being \eqref{eq:zr-ANlow}. Keep $\Phi,\Phi_d,u,w^\pm$ of Part 2 and put
\[\Pi=\mathbf 1_{\{N_\flat<n\le N-\ell\}},\quad\tilde u=\Pi\Phi,\quad w^+_\ell=\sum_{d<\ell}r^de_{M+d},\quad w^-_\ell=\sum_{j<\ell}r^{j+1}e_{N-j},\quad w_\ell=w^+_\ell+w^-_\ell,\]
so $\|\tilde u\|\le1$, $\|w_\ell\|\le W$, and $\tilde u,w^+_\ell,w^-_\ell$ have pairwise disjoint supports.
\begin{lemma}[Localization and outward overlaps]\label{lem:zr-loc}
For $N\ge N_{\rm lo}(1)$: \textup{(a)} $\|(1-\Pi)\Phi\|\le C_Qz$; \textup{(b)} $\|\Phi_d\|\le C_Gr^d$ for $d<\ell$; \textup{(c)} $\langle\tilde u,\Phi_d\rangle\ge r^d[1-C_{\rm out}z]$ for $d<\ell$. Consequently
\[\langle\tilde u,K(\beta)w_\ell^+\rangle/A_N\ \ge\ \sum_{d<\ell}r^{2d}-\frac{C_{\rm out}}{1-r^2}z .\]
\end{lemma}
\begin{proof}
(a) Put $\mathsf H=\mathbf 1_{\{n>N-\ell\}}$ and $\mathsf L=\mathbf 1_{\{n\le N_\flat\}}$; then $1-\Pi=\mathsf H+\mathsf L$. By Lemma~\ref{lem:zr-diag},
\[\begin{aligned}\|\mathsf HKe_M\|^2&=\sum_{n>N-\ell}K_{nM}^2\le K_{MM}\sum_{n\ge N-\ell+1}K_{nn}\\&\le C_dT_cr^{M+N-\ell}e^{2\sqrt{aM}+2\sqrt{aN}}\le C_dT_ce^{-2bM+b(\ell+1)+4h_-\sqrt M}.\end{aligned}\]
With \eqref{eq:zr-Alow}, $b(\ell+1)\le\frac12\delta\sqrt M$, $h-2h_-=\delta$ and $e^{-y}\le2/y^2$ at $y=\frac34\delta\sqrt M$,
\[\|\mathsf H\Phi\|\le\frac{2\sqrt{C_dT_c}}{C_{\rm col}}M^{1/8}e^{b(\ell+1)/2-\delta\sqrt M}\le\frac{2\sqrt{C_dT_c}}{C_{\rm col}}M^{1/8}\frac{32}{9\delta^2M}\le\frac{8\sqrt{C_dT_c}}{C_{\rm col}\delta^2}z .\]
For $\mathsf L$ let $\varrho>0$ and $\mathcal K_\varrho=e^{-\varrho n}Ke^{\varrho n}$. Since $e^{-\varrho n}\mathsf a^*e^{\varrho n}=e^{-\varrho}\mathsf a^*$, \eqref{eq:zl-nf} gives $\mathcal K_\varrho=C_de^{ce^{-\varrho}\mathsf a^*}r^ne^{ce^\varrho\mathsf a}$. With $q=\sqrt r$ one has $\|\mathsf a^jq^n\|^2\le\sup_kq^{2k}\frac{k!}{(k-j)!}\le j!\sum_k\binom kjq^{2k}\le\frac{j!}{(1-q^2)^{j+1}}$, hence, by Cauchy-Schwarz, $\|e^{y\mathsf a}q^n\|\le(1-q^2)^{-1/2}\sum_j\frac{t^j}{\sqrt{j!}}\le\sqrt{\tfrac2{1-q^2}}e^{t^2}$ with $t=|y|/\sqrt{1-q^2}$. So $\|\mathcal K_{\varrho_0}\|\le C_\varrho$ with $\varrho_0=4b$ (the factor $1/r$ in $C_\varrho$ is slack). Writing $\mathsf LKe_M=e^{-\varrho_0M}\mathsf Le^{\varrho_0n}\mathcal K_{\varrho_0}e_M$ and using $M-N_\flat\ge\frac78M$, \eqref{eq:zr-Alow} and $e^{-2bM}\le1/(2bM)$,
\[\|\mathsf L\Phi\|\le\frac{C_\varrho e^{-\varrho_0(M-N_\flat)}}{A_N}\le\frac{2C_\varrho}{C_{\rm col}}M^{1/8}e^{-\frac52bM}\le\frac{C_\varrho}{bC_{\rm col}}M^{-1/16}.\]
Since $\mathsf H,\mathsf L$ have disjoint supports, (a) follows from the definition of $C_Q$.

(b) By \eqref{eq:zl-B2} at $\tau=\beta$, $\nu_{M+d}(\beta)\le Ee^\gamma(M+d)^{-1/8}e^{-b(M+d)+h\sqrt{M+d}}$; divide by \eqref{eq:zr-Alow} and use $\sqrt{M+d}-\sqrt M\le\frac\ell{2\sqrt M}\le\frac1{2h}$: $\|\Phi_d\|\le\frac{2Ee^{\gamma+1/2}}{C_{\rm col}}r^d\le C_Gr^d$.

(c) Let $x=h\sqrt M$, $G=\{|j-x|\le\epsilon x\}$. The computation in the proof of Lemma~\ref{lem:zr-out}(b) gives $\langle\Phi,\Phi_d\rangle\ge r^d[\mathbb P_w(G)-d\epsilon-\frac{d^2}{h\sqrt M}]$, with $\mathbb P_w(j)\propto x^{2j}d_j/(j!)^2$. On $G$, $j\le\frac{17}{16}x$ and $j/M\le\frac{17}{64}$, so $\log d_j\ge-\frac{j^2}{2M}-\frac{j^3}{3M^2}\ge-h^2$; with $\mathbb P_x(G)\ge1-B_{\rm lo}M^{-1/4}\ge\frac12$ (Lemma~\ref{lem:zr-bessel}(c)) we get $\mathbb E_xd_J\ge\frac12e^{-h^2}\ge\frac12e^{-4h^2}$, whence $\mathbb P_w(G^c)\le\mathbb P_x(G^c)/\mathbb E_xd_J\le B_1M^{-1/4}\le B_1z$. For $d<\ell$: $d\epsilon\le z$ and $d^2/(h\sqrt M)\le z/h$. Hence $\langle\Phi,\Phi_d\rangle\ge r^d[1-(B_1+1+\frac1h)z]$, and by (a), (b),
\[\langle\tilde u,\Phi_d\rangle\ge\langle\Phi,\Phi_d\rangle-\|(1-\Pi)\Phi\|\,\|\Phi_d\|\ge r^d[1-C_{\rm out}z].\]
Finally $\langle\tilde u,Kw^+_\ell\rangle/A_N=\sum_{d<\ell}r^d\langle\tilde u,\Phi_d\rangle$.
\end{proof}

\begin{lemma}[Inward overlap]\label{lem:zr-ov}
For $N\ge N_{\rm lo}(1)$, $\langle\tilde u,X_Nw_\ell^-\rangle/A_N\ge\sum_{j<\ell}r^{2j+2}-C_{\rm in}z$.
\end{lemma}
\begin{proof}
\emph{Positivity.} As $\tilde u,w^-_\ell\in\operatorname{ran}P$ and $K_0$ commutes with $P$, $\langle\tilde u,X_Nw^-_\ell\rangle=\langle\tilde u,(K-K_0)w^-_\ell\rangle$. By Duhamel, and because $\langle e_M,K_0(\theta)w^-_\ell\rangle=0$,
\[\langle\tilde u,(K-K_0)w^-_\ell\rangle=g\sqrt M\int_0^\beta\langle\tilde u,K(\beta-\theta)e_M\rangle\,\langle K_0(\theta)e_N,w^-_\ell\rangle\,d\theta .\]
All entries of $\tilde u,w^-_\ell,K,K_0$ are nonnegative, so we may restrict to $\theta\le\beta/2$. Put $\xi=\theta\sqrt N$, $\tilde a=e^{-\omega\theta N}K(\beta-\theta)e_M/A_N$ and $v_N$ as in Lemma~\ref{lem:zr-cut}; then $G_0=g\sqrt{M/N}$ and
\begin{equation}\label{eq:zr-inint}
\frac{\langle\tilde u,(K-K_0)w^-_\ell\rangle}{A_N}\ge G_0\int_0^{\Xi_N}\langle\Pi\Phi,\tilde a\rangle\,\langle v_N,w^-_\ell\rangle\,d\xi,\qquad\Xi_N=\tfrac{\beta\sqrt N}2 .
\end{equation}

\emph{The overlap $\langle\Phi,\tilde a\rangle=M_1$.} By the semigroup property and \eqref{eq:zl-nu}, with $t=\beta-\theta/2$ and $\Lambda_M(y)=\sum_j\binom Mjy^j/j!$,
\[M_1=\frac{e^{-\omega\theta N}\nu_M(t)^2}{\nu_M(\beta)^2}=e^{\omega\theta}\frac{e^{\phi(t)-\phi(\beta)}\,\Lambda_M(h_t^2)}{\Lambda_M(h^2)}\ \ge\ e^{-\theta g^2/\omega}\,\mathbb E_w\big[(h_t/h)^{2J}\big],\]
because $\phi'\in[0,2g^2/\omega]$ and $\beta-t=\theta/2$, where $\mathbb P_w(j)\propto\binom Mjh^{2j}/j!$ as in Lemma~\ref{lem:zr-loc}. On $G$, $J\le(1+\epsilon)h\sqrt M$ and $h_t<h$, and $\mathbb P_w(G)\ge1-B_1z$. Since $(\log\sinh)''=-\sinh^{-2}$ and $\omega t\ge\frac34b$,
\[\log\frac{h_t}h\ge-\frac{\omega\theta}2\coth b-\frac{\omega^2\theta^2}{8\sinh^2(b/2)},\qquad h\omega\coth b=d_0,\qquad\sqrt{M/N}\,(1+\epsilon)\le1+3z,\qquad\theta\le z\xi .\]
Using $\prod(1-x_i)^+\ge1-\sum x_i$ for $x_i\ge0$ and $e^{-x}\ge(1-x)^+$ we obtain, for $\xi\le\Xi_N$,
\begin{equation}\label{eq:zr-M1}
M_1\ge e^{-d_0\xi}\big[1-B_1z-(3d_0+g^2/\omega)z\xi-C_2z\xi^2\big],
\end{equation}
the bracket possibly being negative (then the bound is trivial). Here $\sqrt M\theta^2\le\sqrt2N^{-1/2}\xi^2\le\sqrt2z\xi^2$ and $\frac{17}{16}\sqrt2\cdot\frac{h\omega^2}{4\sinh^2(b/2)}\le C_2$ were used.

\emph{The part outside $\Pi$.} By \eqref{eq:zl-B2}, \eqref{eq:zr-Alow}, $h-h_{\beta-\theta}=\int_{\beta-\theta}^\beta h'_s\,ds\ge d_*\theta$ (as $h'_s=2g\cosh\omega s\ge d_*$ on $[\frac\beta2,\beta]$), and $e^{\omega\theta}\le e^{b/2}$,
\[\|\tilde a\|=\frac{e^{-\omega\theta N}\nu_M(\beta-\theta)}{A_N}\le\frac{2Ee^{\gamma}}{C_{\rm col}}e^{\omega\theta}e^{-d_*\theta\sqrt M}\le C_te^{-d_*\xi}.\]
With Lemma~\ref{lem:zr-loc}(a), $\langle\Pi\Phi,\tilde a\rangle\ge M_1-C_QC_tz\,e^{-d_*\xi}$.

\emph{The short column.} By Lemma~\ref{lem:zr-cut}(i) and $N\ge h^{-2}$ (so $\sqrt{M/N}\le e^{h^2/2}$), $G_0\|v_N\|\le gC_se^{d_s\xi}$, and $0\le\langle v_N,w^-_\ell\rangle\le\|v_N\|W$. Insert \eqref{eq:zr-M1} and the last display into \eqref{eq:zr-inint}. Write the main part $e^{-d_0\xi}\langle v_N,w_\ell^-\rangle$ with the prefactor $G_0\ge g$ and bound the error part with $\langle v_N,w^-_\ell\rangle\le\|v_N\|W$; since $d_0-d_s=\eta_1$ and $d_*-d_s=\eta_2$,
\[\frac{\langle\tilde u,(K-K_0)w^-_\ell\rangle}{A_N}\ge g\int_0^{\Xi_N}e^{-d_0\xi}\langle v_N,w^-_\ell\rangle d\xi-gWC_s\Big[\frac{B_1}{\eta_1}+\frac{3d_0+g^2/\omega}{\eta_1^2}+\frac{2C_2}{\eta_1^3}+\frac{C_QC_t}{\eta_2}\Big]z .\]

\emph{The main term.} In the coordinate $j=N-n$, $e^{\xi\Gamma_N}$ has nonnegative entries and, on $j<\ell$, the off-diagonal entries of $\Gamma_N$ are $\ge g(1-\ell/N)$ (Lemma~\ref{lem:zr-cut}); by monotonicity of the Dyson series, $\langle v_N,w^-_\ell\rangle\ge\langle w^-_\ell,e^{g(1-\ell/N)\xi\mathsf J_\ell}e_0\rangle$, where $\mathsf J_\ell$ is the adjacency operator of the path $\{0,\dots,\ell-1\}$. Since $\|e^{A}-e^{B}\|\le\|A-B\|e^{\max(\|A\|,\|B\|)}$ for commuting $A,B$ and $\|\mathsf J_\ell\|\le2$, replacing $g(1-\ell/N)$ by $g$ changes the overlap by at most $W\frac{2g\ell\xi}Ne^{2g\xi}$; with $\ell/N\le z$ this costs, after integration against $ge^{-d_0\xi}$, at most $\frac{2g^2W}{\eta_0^2}z$. Moreover $\langle w^-_\ell,e^{g\xi\mathsf J_\ell}e_0\rangle\le We^{2g\xi}$, so extending the integral from $\Xi_N$ to $\infty$ costs at most $gW\int_{\Xi_N}^\infty e^{-\eta_0\xi}d\xi\le\frac{2gW}{\beta\eta_0^2}z$. Finally, as $d_0>2g\ge\|g\mathsf J_\ell\|$,
\[\begin{gathered}g\int_0^\infty e^{-d_0\xi}\langle w^-_\ell,e^{g\xi\mathsf J_\ell}e_0\rangle d\xi=\langle w^-_\ell,y\rangle,\\\qquad y=g(d_0-g\mathsf J_\ell)^{-1}e_0,\\\qquad y_j=\frac{r^{j+1}-r^{2\ell+1-j}}{1-r^{2\ell+2}}\ (0\le j<\ell).\end{gathered}\]
Indeed $d_0=g(r+r^{-1})$, so $r^{j+1}$ and $r^{2\ell+1-j}$ solve $d_0y_j=g(y_{j-1}+y_{j+1})$, and the given $y$ has $y_{-1}=1$, $y_\ell=0$, i.e. $(d_0-g\mathsf J_\ell)y=ge_0$. As $0\le r^{j+1}-r^{2\ell+1-j}\le(1-r^{2\ell+2})y_j$, $\langle w^-_\ell,y\rangle\ge\sum_{j<\ell}r^{2j+2}-\ell r^{2\ell+2}$, and $e^{-y}\le4e^{-2}y^{-2}$ with $\ell\ge\frac1{2z}$ gives $\ell e^{-2b\ell}\le\frac{1}{e^2b^2\ell}\le\frac{2z}{eb^2}$. Collecting the four costs gives $C_{\rm in}$.
\end{proof}

\begin{proof}[Proof of \eqref{eq:zr-L}]
If $C_{\rm local}z>1$ there is nothing to prove, so let $C_{\rm local}z\le1$. Let $\Omega=(\tilde uw_\ell^{\mathsf T}+w_\ell\tilde u^{\mathsf T})/W$. It is self-adjoint with $\|\Omega\|=\|\tilde u\|\|w_\ell\|/W\le1$ (disjoint supports), and $H_N\Omega H_N=\Omega$ because $\operatorname{supp}\tilde u\cup\operatorname{supp}w_\ell\subset\{n>N_\flat\}$. By duality and symmetry of $X_N$, $\|H_NX_NH_N\|_1\ge\Tr(\Omega X_N)=\frac2W\langle\tilde u,X_Nw_\ell\rangle$. Since $Pw^+_\ell=0$, $\langle\tilde u,X_Nw_\ell^+\rangle=\langle\tilde u,Kw^+_\ell\rangle$. By Lemmas~\ref{lem:zr-loc} and~\ref{lem:zr-ov}, using $\sum_{d<\ell}r^{2d}+\sum_{j<\ell}r^{2j+2}=W^2(1-r^{2\ell})$ and $r^{2\ell}\le\frac1{2b\ell}\le\frac zb$,
\[\|H_NX_NH_N\|_1\ge\frac{2A_N}W\Big[W^2-\Big(\frac{W^2}b+\frac{C_{\rm out}}{1-r^2}+C_{\rm in}\Big)z\Big]=2A_NW\Big[1-\frac{C_{\rm sum}}{W^2}z\Big].\]
Now $H_N$ acts as the identity on the electronic factor, so $H_N\mathcal DH_N$ is the direct sum of $H_N(Qr^n)H_N$ (twice) and $H_NX_NH_N$ (twice), and
\[H_N\Delta H_N=\frac{H_N\mathcal DH_N}Z-\frac{Z-Z_N}{ZZ_N}H_Ne^{-\beta Ph_xP}H_N,\qquad\|H_N\Delta H_N\|_1\ge\frac2Z\|H_NX_NH_N\|_1-z_N .\]
By the partition-function paragraph above, \eqref{eq:zr-Alow}, $e^{-y}\le6/y^3$ and $M^{-7/8}\le z$, $Z-Z_N\le C_{z,{\rm lo}}\sqrt Me^{-bN+2\sqrt{aM}}\le C_{\rm zrel}z\,A_N$, hence $z_N\le\frac{4WA_N}Z\cdot\frac{C_{\rm zrel}}{4W}z$. Therefore $\|H_N\Delta H_N\|_1\ge\frac{4WA_N}Z\big[1-\frac{C_{\rm sum}}{W^2}z-\frac{C_{\rm zrel}}{4W}z\big]$, and \eqref{eq:zr-Alow} with $\frac{4WrC_{\rm col}}Z=C$ gives $\|H_N\Delta H_N\|_1\ge CF_N[1-C_{\rm local}z]\ge CF_N[1-C_{\rm local}N^{-1/16}]$, because $[1-(A_0+1)z]\ge\frac14>0$ and $z\le N^{-1/16}$.
\end{proof}

\medskip\noindent\textbf{Part 4. The sharp expansion.}
Throughout this part $N$ is large, $M=N+1$, and
\[\varepsilon:=M^{-1/4},\quad\mathsf m:=\log M,\quad\mathcal A:=\frac3{\min\{b,\eta_0,\eta_2\}},\quad\ell_1:=\lceil\mathcal A\mathsf m\rceil,\quad\mathcal K_0:=8+4d_0\mathcal A\]
(this $\varepsilon$ is not the $\epsilon=M^{-1/8}$ of Parts 2 and 3). ``Large'' means $N\ge N_1$, where $N_1\ge\max\{N_{\rm up},N_{\rm lo}(1)\}$ depends only on $(\beta,\omega,|g|)$. We write $\mathsf O(f)$ for a number, a vector norm or a trace norm bounded by $C\mathsf m^kf$, with $C,k$ depending only on $(\beta,\omega,|g|)$; thus $\mathsf O(M^{-1/2})=\mathsf O(\varepsilon^2)=o(\varepsilon)$. Also $e^{-c\ell_1}\le M^{-3}$ for $c\ge\min\{b,\eta_0,\eta_2\}$. The operators $Y$, $\Xi$, $P$, $Q$, $U$, $K$ and the vectors $\Phi_d$, $u$, $w^\pm$, $w=w^++w^-$ are those of Parts 1 and 2; $\Phi_d$ and $\Phi=\Phi_0$ are real.

\smallskip\noindent\emph{Von Mises law.}

\begin{lemma}\label{lem:zr-vm}
For $\kappa\ge2$ let $\psi\in(-\pi,\pi]$ have density $e^{-\kappa(1-\cos\psi)}/\mathcal Z_\kappa$. There is an absolute constant $C$ with $C^{-1}\kappa^{-1/2}\le\mathcal Z_\kappa\le C\kappa^{-1/2}$ and \textup{(i)} $\mathbb P(|\psi|>\psi_0)\le C\kappa^{-1/2}\psi_0^{-1}e^{-2\kappa\psi_0^2/\pi^2}$ for $\psi_0>0$; \textup{(ii)} $\mathbb E\psi^4\le C\kappa^{-2}$; \textup{(iii)} $|\mathbb E[\kappa(1-\cos\psi)]-\frac12|\le C/\kappa$.
\end{lemma}
\begin{proof}
$\mathcal Z_\kappa=2\pi e^{-\kappa}\mathcal I(\kappa/2)$, so Lemma~\ref{lem:zr-bessel}(a),(b) give the first claim. With $\varkappa=2\kappa/\pi^2$ and $\kappa(1-\cos\psi)\ge\varkappa\psi^2$ on $[-\pi,\pi]$, (i) follows from $\int_{\psi_0}^\infty e^{-\varkappa\psi^2}d\psi\le\frac1{2\varkappa\psi_0}e^{-\varkappa\psi_0^2}$ and (ii) from $\int\psi^4e^{-\varkappa\psi^2}d\psi=\frac{3\sqrt\pi}{4\varkappa^{5/2}}$. For (iii), integration by parts gives $\int_{-\pi}^{\pi}\kappa\psi\sin\psi\,e^{-\kappa(1-\cos\psi)}d\psi=\mathcal Z_\kappa-2\pi e^{-2\kappa}$, so $\mathbb E[\kappa\psi\sin\psi]=1-O(e^{-2\kappa}\sqrt\kappa)$. Finally $f(\psi)=1-\cos\psi-\frac12\psi\sin\psi$ is even with $f(0)=0$ and $f'=\frac12(\sin\psi-\psi\cos\psi)\in[0,\psi^3/6]$ on $[0,\pi]$ (its derivative is $\frac12\psi\sin\psi\ge0$), so $0\le f\le\psi^4/24$ and $|\mathbb E\kappa(1-\cos\psi)-\frac12\mathbb E\kappa\psi\sin\psi|\le\frac\kappa{24}\mathbb E\psi^4\le C/\kappa$.
\end{proof}
Consequently $\mathbb E[1-\cos\psi]=\frac1{2\kappa}+O(\kappa^{-2})\le\frac1\kappa$ for $\kappa$ large.

\smallskip\noindent\emph{The column laws.} Realise $\mathcal F=\ell^2(\mathbb N_0)$ as the Bargmann space, $e_n\mapsto\chi^n/\sqrt{n!}$, with $\|f\|^2=\pi^{-1}\int|f|^2e^{-|\chi|^2}dA(\chi)$; then $\mathsf a^*=\chi\cdot$, $\mathsf a=\partial_\chi$, $e^{c\mathsf a}f(\chi)=f(\chi+c)$, $r^nf(\chi)=f(r\chi)$, and by \eqref{eq:zl-nf}, $(K(t)f)(\chi)=\kappa_te^{c_t\chi}f(r_t\chi+c_t)$. Put $x_t=c_t/r_t=\alpha(e^{\omega t}-1)$, so that $x_t+c_t=h_t$, and $\varpi=\chi+x_t$. Then
\begin{equation}\label{eq:zr-Kcol}
K(t)e_l=\kappa_tr_t^l\,e^{c_t\chi}\,\varpi^l/\sqrt{l!},\qquad |K(t)e_l|^2e^{-|\chi|^2}=c_0\frac{r_t^{2l}}{l!}|\varpi|^{2l}e^{-|\varpi|^2+2h_t\operatorname{Re}\varpi},
\end{equation}
with $c_0=\kappa_t^2e^{c_t^2-h_t^2}$ independent of $l$ (complete the square, using $2c_tx_t+x_t^2=h_t^2-c_t^2$). Write $\varpi=\mathsf re^{i\psi}$. For $t\in[\beta/2,\beta]$ let $\mathbb P_t$ be the law of $\varpi$ under the probability measure $\pi^{-1}|K(t)e_M|^2e^{-|\chi|^2}dA/\nu_M(t)^2$, and $\mathbb P=\mathbb P_\beta$. Let $\mathcal B_\lambda=\{|\mathsf r-\sqrt M|\le\lambda\mathsf m,\ |\psi|\le\lambda\varepsilon\mathsf m\}$ and $\mathcal B=\mathcal B_1$.

\begin{lemma}\label{lem:zr-conc}
Let $c_h=h/2+1$ and $t\in[\beta/2,\beta]$. \textup{(a)} Under $\mathbb P_t$ the pair $(\mathsf r,\psi)$ has density $\propto\mathsf r^{2M+1}e^{-\mathsf r^2+2h_t\mathsf r\cos\psi}$; given $\mathsf r$, $\psi$ is von Mises with $\kappa=2h_t\mathsf r$. \textup{(b)} $\mathbb P_t(|\mathsf r-\sqrt M|>u_0)\le CM^{1/4}e^{-(u_0-c_h)^2/2}$ for $u_0\ge c_h$; $\mathbb E_t(\mathsf r-\sqrt M)^2=\mathsf O(1)$; and $\mathbb P_t(\mathcal B_\lambda^c)\le M^{-\mathcal K_0}$ for $\lambda\in\{\frac12,1\}$. \textup{(c)} Pointwise, $\Phi_d=r^d\mu_d\Phi$ with $\mu_d:=\varpi^d/\sqrt{(M+1)\cdots(M+d)}$, and $\mathbb E|\mu_d|^4\le C$ for $0\le d\le\ell_1$ (expectation under $\mathbb P$).
\end{lemma}
\begin{proof}
(a) is \eqref{eq:zr-Kcol} in polar coordinates, since $\frac1{2\pi}\int_{-\pi}^\pi e^{2x\cos\psi}d\psi=\mathcal I(x)$.

(b) Let $h'=h_t\in[h_-,h]$. By (a) the density of $\mathsf r$ is $\propto f(\mathsf r)=\mathsf r^{2M+1}e^{-\mathsf r^2}\mathcal I(h'\mathsf r)$. Put $\tilde f=\mathsf r^{2M+1/2}e^{-\mathsf r^2+2h'\mathsf r}$. Since $\mathcal I(x)\le e^{2x}$, $f\le\mathsf r^{1/2}\tilde f$. Now $(\log\tilde f)'=\frac{2M+1/2}{\mathsf r}-2\mathsf r+2h'$ vanishes at $\mathsf r_*=\frac{h'}2+\sqrt{M+\frac14+\frac{h'^2}4}$, so $|\mathsf r_*-\sqrt M|\le c_h$, and $(\log\tilde f)''=-\frac{2M+1/2}{\mathsf r^2}-2\le-2$, whence $\tilde f(\mathsf r)\le\tilde f(\mathsf r_*)e^{-(\mathsf r-\mathsf r_*)^2}$. On $|\mathsf r-\mathsf r_*|\le1$ one has $\mathsf r\ge\sqrt M/2$, $-(\log\tilde f)''\le5$, and $f\ge\tilde f/(10\sqrt{h'})$ by Lemma~\ref{lem:zr-bessel}(a), so $\int f\ge c\,\tilde f(\mathsf r_*)$ with $c>0$ depending only on $h$. Therefore, using $\mathsf r^{1/2}\le\mathsf r_*^{1/2}(1+|\mathsf r-\mathsf r_*|)^{1/2}$,
\[\mathbb P_t(|\mathsf r-\mathsf r_*|>u_0)\le C\mathsf r_*^{1/2}\int_{|\upsilon|>u_0}(1+|\upsilon|)e^{-\upsilon^2}d\upsilon\le C\mathsf r_*^{1/2}e^{-u_0^2/2},\]
which gives the first claim; integrating the tail from $\mathsf m$ on gives $\mathbb E_t(\mathsf r-\mathsf r_*)^2\le\mathsf m^2+1$, hence the second. For the third, $\mathbb P_t(|\mathsf r-\sqrt M|>\lambda\mathsf m)\le CM^{1/4}e^{-(\mathsf m/2-c_h)^2/2}$ is smaller than any power of $M$. If $\mathsf r\ge\sqrt M/2$ then $\kappa\ge h_-\sqrt M$, and Lemma~\ref{lem:zr-vm}(i) with $\psi_0=\lambda\varepsilon\mathsf m$ gives $\mathbb P_t(|\psi|>\psi_0\,|\,\mathsf r)\le C\mathsf m^{-1}e^{-h_-\mathsf m^2/(2\pi^2)}$, again smaller than any power of $M$; and $\mathbb P_t(\mathsf r<\sqrt M/2)$ is negligible. 

(c) Dividing the first formula of \eqref{eq:zr-Kcol} for $l=M+d$ by that for $l=M$ gives $\Phi_d=r^d\mu_d\Phi$. Moreover, by the second formula in \eqref{eq:zr-Kcol}, $\int|\varpi|^{2l}e^{-|\varpi|^2+2h\operatorname{Re}\varpi}dA=\pi\nu_l^2\,l!\,r^{-2l}/c_0$, so $\mathbb E|\varpi|^{2k}=\frac{(M+k)!}{M!}r^{-2k}\|\Phi_k\|^2$. By Lemma~\ref{lem:zr-out}(a) with $k=2d$,
\[\begin{gathered}\mathbb E|\mu_d|^4=\frac{(M+2d)!\,M!}{((M+d)!)^2}\,r^{-4d}\|\Phi_{2d}\|^2\\\le(1+4BM^{-1/8})e^{2hd/\sqrt M}\prod_{i=1}^d\frac{M+d+i}{M+i}\\\le(1+4BM^{-1/8})e^{2hd/\sqrt M+d^2/M},\end{gathered}\]
which is bounded for $d\le\ell_1$.
\end{proof}

\smallskip\noindent\emph{Normalisation.}

\begin{lemma}\label{lem:zr-norm}
$A_N^2=C_{\rm col}^2M^{-1/4}e^{-2bM+2h\sqrt M}\,[1+\mathsf O(M^{-1/2})]$; consequently $A_N=rC_{\rm col}F_N\,[1+\mathsf O(N^{-1/2})]$.
\end{lemma}
\begin{proof}
In the notation of the proof of Lemma~\ref{lem:zr-columns}, $A_N^2=e^{\phi(\beta)}e^{-2bM}\mathcal I(x)\,\mathbb E_xd_J$ with $x=h\sqrt M$, $d_j=\prod_{i<j}(1-i/M)$ and $J$ of law $x^{2j}/((j!)^2\mathcal I(x))$. Write $J=x+\tau$. Since $\frac{j}{(j!)^2}\cdot j=\frac1{((j-1)!)^2}$, $\mathbb EJ^2=x^2$ exactly. Also $\mathbb EJ=\frac{x\mathcal I'(x)}{2\mathcal I(x)}=x\,\mathbb E\cos y$, where $y$ is von Mises with $\kappa=2x$. Hence, by Lemma~\ref{lem:zr-vm}(iii), $|\mathbb E\tau|=x\mathbb E(1-\cos y)\le\frac12$ and $\mathbb E\tau^2=2x^2\mathbb E(1-\cos y)\le x$. Let $\mathsf W=\{|\tau|\le\sqrt x\,\mathsf m\}$; by Lemma~\ref{lem:zr-bessel}(c) with $\epsilon=\mathsf m/\sqrt x$, $\mathbb P(\mathsf W^c)\le20\sqrt xe^{-\mathsf m^2/4}$, smaller than any power of $M$.

For $j\le M/2$, $\log(1-y)\le-y$ and $\log(1-y)\ge-y-y^2$ ($y\le\frac12$) give $-\frac{j(j-1)}{2M}-\frac{j^3}{3M^2}\le\log d_j\le-\frac{j(j-1)}{2M}$. On $\mathsf W$, with $j=x+\tau$, $\frac{j(j-1)}{2M}=\frac{h^2}2+\frac{h\tau}{\sqrt M}+\mathsf O(M^{-1/2})$ and $\frac{j^3}{M^2}=\mathsf O(M^{-1/2})$, so $e^{h^2/2}d_J=1-\frac{h\tau}{\sqrt M}+\mathsf O(M^{-1/2})$ (note $h\tau/\sqrt M=\mathsf O(M^{-1/4})$). Using $0\le d_J\le1$, $|\mathbb E\tau\mathbf 1_{\mathsf W^c}|\le(\mathbb E\tau^2)^{1/2}\mathbb P(\mathsf W^c)^{1/2}$ and $|\mathbb E\tau|\le\frac12$,
\[e^{h^2/2}\mathbb E_xd_J=1-\frac h{\sqrt M}\mathbb E\tau+\mathsf O(M^{-1/2})=1+\mathsf O(M^{-1/2}).\]
Finally $\mathcal I(x)=\frac{e^{2x}}{2\sqrt{\pi x}}[1+O(1/x)]$ by Lemma~\ref{lem:zr-bessel}(a),(b), and $C_{\rm col}^2=\frac{e^{\phi(\beta)-h^2/2}}{2\sqrt\pi h^{1/2}}$. For the consequence, $e^{-bM}=re^{-bN}$, $(N/M)^{1/8}=1+O(1/N)$ and $h(\sqrt M-\sqrt N)=O(N^{-1/2})$.
\end{proof}

\smallskip\noindent\emph{Outward columns.} Put $\Psi_1:=\varepsilon^{-1}(\Phi_1/r-\Phi)=\varepsilon^{-1}(\mu_1-1)\Phi$, a real vector, $w_0^+:=w^+=\sum_{d\ge0}r^de_{M+d}$ and $w_1^+:=\sum_{d\ge0}dr^de_{M+d}$.

\begin{lemma}\label{lem:zr-outward}
\textup{(a)} $\|\Psi_1\|^2=\frac1{2h}+\mathsf O(M^{-1/2})$ and $\langle\Phi,\Psi_1\rangle=\mathsf O(\varepsilon)$. \textup{(b)} $\big\|PKQ/A_N-P\Phi(w_0^+)^{\mathsf T}-\varepsilon P\Psi_1(w_1^+)^{\mathsf T}\big\|_1=\mathsf O(\varepsilon^2)$.
\end{lemma}
\begin{proof}
(a) We have $|\mu_1-1|^2=(\mathsf s-1)^2+2\mathsf s(1-\cos\psi)$ with $\mathsf s=\mathsf r/\sqrt{M+1}$. By Lemma~\ref{lem:zr-conc}(b), $\mathbb E(\mathsf s-1)^2=\mathsf O(M^{-1})$. On $\{\mathsf r\ge\sqrt M/2\}$, Lemma~\ref{lem:zr-vm}(iii) with $\kappa=2h\mathsf r$ gives $\mathbb E[1-\cos\psi\,|\,\mathsf r]=\frac1{4h\mathsf r}+O(M^{-1})$, hence $\mathbb E[2\mathsf s(1-\cos\psi)\mathbf 1_{\mathsf r\ge\sqrt M/2}]=\frac1{2h\sqrt{M+1}}+O(M^{-1})$; the complement of $\{\mathsf r\ge\sqrt M/2\}$ is negligible by Lemma~\ref{lem:zr-conc}(b),(c) and Cauchy-Schwarz. Multiplying by $\varepsilon^{-2}=M^{1/2}$ gives the first claim. For the second, the sine part of $\mathbb E\mu_1$ vanishes by the symmetry $\psi\mapsto-\psi$, so $\mathbb E(\mu_1-1)=\frac{\mathbb E\mathsf r-\sqrt{M+1}}{\sqrt{M+1}}-\frac{\mathbb E[\mathsf r(1-\cos\psi)]}{\sqrt{M+1}}=\mathsf O(M^{-1/2})$, because $\mathbb E[\mathsf r(1-\cos\psi)\,|\,\mathsf r]\le\frac1{2h}$ for $\mathsf r\ge\sqrt M/2$. Thus $\langle\Phi,\Psi_1\rangle=\varepsilon^{-1}\mathbb E(\mu_1-1)=\mathsf O(\varepsilon)$.

(b) The operator is $\sum_{d\ge0}P(\Phi_d-r^d\Phi-dr^d\varepsilon\Psi_1)e_{M+d}^{\mathsf T}$, whose trace norm is at most $\sum_d\|\Phi_d-r^d\Phi-dr^d\varepsilon\Psi_1\|$, and $\Phi_d-r^d\Phi-dr^d\varepsilon\Psi_1=r^df_d\Phi$ with $f_d=(\mu_d-1)-d(\mu_1-1)$. Let $d\le\ell_1$. On $\mathcal B$, $\mathsf r=\sqrt M(1+\mathsf O(M^{-1/2}))$, so $\mathsf r^d/\sqrt{(M+1)\cdots(M+d)}=1+\mathsf O(M^{-1/2})$, and $|e^{id\psi}-1-id\psi|\le\frac12d^2\psi^2=\mathsf O(\varepsilon^2)$; hence $\mu_d-1=id\psi+\mathsf O(\varepsilon^2)$ and $f_d=\mathsf O(\varepsilon^2)$ on $\mathcal B$. Off $\mathcal B$, by Cauchy-Schwarz and Lemma~\ref{lem:zr-conc}(b),(c), $\|\mathbf 1_{\mathcal B^c}f_d\Phi\|\le(\mathbb E|f_d|^4)^{1/4}\mathbb P(\mathcal B^c)^{1/4}\le C(1+d)M^{-2}$. For $d>\ell_1$, Lemma~\ref{lem:zr-out}(a) and $h/\sqrt M\le b$ give $\|\Phi_d\|\le Ce^{-bd/2}$, so the term is at most $C(1+d)e^{-bd/2}$ and $\sum_{d>\ell_1}\le C\ell_1e^{-b\ell_1/2}\le C\mathsf mM^{-3/2}$.
\end{proof}

\smallskip\noindent\emph{Inward columns.} Let $\mathsf J$, $v=e^{g\xi\mathsf J}e_0$ and $\iota$ be as in Lemma~\ref{lem:zr-cut}, and let $\hat w_0^-=\sum_{j\ge0}r^{j+1}e_j$, $\hat w_1^-=\sum_{j\ge0}(j+1)r^{j+1}e_j$ on $\ell^2(\mathbb N_0)$, $w_i^-=\iota\hat w_i^-$ (so $w_0^-=w^-$). With $\mathcal H=d_0-g\mathsf J$ (invertible, since $\|g\mathsf J\|\le2g<d_0$) and $r+1/r=d_0/g$, $1/r-r=\omega h/g$, direct computation gives $\mathcal H\hat w_0^-=ge_0$ and $\mathcal H\hat w_1^-=\omega h\,\hat w_0^-$: for $j\ge1$, $d_0r^{j+1}-g(r^j+r^{j+2})=0$ and $d_0(j+1)r^{j+1}-g[jr^j+(j+2)r^{j+2}]=g[r^j-r^{j+2}]=\omega hr^{j+1}$; for $j=0$, $d_0r-gr^2=g$ and $d_0r-2gr^2=g(1-r^2)=\omega hr$. Since $\int_0^\infty e^{-d_0\xi}e^{g\xi\mathsf J}d\xi=\mathcal H^{-1}$ and $\int_0^\infty\xi e^{-d_0\xi}e^{g\xi\mathsf J}d\xi=\mathcal H^{-2}$,
\begin{equation}\label{eq:zr-wint}
w_0^-=g\int_0^\infty e^{-d_0\xi}\,\iota v\,d\xi,\qquad w_1^-=g\omega h\int_0^\infty\xi e^{-d_0\xi}\,\iota v\,d\xi.
\end{equation}

\begin{lemma}\label{lem:zr-inward}
$\big\|PU\Xi P/A_N-P\Phi(w_0^-)^{\mathsf T}-\varepsilon P\Psi_1(w_1^-)^{\mathsf T}\big\|_1=\mathsf O(\varepsilon^2)$.
\end{lemma}
\begin{proof}
For $0\le\theta\le\beta/2$, $\xi=\theta\sqrt N$, $t'=\beta-\theta$, let $\tilde a_\theta=e^{-\omega\theta N}K(t')e_M/A_N$, so that $a_\theta=P\tilde a_\theta$. By Lemma~\ref{lem:zr-columns} at $t'$ and \eqref{eq:zr-ANlow} (using $h_{t'}\le h$), $\|\tilde a_\theta\|\le C$. By \eqref{eq:zr-Kcol}, $\tilde a_\theta=\mathcal S_\theta\Phi$ with
\[\mathcal S_\theta=e^{\omega\theta}\frac{\kappa_{t'}}{\kappa_\beta}\,e^{(c'-c)\chi}\Big(1+\frac{x'-x}\varpi\Big)^M,\qquad x'-x=-\alpha e^b(1-e^{-\omega\theta}),\quad c'-c=-\alpha e^{-b}(e^{\omega\theta}-1),\]
where $x,c$ and $x',c'$ refer to $t=\beta$ and $t'$ (we used $r_{t'}^M/r_\beta^M=e^{\omega\theta M}$ and $M-N=1$). Let $\xi\le\ell_1$ and work on $\mathcal B$. Then $|\varpi|\ge\sqrt M/2$, $\theta\sqrt M=\xi(1+O(1/N))$, $\alpha\omega=g$, and with $e^b=1/r$,
\[M\log\Big(1+\frac{x'-x}\varpi\Big)=-\frac{g\xi}re^{-i\psi}+\mathsf O(M^{-1/2}),\qquad(c'-c)\chi=-gr\xi e^{i\psi}+\mathsf O(M^{-1/2}),\]
and $\log(\kappa_{t'}/\kappa_\beta)+\omega\theta=O(\theta)=\mathsf O(M^{-1/2})$. Here $e^{\pm i\psi}=1\pm i\psi+\mathsf O(\varepsilon^2)$, $g(r+1/r)=d_0$ and $g(1/r-r)=\omega h$, so
\[\log\mathcal S_\theta=-d_0\xi+i\omega h\xi\psi+\mathsf O(M^{-1/2}).\]
With $\Gamma:=\Phi+\omega h\xi\varepsilon\Psi_1=(1+\omega h\xi(\mu_1-1))\Phi$ and $\mu_1-1=i\psi+\mathsf O(\varepsilon^2)$ on $\mathcal B$, this gives $|\mathcal S_\theta-e^{-d_0\xi}(1+\omega h\xi(\mu_1-1))|\le\mathsf O(\varepsilon^2)(1+\xi)^2e^{-d_0\xi}$ on $\mathcal B$. Off $\mathcal B$: $\mathcal B_{1/2}'=\{|\mathsf r'-\sqrt M|\le\frac12\mathsf m,\ |\psi'|\le\frac12\varepsilon\mathsf m\}$, the box for $\varpi'=\chi+x_{t'}$, satisfies $\{\varpi'\in\mathcal B'_{1/2}\}\subset\{\varpi\in\mathcal B\}$, because $|\varpi-\varpi'|=|x-x'|\le C\ell_1/\sqrt N$ and $|\psi-\psi'|\le C|\varpi-\varpi'|/\sqrt M$. So Lemma~\ref{lem:zr-conc}(b) at $t'$ gives $\|\mathbf 1_{\mathcal B^c}\tilde a_\theta\|\le\|\tilde a_\theta\|M^{-\mathcal K_0/2}$, while $\|\mathbf 1_{\mathcal B^c}\Gamma\|\le C(1+\xi)M^{-\mathcal K_0/4}$ by Cauchy-Schwarz and Lemma~\ref{lem:zr-conc}(c). As $M^{-d_0\mathcal A}\le e^{d_0}e^{-d_0\xi}$ for $\xi\le\ell_1$ and $\mathcal K_0/4=2+d_0\mathcal A$, both are $\le C(1+\xi)M^{-2}e^{-d_0\xi}$. Since $(1+\xi)^2e^{-d_0\xi}\le Ce^{-d_*\xi}$ ($d_0>d_*$), with $\mathsf e_\theta:=a_\theta-e^{-d_0\xi}P\Gamma$,
\begin{equation}\label{eq:zr-eth}
\|\mathsf e_\theta\|\le\|\tilde a_\theta-e^{-d_0\xi}\Gamma\|\le\mathsf O(\varepsilon^2)e^{-d_*\xi}\qquad(\xi\le\ell_1).
\end{equation}

By the proof of Lemma~\ref{lem:zr-in}, $PU\Xi P/A_N=G_0\int_0^{\beta\sqrt N/2}a_\theta v_N^{\mathsf T}d\xi$ with $G_0=g\sqrt{M/N}$, and by \eqref{eq:zr-wint}, $P\Phi(w_0^-)^{\mathsf T}+\varepsilon P\Psi_1(w_1^-)^{\mathsf T}=g\int_0^\infty e^{-d_0\xi}P\Gamma(\iota v)^{\mathsf T}d\xi$. On $[0,\ell_1]$ write
\[\begin{aligned}G_0a_\theta v_N^{\mathsf T}-ge^{-d_0\xi}P\Gamma(\iota v)^{\mathsf T}={}&G_0\mathsf e_\theta v_N^{\mathsf T}+G_0e^{-d_0\xi}P\Gamma(v_N-\iota v)^{\mathsf T}\\&+(G_0-g)e^{-d_0\xi}P\Gamma(\iota v)^{\mathsf T}.\end{aligned}\]
Their integrals are bounded in trace norm as follows. Here $G_0\le\sqrt2g$, $\|v_N\|\le C_{\rm sup}e^{d_s\xi}$, $\|P\Gamma\|\le C$ (as $\varepsilon\xi\le\varepsilon\ell_1\le1$).
\begin{itemize}
\item By \eqref{eq:zr-eth}, $\int_0^{\ell_1}\|G_0\mathsf e_\theta\|\|v_N\|d\xi\le\mathsf O(\varepsilon^2)\int_0^\infty e^{-\eta_2\xi}d\xi=\mathsf O(\varepsilon^2)$.
\item By Lemma~\ref{lem:zr-cut}(iii) ($\ell_1\le\varsigma\sqrt N$ for large $N$), $\int_0^{\ell_1}e^{-d_0\xi}\|v_N-\iota v\|d\xi\le N^{-1/2}\int_0^\infty e^{-\zeta\xi}[(q_*^2+\omega q_*)\xi^2+q_*\xi]d\xi=O(N^{-1/2})$.
\item $G_0-g\le g/(2N)$ and $\|\iota v\|\le e^{2g\xi}$ give $O(N^{-1})\int_0^\infty e^{-(d_0-2g)\xi}d\xi=O(N^{-1})$.
\end{itemize}
On $[\ell_1,\infty)$, Lemma~\ref{lem:zr-long} gives $\|a_\theta\|\le(1+L_*(1+\xi/\beta))e^{-d_*\xi}$ (use $z\le1$ and $\|e^{-d_0\xi}u\|\le e^{-d_*\xi}$), so $\int_{\ell_1}^\infty\|G_0a_\theta\|\|v_N\|d\xi\le C\int_{\ell_1}^\infty(1+\xi)e^{-\eta_2\xi}d\xi\le C\mathsf mM^{-3}$, and $\|P\Gamma\|\le C(1+\xi)$, $\|\iota v\|\le e^{2g\xi}$ give $g\int_{\ell_1}^\infty e^{-d_0\xi}\|P\Gamma\|\|\iota v\|d\xi\le C\mathsf mM^{-3}$ (as $\eta_0\ell_1\ge3\mathsf m$). Altogether the error is $\mathsf O(\varepsilon^2)$.
\end{proof}

\smallskip\noindent\emph{Two rank-one terms.}

\begin{lemma}\label{lem:zr-two}
Let $x_1,x_2,y_1,y_2$ be real vectors with $y_1\ne0$, $\mu=\langle y_1,y_2\rangle/\|y_1\|^2$, $y_2^\perp=y_2-\mu y_1\ne0$, $x_1'=x_1+\mu x_2$ and $Y'=x_1y_1^{\mathsf T}+x_2y_2^{\mathsf T}$. With $p_1=\|y_1\|\|x_1'\|$, $p_2=\|y_2^\perp\|\|x_2\|$ and $c_{12}=\|y_1\|\|y_2^\perp\|\langle x_1',x_2\rangle$, if $p_1+p_2>0$ then
\[p_1+p_2-\frac{2|c_{12}|}{p_1+p_2}\le\|Y'\|_1\le p_1+p_2.\]
\end{lemma}
\begin{proof}
$Y'=x_1'y_1^{\mathsf T}+x_2y_2^{\perp\mathsf T}$ with $y_1\perp y_2^\perp$. Let $\tilde Y$ have the orthonormal columns $y_1/\|y_1\|$, $y_2^\perp/\|y_2^\perp\|$ and $\tilde X=[x_1',x_2]\operatorname{diag}(\|y_1\|,\|y_2^\perp\|)$; then $Y'=\tilde X\tilde Y^{\mathsf T}$, and $\|Y'\|_1=\operatorname{tr}\sqrt G$ with $G=\tilde X^{\mathsf T}\tilde X=\begin{pmatrix}p_1^2&c_{12}\\c_{12}&p_2^2\end{pmatrix}$. Hence $(\operatorname{tr}\sqrt G)^2=p_1^2+p_2^2+2\sqrt{p_1^2p_2^2-c_{12}^2}\le(p_1+p_2)^2$. By Cauchy-Schwarz $|c_{12}|\le p_1p_2$, and $\sqrt{p_1^2p_2^2-c_{12}^2}\ge p_1p_2-|c_{12}|$, so $(\operatorname{tr}\sqrt G)^2\ge(p_1+p_2)^2-2|c_{12}|\ge(p_1+p_2-2|c_{12}|/(p_1+p_2))^2$, because $4c_{12}^2/(p_1+p_2)^2\le2|c_{12}|$ as $|c_{12}|\le p_1p_2\le\frac12(p_1+p_2)^2$.
\end{proof}

\begin{proof}[Proof of \eqref{eq:zr-sharp} and \eqref{eq:zr-sharp-loc}]
\emph{The model operator.} Put $w_i=w_i^++w_i^-$ ($i=0,1$; $w_0=w$) and $Y_0=P\Phi w_0^{\mathsf T}+\varepsilon P\Psi_1w_1^{\mathsf T}$. Since $Y=PKQ+PU\Xi P$, Lemmas~\ref{lem:zr-outward} and~\ref{lem:zr-inward} give $\|Y/A_N-Y_0\|_1=\mathsf O(\varepsilon^2)$. Let $\Pi_L=\mathbf 1_{\{N_\flat<n\le N-\ell_1\}}\le P$ and $\Pi_R=\mathbf 1_{\{n>N-\ell_1\}}$, so $\Pi_L\Pi_R=0$, and
\[Y_\sharp:=\Pi_LY_0\Pi_R=x_1y_1^{\mathsf T}+x_2y_2^{\mathsf T},\quad x_1=\Pi_L\Phi,\ x_2=\varepsilon\Pi_L\Psi_1,\ y_1=\Pi_Rw_0,\ y_2=\Pi_Rw_1.\]
The proof of Lemma~\ref{lem:zr-loc}(a) is valid with $\ell=\ell_1$ ($b(\ell_1+1)\le\frac12\delta\sqrt M$) and applies verbatim to $e_{M+1}$ (the diagonal entry $K_{M+1,M+1}$ obeys the bound of $K_{MM}$ up to the factor $e^{\sqrt a}$, and $\|\mathcal K_{\varrho_0}\|\le C_\varrho$ is independent of the vector). Thus for $\Phi_0=\Phi$ and $\Phi_1$,
\[\|(1-\Pi_L)\Phi_d\|\le CM^{1/8}\big(e^{b(\ell_1+1)/2-\delta\sqrt M}+e^{-\frac52bM}\big)\le M^{-2}\quad(d=0,1).\]
Hence $\|(1-\Pi_L)\Phi\|$ and $\|(1-\Pi_L)\varepsilon\Psi_1\|=\|(1-\Pi_L)(\Phi_1/r-\Phi)\|$ are $O(M^{-2})$. Also $\|(1-\Pi_R)w_i\|\le C\ell_1r^{\ell_1}\le CM^{-2}$. Since $Y_0=PY_0$ and $P-\Pi_L=P(1-\Pi_L)$, writing $Y_0-Y_\sharp$ as four rank-one terms, $\|Y_0-Y_\sharp\|_1\le CM^{-2}$. In particular $\|x_1\|=1-O(M^{-4})$, and by Lemma~\ref{lem:zr-outward}(a) $\|x_2\|=\frac\varepsilon{\sqrt{2h}}+\mathsf O(\varepsilon^3)$ and
\[\langle x_1,x_2\rangle=\varepsilon\langle\Phi,\Psi_1\rangle-\langle(1-\Pi_L)\Phi,(1-\Pi_L)\varepsilon\Psi_1\rangle=\mathsf O(\varepsilon^2).\]

\emph{The boundary vectors.} Let $w_i^\infty$ ($i=0,1$) be given by the formulas for $w_i$ with $j$ running over all $j\ge0$ (vectors on $\mathbb Z$, indexed by $n=N-j\in\mathbb Z$ on the left); then $\|w_0^\infty\|^2=\frac{1+r^2}{1-r^2}=W^2$ exactly. Since $\Pi_R$ keeps all $d\ge0$ and the terms $j<\ell_1$, $\|\Pi_Rw_i-w_i^\infty\|\le C\ell_1r^{\ell_1}=O(M^{-2})$. Let $\mathsf k$ be the function equal to $d$ on $e_{M+d}$ ($d\ge0$) and to $j+1$ on $e_{N-j}$ ($j\ge0$), so $w_1^\infty=\mathsf kw_0^\infty$, and give weight $w_0^\infty(n)^2/W^2$ to $n$ (total mass exactly $1$). Then $\mathbb P_w(\mathsf k=0)=1/W^2$ and $\mathbb P_w(\mathsf k=k)=2r^{2k}/W^2$ ($k\ge1$), so $\mathbb E_w\mathsf k=\frac{2r^2}{1-r^4}$, $\mathbb E_w\mathsf k^2=\frac{2r^2}{(1-r^2)^2}$ and
\[\Big\|w_1^\infty-\frac{\langle w_0^\infty,w_1^\infty\rangle}{\|w_0^\infty\|^2}w_0^\infty\Big\|^2=W^2\operatorname{Var}_w\mathsf k=W^2V,\qquad V=\frac{2r^2(1+r^4)}{(1-r^2)^2(1+r^2)^2}.\]
Since $\|y_1\|\ge W/2$, replacing $(y_1,y_2)$ by $(w_0^\infty,w_1^\infty)$ changes $\|y_1\|$, $\mu$ and $\|y_2^\perp\|$ by $O(M^{-2})$. So $\|y_1\|=W+O(M^{-2})$, $\|y_2^\perp\|=W\sqrt V+O(M^{-2})$ and $|\mu|\le C$.

\emph{Trace norm of $Y_\sharp$.} Lemma~\ref{lem:zr-two} applies with $Y'=Y_\sharp$: $\|x_1'\|^2=\|x_1\|^2+2\mu\langle x_1,x_2\rangle+\mu^2\|x_2\|^2$, so $p_1=\|x_1\|\|y_1\|+\mathsf O(\varepsilon^2)=W+\mathsf O(\varepsilon^2)$, $p_2=\|x_2\|\|y_2^\perp\|=\varepsilon W\sqrt{V/(2h)}+\mathsf O(\varepsilon^3)$, and $|c_{12}|\le C\varepsilon^2$. Hence
\[\|Y_\sharp\|_1=W\big[1+A\varepsilon\big]+\mathsf O(\varepsilon^2),\qquad A=\sqrt{V/(2h)}.\]

\emph{The charged block.} Put $X^\sharp=A_N(Y_\sharp+Y_\sharp^{\mathsf T})$. As $\Pi_L\Pi_R=0$, $Y_\sharp+Y_\sharp^{\mathsf T}$ is off-diagonal with blocks $Y_\sharp,Y_\sharp^{\mathsf T}$, so $\|X^\sharp\|_1=2A_N\|Y_\sharp\|_1$. By \eqref{eq:zr-X}, $X_N-X^\sharp=(Y-A_NY_\sharp)+(Y-A_NY_\sharp)^{\mathsf T}-P\Xi^2P+QKQ$, and $\|Y-A_NY_\sharp\|_1=A_N\mathsf O(\varepsilon^2)$. By Lemma~\ref{lem:zr-xi}, $\|P\Xi^2P\|_1\le B_*^2N^{-1/8}e^{-\delta\sqrt N}F_N$, and $\Tr QKQ\le T_cr^Ne^{2\sqrt{aM}}\le CN^{1/8}e^{-\delta\sqrt N}F_N$ (Lemma~\ref{lem:zr-diag}, $e^{-bN}=F_NN^{1/8}e^{-h\sqrt N}$). Since $A_N\ge\frac14rC_{\rm col}F_N$ by \eqref{eq:zr-ANlow}, 
\begin{equation}\label{eq:zr-Xerr}
\|X_N-X^\sharp\|_1=o(\varepsilon F_N),\qquad\|X_N\|_1=2A_NW[1+A\varepsilon]+o(\varepsilon F_N).
\end{equation}

\emph{Proof of \eqref{eq:zr-sharp}.} $\Delta=\mathcal D/Z+(1/Z-1/Z_N)e^{-\beta Ph_xP}$ with $\mathcal D=e^{-\beta h_x}-e^{-\beta Ph_xP}$, and $\|e^{-\beta Ph_xP}\|_1=Z_N$, so $|\|\Delta\|_1-\|\mathcal D\|_1/Z|\le z_N=O(N^{-3/8}F_N)$ by \eqref{eq:zr-zN}. Moreover $\|\mathcal D\|_1=2\|Qr^n\|_1+2\|X_N\|_1$, and $\|Qr^n\|_1=T_ne^{-bN}=T_nN^{1/8}e^{-h\sqrt N}F_N=o(\varepsilon F_N)$. With \eqref{eq:zr-Xerr}, Lemma~\ref{lem:zr-norm}, $\varepsilon=N^{-1/4}(1+O(1/N))$ and $C=4rC_{\rm col}W/Z$,
\[\|\Delta\|_1=\frac{4WA_N}Z[1+A\varepsilon]+o(\varepsilon F_N)=CF_N\,[1+AN^{-1/4}+o(N^{-1/4})].\]

\emph{Proof of \eqref{eq:zr-sharp-loc}.} $H_N=\mathbf 1_{\{n>N_\flat\}}$ fixes $X^\sharp$ (support in $n>N_\flat$) and $Qr^n$ and $QKQ$-type blocks ($H_NQ=Q$), and $\|B-H_NBH_N\|_1\le2\|B\|_1$. As in the proof of \eqref{eq:zr-L}, $H_N\mathcal DH_N$ is the direct sum of $H_N(Qr^n)H_N=Qr^n$ (twice) and $H_NX_NH_N$ (twice), so
\[\|\Delta-H_N\Delta H_N\|_1\le\frac4Z\|X_N-X^\sharp\|_1+2z_N=o(\varepsilon F_N).\]
\end{proof}

\medskip\noindent\textbf{Part 5. From one site to $s$ sites.} Write $P_B=1-H_N=\mathbf 1_{\{n\le N_\flat\}}$, $p_B=\Tr(P_B\rho)$, $q_B=1-p_B=\Tr(H_N\rho)$, $\varphi=\|H_N\Delta H_N\|_1\le\|\Delta\|_1$ and $\mathcal T=\rho^{\otimes s}-\sigma_N^{\otimes s}$, so that $D_N(S)=\|\mathcal T\|_1$ by \eqref{eq:zl-D}. For a one-site operator $Y$, $Y_x$ acts on the factor $x\in S=\{1,\dots,s\}$, and $Y_{\ne x}=\bigotimes_{y\ne x}Y_y$.

\begin{lemma}\label{lem:zr-product}
(a) $F_N\le C_FN^{-1/16}$ for all $N\ge1$, and $q_B\le C_\rho/(2N)$ for $N\ge16(\lceil4a/b^2\rceil+2)$.
(b) $D_N(S)\le s\|\Delta\|_1$.
(c) If $s\|\Delta\|_1\le1$, then $D_N(S)\ge s\varphi\,p_B^{s-1}-s(s-1)q_B\|\Delta\|_1-\frac e2s^2\|\Delta\|_1^2$.
\end{lemma}
\begin{proof}
(a) The maximum of $-by^2+hy$ is $h^2/(4b)$, so $F_N\le e^{h^2/(4b)}N^{-1/8}\le C_FN^{-1/16}$. The four blocks of $h_x$ give $Z\,q_B=2\sum_{n>N_\flat}r^n+2\sum_{n>N_\flat}K_{nn}$ (the sign conjugation $(-1)^n$ commutes with $H_N$). Here $\sum_{n>N_\flat}r^n=T_nr^{N_\flat}$, and \eqref{eq:zr-tail} with $n_0=N_\flat+1>N/8\ge4a/b^2$ gives $\sum_{n\ge n_0}K_{nn}\le T_ce^{-2\sqrt a}r^{N_\flat}e^{2\sqrt{a(N_\flat+1)}}$. Hence $q_B\le\frac{2T}Zr^{N_\flat}e^{2\sqrt{a(N_\flat+1)}}$. By $2\sqrt{ay}\le\frac b2y+\frac{2a}b$ and $N_\flat\ge N/8-1$,
\[r^{N_\flat}e^{2\sqrt{a(N_\flat+1)}}\le e^{-\frac b2N_\flat+\frac b2+\frac{2a}b}\le e^{-bN/16+b+2a/b}\le\frac{16}{bN}e^{b+2a/b},\]
using $e^{-y}\le1/y$ at $y=bN/16$. Thus $q_B\le\frac{32Te^{2a/b+b}}{bZ}\,N^{-1}=\frac{C_\rho}{2N}$.

(b) Telescoping, $\mathcal T=\sum_{x=1}^s\rho^{\otimes(x-1)}\otimes\Delta\otimes\sigma_N^{\otimes(s-x)}$, and $\|\rho\|_1=\|\sigma_N\|_1=1$.

(c) Since $\sigma_N=\rho-\Delta$, expanding $\sigma_N^{\otimes s}=\bigotimes_y(\rho_y-\Delta_y)$ gives $\mathcal T=\sum_x\Delta_x\rho_{\ne x}-\mathcal T_{\ge2}$, where $\mathcal T_{\ge2}=\sum_{|X|\ge2}(-1)^{|X|}\Delta_X\otimes\rho_{S\setminus X}$ and, by $\|\rho\|_1=1$ and the binomial theorem,
\[\|\mathcal T_{\ge2}\|_1\le(1+\|\Delta\|_1)^s-1-s\|\Delta\|_1\le e^{s\|\Delta\|_1}-1-s\|\Delta\|_1\le\tfrac12s^2\|\Delta\|_1^2e^{s\|\Delta\|_1}\le\tfrac e2s^2\|\Delta\|_1^2 .\]
Let $\Pi_x=H_N^{(x)}\prod_{y\ne x}P_B^{(y)}$. These are mutually orthogonal projections (at site $x$ one has $H_N$ and the other has $P_B$, and $H_NP_B=0$). The pinching $Y\mapsto\sum_x\Pi_xY\Pi_x+\Pi_0Y\Pi_0$, $\Pi_0=1-\sum_x\Pi_x$, contracts the trace norm and has block-diagonal output, so $\sum_x\|\Pi_xY\Pi_x\|_1\le\|Y\|_1$. Apply this to $\mathcal T$ and to $\mathcal T_{\ge2}$. The matched term is $\Pi_x\Delta_x\rho_{\ne x}\Pi_x=(H_N\Delta H_N)_x\otimes\bigotimes_{y\ne x}(P_B\rho P_B)_y$, of trace norm $\varphi\,p_B^{s-1}$ because $P_B\rho P_B\ge0$. For $x'\ne x$, $\Pi_x\Delta_{x'}\rho_{\ne x'}\Pi_x=(H_N\rho H_N)_x\otimes(P_B\Delta P_B)_{x'}\otimes\bigotimes_{y\ne x,x'}(P_B\rho P_B)_y$ has trace norm at most $q_B\|\Delta\|_1p_B^{s-2}\le q_B\|\Delta\|_1$. The triangle inequality gives $\|\Pi_x\mathcal T\Pi_x\|_1\ge\varphi p_B^{s-1}-(s-1)q_B\|\Delta\|_1-\|\Pi_x\mathcal T_{\ge2}\Pi_x\|_1$. Summing over $x$,
\[D_N(S)\ge\sum_x\|\Pi_x\mathcal T\Pi_x\|_1\ge s\varphi p_B^{s-1}-s(s-1)q_B\|\Delta\|_1-\|\mathcal T_{\ge2}\|_1 .\qedhere\]
\end{proof}

\begin{proof}[Proof of Theorem~\ref{thm:zero-rate}]
(ii) Upper bound. For $N\ge N_{\rm up}$, Lemma~\ref{lem:zr-product}(b) and \eqref{eq:zr-U} give $R_N(S)\le s\|\Delta\|_1/F_N\le sC+sK_{\rm up}(1)N^{-1/16}=sC+K_{\rm up}(s)N^{-1/16}$.

Lower bound. Let $N\ge\max\{N_{\rm lo}(s),N_{\rm up}\}$. Then $N\ge N_{\rm lo}(1)$, $N\ge16(\lceil4a/b^2\rceil+2)$, and $\|\Delta\|_1\le DF_N\le DC_FN^{-1/16}$ by Proposition~\ref{prop:zr-one-site} and Lemma~\ref{lem:zr-product}(a). As $N\ge(sDC_F)^{16}$, we get $s\|\Delta\|_1\le1$, so Lemma~\ref{lem:zr-product}(c) applies. Put $\ell_0=CF_N[1-C_{\rm local}N^{-1/16}]\le CF_N$, so that $\varphi\ge\ell_0$ by \eqref{eq:zr-L}. By Bernoulli, $p_B^{s-1}=(1-q_B)^{s-1}\ge1-(s-1)q_B$. If $\ell_0\ge0$, then $p_B^{s-1}\varphi\ge p_B^{s-1}\ell_0\ge\ell_0-(s-1)q_B\ell_0\ge\ell_0-(s-1)q_BCF_N$. If $\ell_0<0$, then $p_B^{s-1}\varphi\ge0>\ell_0-(s-1)q_BCF_N$. So in both cases, with $\|\Delta\|_1\le DF_N$,
\[D_N(S)\ge sCF_N[1-C_{\rm local}N^{-1/16}]-s(s-1)q_B(C+D)F_N-\tfrac e2s^2D^2F_N^2 .\]
Divide by $F_N$ and use $q_B\le C_\rho/(2N)\le C_\rho N^{-1/16}$ and $F_N\le C_FN^{-1/16}$:
\[R_N(S)\ge sC-\big[sCC_{\rm local}+s(s-1)C_\rho(C+D)+\tfrac e2s^2D^2C_F\big]N^{-1/16}=sC-K_{\rm lo}(s)N^{-1/16}.\]

(i) By Proposition~\ref{prop:zr-one-site}, $\|\Delta\|_1\le DF_N\to0$, so $s\|\Delta\|_1\le1$ for large $N$. Since $\varphi\le\|\Delta\|_1$ and $p_B^{s-1}\ge1-(s-1)q_B$, Lemma~\ref{lem:zr-product}(c) yields
\[s\|\Delta\|_1\ \ge\ D_N(S)\ \ge\ s\varphi-2s(s-1)q_B\|\Delta\|_1-\tfrac e2s^2\|\Delta\|_1^2 .\]
Here $\varphi\ge\|\Delta\|_1-\|\Delta-H_N\Delta H_N\|_1=\|\Delta\|_1-o(N^{-1/4}F_N)$ by \eqref{eq:zr-sharp-loc}; $q_B\|\Delta\|_1\le\frac{C_\rho}{2N}DF_N=o(N^{-1/4}F_N)$ by Lemma~\ref{lem:zr-product}(a); and $\|\Delta\|_1^2\le D^2F_N^2=o(N^{-1/4}F_N)$ because $F_N\to0$ exponentially. Hence $D_N(S)=s\|\Delta\|_1+o(N^{-1/4}F_N)$, and by \eqref{eq:zr-sharp},
\[R_N(S)=\frac{s\|\Delta\|_1}{F_N}+o(N^{-1/4})=sC\,[\,1+AN^{-1/4}+o(N^{-1/4})\,].\]
Since $A>0$, the bracket exceeds $1$ for all large $N$.

\emph{Remark.} Only the displayed inequalities and \eqref{eq:zr-sharp} were used, with $s$ fixed and $N$ the only variable; no numerical value enters any step.
\end{proof}

\section{Proof of the windowed cavity asymptotics}\label{app:cavity-asymptotic-proof}

\subsection*{Cluster sums and the one-step cavity comparison}

\begin{lemma}[Flow-cluster sums]\label{lem:cavity-flow}
Let $\nu\in\mathcal W_\Delta$ and let $\Gamma=(X,E)$ be a finite simple graph with at most $\Delta$ edges at every vertex. For every $y\in X$,
\[
 \sum_{\varkappa:\,y\in V}|V|\,\mathsf W_\nu(\varkappa)\le\mathsf F^\flat(\nu),
\]
and, consequently, $\sum_{x\in T}\sum_{\varkappa\in\mathcal C(x,S)}\mathsf W_\nu(\varkappa)\le|S|\,\mathsf F^\flat(\nu)$ for all $T,S\subset X$.
\end{lemma}
\begin{proof}
For $\nu=0$ only the trivial cluster has nonzero weight, and the sum is $1\le\mathsf F^\flat(0)$. Let $\nu>0$; then $0<\mathsf Q<\zeta$. \emph{Case $\Delta=2$.} By Lemma~\ref{lem:cmp-count}(b) a cluster through $y$ is a path window or arc ($n=v-1$, weight $\mathsf Q^n$, at most $n+1$ of them for each $n$) or a whole cycle ($n=v\ge3$, weight $\zeta\mathsf Q^{n-1}$), and for each $n$ only one of the two kinds occurs. With $\zeta<\ee^{8\nu}$ and $\sum_{n\ge3}n\mathsf Q^{n-1}\le(1-\mathsf Q)^{-2}$ the sum is at most $\sum_{n\ge0}(n+1)^2\mathsf Q^n+\ee^{8\nu}(1-\mathsf Q)^{-2}=\mathsf F^\flat_{\le2}$. \emph{Case $\Delta\ge3$.} Here $\varrho_\Delta<1$, $\varrho_\Delta^\Delta=\mathsf Q/\zeta$ and $\mathsf q_\Delta<1$. Apply Lemma~\ref{lem:cmp-count}(a) with $\ell=\varrho_\Delta$, $p=1-\varrho_\Delta$. For a cluster through $y$,
\[
 \frac{\mathsf W_\nu(\varkappa)}{p^n\ell^{\Delta v-2n}}=\frac{\mathsf Q^{v-1}\zeta^{n-v+1}}{p^n\ell^{\Delta v-2n}}=\frac{\zeta}{\mathsf Q}\Bigl(\frac{\mathsf Q}{\zeta\ell^{\Delta}}\Bigr)^v\Bigl(\frac{\zeta\ell^2}{p}\Bigr)^n=\frac\zeta{\mathsf Q}\,\mathsf q_\Delta^{\,n}.
\]
With $v\le n+1$ and $(n+1)\mathsf q_\Delta^n\le(1-\mathsf q_\Delta)^{-1}$, multiplying by $v\,p^n\ell^{\Delta v-2n}$ and summing over $\varkappa$ with Lemma~\ref{lem:cmp-count}(a) gives the bound $\mathsf F^\flat_\Delta$. For the consequence, a cluster with $V\cap S\ne\emptyset$ is counted at most $|V|$ times on the left and contains some $y\in S$, so the left side is at most $\sum_{y\in S}\sum_{\varkappa:\,y\in V}|V|\mathsf W_\nu(\varkappa)$.
\end{proof}

\emph{Mixed-versus-full comparison.} By Lemma~\ref{lem:cmp-component}, \eqref{eq:cmp-diff}, \eqref{eq:cmp-flow-sum} and Lemma~\ref{lem:cavity-flow} (the telescoping in \eqref{eq:cmp-flow-sum} may start from any $U\subset X$ and stop at any $U'\supset U$), for every admissible system, every $U\subset U'\subset X$, $N\ge N_{\rm b}$, $S\subset X$ with $|S|=l$ and $A\in\mathfrak A_S^{\rm ev}$,
\begin{equation}\label{eq:cav-mixed}
 |\langle A\rangle_U-\langle A\rangle_{U'}|\le\mathsf K_l\,\varphi_N\,\|A\|,\qquad\mathsf K_l=2\,l\,9^{l-1}J\,\mathsf F^\flat(u),\quad\mathsf K_0=0,
\end{equation}
the chain from $U$ to $U'$ adding the vertices of $U'\setminus U$ one at a time; $\mathsf K_l$ increases with $l$. In particular, taking $U=\emptyset$, $U'=X$, $N=B$ and $A=\mathbf 1-p_y(B)$ (for which $\langle A\rangle_X=0$), the full state has the one-site tail bound
\begin{equation}\label{eq:cav-tail}
 \Tr\bigl[(\mathbf 1-p_y(B))\varrho^\emptyset_y\bigr]\le\mathsf K_1\,\varphi_B\qquad(B\ge N_{\rm b}),
\end{equation}
where $\varrho^U_T$ denotes the reduced state on the sites $T$ of $\langle\cdot\rangle_U$.

For Lemma~\ref{lem:neutral-gain}, $\mathcal K(v,v')$ and $\mathcal K_0(v,v')$ are the ordered products of Lemma~\ref{lem:rank-two-path}: generated on $[v',v]$ by $h_{gq(\tau)}=\omega\mathfrak a^*\mathfrak a+gq(\tau)(\mathfrak a+\mathfrak a^*)$, respectively with the link between the number states $N$ and $N+1$ removed from each generator. Let $P=p_N$, $Q=1-P$.

\begin{lemma}[Neutral gain with a rate]\label{lem:neutral-gain}
Let $N\ge N_{\rm b}$, let $q:[0,\beta]\to\{-1,0,1\}$ be piecewise constant with finitely many pieces, let $0<\eta<\beta/2$, and suppose $q=0$ on an interval $I\subset[\eta,\beta-\eta]$ of length $\ell>0$. Put $d_\ell=G\ell\,\ee^{-2b}$, $d=\min\{d_\ell,\lambda_0\eta\}$ and $\mathsf C_*=\ee^{g^2\beta^2}$. Then, with $P=p_N$,
\[
 \|\mathcal K(\beta,0)-P\mathcal K_0(\beta,0)P\|_1\le2G\beta\,\mathsf C_*^2\ee^{2h}\sqrt{N+1}\;\ee^{-bN+(h-d)\sqrt N}+T_{\rm b}\,\ee^{-bN+2\sqrt a\sqrt N}.
\]
\end{lemma}
\begin{proof}
\emph{Majorant.} Put $f(\tau)=G|q(\tau)|\ge0$. Expanding each heat factor about $\omega\mathfrak n$, following the proof of \eqref{eq:exp-domination} (applied on each piece with coupling $gq_j$), and composing by positivity,
$|\mathcal K(v,v')_{ij}|,\ |\mathcal K_0(v,v')_{ij}|\le\mathsf K_f(v,v')_{ij}$, where $\mathsf K_f$ is the ordered product generated by $-(\omega\mathfrak n-f(\tau)(\mathfrak a+\mathfrak a^*))$ (entrywise nonnegative, with symmetric factors). Hence the column and row norms
of $\mathcal K,\mathcal K_0$ at $m$ are at most $\langle m|\mathsf K_f^{\mathsf T}\mathsf K_f|m\rangle^{1/2}$ and $\langle m|\mathsf K_f\mathsf K_f^{\mathsf T}|m\rangle^{1/2}$. These are diagonal elements of ordered heat products for the two symmetric schedules
$\tilde f$ of length $L=2(v-v')$: the original schedule followed by its reflection for the column bound, and its reflection followed by the original schedule for the row bound. In either order every neutral interval occurs twice.

\emph{Normal form.} For a schedule $\tilde f\ge0$ on $[0,L]$ let $A(\tau)=\int_0^\tau\ee^{-\omega(\tau-\tau')}\tilde f(\tau')d\tau'$, $B(\tau)=\int_0^\tau\ee^{-\omega\tau'}\tilde f(\tau')d\tau'$, $C(\tau)=\int_0^\tau\tilde f A$. Then the ordered product is
$\mathsf U(\tau)=\ee^{C}\ee^{A\mathfrak a^*}\ee^{-\omega\tau\mathfrak n}\ee^{B\mathfrak a}$. To verify this, apply the displayed product to a number vector $|m\rangle$. The lowering exponential terminates, and for each resulting number vector $|j\rangle$ the coefficients of $\ee^{A\mathfrak a^*}|j\rangle$ are $A^k\sqrt{(j+k)!}/(k!\sqrt{j!})$. Their factorial decay, also after multiplication by any fixed power of $j+k$ or differentiation in $A$, gives convergence in the domain of $\mathfrak n$ and piecewise norm differentiability, locally uniformly in $\tau$.
Differentiating the product on $|m\rangle$ and using the commutators on these convergent vectors yields
\[
 \mathsf U'|m\rangle=\bigl[-\omega\mathfrak n+\tilde f(\mathfrak a+\mathfrak a^*)\bigr]\mathsf U|m\rangle,
\]
because $A'=\tilde f-\omega A$, $B'=\tilde f\ee^{-\omega\tau}$ and $C'=\tilde f A$. The initial value is $|m\rangle$. On each constant-schedule interval the energy inequality
$\langle\psi,[-\omega\mathfrak n+\tilde f(\mathfrak a+\mathfrak a^*)]\psi\rangle\le(\tilde f^2/\omega)\|\psi\|^2$
gives uniqueness by Gronwall; concatenation covers the finitely many pieces. Thus the product agrees with the ordered heat propagator on number vectors and hence in its matrix elements. With $\mu=\ee^{-\omega L}$ and $A=A(L)$, $B=B(L)$, $C=C(L)$,
\[
 \langle m|\mathsf U|m\rangle=\ee^{C}\mu^m\sum_{j\le m}\binom mj\frac{(AB/\mu)^j}{j!}\le\ee^{C}\mu^m\sum_j\frac{(ABm/\mu)^j}{(j!)^2}\le\ee^{C}\mu^{m}\ee^{2\sqrt{ABm/\mu}},
\]
using $\binom mj\le m^j/j!$ and $\sum_jy^j/(j!)^2=\frac1\pi\int_0^\pi\ee^{2\sqrt y\cos\theta}d\theta\le\ee^{2\sqrt y}$. Moreover $A(\tau)\le G\tau$, so $C\le g^2L^2/2\le2g^2\beta^2$.

\emph{Neutral gain.} Let $c_L=|\alpha|(1-\ee^{-\omega L})$ and $h_\tau=2|\alpha|\sinh(\omega\tau)$, so $c_L\ee^{\omega L/2}=h_{L/2}$. Without a neutral interval, $A,B\le c_L$. If the schedule contains a neutral interval of length $\ell$, then, as the weights are at least $\ee^{-\omega L}\ge\ee^{-2b}$,
$A,B\le c_L-d_\ell$. Hence the column and row norms at $m$ of $\mathcal K(v,v')$ and $\mathcal K_0(v,v')$ are at most
\begin{equation}\label{eq:cav-colrow}
 \mathsf C_*\exp\bigl[-\omega(v-v')m+(h_{v-v'}-d')\sqrt m\bigr],\qquad d'=d_\ell\ \text{if }[v',v]\supset I,\ \ d'=0\text{ otherwise}
\end{equation}
(trivially true at $v=v'$).

\emph{Link Duhamel.} $\partial_\tau[\mathcal K(\beta,\tau)\mathcal K_0(\tau,0)]=\mathcal K(\beta,\tau)\Lambda(\tau)\mathcal K_0(\tau,0)$ with $\Lambda(\tau)=gq(\tau)\sqrt{N+1}(|N\rangle\langle N+1|+|N+1\rangle\langle N|)$ (domains as in Lemma~\ref{lem:rank-two-path}), and $\||x\rangle\langle y|\|_1=\|x\|\|y\|$, so
\[
 \|\mathcal K-\mathcal K_0\|_1\le G\sqrt{N+1}\int_0^\beta\bigl[\mathrm{col}_N(\mathcal K(\beta,\tau))\mathrm{row}_{N+1}(\mathcal K_0(\tau,0))+\mathrm{col}_{N+1}(\mathcal K(\beta,\tau))\mathrm{row}_N(\mathcal K_0(\tau,0))\bigr]d\tau.
\]
By \eqref{eq:cav-colrow}, with durations $v_1=\beta-\tau$, $v_2=\tau$ and $\kappa_k=h_{v_k}-d'_k$, each product is at most
$\mathsf C_*^2\exp[-\omega(v_1m_1+v_2m_2)+\kappa_1\sqrt{m_1}+\kappa_2\sqrt{m_2}]$ with $\{m_1,m_2\}=\{N,N+1\}$. Here $\omega(v_1m_1+v_2m_2)\ge bN$, and $\kappa_k\sqrt{m_k}\le\kappa_k\sqrt N+h$ (as $\kappa_k\le h_\beta=h$). Moreover $h_{v_1}+h_{v_2}=f_*(\tau):=2|\alpha|[\sinh\omega\tau+\sinh\omega(\beta-\tau)]$. This is symmetric about $\beta/2$, with $h-f_*$ concave, vanishing at $0,\beta$ and equal to $h-2\sqrt a=\delta_{\rm sh}$ at $\beta/2$ (since $2\sqrt a=4|\alpha|\sinh(b/2)$), so $h-f_*(\tau)\ge\lambda_0\min(\tau,\beta-\tau)$.
Therefore the exponent is at most $-bN+(h-\lambda_0\min(\tau,\beta-\tau)-d'_1-d'_2)\sqrt N+2h$. For $\eta\le\tau\le\beta-\eta$ use $d'_k\ge0$: the gain is at least $\lambda_0\eta\sqrt N$. For $\tau<\eta$ the interval $[\tau,\beta]\supset I$, so $d'_1=d_\ell$; for $\tau>\beta-\eta$, $[0,\tau]\supset I$, so $d'_2=d_\ell$. In all cases the total gain is at least $d\sqrt N$, whence
\[
 \|\mathcal K(\beta,0)-\mathcal K_0(\beta,0)\|_1\le2G\beta\,\mathsf C_*^2\ee^{2h}\sqrt{N+1}\,\ee^{-bN+(h-d)\sqrt N}.
\]

\emph{Discarded block.} $\mathcal K_0=P\mathcal K_0P+Q\mathcal K_0Q$, and the proof of Lemma~\ref{lem:rank-two-path} gives $\|Q\mathcal K_0(\beta,0)Q\|_1\le\Tr(Q\ee^{-\beta h_*})\le T_{\rm b}\ee^{-bN+2\sqrt a\sqrt N}$ for every charge path ($h_*=\omega\mathfrak n-G(\mathfrak a+\mathfrak a^*)$). So
$\|\mathcal K-P\mathcal K_0P\|_1\le\|\mathcal K-\mathcal K_0\|_1+\|Q\mathcal K_0Q\|_1$.
\end{proof}

Put $d_0=\min\{G\beta\ee^{-2b}/8,\ \delta_{\rm sh}/8\}$ and $C_{\rm path}=2\sqrt2\,G\beta\,\ee^{2g^2\beta^2+2h}$. For $\vartheta\in\{\frac18,\frac7{16}\}$ put $\nu_\vartheta=\vartheta-\frac1{16}$ (so $\nu_{1/8}=\frac1{16}$, $\nu_{7/16}=\frac38$) and $\tilde R^\vartheta_N=C_{\rm path}N^{5/8}\ee^{-d_0N^{1/2-\vartheta}}+T_{\rm b}N^{1/8}\ee^{-\delta_{\rm sh}\sqrt N}$. Since $N^{11/16}\ee^{-d_0N^{3/8}}\le T(\frac{11}6,d_0)$, $N^{3/16}\ee^{-\delta_{\rm sh}\sqrt N}\le T(\frac38,\delta_{\rm sh})$, $N\ee^{-d_0N^{1/16}}\le T(16,d_0)$ and $N^{1/2}\ee^{-\delta_{\rm sh}\sqrt N}\le T(1,\delta_{\rm sh})$,
\begin{equation}\label{eq:cav-rem}
 \tilde R^\vartheta_N\le R_\vartheta N^{-\nu_\vartheta},\qquad R_{1/8}=C_{\rm path}T(\tfrac{11}6,d_0)+T_{\rm b}T(\tfrac38,\delta_{\rm sh}),\quad R_{7/16}=C_{\rm path}T(16,d_0)+T_{\rm b}T(1,\delta_{\rm sh}).
\end{equation}

\begin{lemma}[Word comparison]\label{lem:cavity-word}
Let $(\Gamma,(t_e))$ be admissible, $N\ge N_{\rm b}$, $U\subset X$, $x\in X\setminus U$, $W=U\cup\{x\}$ and $\varkappa=(V,C)$ a cluster with $x\in V$. For a word $w'$ on the edges $C$ with $m=|w'|$ letters, let $T^{V;U,U'}_{w'}$ ($U'\in\{U,W\}$) be its operator in the notation of Lemma~\ref{lem:cmp-resolved} (built with the on-site operator $\mathsf B^V$ of the modes of $V$ in the two copies, $B_U$ in copy $1$ and $B_{U'}$ in copy $2$), $\Delta T_{w'}=T^{V;U,W}_{w'}-T^{V;U,U}_{w'}$ and $\mathfrak Z=Z_{\rm ons}(V;U)Z_{\rm ons}(V;W)$.
\begin{enumerate}
\item[(a)] $\|\Delta T_{w'}\|_1\le\dfrac{u^m}{m!}\,\varepsilon_N\,\mathfrak Z$.
\item[(b)] If $w'$ has no copy-$2$ letter at $x$, then for every even $\mathcal A$ acting on modes other than $(x,2)$ and every even trace-class $\mathcal E'$ on the modes outside $V$, $|\Tr[\mathcal A(\Delta T_{w'}\otimes\mathcal E')]|\le\|\mathcal A\|\dfrac{u^m}{m!}\dfrac{Z_1z_N}4\mathfrak Z\|\mathcal E'\|_1$.
\item[(c)] If $w'$ has a copy-$2$ letter at $x$, then for $\vartheta\in\{\frac18,\frac7{16}\}$
$\|\Delta T_{w'}\|_1\le\dfrac{u^m}{m!}\,\mathfrak Z\,\varphi_N\Bigl[\dfrac{J(m+1)^2}{4N^{\vartheta}}+\tilde R^\vartheta_N\Bigr]$.
\end{enumerate}
\end{lemma}
\begin{proof}
Use the projected spaces of Lemma~\ref{lem:cmp-resolved}(ii): $\mathbb D_V^{U,U}=\ell^2\otimes\mathbb D'_\star$ and $\mathbb D_V^{U,W}=P\ell^2\otimes\mathbb D'_\star$, with the same projected remaining space $\mathbb D'_\star$ in both cases. The oscillator $\ell^2$ carries $\mathfrak a_x^{(2)}$, while $\Pi_\eta$, $\eta\in\{0,1\}^2$, projects onto the occupations of $c^{(2)}_{x\uparrow},c^{(2)}_{x\downarrow}$ on $\mathbb D'_\star$. On the respective projected spaces $\mathsf B^V=\sum_\eta h_{gq(\eta)}\otimes\Pi_\eta+1\otimes\mathsf B'$ for $(U,U)$, and the same with $Ph_{gq(\eta)}P$ acting on $P\ell^2$ for $(U,W)$; the common $\mathsf B'$ acts on $\mathbb D'_\star$ and commutes with $\Pi_\eta$. Generators are not zero-extended: exponentials and word operators are formed, and trace norms taken, on their projected spaces before extending the resulting operators by zero to the ambient space. Each letter satisfies $\Lambda\Pi_\eta=\Pi_{\eta'}\Lambda\Pi_\eta$ or $0$. Fix $\eta$ as the input occupation (the rightmost $\Pi_\eta$ acts first), define $\eta^m=\eta$ and $\eta^{j-1}$ by $\Lambda_{\lambda_j}\Pi_{\eta^j}=\Pi_{\eta^{j-1}}\Lambda_{\lambda_j}\Pi_{\eta^j}$; chains that break contribute $0$. Inserting $1=\sum_\eta\Pi_\eta$,
\[
 T^{V;U,U}_{w'}=\Bigl(\prod_jt_{e_j}\Bigr)\sum_\eta\int\mathcal K_\eta(s)\otimes R_\eta(s)\,ds,\qquad \mathcal K_\eta=\ee^{-s_0h_{gq(\eta^0)}}\cdots\ee^{-s_mh_{gq(\eta^m)}},
\]
$R_\eta=\ee^{-s_0\mathsf B'}\Pi_{\eta^0}\Lambda_{\lambda_1}\Pi_{\eta^1}\ee^{-s_1\mathsf B'}\Pi_{\eta^1}\cdots\Pi_{\eta^{m-1}}\Lambda_{\lambda_m}\Pi_{\eta^m}\ee^{-s_m\mathsf B'}\Pi_{\eta^m}$ for $m\ge1$, and $R_\eta=\ee^{-\beta\mathsf B'}\Pi_\eta$ for $m=0$ (each $\Lambda_{\lambda_j}$ acts on $\mathbb D'_\star$ only), over the simplex $s_0+\dots+s_m=\beta$; for $(U,W)$ the same with $\mathcal K_\eta$ replaced by $\mathcal K^{\rm cut}_\eta=P\ee^{-s_0(Ph_{gq(\eta^0)}P)|_{P\ell^2}}P\cdots P\ee^{-s_m(Ph_{gq(\eta^m)}P)|_{P\ell^2}}P=P\mathcal K_{\eta,0}P$ (Lemma~\ref{lem:onsite-construction}(i); here $\mathcal K_{\eta,0}$ is the product with the link between $N$ and $N+1$ removed). The projections commute with $\mathsf B'$ and the chain property gives this factorization; each heat interval is thus restricted to one rank-one electron occupation. By H\"older's inequality with exponents $\beta/s_j$, $\|R_\eta\|_1\le\Tr[\ee^{-\beta\mathsf B'}\Pi_\eta]=Z_{\rm ons}(V;U)Z_{\rm ons}(V\setminus\{x\};W)$, since $\mathsf B'$ is the on-site operator of all modes of $V$ in copy $1$ and of $V\setminus\{x\}$ in copy $2$ (the electron modes of $(x,2)$ being fixed by $\Pi_\eta$), and \eqref{eq:cav-ons} was used. At most four $\eta$ occur and $4\le z_x^{W}$, so $4\,Z_{\rm ons}(V;U)Z_{\rm ons}(V\setminus\{x\};W)\le\mathfrak Z$; with the simplex volume $\beta^m/m!$ and $|\prod t_{e_j}|\le|t|^m$,
\begin{equation}\label{eq:cav-word}
 \|\Delta T_{w'}\|_1\le\frac{u^m}{m!}\,\mathfrak Z\ \max_{\eta}\ \mathrm{avg}_{s}\ \|\mathcal K^{\rm cut}_\eta(s)-\mathcal K_\eta(s)\|_1 ,
\end{equation}
the average being over the simplex (uniform). Since $\|\mathcal K^{\rm cut}_\eta-\mathcal K_\eta\|_1\le\varepsilon_N$ by Lemma~\ref{lem:rank-two-path}, (a) follows.

(b) No letter touches $(x,2)$, so
\[
 T^{V;U,W}_{w'}-T^{V;U,U}_{w'}
 =(\ee^{-\beta P\mathfrak h_xP}-\ee^{-\beta\mathfrak h_x})^{(x,2)}
 \otimes\tilde T_{w'}=-Y_N^{(x,2)}\otimes\tilde T_{w'} ,
\]
with $\|\tilde T_{w'}\|_1\le(u^m/m!)Z_{\rm ons}(V;U)Z_{\rm ons}(V\setminus\{x\};W)$. The operators $\mathcal A$, $\tilde T_{w'}$, $\mathcal E'$ are even and act on modes other than $(x,2)$, so $\Tr[\mathcal A(Y_N^{(x,2)}\otimes\tilde T_{w'}\otimes\mathcal E')]=\Tr Y_N\cdot\Tr[\mathcal A(\tilde T_{w'}\otimes\mathcal E')]$ (Lemma~\ref{lem:cmp-copies}(c)), $\Tr Y_N=Z_1z_N$, and $Z_{\rm ons}(V\setminus\{x\};W)\le Z_{\rm ons}(V;W)/4$.

(c) A copy-$2$ letter at $x$ changes the occupation of one mode $(x,2,\sigma)$ by one, so in every nonbreaking chain two consecutive charges $q(\eta^{j-1}),q(\eta^j)\in\{-1,0,1\}$ differ by exactly $1$ at that letter, and one of them is $0$: the pattern $\mathbf q=(q(\eta^0),\dots,q(\eta^m))$ has an entry $q^j=0$. The gaps $(s_0,\dots,s_m)$ are uniform on the simplex, so with $e_N=\beta N^{-\vartheta}/4$ the probability that some gap is below $e_N$ is at most $(m+1)m\,e_N/\beta\le(m+1)^2N^{-\vartheta}/4$. On the complementary event the neutral gap $s_j\ge e_N$ contains its centered subinterval $I$ of length $e_N/2$. It lies at distance at least $e_N/4$ from both gap endpoints, hence also from the endpoints of $[0,\beta]$, and so lies inside $[e_N/4,\beta-e_N/4]$, so Lemma~\ref{lem:neutral-gain} applies with $\eta=e_N/4<\beta/2$, $\ell=e_N/2$: then $d_\ell=G\beta\ee^{-2b}N^{-\vartheta}/8$ and $\lambda_0\eta=\delta_{\rm sh}N^{-\vartheta}/8$, so $d\ge d_0N^{-\vartheta}$. Because $\ee^{-d\sqrt N}\le\ee^{-d_0N^{1/2-\vartheta}}$, $\sqrt{N+1}\le\sqrt2\sqrt N$, and $\varphi_N=N^{-1/8}\ee^{-bN+h\sqrt N}$, Lemma~\ref{lem:neutral-gain} gives $\|\mathcal K^{\rm cut}_\eta(s)-\mathcal K_\eta(s)\|_1\le\varphi_N\tilde R^\vartheta_N$. On the bad event use $\varepsilon_N=J\varphi_N$. Inserting both into \eqref{eq:cav-word} gives (c).
\end{proof}

For an admissible system, $x\in X$ and $U\subset X\setminus\{x\}$, let $H^{\Gamma-x}_U$ be the operator $H_U$ of $\Gamma-x$ with $Z^{\Gamma-x}_U$ its partition function, and for $A\in\mathfrak A_S^{\rm ev}$
$\mathsf L^{\Gamma,U}_x(A)=(Z^{\Gamma-x}_U)^{-1}\Tr[A(L_N\otimes\ee^{-\beta H_U^{\Gamma-x}})]$, the tensor product being that of even operators on the modes at $x$ and on $X\setminus\{x\}$ (Lemma~\ref{lem:cmp-copies}(c)).

\subsection*{One-site inputs and constants}

Put $C_\varphi=\ee^{h^2/(4b)}$ and $B_\varphi=\sqrt2\,C_\varphi$. Since $-bN+h\sqrt N\le h^2/(4b)$, we have $\varphi_N\le C_\varphi N^{-1/8}\le C_\varphi N^{-1/16}$, and $\varphi_B\le C_\varphi B^{-1/8}\le B_\varphi N^{-1/8}$ whenever $B\ge N/16$ (as $16^{1/8}=\sqrt2$). Let $N_{\rm up}$, $N_{\rm lo}(1)$, $K_{\rm up}(1)$, $H_z$, $C_{\rm local}$ be the constants of Proposition~\ref{prop:zr-one-site} (see \eqref{eq:zr-const}); $N_{\rm up}\ge4a/b^2$, so $N_{\rm zr}=\max\{N_{\rm lo}(1),N_{\rm up}\}\ge N_{\rm b}$. Put
\[
 M_{\rm up}=K_{\rm up}(1)+H_z,\quad M_{\rm hi}=C_1C_{\rm local}+H_z,\quad M_{\rm lo}=M_{\rm up}+M_{\rm hi},\quad J_L=C_1+M_{\rm up}.
\]

\begin{lemma}[One site]\label{lem:cavity-onesite}
Let $\rho=\ee^{-\beta\mathfrak h_x}/Z_1$, $\sigma_N=\ee^{-\beta P\mathfrak h_xP}/Z_N$, $\Delta_N=\rho-\sigma_N$ and let $H_N=\mathbf 1_{\{\mathfrak n_x>\lfloor N/8\rfloor\}}$. Then $L_N=\Delta_N+z_N\sigma_N$, and for $N\ge N_{\rm zr}$
\begin{equation}\label{eq:cav-onesite}
\begin{aligned}
 \|L_N\|_1&\le\bigl(C_1+M_{\rm up}N^{-1/16}\bigr)\varphi_N\le J_L\varphi_N,\qquad
 \|H_NL_NH_N\|_1\ge\bigl(C_1-M_{\rm hi}N^{-1/16}\bigr)\varphi_N,\\
 &\|(1-H_N)L_N(1-H_N)\|_1\le M_{\rm lo}N^{-1/16}\varphi_N .
\end{aligned}
\end{equation}
\end{lemma}
\begin{proof}
Since $Z_N=Z_1(1-z_N)$, $L_N=\rho-(1-z_N)\sigma_N=\Delta_N+z_N\sigma_N$, and $\|\sigma_N\|_1=1$. Proposition~\ref{prop:zr-one-site} at the zero-hopping one-site operator (there $F_N=\varphi_N$, $C=C_1$, $h_x=\mathfrak h_x$, $\Delta=\Delta_N$) gives $z_N\le H_zN^{-1/16}\varphi_N$ by \eqref{eq:zr-Z}, $\|\Delta_N\|_1\le\varphi_N[C_1+K_{\rm up}(1)N^{-1/16}]$ by \eqref{eq:zr-U}, and $\|H_N\Delta_NH_N\|_1\ge C_1\varphi_N[1-C_{\rm local}N^{-1/16}]$ by \eqref{eq:zr-L}. Hence $\|L_N\|_1\le\|\Delta_N\|_1+z_N$ and $\|H_NL_NH_N\|_1\ge\|H_N\Delta_NH_N\|_1-z_N$ give the first two bounds. The compressions $H_NL_NH_N$ and $(1-H_N)L_N(1-H_N)$ are the diagonal blocks of $L_N$, so their trace norms add up to at most $\|L_N\|_1$ (pinching); this gives the third bound with $M_{\rm up}+M_{\rm hi}$.
\end{proof}

With $\mathsf F_1=\mathsf F^\flat(a_0u)$, $\mathsf P_s=2s\,9^{s-1}\mathsf F_1$ and, for $\vartheta\in\{\frac18,\frac7{16}\}$, $\mathsf c_\vartheta=2+\nu_\vartheta/\log a_0$, $\mathsf B_\vartheta=\frac14\mathsf c_\vartheta^2(32/\ee)^2$, $\mathsf k_\vartheta=J\mathsf B_\vartheta+R_\vartheta+J$ (with $R_\vartheta$ of \eqref{eq:cav-rem}), the constants of the theorem are
\begin{equation}\label{eq:cav-const}
\begin{aligned}
 K_1&=\mathsf P_s\bigl[\mathsf k_{1/8}+\tfrac14Z_1H_z\bigr]+sJ_LC_\varphi\bigl(8\Delta u\,\mathsf K_{\Delta+1}+2H_z+\mathsf K_{s-1}\bigr)+2sH_z,\\
 K&=K_1+s\max\{M_{\rm up},M_{\rm hi}\}+s(s-1)\bigl(J_L\mathsf K_1B_\varphi+M_{\rm lo}\bigr),\\
 N_0&=\Bigl\lceil\max\bigl\{16N_{\rm zr},\ (2H_zC_\varphi)^8,\ (4\Delta u\,\mathsf K_{\Delta+1}C_\varphi)^{16}\bigr\}\Bigr\rceil .
\end{aligned}
\end{equation}
All are finite and explicit in $(\beta,\omega,g,\Delta,s,u)$ ($u$ enters through $a_0$, $\mathsf F_1$, $\mathsf K_l$). For $N\ge N_0$: $N\ge16N_{\rm zr}\ge16N_{\rm b}$, so $N\ge e$, $\lfloor N/8\rfloor\ge N/16\ge N_{\rm b}$; $z_N\le H_zC_\varphi N^{-1/8}\le\frac12$; and $2\Delta u\,\mathsf K_{\Delta+1}\varphi_N\le\frac12$.

\subsection*{The one-step comparison}

\begin{lemma}[One-step comparison]\label{lem:cavity-step}
Let $(\Gamma,(t_e))$ be admissible, $N\ge N_{\rm b}$, $U\subset X$, $x\in X\setminus U$, $W=U\cup\{x\}$, $S\subset X$ with $|S|=s$, $A\in\mathfrak A_S^{\rm ev}$, $\|A\|\le1$ and $\vartheta\in\{\frac18,\frac7{16}\}$. Put $\mathsf p=Z_1Z_U^{\Gamma-x}/Z^\Gamma_W$. Then
\[
 \langle A\rangle_U-\langle A\rangle_W=\mathbf 1_{\{x\in S\}}\,\mathsf p\bigl[\mathsf L^{\Gamma,U}_x(A)-z_N\langle A\rangle_U\bigr]+\mathfrak N,
\]
\[
 |\mathfrak N|\le2\cdot9^{s-1}\Bigl[\mathsf k_\vartheta N^{-\nu_\vartheta}\varphi_N+\mathbf 1_{\{x\notin S\}}\tfrac14Z_1z_N\Bigr]\sum_{\varkappa\in\mathcal C(x,S)}\mathsf W_{a_0u}(\varkappa).
\]
\end{lemma}
\begin{proof}
\emph{Set-up.} By \eqref{eq:cmp-diff}, $\langle A\rangle_U-\langle A\rangle_W=(Z_UZ_W)^{-1}\sum_{\varkappa\in\mathcal C(x,S)}\Tr[A^-D_\varkappa]$, $D_\varkappa=G^{U,W}_\varkappa-G^{U,U}_\varkappa$, $A^-=A^{(1)}-A^{(2)}$. Let $\Xi_x$ be the set of all letters except the copy-$2$ letters on edges at $x$; it is closed under the adjoint. For a cluster $\varkappa=(V,C)\ni x$, call a word $w'\in\mathcal W_C$ of class $\Xi$ if all its letters lie in $\Xi_x$ and of class (i) otherwise, i.e.\ if it has a copy-$2$ letter at $x$. This splits $D_\varkappa=D^\Xi_\varkappa+D^{(i)}_\varkappa$ and, for flows $f$, $D^f_\varkappa=D^{\Xi,f}_\varkappa+D^{(i),f}_\varkappa$. For class $\Xi$, the inclusion-exclusion over $C'\subset C$ uses Lemma~\ref{lem:cmp-words} with the adjoint-closed letter set for $C'\cup E^{\rm out}_\varkappa$ intersected with $\Xi_x$; no exterior edge meets $x$, so the exterior factor is unchanged. Fourier extraction gives the factorization at each flow. For class (i), subtract this restricted series from the unrestricted series at each flow, retaining the same exterior factor. The rotation covariance and corresponding divergence constraint hold for both classes, since they hold wordwise. Hence for $\bullet\in\{\Xi,(i)\}$
\begin{equation}\label{eq:cav-split}
 D^{\bullet,f}_\varkappa=\bigl(\Phi^{\bullet,f;U,W}-\Phi^{\bullet,f;U,U}\bigr)\otimes\mathcal E,\qquad\Phi^{\bullet,f;U,U'}=\sum_{w'}T^{V;U,U'}_{w'},
\end{equation}
the sum over the words $w'\in\mathcal W_C$ of flow $f$ and class $\bullet$, with the same $\mathcal E$ as in Lemma~\ref{lem:cmp-resolved}(i), $\|\mathcal E\|_1=(Z^{\rm out})^2$.

For $\nu\in\mathcal W_\Delta$ let $\omega_\nu(f)=\sum_{w'\in\mathcal W_C,\,f(w')=f}\nu^{|w'|}/|w'|!=\prod_{e\in C}\mathsf w(f_e)$, computed with $\nu$ in place of $u$ (Lemma~\ref{lem:cmp-bessel}, valid for $0<\nu<1$). The spanning-tree argument in the proof of Lemma~\ref{lem:cmp-component} gives $\sum_{f\ \rm adm}\omega_\nu(f)\le\mathsf W_\nu(\varkappa)$ for every admissible set of divergences, and $\omega_u\le\omega_{a_0u}$ termwise. Fix $\varkappa\in\mathcal C(x,S)$, $\mu=|V\cap S|\ge1$, and write $A=\sum_qA_q$ as in that proof: each $A_q$ is even, rotation-covariant of charge $q$, $\|A_q\|\le1$, and by Lemma~\ref{lem:cmp-resolved}(iv) only the admissible flows ($\operatorname{div}f_{\bar i\sigma}=0$, $\operatorname{div}f_{i\sigma}(z)=-q_{z\sigma}$) and the at most $9^{\mu-1}$ vectors $q$ with $\sum_zq_{z\sigma}=0$ ($\sigma=\uparrow,\downarrow$) contribute to $\Tr[A^{(i)}_qD^{\bullet,f}_\varkappa]$.

\emph{Class (i).} Let $w'$ have $m\ge1$ letters and flow $f$, and put $\nu=\nu_\vartheta$, $\bar m=\lceil\nu\log N/\log a_0\rceil$, so that $a_0^{\bar m}\ge N^{\nu}$ and, for every $N\ge1$, $\bar m+1\le\mathsf c_\vartheta\max\{1,\log N\}$. Since $y=N^{1/16}$ has $(\log y)^2/y\le4/\ee^2$, $\max\{1,\log N\}^2N^{-1/16}\le(32/\ee)^2$, hence $(\bar m+1)^2N^{-\vartheta}/4\le\mathsf B_\vartheta N^{-\nu}$. If $m\le\bar m$, Lemma~\ref{lem:cavity-word}(c) and \eqref{eq:cav-rem} give $\|\Delta T_{w'}\|_1\le\frac{u^m}{m!}\mathfrak Z\varphi_N(J\mathsf B_\vartheta+R_\vartheta)N^{-\nu}$. If $m>\bar m$, Lemma~\ref{lem:cavity-word}(a) gives $\|\Delta T_{w'}\|_1\le\frac{u^m}{m!}J\varphi_N\mathfrak Z$ and $u^m\le a_0^{-\bar m}(a_0u)^m\le N^{-\nu}(a_0u)^m$. In both cases $\|\Delta T_{w'}\|_1\le\mathsf k_\vartheta N^{-\nu}\varphi_N\mathfrak Z\,(a_0u)^m/m!$. Summing over $w'$, by \eqref{eq:cav-split} and Lemma~\ref{lem:cmp-cavity} ($\mathfrak Z(Z^{\rm out})^2\le Z_UZ_W$),
\[
 \bigl|\Tr[A_q^{(i)}D^{(i),f}_\varkappa]\bigr|\le\mathsf k_\vartheta N^{-\nu}\varphi_N\,\omega_{a_0u}(f)\,Z_UZ_W .
\]
Summing over admissible $f$, over $q$ and over $i=1,2$: \[|\Tr[A^-D^{(i)}_\varkappa]|\le2\cdot9^{s-1}\mathsf k_\vartheta N^{-\nu}\varphi_N Z_UZ_W\mathsf W_{a_0u}(\varkappa).\]

\emph{Class $\Xi$, $x\notin S$.} The operator $A_q^{(i)}$ is even and acts on modes other than $(x,2)$. By \eqref{eq:cav-split} and Lemma~\ref{lem:cavity-word}(b) with $\mathcal A=A_q^{(i)}$, $\mathcal E'=\mathcal E$,
$|\Tr[A_q^{(i)}D^{\Xi,f}_\varkappa]|\le\frac14Z_1z_N\mathfrak Z(Z^{\rm out})^2\omega_u(f)\le\frac14Z_1z_NZ_UZ_W\omega_{a_0u}(f)$. As above $|\Tr[A^-D^\Xi_\varkappa]|\le2\cdot9^{s-1}\frac14Z_1z_NZ_UZ_W\mathsf W_{a_0u}(\varkappa)$.

\emph{Class $\Xi$, $x\in S$ (exact).} Now $\mathcal C(x,S)$ is the set of all clusters of $x$, and the words of class $\Xi$ over all clusters are all words over the letters $\Xi_x$, so by Lemma~\ref{lem:cmp-words}, $\sum_\varkappa D^\Xi_\varkappa=M^\Xi_{U,W}-M^\Xi_{U,U}$ with $M^\Xi_{U,U'}=\ee^{-\beta(\mathsf B+\mathbb V_\Xi)}$ on the corresponding domain, $\mathsf B=B_U^{(1)}+B_{U'}^{(2)}$, $\mathbb V_\Xi=V_E^{(1)}+V_{E\setminus E_x}^{(2)}$ (all edges in copy $1$, those not at $x$ in copy $2$). In copy $2$ the site $(x,2)$ is decoupled, so by Lemma~\ref{lem:cmp-copies}(a),(c)
\[
 M^\Xi_{U,W}-M^\Xi_{U,U}=\ee^{-\beta H_U^{(1)}}\bigl[(\ee^{-\beta P\mathfrak h_xP}-\ee^{-\beta\mathfrak h_x})\otimes\ee^{-\beta H_U^{\Gamma-x}}\bigr]^{(2)}=-Z_1\ee^{-\beta H_U^{(1)}}\bigl(L_N\otimes\ee^{-\beta H_U^{\Gamma-x}}\bigr)^{(2)}.
\]
Tracing against $A^{(1)}$ gives $-Z_1Z_U\langle A\rangle_U\,z_N\,Z_U^{\Gamma-x}$ (using $\Tr L_N=z_N$) and against $A^{(2)}$ gives $-Z_1Z_UZ_U^{\Gamma-x}\mathsf L^{\Gamma,U}_x(A)$, so $\Tr[A^-(M^\Xi_{U,W}-M^\Xi_{U,U})]=Z_1Z_UZ_U^{\Gamma-x}[\mathsf L^{\Gamma,U}_x(A)-z_N\langle A\rangle_U]$. Dividing by $Z_UZ_W$ gives the term with $\mathsf p$.

Collecting the three cases and dividing the class (i) and $x\notin S$ bounds by $Z_UZ_W$ proves the lemma.
\end{proof}

\begin{lemma}[Cavity ratios]\label{lem:cavity-pweight}
Let $\Lambda=(X,E)$ be a finite simple graph with at most $\Delta$ edges at every vertex and all strengths $t$, $N\ge N_{\rm b}$, $x\in X$, $U\subset X\setminus\{x\}$, $W=U\cup\{x\}$, $w_W=Z_NZ_U^{\Lambda-x}/Z^\Lambda_W$ and $\mathsf p=Z_1Z_U^{\Lambda-x}/Z^\Lambda_W=w_W/(1-z_N)$. Then $0<w_W\le1$, $0<d_{\Lambda,x}\le1$ and $|\log w_W-\log d_{\Lambda,x}|\le2\Delta u\,\mathsf K_{\Delta+1}\varphi_N$. For $N\ge N_0$, $\mathsf p\le2$ and $|\mathsf p-d_{\Lambda,x}|\le8\Delta u\,\mathsf K_{\Delta+1}\varphi_N+2z_N$.
\end{lemma}
\begin{proof}
Let $V_x=\sum_{e\ni x}V_e$ ($\|V_x\|\le2\Delta|t|$, even, supported on the closed neighbourhood of $x$, at most $\Delta+1$ sites) and, for $\theta\in[0,1]$, let $\Lambda^\theta$ have the strengths at $x$ multiplied by $\theta$; each $\Lambda^\theta$ is admissible. With $\langle\cdot\rangle^\theta_{U'}$ its state, $\frac{\mathrm d}{\mathrm d\theta}\log Z^{\Lambda^\theta}_{U'}=-\beta\langle V_x\rangle^\theta_{U'}$ ($V_x$ is bounded and the semigroups are trace class). At $\theta=0$ the site $x$ decouples, $Z_\emptyset^{\Lambda^0}=Z_1Z_{\Lambda-x}$ and $Z_W^{\Lambda^0}=Z_NZ_U^{\Lambda-x}$. Therefore
\[
 \log d_{\Lambda,x}=\beta\int_0^1\langle V_x\rangle^\theta_\emptyset\,\mathrm d\theta,\qquad\log w_W=\beta\int_0^1\langle V_x\rangle^\theta_W\,\mathrm d\theta,
\]
and \eqref{eq:cav-mixed} for $\Lambda^\theta$ ($U=\emptyset\subset W$, at most $\Delta+1$ sites, $\mathsf K_l$ increasing) gives $|\langle V_x\rangle^\theta_W-\langle V_x\rangle^\theta_\emptyset|\le2\Delta|t|\mathsf K_{\Delta+1}\varphi_N$, hence the logarithmic bound. The Jensen step in the proof of Lemma~\ref{lem:cmp-cavity}, applied with the edges at $x$ removed, gives $Z_W^\Lambda\ge Z_NZ_U^{\Lambda-x}$ and $Z_\Lambda\ge Z_1Z_{\Lambda-x}$, i.e.\ $w_W\le1$, $d_{\Lambda,x}\le1$. Since $Z_N=Z_1(1-z_N)$, $\mathsf p=w_W/(1-z_N)$. Let $N\ge N_0$, so $z_N\le\frac12$ and $|\delta|\le\frac12$ for $\delta=\log w_W-\log d_{\Lambda,x}$. Then $\mathsf p\le2$, $|w_W-d_{\Lambda,x}|=d_{\Lambda,x}|\ee^\delta-1|\le2|\delta|\le4\Delta u\,\mathsf K_{\Delta+1}\varphi_N$ and $\mathsf p-d_{\Lambda,x}=(w_W-d_{\Lambda,x})/(1-z_N)+d_{\Lambda,x}z_N/(1-z_N)$.
\end{proof}

\begin{proposition}[Cavity expansion]\label{prop:cavity-expansion}
Let $\Lambda$, $S$, $s$ be as in Theorem~\ref{thm:cavity-asymptotic}, $N\ge N_0$, $\vartheta\in\{\frac18,\frac7{16}\}$, $\tau_x=\varrho^{\Lambda-x,\emptyset}_{S\setminus\{x\}}$ the full state of $\Lambda-x$ on $S\setminus\{x\}$, and $\mathcal T=\varrho^\emptyset_S-\varrho^X_S$, $\mathcal O=\sum_{x\in S}d_{\Lambda,x}L_N^{(x)}\otimes\tau_x$. Then
\begin{equation}\label{eq:cav-expansion}
 \|\mathcal T-\mathcal O\|_1\le E^\vartheta_N:=\mathsf P_s\bigl[\mathsf k_\vartheta N^{-\nu_\vartheta}\varphi_N+\tfrac14Z_1z_N\bigr]+s\bigl[(8\Delta u\,\mathsf K_{\Delta+1}\varphi_N+2z_N)J_L\varphi_N+J_L\mathsf K_{s-1}\varphi_N^2+2z_N\bigr].
\end{equation}
\end{proposition}
\begin{proof}
$\mathcal T$ and $\mathcal O$ are even trace-class self-adjoint operators, so $\|\mathcal T-\mathcal O\|_1=\sup|\Tr[A(\mathcal T-\mathcal O)]|$ over $A\in\mathfrak A_S^{\rm ev}$, $\|A\|\le1$ (the polar part is even). Fix such $A$ and order $X=\{x_1,\dots,x_n\}$, $U_k=\{x_1,\dots,x_k\}$. Then $\Tr[A\mathcal T]=\sum_{k=0}^{n-1}(\langle A\rangle_{U_k}-\langle A\rangle_{U_{k+1}})$, and Lemma~\ref{lem:cavity-step} applies to each term with $x=x_{k+1}$. By Lemma~\ref{lem:cavity-flow} with $\nu=a_0u\in\mathcal W_\Delta$, $\sum_{x\in X}\sum_{\varkappa\in\mathcal C(x,S)}\mathsf W_{a_0u}(\varkappa)\le s\mathsf F_1$, so the $\mathfrak N_k$ contribute at most $\mathsf P_s[\mathsf k_\vartheta N^{-\nu_\vartheta}\varphi_N+\frac14Z_1z_N]$. For $x=x_{k+1}\in S$ write $\mathsf L_k=\mathsf L^{\Lambda,U_k}_x(A)$, $\mathsf L^\emptyset=\mathsf L^{\Lambda,\emptyset}_x(A)=\Tr[A(L_N\otimes\tau_x)]$, so that $\Tr[A\mathcal O]=\sum_{x\in S}d_{\Lambda,x}\mathsf L^\emptyset$, and $\mathsf p_k\mathsf L_k=d_{\Lambda,x}\mathsf L^\emptyset+(\mathsf p_k-d_{\Lambda,x})\mathsf L_k+d_{\Lambda,x}(\mathsf L_k-\mathsf L^\emptyset)$. Here $|\mathsf L_k|\le\|L_N\|_1\le J_L\varphi_N$, and Lemma~\ref{lem:cavity-pweight} bounds $|\mathsf p_k-d_{\Lambda,x}|$. For the last difference let $L_N=\sum_j\lambda_j|\psi_j\rangle\langle\psi_j|$ with $\psi_j$ of definite parity at $x$ and $\sum|\lambda_j|=\|L_N\|_1$, and $A_j=\langle\psi_j|A|\psi_j\rangle_x\in\mathfrak A^{\rm ev}_{S\setminus\{x\}}$, $\|A_j\|\le1$ (even since $A$ is even and $\psi_j$ has definite parity); then $\mathsf L_k-\mathsf L^\emptyset=\sum_j\lambda_j\bigl(\langle A_j\rangle^{\Lambda-x}_{U_k}-\langle A_j\rangle^{\Lambda-x}_\emptyset\bigr)$, and \eqref{eq:cav-mixed} on $\Lambda-x$ with $|S\setminus\{x\}|=s-1$ gives $|\mathsf L_k-\mathsf L^\emptyset|\le\mathsf K_{s-1}\varphi_N\|L_N\|_1\le J_L\mathsf K_{s-1}\varphi_N^2$. Finally $\mathsf p_kz_N|\langle A\rangle_{U_k}|\le2z_N$. Summing over the $s$ sites of $S$ gives the second bracket.
\end{proof}

\subsection*{Proof of Theorem~\ref{thm:cavity-asymptotic}}

For $N\ge N_0$ we have $z_N/\varphi_N\le H_zN^{-1/16}$, $\varphi_N\le C_\varphi N^{-1/16}$ and $z_N\le H_zC_\varphi N^{-1/16}$, so \eqref{eq:cav-expansion} with $\vartheta=\frac18$ ($\nu_\vartheta=\frac1{16}$) gives $E^{1/8}_N\le K_1N^{-1/16}\varphi_N$. Write $D=D^\Lambda_N(S)=\|\mathcal T\|_1$, $\mathcal O_x=L_N^{(x)}\otimes\tau_x$ and $d_x=d_{\Lambda,x}$.

\emph{(a), upper bound.} $D\le\|\mathcal O\|_1+E^{1/8}_N\le\sum_xd_x\|L_N\|_1+E^{1/8}_N$, so by \eqref{eq:cav-onesite} $D/\varphi_N-C_1\sum_xd_x\le(sM_{\rm up}+K_1)N^{-1/16}$.

\emph{(a), lower bound.} Let $H^{(y)}=\mathbf 1_{\{\mathfrak n_y>\lfloor N/8\rfloor\}}$ and, for $x\in S$, $\Pi_x=H^{(x)}\prod_{y\in S\setminus\{x\}}(1-H^{(y)})$; these are mutually orthogonal even projections, so for every trace-class $\mathcal R$, $\sum_x\|\Pi_x\mathcal R\Pi_x\|_1\le\|\mathcal R\|_1$ (pinching). Hence $D\ge\sum_x\|\Pi_x\mathcal T\Pi_x\|_1\ge\sum_x\|\Pi_x\mathcal O\Pi_x\|_1-E^{1/8}_N$, and
\[
 \|\Pi_x\mathcal O\Pi_x\|_1\ge d_x\|\Pi_x\mathcal O_x\Pi_x\|_1-\sum_{x'\ne x}d_{x'}\|\Pi_x\mathcal O_{x'}\Pi_x\|_1 .
\]
For $x'\ne x$, $\Pi_x$ contains $1-H^{(x')}$, so $\|\Pi_x\mathcal O_{x'}\Pi_x\|_1\le\|(1-H)L_N(1-H)\|_1\le M_{\rm lo}N^{-1/16}\varphi_N$ by \eqref{eq:cav-onesite} ($\|\tau_{x'}\|_1=1$). Further $\Pi_x\mathcal O_x\Pi_x=(H_NL_NH_N)^{(x)}\otimes\Pi''\tau_x\Pi''$ with $\Pi''=\prod_{y\in S\setminus\{x\}}(1-H^{(y)})$, so its trace norm is $\|H_NL_NH_N\|_1\Tr[\Pi''\tau_x]$. By \eqref{eq:cav-tail} on $\Lambda-x$ with $B=\lfloor N/8\rfloor\ge N_{\rm b}$, $\Tr[\Pi''\tau_x]\ge1-\eta$, $\eta=(s-1)\mathsf K_1\varphi_B\le(s-1)\mathsf K_1B_\varphi N^{-1/16}$ (as $B\ge N/16$). Using $\|H_NL_NH_N\|_1\le J_L\varphi_N$ and \eqref{eq:cav-onesite}, $\|\Pi_x\mathcal O_x\Pi_x\|_1\ge\varphi_N[C_1-(M_{\rm hi}+(s-1)\mathsf K_1B_\varphi J_L)N^{-1/16}]$. With $d_x\le1$ this gives $D/\varphi_N-C_1\sum_xd_x\ge-N^{-1/16}[sM_{\rm hi}+s(s-1)J_L\mathsf K_1B_\varphi+s(s-1)M_{\rm lo}+K_1]$. Together with the upper bound, $|D/\varphi_N-C_1\sum_{x\in S}d_{\Lambda,x}|\le KN^{-1/16}$ for all $N\ge N_0$.

\emph{(b).} The bounds on $d_{\Lambda,x}$ and the criterion for $d_{\Lambda,x}=1$ are Proposition~\ref{prop:cavity-weights}(a),(b), and $d_{\Lambda,x}\ge\ee^{-\deg x\,u^2}\ge\ee^{-\Delta u^2}$. The two-sided bound on $D$ follows from (a) with $\ee^{-\Delta u^2}\le d_{\Lambda,x}\le1$.

\emph{(c).} Let $N\ge N_{\rm b}$. The cutoff states $\varrho^{X_k}_S$ live on the finite-dimensional space where $\mathfrak n_y\le N$ for $y\in S$, so convergence of $\langle A\rangle^{\Lambda_k}_{X_k}$ for all $A\in\mathfrak A_S^{\rm ev}$ means convergence in trace norm. For the full states, \eqref{eq:cav-tail} gives $\Tr[(1-P_B)\varrho^{\emptyset,k}_S]\le s\mathsf K_1\varphi_B$ uniformly in $k$, with $P_B=\prod_{y\in S}p_y(B)$ ($B\ge N_{\rm b}$). Since $\|\varrho-P_B\varrho P_B\|_1\le2\sqrt{\Tr[(1-P_B)\varrho]}$ for a density operator and $P_B\varrho^{\emptyset,k}_SP_B$ converges in trace norm (finite dimension, $P_BAP_B$ is even), $(\varrho^{\emptyset,k}_S)_k$ is Cauchy in trace norm and has a limit. Thus $D^{\Lambda_k}_N(S)=\|\varrho^{\emptyset,k}_S-\varrho^{X_k}_S\|_1$ converges, to the norm of the difference of the two limiting states, which is the supremum over $A$ of the difference of the limiting local expectations. The same applies to $S'=\{x\}\subset S$. By (a) for $S'$ (with its own constants $K'$, $N_0'$), $\limsup_kd_{\Lambda_k,x}-\liminf_kd_{\Lambda_k,x}\le2K'N^{-1/16}/C_1$ for every $N\ge N_0'$; letting $N\to\infty$, $d_x=\lim_kd_{\Lambda_k,x}$ exists, and $\ee^{-\Delta u^2}\le d_x\le1$. Passing to the limit $k\to\infty$ at fixed $N\ge N_0$ in (a) gives the displayed bound, and $KN^{-1/16}\to0$ gives the limit as $N\to\infty$.

\emph{(e).} \emph{One-site sharp inputs.} By \eqref{eq:zr-Z-exp}, $\sqrt{N+1}\le\sqrt2\sqrt N$ and $\sqrt{N+1}-\sqrt N\le\frac12$, $z_N/\varphi_N\le(C_{z,{\rm up}}\sqrt2\,\ee^{\sqrt a}/Z_1)N^{5/8}\ee^{-\delta_{\rm sh}\sqrt N}$ for $N\ge N_{\rm up}$, which is $O(N^{-k})$ for every $k$ because $\delta_{\rm sh}>0$. By \eqref{eq:zr-sharp} and \eqref{eq:zr-sharp-loc}, $\|\Delta_N\|_1$ and $\|H_N\Delta_NH_N\|_1$ both equal $C_1\varphi_N[1+\mathsf A_1N^{-1/4}+o(N^{-1/4})]$ (the second since $\|H\Delta H\|_1\ge\|\Delta\|_1-\|\Delta-H\Delta H\|_1$). Since $L_N=\Delta_N+z_N\sigma_N$, the same holds for $\|L_N\|_1$ and $\|H_NL_NH_N\|_1$, and by pinching $\|(1-H_N)L_N(1-H_N)\|_1\le\|L_N\|_1-\|H_NL_NH_N\|_1=o(N^{-1/4}\varphi_N)$. Call these three facts (S).

\emph{Second-order expansion.} By \eqref{eq:cav-expansion} with $\vartheta=\frac7{16}$ ($\nu_\vartheta=\frac38$), $E^{7/16}_N/\varphi_N\le\mathsf P_s\mathsf k_{7/16}N^{-3/8}+O(z_N/\varphi_N)+O(\varphi_N)+O(z_N)=o(N^{-1/4})$, because $\varphi_N$ and $z_N$ decay faster than any power. For the following asymptotic argument take also $N\ge16(2h/b)^2$. Repeat the proof of (a) with $E^{7/16}_N$ and the facts (S) instead of \eqref{eq:cav-onesite}: $\eta\le(s-1)\mathsf K_1\varphi_B$ with $B=\lfloor N/8\rfloor\ge N/16$, and $\varphi_B\le\ee^{-bB/2}\le\ee^{-bN/32}$ for $B\ge(2h/b)^2$. This gives
\[
 \frac D{\varphi_N}=C_1\bigl(1+\mathsf A_1N^{-1/4}\bigr)\sum_{x\in S}d_{\Lambda,x}+o(N^{-1/4}),
\]
with a remainder bounded by a quantity that depends only on $(\beta,\omega,g,t,\Delta,s)$ and tends to zero faster than $N^{-1/4}$: every term above is bounded in terms of the one-site inputs, $\mathsf K_l$, $s$ and $\Delta$, not of $\Lambda$ or $S$. Define $\varpi(N)=\sup_{\Lambda,S}N^{1/4}|D^\Lambda_N(S)/\varphi_N-C_1(1+\mathsf A_1N^{-1/4})\sum_xd_{\Lambda,x}|$; it is finite for $N\ge N_0$ by (a) and $\varpi(N)\to0$ by the preceding display. This is (e) for finite graphs; the statement for $D^\infty_N(S)$ follows from the limit $k\to\infty$ at fixed $N$ as in (c). \hfill$\square$

\section{Proofs for cavity weights}\label{app:cavity-weights-proof}

\subsection{Tools}\label{sec:cw-tools}

For $\beta>0$ and $m\ge0$ let
$\Sigma_m(\beta)=\{(\tau_1,\dots,\tau_m)\in(0,\infty)^m:\tau_1+\dots+\tau_m<\beta\}$, put $\tau_0=\beta-\sum_{j\ge1}\tau_j$, and note $\operatorname{vol}\Sigma_m(\beta)=\beta^m/m!$. $\norm{\cdot}_p$ is the Schatten $p$-norm; we use H\"older's inequality $\norm{X_1\cdots X_n}_1\le\prod_j\norm{X_j}_{p_j}$ for $p_j\ge1$, $\sum_j1/p_j=1$, and $\norm{\ee^{-sK}}_p=(\Tr\ee^{-spK})^{1/p}$.

\begin{lemma}[Dyson series in trace norm]\label{lem:cw-dyson}
Let $K$ be self-adjoint and bounded below with $\Tr\ee^{-\tau K}<\infty$ for every $\tau>0$, and let $B$ be bounded and self-adjoint. For $\tau\in\Sigma_m(\beta)$ put $G_m(\tau)=\ee^{-\tau_0K}B\ee^{-\tau_1K}B\cdots B\ee^{-\tau_mK}$ and $D_m=\int_{\Sigma_m(\beta)}G_m(\tau)\,d\tau$. Then $\norm{G_m(\tau)}_1\le\norm B^m\Tr\ee^{-\beta K}$, the integral is a Bochner integral in trace class, $\norm{D_m}_1\le\norm B^m\beta^m\Tr\ee^{-\beta K}/m!$, and
\[
\ee^{-\beta(K+B)}=\sum_{m\ge0}(-1)^mD_m\quad\text{in trace norm.}
\]
In particular $\Tr\ee^{-\tau(K+B)}<\infty$ for all $\tau>0$ and $\Tr\ee^{-\beta(K+B)}=\sum_m(-1)^m\int_{\Sigma_m(\beta)}\Tr G_m(\tau)\,d\tau$.
\end{lemma}
\begin{proof}
For $\tau\in\Sigma_m(\beta)$ all $\tau_j>0$, and $\sum_j\tau_j/\beta=1$. H\"older with $p_j=\beta/\tau_j\ge1$ gives
\[
 \norm{G_m(\tau)}_1\le\norm B^m\prod_j\norm{\ee^{-\tau_jK}}_{p_j}
 =\norm B^m\prod_j(\Tr\ee^{-\beta K})^{\tau_j/\beta}.
\]
The map $s\mapsto\ee^{-sK}$ is continuous from $(0,\infty)$ into trace class: $\norm{\ee^{-sK}-\ee^{-s'K}}_1=\sum_k\abs{\ee^{-s\lambda_k}-\ee^{-s'\lambda_k}}\to0$ as $s'\to s$ by dominated convergence, using $\sum_k\ee^{-(s-\eta)\lambda_k}<\infty$ and boundedness of $\lambda_k$ from below. Since $\norm{X_0BX_1\cdots}_1\le\norm{X_0}_1\prod\norm{\cdot}_{\rm op}$ and $\norm{\ee^{-sK}}_{\rm op}$ is locally bounded, $G_m$ is continuous into trace class on the open simplex, so $D_m$ exists as a Bochner integral and the bound on $\norm{D_m}_1$ follows from the volume. The identity $\ee^{-\beta(K+B)}=\sum(-1)^mD_m$ is the Dyson-Phillips expansion for a bounded perturbation of the semigroup generated by $-K$, convergent in operator norm since $\norm{D_m}_{\rm op}\le\norm B^m\beta^m\ee^{\beta\abs{\inf K}}/m!$; the series also converges in trace norm by the bound above, so the sums agree and are trace class. Applying this for every $\beta>0$ gives the last two claims, since $\Tr$ is continuous on trace class and commutes with the Bochner integral.
\end{proof}

\begin{lemma}[Incident structure]\label{lem:cw-incident}
Fix $x$ with $d_x\ge1$ and for $\sigma\in\{\uparrow,\downarrow\}$ put $c=c_{x\sigma}$, $f_\sigma=d_x^{-1/2}\sum_{y\sim x}c_{y\sigma}$, $n_c=c^*c$, $n_f=f_\sigma^*f_\sigma$,
\[
J_\sigma=c^*f_\sigma+f_\sigma^*c,\qquad E_\sigma=n_c(1-n_f)+(1-n_c)n_f,\qquad \Pi_\sigma=(-1)^{n_{x\sigma}} .
\]
Then, with $K$ either $H_{\rm ons}$ or $H_{\rm dec}$ (full or capped, on $P_{\mathbf N}\mathcal H$) and $\Tr$ the trace on the corresponding space:
\begin{enumerate}
\item[(i)] $T_x=-t\sqrt{d_x}\,(J_\uparrow+J_\downarrow)$, $J_\sigma$ is self-adjoint, $J_\sigma^2=E_\sigma$ is an orthogonal projection, $J_\sigma E_\sigma=E_\sigma J_\sigma=J_\sigma$ and $\norm{J_\sigma}\le1$.
\item[(ii)] $\Pi_\sigma$ commutes with $K$ and with $P_{\mathbf N}$, $\Pi_\sigma J_\sigma\Pi_\sigma=-J_\sigma$, and $\Pi_\sigma J_{\sigma'}\Pi_\sigma=J_{\sigma'}$ for $\sigma'\ne\sigma$.
\item[(iii)] $\Tr[E_\sigma\ee^{-\tau K}]=\frac12\Tr\ee^{-\tau K}$ for $K=H_{\rm dec}$ and all $\tau>0$.
\end{enumerate}
\end{lemma}
\begin{proof}
(i) Since $\sum_{y\sim x}c_{x\sigma}^*c_{y\sigma}=\sqrt{d_x}\,c^*f_\sigma$, the formula for $T_x$ holds. As $\Lambda$ is simple, $x$ is not among its neighbours, so $c$ anticommutes with $f_\sigma,f_\sigma^*$, and $\{f_\sigma,f_\sigma^*\}=d_x^{-1}\sum_{y,y'}\{c_{y\sigma},c_{y'\sigma}^*\}=1$. Then $c^*fc^*f=-c^*c^*ff=0$, $f^*cf^*c=0$, $c^*ff^*c=n_c(1-n_f)$ ($c$ commutes with $ff^*$) and $f^*cc^*f=n_f(1-n_c)$. So $J_\sigma^2=E_\sigma$; $E_\sigma=n_c+n_f-2n_cn_f$ with commuting projections $n_c,n_f$ is a projection. Then $J_\sigma^4=J_\sigma^2$, so the spectrum of $J_\sigma$ is in $\{-1,0,1\}$, $J_\sigma^3=J_\sigma$, i.e.\ $J_\sigma E_\sigma=E_\sigma J_\sigma=J_\sigma$ and $\norm{J_\sigma}\le1$.

(ii) $K$, $P_{\mathbf N}$ depend on the electrons at $x$ only through $q_x$, hence through the numbers $n_{x\sigma}$, which commute with $\Pi_\sigma$; the hopping terms of $H_{\rm dec}$ avoid $x$. Moreover $c_{x\sigma}$ lowers $n_{x\sigma}$ by one, so $\Pi_\sigma c_{x\sigma}\Pi_\sigma=-c_{x\sigma}$ and $\Pi_\sigma c_{x\sigma}^*\Pi_\sigma=-c_{x\sigma}^*$, while $f_\sigma$ commutes with $\Pi_\sigma$; $J_{\sigma'}$ with $\sigma'\ne\sigma$ does not involve $c_{x\sigma}$.

(iii) Let $K=H_{\rm dec}=h_x+H_{\Lambda\setminus x}$ (compressed by $P_{\mathbf N}=P_x\otimes P_{\Lambda\setminus x}$ in the capped case). On $\mathcal H=\mathcal H_x\hat\otimes\mathcal H_{\Lambda\setminus x}$, with $\mathcal H_x$ built from $c_{x\uparrow},c_{x\downarrow},b_x$, the operators $\ee^{-\tau h_x}=:A$, $\ee^{-\tau H_{\Lambda\setminus x}}=:B'$, $n_c$, $n_f$ are even and live on one factor each, so $\Tr[A\hat\otimes B']=\Tr A\,\Tr B'$ and
\[
\Tr[E_\sigma\ee^{-\tau K}]=\Tr[n_cA]\Tr B'+\Tr A\,\Tr[n_fB']-2\Tr[n_cA]\Tr[n_fB'] .
\]
Let $\Theta(q)=\Tr_{\ell^2}\ee^{-\tau(\omega n+gq(b+b^*))}$ (with the cap $N_x$ when present). The oscillator parity $(-1)^n$ commutes with $n$ and with the cap and maps $b+b^*\mapsto-(b+b^*)$, so $\Theta(1)=\Theta(-1)$. The electron states at $x$ have $q=n_{x\sigma}+n_{x\sigma'}-1$; hence $\Tr[n_cA]=\Theta(0)+\Theta(1)$ and $\Tr A=\Theta(-1)+2\Theta(0)+\Theta(1)=2(\Theta(0)+\Theta(1))$, so $\Tr[n_cA]=\frac12\Tr A$. Inserting, $\Tr[E_\sigma\ee^{-\tau K}]=\frac12\Tr A\Tr B'+\Tr A\Tr[n_fB']-\Tr A\Tr[n_fB']=\frac12\Tr\ee^{-\tau K}$.
\end{proof}

\begin{lemma}[Projected H\"older bound]\label{lem:cw-holder}
Let $K$ be as in Lemma~\ref{lem:cw-dyson}, $E$ an orthogonal projection and $0<\varrho\le\beta$. Then $\norm{\ee^{-\varrho K/2}E}_{2\beta/\varrho}\le(\Tr[E\ee^{-\beta K}])^{\varrho/(2\beta)}$.
\end{lemma}
\begin{proof}
Put $\theta=\beta/\varrho\ge1$ and $Q=E\ee^{-\varrho K}E\ge0$, which is trace class. Then $\norm{\ee^{-\varrho K/2}E}_{2\theta}^{2\theta}=\Tr Q^\theta$. Let $\phi_j$ be orthonormal eigenvectors of $Q$ for its nonzero eigenvalues $\lambda_j$; they lie in $\operatorname{ran}E$ and $\lambda_j=\langle\phi_j,\ee^{-\varrho K}\phi_j\rangle$. By Jensen's inequality for the spectral measure of $K$ in $\phi_j$ and the convex function $z\mapsto z^\theta$, $\lambda_j^\theta\le\langle\phi_j,\ee^{-\theta\varrho K}\phi_j\rangle=\langle\phi_j,\ee^{-\beta K}\phi_j\rangle$. Summing over an orthonormal family in $\operatorname{ran}E$ gives $\Tr Q^\theta\le\Tr[E\ee^{-\beta K}E]=\Tr[E\ee^{-\beta K}]$. Raise to the power $1/(2\theta)=\varrho/(2\beta)$.
\end{proof}

\begin{lemma}[Incident words]\label{lem:cw-word}
Let $d_x\ge1$, $K=H_{\rm dec}$, $Z_{\rm dec}=\Tr\ee^{-\beta K}$, $m\ge1$, $s=(s_1,\dots,s_m)\in\{\uparrow,\downarrow\}^m$ with $m_\sigma=\#\{i:s_i=\sigma\}$, and $\tau\in\Sigma_m(\beta)$. Put $W_s(\tau)=\ee^{-\tau_0K}J_{s_1}\ee^{-\tau_1K}\cdots J_{s_m}\ee^{-\tau_mK}$. Then $\Tr W_s(\tau)=0$ unless $m_\uparrow$ and $m_\downarrow$ are both even, and always $\abs{\Tr W_s(\tau)}\le\frac12Z_{\rm dec}$.
\end{lemma}
\begin{proof}
Parity: by Lemma~\ref{lem:cw-incident}(ii), conjugation by $\Pi_\sigma$ fixes the exponentials and multiplies $W_s$ by $(-1)^{m_\sigma}$, so $\Tr W_s=(-1)^{m_\sigma}\Tr W_s$.

Bound: by cyclicity ($\ee^{-\tau_0K}$ is trace class), $\Tr W_s=\Tr[J_{s_1}\ee^{-\varrho_1K}J_{s_2}\cdots J_{s_m}\ee^{-\varrho_mK}]$ with $\varrho_i=\tau_i$ for $i<m$, $\varrho_m=\tau_m+\tau_0$, so $\varrho_i>0$ and $\sum_i\varrho_i=\beta$. Write $E_i=E_{s_i}$, $E_{m+1}=E_1$. Since $J_{s_i}=E_iJ_{s_i}E_i$ (Lemma~\ref{lem:cw-incident}(i)) and by cyclicity again, $\Tr W_s=\Tr[J_{s_1}L_1J_{s_2}L_2\cdots J_{s_m}L_m]$ with $L_i=E_i\ee^{-\varrho_iK}E_{i+1}=(E_i\ee^{-\varrho_iK/2})(\ee^{-\varrho_iK/2}E_{i+1})$. H\"older with $2m$ factors of exponent $p_i=2\beta/\varrho_i$ (note $\sum_i2/p_i=1$), $\norm{J}\le1$ and Lemma~\ref{lem:cw-holder} give
\[
\abs{\Tr W_s}\le\prod_{i=1}^m\bigl(\Tr[E_i\ee^{-\beta K}]\bigr)^{\varrho_i/(2\beta)}\bigl(\Tr[E_{i+1}\ee^{-\beta K}]\bigr)^{\varrho_i/(2\beta)}=\bigl(\tfrac12Z_{\rm dec}\bigr)^{\sum_i\varrho_i/\beta}=\tfrac12Z_{\rm dec},
\]
using $\Tr[E_\sigma\ee^{-\beta K}]=\frac12Z_{\rm dec}$ from Lemma~\ref{lem:cw-incident}(iii).
\end{proof}

\begin{lemma}[Mixed oscillator trace]\label{lem:cw-mixed}
Let $\mathsf a$ be an annihilation operator on $\ell^2(\mathbb N_0)$, $\mathsf n=\mathsf a^*\mathsf a$, $\mathsf W(\delta)=\exp[\delta(\mathsf a^*-\mathsf a)]$ for real $\delta$. For $0<r_1,r_2<1$,
\[
\Tr\bigl[r_1^{\mathsf n}\mathsf W(\delta)r_2^{\mathsf n}\mathsf W(\delta)^*\bigr]=\frac1{1-r_1r_2}\exp\Bigl[-\delta^2\frac{(1-r_1)(1-r_2)}{1-r_1r_2}\Bigr].
\]
Consequently, for real $\alpha$, $q,q'$ and $h(q)=\omega\mathsf n+gq(\mathsf a+\mathsf a^*)$ with $\alpha=g/\omega$,
\begin{equation}\label{eq:cw-disp}
\Tr\bigl[\ee^{-(1-v)\beta h(q)}\ee^{-v\beta h(q')}\bigr]=\frac{1}{1-\ee^{-b}}\exp\Bigl\{\gamma\bigl[(1-v)q^2+vq'^2\bigr]-\frac\gamma b(q-q')^2F_b(v)\Bigr\},\qquad v\in[0,1],
\end{equation}
and in particular $\Tr\ee^{-\beta h(q)}=\ee^{\gamma q^2}/(1-\ee^{-b})$.
\end{lemma}
\begin{proof}
Let $(e_k)_{k\ge0}$ be the occupation basis of $\ell^2(\mathbb N_0)$ and $\epsilon_z=\sum_{k\ge0}z^k(k!)^{-1/2}e_k$ ($z\in\mathbb C$), so $\langle\epsilon_z,\epsilon_w\rangle=\ee^{\bar zw}$, $\mathsf a\epsilon_z=z\epsilon_z$, $\mathsf a^*\epsilon_z=\partial_z\epsilon_z$, $r^{\mathsf n}\epsilon_z=\epsilon_{rz}$. By $\mathsf W(\delta)=\ee^{-\delta^2/2}\ee^{\delta\mathsf a^*}\ee^{-\delta\mathsf a}$ and $\ee^{\delta\partial_z}\epsilon_z=\epsilon_{z+\delta}$, we get $\mathsf W(\delta)\epsilon_z=\ee^{-\delta^2/2-\delta z}\epsilon_{z+\delta}$ and $\mathsf W(\delta)^*\epsilon_z=\mathsf W(-\delta)\epsilon_z=\ee^{-\delta^2/2+\delta z}\epsilon_{z-\delta}$. Therefore
\[
r_1^{\mathsf n}\mathsf W(\delta)r_2^{\mathsf n}\mathsf W(\delta)^*\epsilon_z=\ee^{-\delta^2+\delta z-\delta r_2(z-\delta)}\,\epsilon_{\zeta},\qquad \zeta=r_1r_2z+r_1\delta(1-r_2),
\]
For $X$ the operator in the trace, the diagonal kernel is
\[
\langle\epsilon_z,X\epsilon_z\rangle
=\exp[-\delta^2(1-r_2)+\delta(1-r_2)z+r_1\delta(1-r_2)\bar z+r_1r_2\abs z^2].
\]
Since \[\int\langle\chi,\epsilon_z\rangle\langle\epsilon_z,\phi\rangle\,\ee^{-\abs z^2}d^2z/\pi=\langle\chi,\phi\rangle\] for all $\phi,\chi$ (test the identity on the basis $(e_k)$, using $\int\bar z^jz^k\ee^{-\abs z^2}d^2z/\pi=k!\,\delta_{jk}$, and extend by the bound below), for trace-class $X=\sum_ks_k\langle\chi_k,\,\cdot\,\rangle\phi_k$ with unit vectors $\phi_k,\chi_k$ and $\sum_k\abs{s_k}<\infty$ one has $\Tr X=\sum_ks_k\langle\chi_k,\phi_k\rangle=\int\langle\epsilon_z,X\epsilon_z\rangle\ee^{-\abs z^2}d^2z/\pi$ (Fubini, using $\int\abs{\langle\chi,\epsilon_z\rangle\langle\epsilon_z,\phi\rangle}\ee^{-\abs z^2}d^2z/\pi\le\norm\phi\norm\chi$ by the Cauchy-Schwarz inequality). Finally, the Gaussian integral $\int\ee^{-a\abs z^2+B\bar z+Cz}d^2z/\pi=a^{-1}\ee^{BC/a}$ with $a=1-r_1r_2$, $B=r_1\delta(1-r_2)$, $C=\delta(1-r_2)$ gives $a^{-1}\exp[-\delta^2(1-r_2)+r_1\delta^2(1-r_2)^2/a]$, and $-(1-r_2)+r_1(1-r_2)^2/(1-r_1r_2)=-(1-r_1)(1-r_2)/(1-r_1r_2)$.

For~\eqref{eq:cw-disp}: from $\mathsf W(\delta)^*\mathsf a\mathsf W(\delta)=\mathsf a+\delta$ we get $\mathsf W(\delta)^*\mathsf n\mathsf W(\delta)=\mathsf n+\delta(\mathsf a+\mathsf a^*)+\delta^2$, hence with $\delta=\alpha q$, $h(q)=\mathsf W(\alpha q)^*\omega\mathsf n\mathsf W(\alpha q)-\frac{g^2}\omega q^2$ and $\ee^{-sh(q)}=\ee^{sg^2q^2/\omega}\mathsf W(\alpha q)^*\ee^{-s\omega\mathsf n}\mathsf W(\alpha q)$. With $s=(1-v)\beta$, $s'=v\beta$, $r_1=\ee^{-b(1-v)}$, $r_2=\ee^{-bv}$ (so $r_1r_2=\ee^{-b}$) the trace in~\eqref{eq:cw-disp} equals $\ee^{\gamma[(1-v)q^2+vq'^2]}\Tr[\mathsf W(\alpha q)^*r_1^{\mathsf n}\mathsf W(\alpha q)\mathsf W(\alpha q')^*r_2^{\mathsf n}\mathsf W(\alpha q')]$. By cyclicity and $\mathsf W(\alpha q)\mathsf W(\alpha q')^*=\mathsf W(\alpha(q-q'))=:\mathsf W(\delta)$, the remaining trace factor is $\Tr[r_1^{\mathsf n}\mathsf W(\delta)r_2^{\mathsf n}\mathsf W(\delta)^*]$ with $\delta^2=\alpha^2(q-q')^2=\frac\gamma b(q-q')^2$ and $(1-r_1)(1-r_2)/(1-r_1r_2)=F_b(v)$.
\end{proof}

\subsection{Proof of Proposition~\ref{prop:cavity-weights}}\label{sec:cw-proof}

\paragraph{Trace-class property.}
On $P_{\mathbf N}\mathcal H$ the operator $H_{\rm ons}$ is a sum of commuting even site operators, so $\Tr\ee^{-\tau H_{\rm ons}}=\prod_x\Tr\ee^{-\tau P_xh_xP_x}$, which is finite: for $N_x<\infty$ the site space is finite dimensional, and for $N_x=\infty$ the trace equals $\Tr\ee^{-\tau h_x}=2(1+\ee^{\tau g^2/\omega})/(1-\ee^{-\omega\tau})$ by~\eqref{eq:cw-disp} with $q=-1,0,0,1$. Since $Y_{\rm env},Y_{\rm inc}$ are bounded and commute with $P_{\mathbf N}$, Lemma~\ref{lem:cw-dyson} applied twice ($K=H_{\rm ons},B=tY_{\rm env}$; then $K=H_{\rm dec},B=T_x$) shows that $H_{\rm dec}$ and $H$ also have trace-class semigroups, so $Z_{\rm dec}=\Tr\ee^{-\beta H_{\rm dec}}$ and $Z=\Tr\ee^{-\beta H}$ are finite and positive and $w_x=Z_{\rm dec}/Z$ is well defined.

\paragraph{Case $d_xt=0$.} Then $T_x=0$, $H=H_{\rm dec}$, $w_x=1$, and every quantity in (a), (b) takes its trivial value ($\varsigma_x=0$). For proofs (a) and (b) assume $d_xt\ne0$; part (c) treats $d_x=0$ separately.

\paragraph{Proof of (a).}
$H_{\rm dec}$ has pure point spectrum with finite multiplicities, and $\Pi_\uparrow,\Pi_\downarrow$ commute with $H_{\rm dec}$ and with each other (Lemma~\ref{lem:cw-incident}(ii)), so there is an orthonormal basis $(\psi_j)$ of $P_{\mathbf N}\mathcal H$ of joint eigenvectors, $H_{\rm dec}\psi_j=\lambda_j\psi_j$, $\Pi_\sigma\psi_j=\pm\psi_j$. For such $\psi$, $\langle\psi,J_\sigma\psi\rangle=\langle\Pi_\sigma\psi,J_\sigma\Pi_\sigma\psi\rangle=\langle\psi,\Pi_\sigma J_\sigma\Pi_\sigma\psi\rangle=-\langle\psi,J_\sigma\psi\rangle=0$, so $\langle\psi_j,T_x\psi_j\rangle=0$ and $\langle\psi_j,H\psi_j\rangle=\lambda_j$ ($\psi_j\in D(H)=D(H_{\rm dec})$). Jensen's inequality for the spectral measure of $H$ in $\psi_j$ and the convex function $\lambda\mapsto\ee^{-\beta\lambda}$ gives $\langle\psi_j,\ee^{-\beta H}\psi_j\rangle\ge\ee^{-\beta\lambda_j}$, with equality if and only if the spectral measure is a point mass, i.e.\ $\psi_j$ is an eigenvector of $H$. Summing, $Z\ge Z_{\rm dec}$. If equality held for all $j$, then $T_x\psi_j=(H-H_{\rm dec})\psi_j=0$ for all $j$, hence $T_x=0$. But $T_x\ne0$: take $\Psi=c_{x\uparrow}^*\Omega_{\rm f}\otimes\Omega$, where $\Omega_{\rm f}$ is the fermion vacuum and $\Omega$ the vacuum of all oscillators; $\Psi$ lies in $P_{\mathbf N}\mathcal H$ for every cap, and $T_x\Psi=-t\sum_{y\sim x}c_{y\uparrow}^*\Omega_{\rm f}\otimes\Omega$ is nonzero because $t\ne0$, $d_x\ge1$, and the vectors for distinct $y$ are orthogonal. Hence $Z>Z_{\rm dec}$, i.e.\ $w_x<1$. Positivity was shown above.

\paragraph{Proof of (b).}
Apply Lemma~\ref{lem:cw-dyson} with $K=H_{\rm dec}$, $B=T_x=-t\sqrt{d_x}(J_\uparrow+J_\downarrow)$. The $m$-th term is
\[
 (t\sqrt{d_x})^m\sum_{s\in\{\uparrow,\downarrow\}^m}
 \int_{\Sigma_m(\beta)}\Tr W_s(\tau)\,d\tau ,
\]
and the $m=0$ term is $Z_{\rm dec}$. By Lemma~\ref{lem:cw-word} only sequences with $m_\uparrow,m_\downarrow$ even contribute, each with $\abs{\Tr W_s}\le\frac12Z_{\rm dec}$. There are $m!/(m_\uparrow!m_\downarrow!)$ sequences with given counts and $\operatorname{vol}\Sigma_m(\beta)=\beta^m/m!$, so
\[
\abs{Z-Z_{\rm dec}}\le\frac{Z_{\rm dec}}2\sum_{\substack{m_\uparrow,m_\downarrow\text{ even}\\(m_\uparrow,m_\downarrow)\ne(0,0)}}\frac{\varsigma_x^{m_\uparrow+m_\downarrow}}{m_\uparrow!\,m_\downarrow!}=\frac{Z_{\rm dec}}2(\cosh^2\varsigma_x-1)=\frac{Z_{\rm dec}}2\sinh^2\varsigma_x ,
\]
using $\beta\abs t\sqrt{d_x}=\varsigma_x$ and $\sum_{k\text{ even}}\varsigma^k/k!=\cosh\varsigma$. With $Z\ge Z_{\rm dec}$ from (a), $Z\le Z_{\rm dec}(1+\frac12\sinh^2\varsigma_x)$, i.e.\ $w_x\ge2/(2+\sinh^2\varsigma_x)$ and $1-w_x\le\sinh^2\varsigma_x/(2+\sinh^2\varsigma_x)$.

Elementary inequalities, for $\varsigma>0$ and $S=\sinh^2\varsigma$:
\begin{itemize}
\item $\frac2{2+S}>\frac1{1+S}=\operatorname{sech}^2\varsigma$, because $2+2S>2+S$.
\item $\operatorname{sech}^2\varsigma>\ee^{-\varsigma^2}$: $(\log\cosh\varsigma)'=\tanh\varsigma<\varsigma$ gives $\log\cosh\varsigma<\varsigma^2/2$.
\item $\ee^{-\varsigma^2}>1-\varsigma^2$.
\item $\frac S{2+S}<\frac{\varsigma^2}2$, equivalently $S(1-\varsigma^2/2)<\varsigma^2$. If $\varsigma^2\ge2$ the left side is $\le0$. If $\varsigma^2<2$: $S=\frac12(\cosh2\varsigma-1)=\sum_{j\ge0}a_j\varsigma^{2j+2}$ with $a_j=2^{2j+1}/(2j+2)!$, $a_0=1$, $a_{j+1}/a_j=4/((2j+3)(2j+4))\le\frac13$, strictly less for $j\ge1$, so $S<\varsigma^2\sum_j(\varsigma^2/3)^j=\varsigma^2/(1-\varsigma^2/3)\le\varsigma^2/(1-\varsigma^2/2)$.
\end{itemize}
With $\varsigma=\varsigma_x$, $\varsigma_x^2=d_xu^2$, this proves~(b) including the strictness statements.

\paragraph{Proof of (c).}
If $d_x=0$, then $H=H_{\rm dec}$ for every $t$ and both sides of the asserted limit are zero; this covers edgeless graphs. For the limit and remainder argument through the evaluation of $\kappa$ only, take $d_x>0$, so $|E|>0$ and $\nu>0$. Work in the full model. Write $K=H_{\rm ons}$, $Z_{\rm ons}=\Tr\ee^{-\beta K}=Z_1^{\abs\Lambda}$, $\nu=2\abs E\ge\norm Y,\norm{Y_{\rm env}}$ (each spin hop $c^*c'+c'^*c$ has norm $1$). For a bounded $B'$ set $\mathcal T_m(B')=\int_{\Sigma_m(\beta)}\Tr[\ee^{-\tau_0K}B'\ee^{-\tau_1K}\cdots B'\ee^{-\tau_mK}]d\tau$, so $\abs{\mathcal T_m(B')}\le Z_{\rm ons}(\beta\norm{B'})^m/m!$ by Lemma~\ref{lem:cw-dyson}, and
\[
Z=\sum_m(-t)^m\mathcal T_m(Y),\qquad Z_{\rm dec}=\sum_m(-t)^m\mathcal T_m(Y_{\rm env}) .
\]
$K=\bigoplus_{\mathbf n}K_{\mathbf n}$ is block diagonal in the occupation basis $(e_{\mathbf n})$ of the fermion modes, with $K_{\mathbf n}=\sum_z h(q_z(\mathbf n))$ on $\bigotimes_z\ell^2(\mathbb N_0)$, $h(q)=\omega n+gq(b+b^*)$. Every hop in $Y$ changes the occupation. Hence a trace of a product with $K$-exponentials and a single factor $Y$ vanishes, so $\mathcal T_1(Y)=\mathcal T_1(Y_{\rm env})=0$. For $m=2$, $\mathcal T_2$ is a quadratic form $\mathcal B(\cdot,\cdot)$, and
\[
\mathcal T_2(Y)-\mathcal T_2(Y_{\rm env})=\mathcal B(Y_{\rm inc},Y_{\rm inc})+\mathcal B(Y_{\rm env},Y_{\rm inc})+\mathcal B(Y_{\rm inc},Y_{\rm env}) .
\]
In the cross terms $Y_{\rm env}$ moves electrons among modes different from those at $x$ and $Y_{\rm inc}$ moves one electron into or out of a mode at $x$, so the product changes the occupation of $x$ and has zero diagonal blocks: the cross terms vanish. Therefore, with $u=\beta\abs t$,
\begin{equation}\label{eq:cw-remainder}
\Bigl|Z-Z_{\rm dec}-t^2\mathcal B(Y_{\rm inc},Y_{\rm inc})\Bigr|\le 2Z_{\rm ons}\sum_{m\ge3}\frac{(u\nu)^m}{m!}\le\frac{Z_{\rm ons}}3(u\nu)^3\ee^{u\nu},\qquad \abs{Z-Z_{\rm ons}}\le Z_{\rm ons}(\ee^{u\nu}-1).
\end{equation}
By cyclicity, integrating out $\tau_2\in(0,\beta-\tau_1)$ and putting $\tau_1=\beta v$,
\[
t^2\mathcal B(Y_{\rm inc},Y_{\rm inc})=u^2\kappa,\qquad \kappa=\int_0^1(1-v)M(v)\,dv,\qquad M(v)=\Tr\bigl[\ee^{-(1-v)\beta K}Y_{\rm inc}\ee^{-v\beta K}Y_{\rm inc}\bigr].
\]
Since $1-w_x=(Z-Z_{\rm dec})/Z$ and \eqref{eq:cw-remainder} gives $Z/Z_{\rm ons}=1+O(u)$ and $(Z-Z_{\rm dec})/u^2=\kappa+O(u)\cdot Z_{\rm ons}$, we have $(1-w_x)/u^2=\kappa/Z_{\rm ons}+O(u)$ for $u\le\nu^{-1}\log\frac32$, with constants depending only on $\Lambda,\beta,\omega,g$.

\emph{Evaluation of $M$.} In the occupation basis, $\langle e_{\mathbf n},Y_{\rm inc}e_{\mathbf n'}\rangle\in\{0,\pm1\}$ and
\[
M(v)=\sum_{\mathbf n,\mathbf n'}\langle e_{\mathbf n},Y_{\rm inc}e_{\mathbf n'}\rangle\langle e_{\mathbf n'},Y_{\rm inc}e_{\mathbf n}\rangle\,\Tr_{\rm bos}\bigl[\ee^{-(1-v)\beta K_{\mathbf n}}\ee^{-v\beta K_{\mathbf n'}}\bigr],
\]
where the matrix-element product is $1$ if $\mathbf n'$ arises from $\mathbf n$ by one hop of a spin-$\sigma$ electron along an edge $\{x,y\}$ and $0$ otherwise. Such ordered pairs are labelled by the edge $\{x,y\}$, the spin $\sigma$, the direction of the hop, the occupations $a=n_{x\bar\sigma}$, $a'=n_{y\bar\sigma}$ of the other spin at $x,y$, and the occupations at all other modes; there are $4d_x$ (edge, spin, direction) classes. The oscillator trace factorizes over sites. At a site $z\ne x,y$ the charge is the same on both sides and \eqref{eq:cw-disp} gives $\ee^{\gamma q_z^2}/(1-\ee^{-b})$; summing over its four electron states gives $Z_1=2(1+\ee^\gamma)/(1-\ee^{-b})$. At $x$ and $y$ the charges $(q,q')$ differ by $\pm1$: for the direction moving the electron from $x$ to $y$ (the other direction is identical after exchanging $x,y$), $(q_x,q_x')=(a,a-1)$ and $(q_y,q_y')=(a'-1,a')$. By \eqref{eq:cw-disp} each of the two sites contributes $(1-\ee^{-b})^{-1}\exp\{\gamma[(1-v)q^2+vq'^2]-\frac\gamma bF_b(v)\}$, and the sum over $a$ of $\exp\{\gamma[(1-v)a+v(1-a)]\}$ is $\ee^{\gamma v}+\ee^{\gamma(1-v)}$, and likewise for $a'$. So one class contributes
\[
\frac{[\ee^{\gamma v}+\ee^{\gamma(1-v)}]^2}{4(1+\ee^\gamma)^2}\ee^{-2(\gamma/b)F_b(v)}\cdot Z_{\rm ons}=\tfrac14A_\gamma(v)^2\ee^{-2(\gamma/b)F_b(v)}Z_{\rm ons},
\]
as $\ee^{\gamma v}+\ee^{\gamma(1-v)}=\ee^\gamma(\ee^{-\gamma(1-v)}+\ee^{-\gamma v})$ and $(1+\ee^\gamma)=\ee^\gamma(1+\ee^{-\gamma})$. Summing the $4d_x$ classes, $M(v)/Z_{\rm ons}=d_xA_\gamma(v)^2\ee^{-2(\gamma/b)F_b(v)}$. The integrand is symmetric under $v\mapsto1-v$ ($A_\gamma(1-v)=A_\gamma(v)$, $F_b(1-v)=F_b(v)$), so $\int_0^1(1-v)(\cdot)=\frac12\int_0^1(\cdot)$ and
\[
\kappa/Z_{\rm ons}=\frac{d_x}2\int_0^1A_\gamma(v)^2\ee^{-2(\gamma/b)F_b(v)}dv=d_xc_{\rm cav}(b,\gamma),
\]
which gives the limit in (c) for either sign of $t$ because $u^2=(\beta t)^2$.

\emph{Bounds on $c_{\rm cav}$.} These bounds depend only on $b,\gamma$ and hold also for an isolated vertex, independently of the preceding assumption $d_x>0$. $F_b\ge0$, and $0<A_\gamma(v)=\cosh(\gamma(v-\frac12))/\cosh(\gamma/2)\le1$ with $A_\gamma<1$ on $(0,1)$ when $\gamma>0$ and $A_0\equiv1$. Hence $0<c_{\rm cav}\le\frac12\int_0^1A_\gamma^2\le\frac12$, with equality throughout if and only if $\gamma=0$, i.e.\ $g=0$ (for $\gamma>0$, $\int_0^1A_\gamma^2<1$). For $\gamma>0$, $\int_0^1A_\gamma^2dv=\cosh^{-2}(\gamma/2)\int_{-1/2}^{1/2}\cosh^2(\gamma y)dy=\cosh^{-2}(\gamma/2)\cdot\frac12(1+\sinh\gamma/\gamma)$, and $2\cosh^2(\gamma/2)=1+\cosh\gamma$, so
\begin{equation}\label{eq:cw-cbound}
c_{\rm cav}(b,\gamma)\le\frac{1+\sinh\gamma/\gamma}{2(1+\cosh\gamma)} .
\end{equation}

\paragraph{Proof of (d).}
At fixed $b$, $\gamma\mapsto c_{\rm cav}(b,\gamma)$ is continuous on $[0,\infty)$ (dominated convergence, integrand in $[0,1]$), $c_{\rm cav}(b,0)=\frac12$, and $c_{\rm cav}(b,\gamma)<\frac12$ for $\gamma>0$ by (c). Hence $\sup_{g\ne0}c_{\rm cav}=\frac12$ is not attained, and $g_n=\omega/n$ gives $\gamma_n=b/n^2\to0$. Choose a graph with an edge and let $x$ be an endpoint, so $d_x>0$. If $1-w_x\le\kappa d_xu^2$ held universally with $\kappa<\frac12$, then by (c) $d_xc_{\rm cav}\le\kappa d_x$, i.e.\ $c_{\rm cav}\le\kappa$ for all parameters, contradicting the supremum (take $g_n$ with $c_{\rm cav}>\kappa$). For a single edge and $g=0$ the oscillators decouple. Each spin sector has two electron modes with hopping $-t(c_x^*c_y+c_y^*c_x)$, one-particle energies $\mp t$, and trace $(1+\ee^u)(1+\ee^{-u})=4\cosh^2(u/2)$; the two spins give $16\cosh^4(u/2)$ against $16$ for $t=0$, so $w_x=\operatorname{sech}^4(u/2)$ and $(1-w_x)/u^2\to\frac12$.

\paragraph{Proof of (e).}
Parameters: $b=\beta\omega=12800$, $\gamma=\beta g^2/\omega=1280^2/12800=128$, $\alpha^2=\gamma/b=\frac1{100}$, $u=8$, $\Lambda=\{x,y\}$ with one edge, $d_x=1$, full model.

\emph{Upper bound for the coefficient.} By \eqref{eq:cw-cbound}, $c_{\rm cav}u^2\le64\,\frac{1+\sinh128/128}{2(1+\cosh128)}=\frac{128+\sinh128}{4(1+\cosh128)}$. Since $\sinh128<1+\cosh128$ and $1+\cosh128>8192$, this is $<\frac14+\frac{32}{8192}=\frac14+\frac1{256}=\frac{65}{256}$.

\emph{Lower bound for $1-w_x$.} Here $H_{\rm dec}=h_x+h_y=H_{\rm ons}$ and $Z_{\rm dec}=Z_1^2=\bigl[2(1+\ee^{128})/(1-\ee^{-12800})\bigr]^2$. For orthonormal $\psi_1,\dots,\psi_4\in D(H)$, Jensen's inequality gives $Z\ge\sum_{j=1}^4\ee^{-\beta\langle\psi_j,H\psi_j\rangle}$. Let $\mathcal U$ act on $e_{\mathbf n}\otimes\bigotimes_z\ell^2(\mathbb N_0)$ as $\bigotimes_z\mathsf W(\alpha q_z(\mathbf n))$, with $\mathsf W(\delta)=\exp[\delta(b_z^*-b_z)]$ on the oscillator at $z$ as in Lemma~\ref{lem:cw-mixed}; $\mathcal U$ is unitary. By the displacement identity in the proof of that lemma, $H_{\rm ons}=\mathcal U^*\bigl(\omega\sum_zn_z-\frac{g^2}\omega\sum_zq_z^2\bigr)\mathcal U$. Let $\psi=\mathcal U^*(\phi\otimes\Omega)$ with $\phi$ in the electron space and $\Omega$ the oscillator vacuum. Then $\langle\Omega,n_z\Omega\rangle=0$, and the matrix element of $\mathcal UY\mathcal U^*$ between $e_{\mathbf n}\otimes\Omega$ and $e_{\mathbf n'}\otimes\Omega$ is $\langle e_{\mathbf n},Ye_{\mathbf n'}\rangle\prod_z\langle\Omega,\mathsf W(\alpha(q_z-q_z'))\Omega\rangle$, where $q_z,q_z'$ are the charges of $\mathbf n,\mathbf n'$; by $\langle\Omega,\mathsf W(\delta)\Omega\rangle=\ee^{-\delta^2/2}$ and since a hop between $x$ and $y$ has $\abs{q_z-q_z'}=1$ at both sites and $0$ elsewhere, this equals $\ee^{-\alpha^2}\langle e_{\mathbf n},Ye_{\mathbf n'}\rangle$. Hence, for $t>0$,
\[
\beta\langle\psi,H\psi\rangle=\Bigl\langle\phi,\Bigl(-\gamma\sum_zq_z^2+u\,\ee^{-\alpha^2}Y\Bigr)\phi\Bigr\rangle\qquad(t>0).
\]
Write $\Omega_{\rm f}$ for the fermion vacuum, $e_{ab}=c_{a\uparrow}^*c_{b\downarrow}^*\Omega_{\rm f}$ for $a,b\in\{x,y\}$, and $e_{\rm full}=c_{x\uparrow}^*c_{x\downarrow}^*c_{y\uparrow}^*c_{y\downarrow}^*\Omega_{\rm f}$. A direct computation gives $Ye_{xx}=Ye_{yy}=-(e_{xy}+e_{yx})$ and $Ye_{xy}=Ye_{yx}=-(e_{xx}+e_{yy})$, while $Y\Omega_{\rm f}=0=Ye_{\rm full}$. The charges $(q_x,q_y)$ are $(-1,-1)$ on $\Omega_{\rm f}$, $(1,1)$ on $e_{\rm full}$, $(1,-1)$ on $e_{xx}$, $(-1,1)$ on $e_{yy}$ and $(0,0)$ on $e_{xy},e_{yx}$; thus $\sum_zq_z^2=2$ on the first four vectors and $0$ on the last two. Take $\psi_j=\mathcal U^*(\phi_j\otimes\Omega)$ with
\[
\begin{gathered}\phi_1=\Omega_{\rm f},\quad\phi_2=e_{\rm full},\quad\phi_3=\tfrac1{\sqrt2}(e_{xx}-e_{yy}),\\\phi_4=\text{lowest eigenvector of }-\gamma\textstyle\sum_zq_z^2+a\,Y\text{ on }\operatorname{span}\{s_1,s_2\},\end{gathered}
\]
with $s_1=\frac1{\sqrt2}(e_{xx}+e_{yy})$, $s_2=\frac1{\sqrt2}(e_{xy}+e_{yx})$ and $a=u\ee^{-\alpha^2}=8\ee^{-1/100}$. The $\phi_j$ are orthonormal, hence so are the $\psi_j$; $\beta\langle\psi_j,H\psi_j\rangle=-2\gamma$ for $j=1,2,3$ (the hop vanishes on them), and, since $Ys_1=-2s_2$, $Ys_2=-2s_1$, the compressed matrix on $\{s_1,s_2\}$ is $\begin{pmatrix}-2\gamma&-2a\\-2a&0\end{pmatrix}$, with lowest eigenvalue $-\gamma-\sqrt{\gamma^2+4a^2}=-2\gamma-\delta$, where
\[
\delta=\sqrt{\gamma^2+4a^2}-\gamma=\frac{256\,\ee^{-1/50}}{\sqrt{128^2+256\,\ee^{-1/50}}+128}\ \ge\ \frac{256}{257}\Bigl(1-\frac1{50}\Bigr)>\frac9{10},
\]
using $\sqrt{128^2+x}\le128+x/256$ ($x\le256$) and $\ee^{-y}\ge1-y$. Hence $Z\ge\ee^{2\gamma}(3+\ee^\delta)$ with $\ee^\delta>1+\frac9{10}+\frac12(\frac9{10})^2+\frac16(\frac9{10})^3=\frac{4853}{2000}$, and
\[
w_x\le\frac{4\ee^{256}(1+\ee^{-128})^2/(1-\ee^{-12800})^2}{\ee^{256}(3+\ee^\delta)}<\frac{4\,(1001/1000)^2}{3+4853/2000}=\frac{4.008004}{5.4265}<0.74=\frac{37}{50},
\]
so $1-w_x>\frac{13}{50}>\frac{65}{256}$ (as $0.26>0.2539\ldots$). Together with the upper bound for $c_{\rm cav}u^2$, this proves~(e). \hfill$\square$

\subsection{Proof of Proposition~\ref{prop:cavity-cutoff}}\label{app:cw-cutoff-proof}

\begin{proof}
Fix $\varepsilon>0$ and take $N_0$ from (E). By part (a) of Proposition~\ref{prop:cavity-weights}, $w_{\Lambda,x}\le1$ and by (b), $w_{\Lambda,x}\ge2/(2+\sinh^2\varsigma_x)>0$ with $\varsigma_x\le\sqrt\Delta\,u$. For a graph in $\mathcal G$ with a set $S$ of $s$ vertices, (E) and $R_N^\Lambda(S)\ge0$ give $C_1\sum_{x\in S}w_{\Lambda,x}\ge R_N^\Lambda(S)-\varepsilon\ge-\varepsilon$ for every $\varepsilon>0$; as $\sum_{x\in S}w_{\Lambda,x}>0$, this forces $C_1\ge0$. Then $R_N\le C_1\sum_{x\in S}w_{\Lambda,x}+\varepsilon\le sC_1+\varepsilon$ and $R_N\ge C_1\sum_{x\in S}w_{\Lambda,x}-\varepsilon=sC_1-C_1\sum_{x\in S}(1-w_{\Lambda,x})-\varepsilon$. By (b), $1-w_{\Lambda,x}\le\frac{\sinh^2\varsigma_x}{2+\sinh^2\varsigma_x}\le\frac{\sinh^2(\sqrt\Delta u)}{2+\sinh^2(\sqrt\Delta u)}$, since $d_x\le\Delta$ and $S\mapsto S/(2+S)$ is increasing, which gives the first lower bound; also $1-w_{\Lambda,x}\le d_xu^2/2\le\Delta u^2/2$. Taking $\inf$, $\sup$, $\liminf$, $\limsup$ and then $\varepsilon\to0$ gives the displayed chain; none of the constants depends on $\abs\Lambda$. For a fixed pair, (E) says $R_N^\Lambda(S)\to C_1\sum_{x\in S}w_{\Lambda,x}$, so $\rho_t=C_1\sum_{x\in S}w_{\Lambda,x}$, and $(sC_1-\rho_t)/(\beta t)^2=C_1\sum_{x\in S}(1-w_{\Lambda,x})/(\beta t)^2\to C_1c_{\rm cav}(b,\gamma)\sum_{x\in S}d_x$ by part (c) of Proposition~\ref{prop:cavity-weights}, as $S$ is a finite set. (The window $q_{\rm par}<1$ contains all small $\abs t$, since $q_{\rm new}\to0$ as $u\to0$.)
\end{proof}

\section{Proof of the fixed-graph asymptotics}\label{app:fg-proof}

We use the same one-oscillator and one-site estimates as in the
windowed proof. The comparison below sums single-copy words globally;
it uses neither the two-copy estimates nor their hopping restrictions.

\subsection*{Mixed cutoffs and the one-site inputs}

Write $n=|X|$, $M_\Lambda=|E|$, $\Delta_\Lambda=\max_{x\in X}\deg x$,
$s=|S|$ and $u=\beta|t|$. We allow real edge strengths $|t_e|\le |t|$
for comparisons on subgraphs or during interpolation. Put
$\mathfrak h_y=\omega\mathfrak n_y+gq_y(\mathfrak a_y+\mathfrak a_y^*)$
and let $B_U$ be the onsite sum on the space with $p_y(N)$ imposed at
$y\in U$, where $p_y(L)=\mathbf 1_{\{\mathfrak n_y\le L\}}$. Thus its
summand is the compression of $\mathfrak h_y$ at $y\in U$, and the full
operator at other sites. Let $V_E=\sum_{e\in E}V_e$ be the hopping,
$H_U^\Lambda=B_U+V_E$, and define
\[
 Z_U^\Lambda=\Tr\ee^{-\beta H_U^\Lambda},\qquad
 \langle A\rangle_U^\Lambda=(Z_U^\Lambda)^{-1}
             \Tr(A\ee^{-\beta H_U^\Lambda}).
\]
For $e=\{y,y'\}$ the hopping convention is
\[
 -V_e=t_e\sum_{\sigma\in\{\uparrow,\downarrow\}}
          (c^*_{y\sigma}c_{y'\sigma}+c^*_{y'\sigma}c_{y\sigma}) .
\]
Hopping preserves each retained space and $\|V_e\|\le2|t_e|$ by the
CAR. The construction and trace bounds of
Lemma~\ref{lem:onsite-construction}(vi) apply; only heat and word
operators are extended by zero. Use $Z_{\rm ons}(Y;U)$ for the product
of onsite partition functions on $Y$ with the cut imposed at $Y\cap U$
(cf.\ \eqref{eq:cmp-ons}). On the empty graph the partition function
and density are both the scalar $1$.

Use the constants $J=W_b$, $N_{\rm b}=N_b$, $T_b$, $a$, $\delta_{\rm sh}$
and $\lambda_0$ of Lemma~\ref{lem:rank-two-path}, so $\delta_{\rm sh}>0$.
For $G=|g|$, the constants $R_\vartheta$ and $\widetilde R_N^\vartheta$
in \eqref{eq:cav-rem} use $T_{\rm b}=T_b$ and the same $\delta_{\rm sh}$.
Here $\vartheta\in\{1/8,7/16\}$ and $\nu_\vartheta=\vartheta-1/16$.
The oscillator results involve imaginary time on $[0,\beta]$; $b$,
$u$ and the gap fractions used below are dimensionless.

Let $Z_{1,N}$ be the retained one-site partition function and let
$L_N$ be the difference of full and retained one-site heat operators
divided by $Z_1$, in that order. Put $z_N=\Tr L_N=1-Z_{1,N}/Z_1$ and
$B=\lfloor N/8\rfloor$. On one site let $Q=\mathbf1_{\{\mathfrak n>B\}}$.
With $N_{\rm up},N_{\rm lo}(1),K_{\rm up}(1),H_z,C_{\rm local}$ as in
\eqref{eq:zr-const}, define
\begin{align*}
 N_{\rm zr}&=\max\{N_{\rm up},N_{\rm lo}(1)\}, &
 M_{\rm up}&=K_{\rm up}(1)+H_z,\\
 M_{\rm hi}&=C_1C_{\rm local}+H_z, &
 M_{\rm lo}&=M_{\rm up}+M_{\rm hi},\\
 J_L&=C_1+M_{\rm up}, & C_\varphi&=\ee^{h^2/(4b)},\qquad
 B_\varphi=\sqrt2\,C_\varphi .
\end{align*}
For $N\ge N_{\rm zr}\ge N_{\rm b}$, Proposition~\ref{prop:zr-one-site}
and Lemma~\ref{lem:cavity-onesite} give
\begin{equation}\label{eq:fg-onesite}
\begin{aligned}
 0\le z_N&\le H_zN^{-1/16}F_N,\\
 \|L_N\|_1&\le (C_1+M_{\rm up}N^{-1/16})F_N\le J_LF_N,\\
 \|QL_NQ\|_1&\ge (C_1-M_{\rm hi}N^{-1/16})F_N,\\
 \|(1-Q)L_N(1-Q)\|_1&\le M_{\rm lo}N^{-1/16}F_N .
\end{aligned}
\end{equation}
Completing the square gives $F_N\le C_\varphi N^{-1/8}$, and
$F_B\le B_\varphi N^{-1/8}$ if $B\ge N/16$. Also $F_N\le1$ for
$N\ge N_{\rm zr}$ since $N_{\rm up}\ge(h/b)^2$.

\subsection*{Single-copy words and factorial summation}

Fix $x\notin U$ and $W=U\cup\{x\}$. For a directed spin-hopping letter
$\lambda=(y,y',\sigma)$ on an edge $e(\lambda)$, put
$J_\lambda=c^*_{y\sigma}c_{y'\sigma}$, a contraction. For a length-$m$
word $w=(\lambda_1,\dots,\lambda_m)$ and $U'\in\{U,W\}$, use
\begin{equation}\label{eq:fg-word}
\begin{aligned}
 T_w^{U'}&=a_w\int_{\Sigma_m(\beta)}
   \ee^{-s_0B_{U'}}J_{\lambda_1}\ee^{-s_1B_{U'}}\cdots
     J_{\lambda_m}\ee^{-s_mB_{U'}}\,\mathrm ds_1\cdots\mathrm ds_m,\\
 a_w&=\prod_{j=1}^m t_{e(\lambda_j)},\qquad
 \Sigma_m(\beta)=\bigl\{(s_1,\dots,s_m)\in[0,\infty)^m:
                         \textstyle\sum_{j=1}^m s_j\le\beta\bigr\},\\
 s_0&=\beta-\textstyle\sum_{j=1}^m s_j .
\end{aligned}
\end{equation}
For $m=0$ this is the onsite heat operator. By Lemma~\ref{lem:cmp-words}
(and its edge-strength variant preceding Definition~\ref{def:cavity-ratio}),
the words over the $4M_\Lambda$ letters give the heat operator in an
absolutely trace-norm convergent series. A subset of letters closed
under adjoint gives the series for its restricted hopping.

Write $\Delta T_w=T_w^U-T_w^W$. Separating the oscillator at $x$ leaves
the same spectator space (all fermions and the other retained or full
oscillators) on both sides. On it let $B'$ be the remaining onsite sum
and $\Pi_\eta$ the projection onto the two occupations
$\eta\in\{0,1\}^2$ at $x$. These commute with $B'$. Insert the four
terminal projections at the right of a word. A letter either annihilates
the projected chain or determines the preceding occupation at $x$ from
the next one. For each surviving chain $\eta^m=\eta,\ldots,\eta^0$ the
oscillator factor is the ordered product $\mathcal K_\eta$ at the
charges $q(\eta^j)=\eta^j_\uparrow+\eta^j_\downarrow-1$ and times $s_j$
(with the rightmost factor acting first). For $W$ it is
$p_x(N)\mathcal K_{\eta,0}p_x(N)$, the link-cut product compressed to
the retained space by Lemma~\ref{lem:onsite-construction}(i). The
spectator factor on either side is
$D_0J_{\lambda_1}D_1\cdots J_{\lambda_m}D_m$, where
$D_j=\ee^{-s_jB'}\Pi_{\eta^j}$.

At positive gaps each projected trace $\Tr(\ee^{-\beta B'}\Pi_{\eta^j})$
is $Z_{\rm ons}(X\setminus\{x\};U)$, independent of the occupation at
$x$. Schatten H\"older with exponents $\beta/s_j$ bounds the spectator
trace norm by that same product of partition functions, also for the
empty word. Let $P=p_x(N)$ and $Z_W^{\rm ons}=Z_{\rm ons}(X;W)$. The
occupation sum is bounded by four times the largest surviving-chain
bound (and is zero if none survive). The factor four is absorbed by
$Z_{1,N}\ge4$ at $x$ from \eqref{eq:cmp-zcut}. Separately, the simplex
integral is its exact volume $\beta^m/m!$ times the uniform gap average.
The resulting inequality is
\begin{equation}\label{eq:fg-chain}
 \|\Delta T_w\|_1\le \frac{u^m}{m!}Z_W^{\rm ons}\,
    \max_\eta\operatorname{avg}_{\Sigma_m(\beta)}
    \|\mathcal K_\eta-P\mathcal K_{\eta,0}P\|_1 .
\end{equation}
The maximum is over surviving chains. Lemma~\ref{lem:rank-two-path}
bounds the last factor by $JF_N$ for $N\ge N_{\rm b}$.

Call a word incident if it uses an edge at $x$. In every surviving
chain for such a word, a hop at $x$ changes one occupation by one, so
one of the two adjacent charges is zero. For $m\ge1$ take
$e_N=\beta N^{-\vartheta}/4$. Under the uniform gap average the
probability that a given gap is smaller than $e_N$ is
$1-(1-e_N/\beta)^m\le m e_N/\beta$, by the volume of the translated
simplex. The probability that any gap is small is at most
$(m+1)^2N^{-\vartheta}/4$. On that event use the all-path bound.
Otherwise the neutral gap contains a centered interval of length
$e_N/2$ in $[e_N/4,\beta-e_N/4]$. Apply Lemma~\ref{lem:neutral-gain}
with $\eta=e_N/4$, $\ell=e_N/2$. Its parameter is
$d=d_0 N^{-\vartheta}$ with the $d_0$ preceding \eqref{eq:cav-rem}.
Using $\sqrt{N+1}\le\sqrt{2N}$ bounds the path defect by
$F_N\widetilde R_N^\vartheta$. With \eqref{eq:cav-rem} the incident
estimate becomes
\begin{equation}\label{eq:fg-incident-word}
 \|\Delta T_w\|_1\le \frac{u^m}{m!}Z_W^{\rm ons} F_N N^{-\nu_\vartheta}
       \left[\frac{J(m+1)^2}{4}+R_\vartheta\right].
\end{equation}
Thus the gain holds after averaging, not for arbitrary individual gaps.

Put $v=M_\Lambda u$ and $R_{U,x}=\sum_{w\ {\rm incident}}\Delta T_w$.
The min--max trace bound in Lemma~\ref{lem:onsite-construction}(vi)(b)
gives $Z_W^{\rm ons}\le\ee^{2v}Z_W^\Lambda$. Summing the all-path
estimate with $(4M_\Lambda)^m$ words of length $m$ gives the first of
\begin{equation}\label{eq:fg-sums}
\begin{aligned}
 \|\ee^{-\beta H_U^\Lambda}-\ee^{-\beta H_W^\Lambda}\|_1
    &\le \ee^{6v}JF_N Z_W^\Lambda,\\
 \|R_{U,x}\|_1 &\le \mathsf M_\vartheta N^{-\nu_\vartheta}F_N Z_W^\Lambda,\\
 \mathsf M_\vartheta&=4v\ee^{6v}[J(v+1)+R_\vartheta].
\end{aligned}
\end{equation}
For the second, sum \eqref{eq:fg-incident-word} over $m\ge1$. The two
series are bounded using
\begin{align*}
 \sum_{m\ge1}\frac{(4v)^m}{m!}
   &=\ee^{4v}-1\le4v\ee^{4v},\\
 \sum_{m\ge1}\frac{(4v)^m}{m!}(m+1)^2
   &=(16v^2+12v+1)\ee^{4v}-1\le16v(v+1)\ee^{4v}.
\end{align*}
This sums the rescaled incident estimate at every real hopping, with
constants depending on the edge count. The zero-hopping and edgeless
cases are included with $\mathsf M_\vartheta=0$.

\subsection*{Mixed comparison and cavity ratios}

Define $\mathsf K_{\rm mix}=2n\ee^{6v}J$. For a single step $W=U\cup\{x\}$ with $x\notin U$, the
normalized expectation difference is bounded by $2\|A\|$ times the
unnormalized heat difference in trace norm divided by $Z_W^\Lambda$:
one term is the numerator difference and the other is the change in
partition function, which is at most the same trace norm. Telescoping
over at most $n$ steps using \eqref{eq:fg-sums} gives, for $N\ge N_{\rm b}$,
\begin{equation}\label{eq:fg-mixed}
 |\langle A\rangle_U-\langle A\rangle_{U'}|
 \le \mathsf K_{\rm mix}F_N\|A\|\qquad(U\subseteq U').
\end{equation}
This holds for bounded $A$ on the full space, also on subgraphs of
$\Lambda$ and for edge strengths bounded by $|t|$, since the same word
and perturbation bounds apply. In particular, for $B\ge N_{\rm b}$,
if $\tau_x$ is the uncut reduction of $\Lambda-x$ to $S\setminus\{x\}$,
\begin{equation}\label{eq:fg-tail}
 \Tr[(1-p_y(B))\tau_x]\le\mathsf K_{\rm mix}F_B
 \qquad(y\in S\setminus\{x\}).
\end{equation}
Indeed, the expectation of $1-p_y(B)$ vanishes when all cavity sites
are cut at $B$.

The explicit constants in Theorem~\ref{thm:fg-asymptotic} are
\begin{equation}\label{eq:fg-constants}
\begin{aligned}
 N_{0,\mathrm{fg}}&=\Big\lceil\max\Big\{16N_{\rm zr},\ (2H_zC_\varphi)^8,\\[-2pt]
 &\hspace{4.5em}(4\Delta_\Lambda u\,\mathsf K_{\rm mix}C_\varphi)^{16}
                   \Big\}\Big\rceil,\\
 K_{1,\mathrm{fg}}&=2n\mathsf M_{1/8}+(4n-2s)H_z\\
 &\quad+sJ_L[(8\Delta_\Lambda u+1)\mathsf K_{\rm mix}C_\varphi+2H_z],\\
 K_{\mathrm{fg}}&=K_{1,\mathrm{fg}}+s\max\{M_{\rm up},M_{\rm hi}\}\\
 &\quad+s(s-1)[J_L\mathsf K_{\rm mix} B_\varphi+M_{\rm lo}].
\end{aligned}
\end{equation}
For $N\ge N_{0,\mathrm{fg}}$, $B=\lfloor N/8\rfloor\ge N/16\ge N_{\rm b}$.
From \eqref{eq:fg-onesite} and $F_N\le C_\varphi N^{-1/8}$ we get
$z_N\le H_z C_\varphi N^{-1/8}\le1/2$ (using the weaker exponent).
Also $2\Delta_\Lambda u\,\mathsf K_{\rm mix}F_N\le1/2$, using
$F_N\le C_\varphi N^{-1/16}$.

Positivity and the upper bound by $1$ for both $w_{\Lambda,x}$ and
$w_W=Z_{1,N} Z_U^{\Lambda-x}/Z_W^\Lambda$ (for a single step $W=U\cup\{x\}$ with $x\notin U$) follow by the Jensen argument
in Lemma~\ref{lem:cmp-cavity}: in a decoupled eigenbasis of definite
site-$x$ fermion parity, the incident hopping has zero diagonal. To
compare the ratios, use the interpolation identity of
Lemma~\ref{lem:cavity-pweight}, not its windowed bound. Scale the
incident hopping $V_x=\sum_{e\ni x}V_e$ by $\theta\in[0,1]$. At
$\theta=0$ the two mixed and uncut partition functions factor, and
$\partial_\theta\log Z=-\beta\langle V_x\rangle$. Thus
\begin{equation}\label{eq:fg-log}
 \log w_W-\log w_{\Lambda,x}
   =\beta\int_0^1(\langle V_x\rangle_W^\theta
                      -\langle V_x\rangle_\emptyset^\theta)\,\mathrm d\theta.
\end{equation}
Since $\|V_x\|\le 2\Delta_\Lambda|t|$, its absolute value is at most
$2\Delta_\Lambda u\,\mathsf K_{\rm mix}F_N$ by \eqref{eq:fg-mixed}.
For $N\ge N_{0,\mathrm{fg}}$ apply $|\ee^z-1|\le2|z|$ for real
$|z|\le1/2$ to the log difference. Using $z_N\le1/2$, we obtain
\begin{equation}\label{eq:fg-pweight}
\begin{aligned}
 \mathsf p&=\frac{Z_1Z_U^{\Lambda-x}}{Z_W^\Lambda}
            =\frac{w_W}{1-z_N}\le2,\\
 |\mathsf p-w_{\Lambda,x}|&\le8\Delta_\Lambda u\,\mathsf K_{\rm mix}F_N+2z_N .
\end{aligned}
\end{equation}
For the last inequality use $(w_W-w_{\Lambda,x}+z_Nw_{\Lambda,x})/(1-z_N)$
for the difference.

\subsection*{Exact normalization and the cavity expansion}

The nonincident words are the entire series on the graph with edges
at $x$ removed. By Lemmas~\ref{lem:cmp-words} and
\ref{lem:onsite-construction}(vi)(c), their difference is the one-site
heat difference tensored with the cavity heat operator. In the graded
factorization with $x$ first this gives
\begin{equation}\label{eq:fg-heat-split}
 \ee^{-\beta H_U^\Lambda}-\ee^{-\beta H_W^\Lambda}
    = Z_1L_N^{(x)}\otimes\ee^{-\beta H_U^{\Lambda-x}}+R_{U,x}.
\end{equation}
The factors are even, so Lemma~\ref{lem:cmp-copies}(c) gives the
ordinary tensor product in this representation. Define
\[
 \mathsf L_x^U(A)=\frac{\Tr[A(L_N^{(x)}\otimes\ee^{-\beta H_U^{\Lambda-x}})]}
                       {Z_U^{\Lambda-x}} .
\]
Tracing \eqref{eq:fg-heat-split} gives the partition function change
$Z_1z_NZ_U^{\Lambda-x}+\Tr R_{U,x}$. Subtracting that change times
$\langle A\rangle_U^\Lambda$ from the trace with insertion $A$, and
dividing by $Z_W^\Lambda$, gives the exact normalized difference:
\begin{equation}\label{eq:fg-normalize}
\begin{aligned}
 \langle A\rangle_U^\Lambda-\langle A\rangle_W^\Lambda
   &=\mathsf p[\mathsf L_x^U(A)-z_N\langle A\rangle_U^\Lambda]\\
   &\quad+\frac{\Tr(AR_{U,x})-\langle A\rangle_U^\Lambda\Tr R_{U,x}}
                 {Z_W^\Lambda} .
\end{aligned}
\end{equation}
For an even contraction $A$ the last line is bounded in modulus by
$2\mathsf M_\vartheta N^{-\nu_\vartheta}F_N$ by \eqref{eq:fg-sums}.
If $x\notin S$, the even observable acts on the cavity alone and the
first line is $\mathsf p z_N(\langle A\rangle_U^{\Lambda-x}-\langle A\rangle_U^\Lambda)$,
of modulus at most $4z_N$ by \eqref{eq:fg-pweight}.

Use one fixed graded Fock representation with the modes of $S$ first.
Write $\varrho_T^{\Lambda,U}$ for the reduction to modes and oscillators
of $T$. Each reduction is even since the full density commutes with
total fermion parity. Set
\begin{equation}\label{eq:fg-cavity-operators}
\begin{aligned}
 \mathcal T&=\varrho_S^{\Lambda,\emptyset}-\varrho_S^{\Lambda,X},\\
 \mathcal O&=\sum_{x\in S}w_{\Lambda,x}\mathcal O_x,\qquad
 \mathcal O_x=L_N^{(x)}\otimes\tau_x,\qquad
 \tau_x=\varrho_{S\setminus\{x\}}^{\Lambda-x,\emptyset} .
\end{aligned}
\end{equation}
Each tensor product is formed with $x$ first within $S$, then
transported by the canonical Fock unitary and oscillator reordering to
the fixed representation on $S$ before addition or compression.
Evenness removes strings from products on the disjoint factors
(Lemma~\ref{lem:cmp-copies}(c)). For an even self-adjoint trace-class
operator on $S$, its sign is even, so the supremum over even local
contractions attains the trace norm. In particular
$D_N^\Lambda(S)=\|\mathcal T\|_1$ with no factor of $1/2$.

Telescope \eqref{eq:fg-normalize} over the $n$ steps of adding one site
to the cut, starting at $U=\emptyset$. The incident terms and the steps
outside $S$ already have the bounds just obtained. For each $x\in S$,
keep the step with this $x$ and replace $\mathsf p$ by $w_{\Lambda,x}$
and $\mathsf L_x^U(A)$ by $\mathsf L_x^\emptyset(A)=\Tr(A\mathcal O_x)$.
The first replacement costs at most $J_LF_N$ times the difference in
\eqref{eq:fg-pweight}. For the second, diagonalize $L_N$ at $x$ with
orthonormal definite-parity eigenvectors. The partial matrix elements
of $A$ in these vectors, taken with $x$ first within $S$, are even
contractions supported on $S\setminus\{x\}$. (For $s=1$, $S\setminus\{x\}=\emptyset$, so these partial matrix elements are scalar multiples of the identity on the cavity and the difference vanishes trivially.) Apply \eqref{eq:fg-mixed}
on the cavity to each one (for $s\ge2$), weighted by the corresponding eigenvalue.
Since $\|L_N\|_1\le J_LF_N$, this costs at most
$J_L\mathsf K_{\rm mix}F_N^2$. The subtracted scalar in the first line
of \eqref{eq:fg-normalize} costs at most $2z_N$ for each $x\in S$.
Thus the even trace duality applied to $\mathcal T-\mathcal O$ gives
\begin{equation}\label{eq:fg-expansion}
\begin{aligned}
 \|\mathcal T-\mathcal O\|_1&\le E_N^\vartheta,\\
 E_N^\vartheta&=2n\mathsf M_\vartheta N^{-\nu_\vartheta}F_N+(4n-2s)z_N\\
   &\quad+sJ_LF_N[(8\Delta_\Lambda u+1)\mathsf K_{\rm mix}F_N+2z_N].
\end{aligned}
\end{equation}
For $\vartheta=1/8$, use $z_N/F_N\le H_zN^{-1/16}$,
$z_N\le H_zN^{-1/16}$ (since $F_N\le1$), and
$F_N\le C_\varphi N^{-1/16}$. This gives
$E_N^{1/8}\le K_{1,\mathrm{fg}}N^{-1/16}F_N$.

\subsection*{Pinching and both orders of the asymptotics}

Use the high-at-one-site blocks of the proof of
Theorem~\ref{thm:cavity-asymptotic}. Let
$Q^{(y)}=\mathbf1_{\{\mathfrak n_y>B\}}$ on the support and define
\[
 P''_x=\prod_{y\in S\setminus\{x\}}(1-Q^{(y)}),\qquad
 P_x=Q^{(x)}P''_x .
\]
These projections are parity-diagonal oscillator projections; in each
site-first representation they act by the displayed local products.
The $P_x$ are mutually orthogonal. Pinching with these blocks and the
complement is contractive in trace norm, so
\begin{equation}\label{eq:fg-pinch}
\begin{aligned}
 D_N^\Lambda(S)&\le\sum_{x\in S}w_{\Lambda,x}\|L_N\|_1+E_N^\vartheta,\\
 D_N^\Lambda(S)&\ge\sum_{x\in S}\|P_x\mathcal O P_x\|_1-E_N^\vartheta .
\end{aligned}
\end{equation}
For $x'\ne x$, the block $P_x\mathcal O_{x'}P_x$ has trace norm at most
$\|(1-Q)L_N(1-Q)\|_1$, because it compresses $x'$ to the low sector
and $\tau_{x'}$ is a density. On the matching block the tensor factors
are $QL_NQ$ at $x$ and $P''_x\tau_x P''_x$ on the cavity support, so
\[
 \|P_x\mathcal O_xP_x\|_1=\|QL_NQ\|_1\Tr(P''_x\tau_x),\qquad
 1-\Tr(P''_x\tau_x)\le(s-1)\mathsf K_{\rm mix}F_B
\]
by the union bound and \eqref{eq:fg-tail}. Use the reverse triangle
inequality for the matching term minus the nonmatching terms in each
block. Since $w_{\Lambda,x}\le1$, the summed spectator loss is at most
$s(s-1)\|QL_NQ\|_1\mathsf K_{\rm mix}F_B$, and the summed
nonmatching loss is at most $s(s-1)\|(1-Q)L_N(1-Q)\|_1$.

Inserting \eqref{eq:fg-onesite} into these bounds with $\vartheta=1/8$
and using $F_B\le B_\varphi N^{-1/16}$ proves \eqref{eq:fg-rate}.
The errors on the upper and lower sides, in units of $N^{-1/16}F_N$,
are bounded respectively by $K_{1,\mathrm{fg}}+sM_{\rm up}$ and
\[
 K_{1,\mathrm{fg}}+sM_{\rm hi}
       +s(s-1)[J_L\mathsf K_{\rm mix}B_\varphi+M_{\rm lo}].
\]
Both are bounded by $K_{\mathrm{fg}}$ of \eqref{eq:fg-constants}.

For the sharper expansion, \eqref{eq:zr-Z-exp} gives
$z_N/F_N=O(N^{5/8}\ee^{-\delta_{\rm sh}\sqrt N})$. In particular this is
$o(N^{-1/4})$. If $\Delta_N$ is the normalized one-site difference
and $\sigma_N$ the retained one-site density, then
$L_N=\Delta_N+z_N\sigma_N$ by Lemma~\ref{lem:cavity-onesite}.
The sharp norm \eqref{eq:zr-sharp} and localization
\eqref{eq:zr-sharp-loc} imply that both $\|L_N\|_1/F_N$ and
$\|QL_NQ\|_1/F_N$ equal
$C_1(1+\mathsf A_1N^{-1/4})+o(N^{-1/4})$. Indeed the high compression
changes the norm of $\Delta_N$ by at most the localization error,
and the normalization correction costs at most $z_N$ for either norm.
Pinching on one site then gives $\|(1-Q)L_N(1-Q)\|_1=o(N^{-1/4}F_N)$.

Now choose $\vartheta=7/16$. In \eqref{eq:fg-expansion} the first term
is $O(N^{-3/8}F_N)$; all other terms divided by $F_N$ decay faster
than any inverse power for fixed parameters by the sharp trace deficit
and the form of $F_N$. Also $F_B=o(N^{-1/4})$ since $B\ge N/16$ and
$F_B\le\ee^{-bB/2}$ for $B\ge(2h/b)^2$. Thus in \eqref{eq:fg-pinch}
the expansion, spectator and nonmatching errors are all
$o(N^{-1/4}F_N)$. The matching blocks and the upper bound have the
same sharp one-site coefficient, giving \eqref{eq:fg-sharp}. No
quantitative estimate of its little-o follows from the qualitative
sharp localization and norm inputs. \hfill$\square$

\section{An all-hopping lower bound and a diagonal-tail upper bound}\label{app:all-hopping-proof}

\begin{lemma}[Incident-hop comparison]\label{lem:incident-comparison}
Under the finite-volume assumptions of Theorem~\ref{thm:all-hopping},
fix a site $z$, cut only its incident edges, and write
$H_T=H_{\rm dec}+V$, where $H_{\rm dec}=h_z+H_{\rm env}$ and
$h_z=\omega n_z+gq_z(b_z+b_z^*)$. Put
$Z=\Tr\ee^{-\beta H_T}$, $Z_{\rm env}=\Tr\ee^{-\beta H_{\rm env}}$,
$B=B_{\rm h}$, $I=I_{\rm h}$, $\eta=\eta_{\rm h}$ and
$C_*=S_{\rm h}$. Then
\begin{equation}\label{eq:all-hop-partition}
 \ee^{-\beta B}Z_1Z_{\rm env}\le Z\le
 \ee^{\beta B}Z_1Z_{\rm env}.
\end{equation}
For a piecewise constant path $q(s)\in\{-1,0,1\}$, put
$f(s)=-gq(s)$, and let $K(f)$ be the time-ordered product of heat
kernels of $\omega n-f(s)(\mathfrak a+\mathfrak a^*)$ on
$[0,\beta]$, with later times on the left. On number-state inputs,
\begin{gather}\label{eq:incident-normal-form}
 K(f)=\ee^{C_f}\ee^{u\mathfrak a^*}r^n\ee^{v\mathfrak a},\qquad
 u=\int_0^\beta f(s)\ee^{-\omega(\beta-s)}\,ds,\qquad
 v=\int_0^\beta f(s)\ee^{-\omega s}\,ds,\nonumber\\
 C_f=\int_0^\beta\int_0^s f(s)f(w)\ee^{-\omega(s-w)}\,dw\,ds.
\end{gather}
Let $K_*=\exp[-\beta(\omega n-|g|(\mathfrak a+\mathfrak a^*))]$.
For integers $0\le\ell\le M$, put $D=M-\ell$. Then
\begin{equation}\label{eq:all-hop-deficit}
 |K(f)_{\ell M}|\le (K_*)_{\ell M},\qquad
 |K(f)_{\ell M}|\le\ee^{-\eta D\delta}(K_*)_{\ell M}
 \quad\text{if }q=0\text{ on an interval of length }\delta.
\end{equation}
If $M>D\ge1$, $\ell=M-D$, $P_q$ projects onto the unique onsite
electron occupation with $q=-\operatorname{sign}(g)$, and
$A_D=P_q\otimes|M\rangle\langle\ell|$, then
\begin{equation}\label{eq:all-hop-remainder}
 \bigl|\Tr(A_D\ee^{-\beta H_T})-Z_{\rm env}(K_*)_{\ell M}\bigr|
 \le Z_{\rm env}(K_*)_{\ell M}
 \frac{I(\ee^{\beta I}-1)}{\eta D}.
\end{equation}
The comparison is at fixed finite volume and requires no sign condition
on hopping paths.
\end{lemma}

\begin{proof}
Order the two fermion modes at $z$ first in a tensor representation.
Environment odd letters may acquire a local parity factor, while
environment even terms do not; hence $H_{\rm dec}$ is an ordinary tensor
sum. Each incident edge has norm at most $2|t|$: for each spin, the
exchange of the two modes has norm one. Thus $\norm V\le B$. Moreover
$V$ is a sum of at most $4\Delta$ directed spin terms, each $-t$ times
a product of local and environment letters of norm at most one. Every
local letter either annihilates an electron occupation vector or maps
it to one other such vector up to a sign, changing its electron number
by one. Possible local parity factors only change signs.

The two charged onsite sectors have oscillator energy shifted by
$-g^2/\omega$, and the two neutral sectors are unshifted; hence
$\Tr\ee^{-\beta h_z}=Z_1$. A finite sum of displaced onsite
oscillators is bounded below, has compact resolvent and has trace-class
heat at every positive time. Finite-volume hopping is bounded, so these
properties persist under hopping, and min-max changes each ordered
eigenvalue by at most the hopping norm. Applying it to
$H_{\rm dec}-B\le H_T\le H_{\rm dec}+B$ proves
\eqref{eq:all-hop-partition}. This is a trace comparison, not an
operator ordering of heat kernels.

For the normal form, replace the endpoint $\beta$ by $\tau$. The
parameters obey $u'=f-\omega u$, $v'=f\ee^{-\omega\tau}$ and
$C_f'=fu$, with zero initial values. Differentiating the normal form
gives the left generator $-\omega n+f(\mathfrak a+\mathfrak a^*)$;
the scalar terms cancel. This differentiation is strong on finite
number-state inputs: the annihilation series terminates, and the
creation series and its derivatives, including multiplication by $n$,
converge in norm uniformly for bounded parameters. The vectors are
continuous at segment endpoints. Uniqueness on each segment follows by
pairing with the time-reversed bounded heat semigroup on domain test
vectors, so the formula is the ordered product.

Constant $f=|g|$ gives $u=v=c_0$ and $C_f=C_*$. For any charge path,
$C_f\le C_*$ and $|u|,|v|\le c_0$. If $q=0$ on an interval of length
$\delta$, both weighted integrals lose at least $|g|r\delta$, so
$|u|,|v|\le c_0(1-\eta\delta)$. The factor $1-\eta\delta$ is nonnegative because
$\eta\beta=b/(\ee^b-1)<1$. For $0\le\ell\le M$, the normal form gives
\[
 K(f)_{\ell M}=\ee^{C_f}\sqrt{\ell!M!}
 \sum_{k=0}^{\ell}\frac{r^k u^{\ell-k}v^{M-k}}
 {(\ell-k)!(M-k)!k!}.
\]
All terms for $K_*$ are nonnegative, and each has total degree at least
$D=M-\ell$. The two estimates in \eqref{eq:all-hop-deficit} follow,
using $(1-\eta\delta)^D\le\ee^{-\eta D\delta}$.

The ordered Dyson expansion of $\Tr(A_D\ee^{-\beta H_T})$ about
$H_{\rm dec}$ converges in trace norm. Trace-ideal H\"older with
exponents $\beta/u$ for heat factors of lengths $u$ bounds the product
of their norms by $Z_1Z_{\rm env}$; the $m$th integrated term is at
most $Z_1Z_{\rm env}(\beta\norm V)^m/m!$. Iterated
bounded-perturbation Duhamel also identifies the series with the heat
semigroup. The same H\"older estimate applied to $H_{\rm env}$ shows
that every environment trace with norm-one letters interspersed has
absolute value at most $Z_{\rm env}$.

The zero-hop term is $Z_{\rm env}(K_*)_{\ell M}>0$. One hop cannot
return the initial charged electron occupation to itself. In any
surviving word of $m\ge2$ incident hops, the first hop takes that
occupation to a neutral one and the local charge stays zero from its
time $s_1$ until the second hop at $s_2$. A fixed word has no local
occupation branching. Thus \eqref{eq:all-hop-deficit} bounds its boson
factor by $\ee^{-\eta D(s_2-s_1)}(K_*)_{\ell M}$. Summing absolute
values over letters costs at most $I^m$, without any sign assumption.
For $\kappa=\eta D$, fixing $\delta=s_2-s_1$ and shifting the last
$m-1$ times gives
\[
 \int_{0<s_1<\cdots<s_m<\beta}\ee^{-\kappa(s_2-s_1)}\,ds
 =\int_0^\beta\ee^{-\kappa\delta}
 \frac{(\beta-\delta)^{m-1}}{(m-1)!}\,d\delta
 \le\frac{\beta^{m-1}}{(m-1)!\kappa}.
\]
Summing over $m\ge2$ proves \eqref{eq:all-hop-remainder}. This is an
absolute remainder relative to the actual zero-hop term; no
partition-function limit is used.
\end{proof}

\begin{proof}[Proof of Theorem~\ref{thm:all-hopping}]
For brevity write $B=B_{\rm h}$, $I=I_{\rm h}$,
$\eta=\eta_{\rm h}$, $R_0=R_{\rm h}$, $M_0=M_{\rm h}$,
$C_*=S_{\rm h}$, $L_0=L_{\rm h,0}$ and $L=L_{\rm h}$. Fix $z\in S$
and use the notation of Lemma~\ref{lem:incident-comparison}.

First suppose $N\ge M_0-1$. Set $M=N+1$, $R=\sqrt M$,
$w=\lfloor\sqrt R\rfloor$, $j_0=\lfloor x_0R\rfloor$ and
$D_0=\lfloor y_0R\rfloor$. Take the integer ranges
$D_0\le D\le D_0+w$ and $j_0\le j\le j_0+w$. Since $R\ge R_0$,
$D\ge y_0R/2\ge1$, $j-D\ge c_0R-1-w\ge1$ because
$c_0R\ge8\sqrt R$, and $j\le(x_0+1)R\le M/2$. Thus the distinct
rows $\ell=M-D$ are retained at cutoff $N$. The relative remainder in
\eqref{eq:all-hop-remainder} is at most
$2I(\ee^{\beta I}-1)/(\eta y_0R)\le1/2$. By Hermiticity and
\eqref{eq:all-hop-partition}, for every selected row,
\begin{equation}\label{eq:all-hop-matrix-lower}
 \langle A_D+A_D^*\rangle_{T,\infty}\ge
 \tfrac12\ee^{-\beta B}\frac{2(K_*)_{M-D,M}}{Z_1}.
\end{equation}
The estimate is relative to each complete positive row entry, so no
relative errors accumulate when rows or terms are summed.

For each pair $(D,j)$ retain the positive term through $k=M-j$ in
$2(K_*)_{M-D,M}/Z_1$. It equals
\[
 \frac{2\ee^{C_*}}{Z_1}r^M r^{-j}c_0^{2j-D}
 \frac{\sqrt{(M-D)!M!}}{(j-D)!j!(M-j)!}.
\]
The two factorial products give
\[
 \frac{\sqrt{(M-D)!M!}}{(M-j)!}\ge
 M^{j-D/2}\ee^{-2j^2/M},
\]
because each factor is at least $M(1-j/M)$ and
$\log(1-u)\ge-2u$ for $0\le u\le1/2$. For each positive integer $m$,
concavity of $\log$ puts the trapezoid on each interval $[k,k+1]$
below its integral. Summing from $k=1$ to $m-1$ yields
\[
 \log(m!)-\tfrac12\log m\le\int_1^m\log x\,dx
 =m\log m-m+1,
\]
and hence $m!\le\ee\sqrt m(m/\ee)^m$; this includes $m=1$.
Put $V=j/R$, $W=(j-D)/R$ and
\[
 \Phi(V,W)=bV+(V+W)\log c_0-V\log V-W\log W+V+W.
\]
On the chosen window,
\[
 |V-x_0|\le2/\sqrt R,\quad |W-c_0|\le4/\sqrt R,\quad
 V\ge x_0/2,\quad W\ge c_0/2,
\]
while $j\le(x_0+1)R$ and $j-D\le(c_0+2)R$. The gradient of
$\Phi$ vanishes at $(x_0,c_0)$, its value there is $h$, and its
Hessian is $-\operatorname{diag}(1/V,1/W)$. Taylor's theorem gives
$R\Phi(V,W)\ge hR-4/x_0-16/c_0$. Substituting the factorial estimates
shows that each pair contributes at least
$L_0r^N R^{-1}\ee^{hR}$ to the bracket in
\eqref{eq:all-hop-matrix-lower}. Here the factor $\ee^{-2}$ in $L_0$
comes from the two small factorial bounds, and their square roots give
the denominator $R\sqrt{(x_0+1)(c_0+2)}$.

Define
\[
 |\psi\rangle=\frac1{\sqrt{w+1}}\sum_{D=D_0}^{D_0+w}|M-D\rangle,
 \qquad O=P_q\otimes(|M\rangle\langle\psi|
 +|\psi\rangle\langle M|).
\]
The rows are distinct and orthogonal to $|M\rangle$, so this even
onsite observable has norm one and its cutoff compression is zero.
For each $D$ the $w+1$ selected $j$ terms add positively. Summing
\eqref{eq:all-hop-matrix-lower} with positive weight
$(w+1)^{-1/2}$ over the $w+1$ rows yields
\[
 D_N(S)\ge Lr^N R^{-1}(w+1)^{3/2}\ee^{hR}
 \ge L(N+1)^{-1/8}\ee^{-bN+h\sqrt{N+1}},
\]
since $w+1\ge\sqrt R$.

For arbitrary $N\ge0$ use the same construction at
$J=\max(N,M_0-1)$. Its high state $|J+1\rangle$ is outside the cutoff
at $N$, so the witness still compresses to zero. Since
$J+1\le M_0(N+1)$, $r^J\ge r^{N+M_0-1}$ and
$\sqrt{J+1}\ge\sqrt N$, the all-$N$ bound follows. For fixed $N$ the
witness is a bounded local observable independent of the enclosing
volume, so both inequalities pass to paired local limits.
\end{proof}

\begin{proof}[Proof of Proposition~\ref{prop:diagonal-tail}]
Fix a site $z$, and use the notation of
Lemma~\ref{lem:incident-comparison}, including $C_*=S_{\rm h}$,
$B=B_{\rm h}$ and $I=I_{\rm h}$. For fixed $n$, insert each of the four
local electron occupation projections separately. In every incident-hop
word, the first inequality of \eqref{eq:all-hop-deficit} with equal row
and column bounds the oscillator factor by $(K_*)_{nn}$, independently
of the initial charge. The environment trace bound and the unrestricted
time simplex then give
\[
 \Tr\bigl[\mathbf1_{\{n_z=n\}}\ee^{-\beta H_T}\bigr]
 \le4\ee^{\beta I}Z_{\rm env}(K_*)_{nn}.
\]
From the normal form,
\[
 (K_*)_{nn}=\ee^{C_*}r^n\sum_{j=0}^n\binom nj\frac{a^j}{j!}
 \le\ee^{C_*}r^n\ee^{2\sqrt{an}}.
\]
Indeed $\binom nj\le n^j/j!$ and
$\sum_{j\ge0}z^{2j}/(j!)^2\le(\sum_{j\ge0}z^j/j!)^2=\ee^{2z}$.
For $M=N+1\ge4a/b^2$, concavity gives
$\sqrt n\le\sqrt M+(n-M)/(2\sqrt M)$ for $n\ge M$, and the
successive geometric majorant has ratio at most $\ee^{-b/2}$.
Summing over $n\ge M$ and dividing by the lower bound in
\eqref{eq:all-hop-partition} proves the displayed diagonal estimate.
Finally,
\[
 h-2\sqrt a=\frac{c_0(1-\sqrt r)^2}{r}>0.
\]
The exponential gap in $\sqrt N$ defeats every fixed polynomial
factor. The tail projection is bounded and local for each fixed $N$,
so the estimate also passes to local limits.
\end{proof}

\section{Rooted bounds for a finite hard-core gas}\label{sec:kp-appendix}
For background on polymer cluster expansions, see \cite{kp,ueltschi}.
We prove the ordered-tuple estimates used here, including the case of a
fixed mark not included among the gas types.

Let $\mathcal P$ be a finite set of polymer types with a symmetric,
reflexive incompatibility relation $\not\sim$. For $\mathcal Q\subseteq
\mathcal P$, set
\[
 Z_{\mathcal Q}(z)=
 \sum_{\substack{I\subseteq\mathcal Q\\ I\text{ pairwise compatible}}}
 \prod_{\gamma\in I}z_\gamma ,
\]
where compatibility is required between distinct members of $I$ and
$z_\gamma$ may be complex. Assume there are finite $a_\gamma\ge0$ such that
\begin{equation}\label{eq:kp-criterion}
 \sum_{\eta\in\mathcal P:\,\eta\not\sim\gamma}
       |z_\eta|\exp(a_\eta)\le a_\gamma
       \qquad(\gamma\in\mathcal P).
\end{equation}

For an ordered tuple $(\gamma_1,\ldots,\gamma_n)$, form the simple graph
$G$ on the occurrence labels $1,\ldots,n$, with edge $ij$ if
$\gamma_i\not\sim\gamma_j$. Write
\[
 \Phi(\gamma_1,\ldots,\gamma_n)
   =\sum_{\substack{H\subseteq G\\ H\text{ connected and spanning}}}
                (-1)^{|E(H)|} .
\]
The one-vertex graph contributes $1$, and a disconnected $G$ contributes
$0$. The occurrences in a tuple are labeled separately even when their
types agree; any two occurrences of the same type are adjacent. The gas
configurations themselves never repeat a type. The logarithm, however,
does: with just one type of activity $z$, the gas is $1+z$ and the
Taylor series of its logarithm has nonzero coefficients at every
positive degree, all from repeated occurrences of that type.

Under \eqref{eq:kp-criterion}, $Z_{\mathcal P}(z)\ne0$, and its logarithm
normalized to zero at zero activities is given by the absolutely
convergent expansion
\begin{equation}\label{eq:kp-log-expansion}
 \log Z_{\mathcal P}(z)=
 \sum_{n\ge1}\frac{1}{n!}
 \sum_{\gamma_1,\ldots,\gamma_n\in\mathcal P}
       \Phi(\gamma_1,\ldots,\gamma_n)\prod_{i=1}^n z_{\gamma_i} .
\end{equation}
For a fixed root $r$, let
$S(r)=\sum_{\eta\in\mathcal P:\,\eta\not\sim r}|z_\eta|\exp(a_\eta)$.
The root may be a gas type, or it may be external, with any specified
set of incompatible ordinary types and no condition imposed on $S(r)$.
For a root weight $b$, the precise bound is
\begin{equation}\label{eq:kp-root-bound}
 \sum_{m\ge0}\frac{1}{m!}
 \sum_{\eta_1,\ldots,\eta_m\in\mathcal P}
     |\Phi(r,\eta_1,\ldots,\eta_m)|\,|b|\prod_{j=1}^m|z_{\eta_j}|
 \le |b|\exp(S(r)).
\end{equation}
In particular, for $r=\gamma\in\mathcal P$ and $b=z_\gamma$, this is at
most $|z_\gamma|\exp(a_\gamma)$. The root is one fixed occurrence, not a
restriction on the types of the $m$ remaining occurrences.

\paragraph{Tree bound.}
For any simple graph $G$ on a finite nonempty set of labels, the modulus
of the connected spanning sum defining $\Phi$ is at most the number of
spanning trees of $G$. For disconnected $G$ both sides vanish. Otherwise,
fix a root label and a total order on the labels. In each connected
spanning subgraph $H$, record the graph distances to the root. Each
nonroot vertex chooses as parent its least-labeled neighbor in $H$ one
level nearer the root. The selected edges form a spanning tree: each
vertex reaches the root along its parent chain, and there is exactly
one edge for each nonroot vertex. This tree preserves the distances
recorded in $H$.

For a rooted spanning tree $T$ of $G$, let $R(T)$ consist of the edges of
$G$ joining vertices at the same depth in $T$, together with the edges
between successive depths for which the shallower vertex has label at
least the label of the deeper vertex's parent in $T$. In particular,
$R(T)$ contains $T$. The extraction returns $T$ exactly for the graphs
with $T\subseteq H\subseteq R(T)$. Indeed, if extraction returns $T$,
the distance and least-parent rules force all edges of $H$ to satisfy
the defining conditions of $R(T)$. Conversely, if $H$ is in that
interval, all edges change depth by at most one, so no path from the
root can beat the tree distance. The tree parent is present and is the
least-labeled neighbor in the preceding level. In each interval the
sum of signs is
\[
 (-1)^{|E(T)|}\sum_{D\subseteq E(R(T))\setminus E(T)}(-1)^{|D|},
\]
which has modulus at most one by the binomial formula. The intervals
partition the connected spanning subgraphs, proving the tree bound.

\paragraph{Summing the rooted trees.}
Put $p_\eta=|z_\eta|$. For a fixed root type $r$, let $T_h(r)$ sum the
weights of rooted trees of height at most $h$, on a fixed root label
and $m$ labeled other vertices, over $m\ge0$ and all assignments of
ordinary types to those other vertices. Each tree has weight
$\prod_{j=1}^m p_{\eta_j}/m!$ if all its edges join incompatible types,
and weight zero otherwise. The height is the maximal distance from the
root along the tree. The root carries no weight in $T_h$, and
$T_0(r)=1$. Splitting off the root gives the exact recursion
\begin{equation}\label{eq:kp-tree-recursion}
 T_{h+1}(r)=\exp\!\left(
             \sum_{\eta\in\mathcal P:\,\eta\not\sim r}
                          p_\eta T_h(\eta)\right).
\end{equation}
To see the factorials, temporarily order the $k$ child subtrees and
write their sizes, including their child roots, as $m_1,\ldots,m_k$ with
$\sum_i m_i=m$. The allocation of labels to these subtrees has
$m!/\prod_i m_i!$ choices, and the choice of each child root contributes
$m_i$. After division by $m!$ and by $k!$ to undo the ordering, the
factor is $1/(k!\prod_i (m_i-1)!)$. This gives the subtree weights on
the right and the exponential series in $k$. The labeled vertex sets
of different subtrees are distinct even if their type assignments
agree, so repeated types require no change in this count. All summands
are nonnegative, which permits the regrouping.

For every ordinary type $\eta$, induction gives
$T_h(\eta)\le\exp(a_\eta)$: the initial value is $1$, and
\eqref{eq:kp-tree-recursion} and \eqref{eq:kp-criterion} give the step.
It follows that $T_h(r)\le\exp(S(r))$ also for any external root (and for
an ordinary root with this sharper exponent). As $h$ increases the
sums are nondecreasing, and every finite tree occurs once the height
cutoff reaches its height. Their limit is therefore the full rooted
tree sum and still has this bound. Applying the tree bound to each
occurrence graph and multiplying by $|b|$ gives
\eqref{eq:kp-root-bound}.

\paragraph{Identification of the logarithm.}
Write $f(\gamma,\eta)=-\mathbf 1_{\{\gamma\not\sim\eta\}}$. As a
formal series in the activities, the gas is
\[
 Z_{\mathcal P}(z)=\sum_{n\ge0}\frac{1}{n!}
 \sum_{\gamma_1,\ldots,\gamma_n\in\mathcal P}
 \prod_{i=1}^n z_{\gamma_i}\prod_{i<j}(1+f(\gamma_i,\gamma_j)).
\]
The last product is one for a compatible tuple and zero otherwise;
reflexivity forbids repeats in such a tuple. Expanding the last product
sums all graphs on the occurrence labels with an edge factor $f$.
For a partition of the labels into the connected components, the
graph sum factors into the product of the connected sums $\Phi$ on
its blocks. This gives the formal exponential of the right side of
\eqref{eq:kp-log-expansion}: in its $k$-fold product the factors for
component sizes $n_1,\ldots,n_k\ge1$ are $1/n_i!$; in the graph sum
there are $n!/\prod_i n_i!$ allocations of $n=\sum_i n_i$ labels to
ordered blocks, divided by $n!$ for the tuple and by $k!$ for the block
ordering. This proves the formal identity degree by degree, before
any convergence assumption.

To pass to the activities in \eqref{eq:kp-criterion}, scale them by a
complex variable $\lambda$. The absolute sum on the right of
\eqref{eq:kp-log-expansion} for $|\lambda|\le1$ is bounded by
$\sum_{\gamma\in\mathcal P}|z_\gamma|\exp(S(\gamma))$: fix the first
entry and use $1/n!\le1/(n-1)!$ and \eqref{eq:kp-root-bound}.
This is a summable termwise majorant from the activities at $\lambda=1$,
so the series is holomorphic in the open unit disk and continuous on
its closure. The formal identity identifies the Taylor series at zero
of its exponential with the polynomial $Z_{\mathcal P}(\lambda z)$.
Equality holds throughout the disk by analyticity and on its boundary
by continuity. Thus the partition function is nonzero there, and the
series is the logarithm along the scaling from zero. Finiteness of
$\mathcal P$ alone does not truncate the connected series; its
convergence, even at equality in \eqref{eq:kp-criterion}, follows from
the rooted bound. Every restriction to $\mathcal Q\subseteq\mathcal P$
inherits the criterion and the same conclusions. The absolute bounds
also give locally uniform convergence when holomorphic activities
are dominated there by a common family of nonnegative magnitudes
satisfying \eqref{eq:kp-criterion}.

\paragraph{Normalized marks and rooting the log.}
For one external root $r$ of weight $b$, let
$\mathcal P_r=\{\eta\in\mathcal P:\eta\sim r\}$ be the types not
incompatible with it. The signed version of the left side of
\eqref{eq:kp-root-bound} is exactly
\begin{equation}\label{eq:kp-mark-ratio}
 \sum_{m\ge0}\frac{b}{m!}\sum_{\eta_1,\ldots,\eta_m\in\mathcal P}
   \Phi(r,\eta_1,\ldots,\eta_m)\prod_{j=1}^m z_{\eta_j}
 = b\,\frac{Z_{\mathcal P_r}(z)}{Z_{\mathcal P}(z)} .
\end{equation}
Indeed, adjoin $r$ as a self-incompatible type of activity $s b$ and
use activities $\lambda z$ for the ordinary types. Its partition
function is $Z_{\mathcal P}(\lambda z)+s b Z_{\mathcal P_r}(\lambda z)$.
In the formal logarithm the coefficient of $s$ is the indicated ratio
with $\lambda z$ in place of $z$. In the formal connected expansion this
coefficient selects exactly one occurrence of $r$. Its $m+1$ possible
positions give $(m+1)/(m+1)!=1/m!$, as in the left side. No convergence
for the augmented gas is needed for this formal coefficient identity.
The rooted bound gives absolute uniform convergence of that series
for $|\lambda|\le1$, while the ratio is holomorphic inside and continuous
on the closed disk by nonvanishing of its denominator. The formal
identity thus gives equality up to and including $\lambda=1$. In
particular the partition ratio has modulus at most $\exp(S(r))$,
by taking $b=1$; no smallness condition is required on the external root.

If instead a set $\mathcal M\subseteq\mathcal P$ of gas types is marked,
with those types included in the criterion, the absolute log sum
restricted to tuples with a mark satisfies
\begin{equation}\label{eq:kp-marked-log}
 \sum_{n\ge1}\frac{1}{n!}
 \sum_{\substack{\gamma_1,\ldots,\gamma_n\in\mathcal P\\
                  \exists i:\,\gamma_i\in\mathcal M}}
 |\Phi(\gamma_1,\ldots,\gamma_n)|\prod_{i=1}^n |z_{\gamma_i}|
 \le \sum_{\gamma\in\mathcal M}|z_\gamma|\exp(S(\gamma)).
\end{equation}
The indicator of at least one mark is at most the number of marked
occurrences. By permutation symmetry, counting every such occurrence
and fixing it in the first position multiplies the first-position sum
by $n$, leaving $1/(n-1)!$. Now apply \eqref{eq:kp-root-bound}; all gas
types, including the rooted type, remain available in the other positions.

\section{Pinsker's inequality for a finite-rank cutoff}\label{sec:entropy-appendix}

Let $H$ be self-adjoint and bounded below, $\beta>0$, and let
$\rho=e^{-\beta H}/\operatorname{Tr}e^{-\beta H}$ be a faithful trace-class
Gibbs density. Let $\sigma$ be any finite-rank density of finite $H$ energy,
where the energy expectation is understood in the quadratic-form sense.
With natural logarithms and $0\log 0=0$, the relative entropy is
\[
 D(\sigma\|\rho)=\operatorname{Tr}(\sigma\log\sigma)
                  +\operatorname{Tr}(\sigma(-\log\rho)).
\]
The first term is the sum over positive eigenvalues of $\sigma$ and is
finite. The second is the nonnegative form expectation; it is finite
because $-\log\rho=\beta H+\log\operatorname{Tr}e^{-\beta H}$.
We prove
\begin{equation}\label{eq:cutoff-pinsker}
 \|\sigma-\rho\|_1^2\leq 2D(\sigma\|\rho).
\end{equation}
For quantum relative entropy see \cite{hiai}; for a finite-dimensional
Pinsker bound see \cite{audenaert}.

\paragraph{A finite-dimensional variational bound.}
For a density $\nu$ and a faithful density $\tau$, diagonalize $\nu$ on
its support as $\sum_i a_i |u_i\rangle\langle u_i|$ and set
$b_i=\langle u_i,\tau u_i\rangle>0$. Scalar concavity of $\log$ applied
to the spectral weights of $\tau$ in $u_i$ gives
$\langle u_i,\log\tau\,u_i\rangle\leq\log b_i$. The scalar bound
$-\log x\geq 1-x$ then gives
\[
 D(\nu\|\tau)\geq\sum_i a_i\log(a_i/b_i)
 \geq\sum_i(a_i-b_i)\geq0,
\]
since $\sum_i a_i=1$ and $\sum_i b_i\leq1$. For a faithful density $\mu$
and a self-adjoint matrix $B$, choose $\tau=e^{\log\mu+\lambda B}/F(\lambda)$,
where $F(\lambda)=\operatorname{Tr}e^{\log\mu+\lambda B}$. Using
$\log\tau=\log\mu+\lambda B-(\log F(\lambda))I$ proves
\[
 D(\nu\|\mu)\geq \lambda\operatorname{Tr}(\nu B)-\log F(\lambda).
\]

\paragraph{The trace-exponential bound.}
We need only the following special case of the trace bound for a projection,
in a form also valid for its compressions. For a self-adjoint matrix $L$,
$0\leq B\leq I$ and $\lambda\geq0$,
\begin{equation}\label{eq:binary-trace-exp}
 \operatorname{Tr}e^{L+\lambda B}
 \leq \operatorname{Tr}e^L+(e^\lambda-1)\operatorname{Tr}(Be^L).
\end{equation}
For a projection $B$, the right side is $\operatorname{Tr}(e^L e^{\lambda B})$,
so this is the projection case of Golden-Thompson for $\lambda\geq0$.
To prove it, put $X=L+\lambda B$ and $G(\lambda)=\operatorname{Tr}e^X$.
Differentiating the norm-convergent exponential series gives
\[
 \frac{d}{d\lambda}e^X=\int_0^1 e^{(1-u)X}B e^{uX}\,du.
\]
Indeed the differentiated series has coefficient $1/(a+b+1)!$ on
$X^a B X^b$, as does the integral by integrating
$(1-u)^a u^b/(a!b!)$ by parts. Both expansions converge absolutely and
locally uniformly in $\lambda$; in particular the differentiated power
series is bounded in norm by $\|B\|\sum_{n\geq1}n\|X\|^{n-1}/n!$.
Cyclicity gives $G'=\operatorname{Tr}(Be^X)$. In an eigenbasis of $X$
with eigenvalues $x_i$, the derivative of this trace is
\[
 G''=\int_0^1\sum_{i,j}|B_{ij}|^2 e^{u x_i+(1-u)x_j}\,du
 \leq\operatorname{Tr}(B^2e^X)\leq G'.
\]
The first inequality uses convexity of the scalar exponential: summing
with $e^{u x_i+(1-u)x_j}$ replaced by $e^{x_i}$ or by $e^{x_j}$ gives
$\operatorname{Tr}(B^2e^X)$ in either case. The second uses $B^2\leq B$
by diagonalization and positivity of the diagonal entries of $B-B^2$
in the eigenbasis of $X$. Thus $e^{-\lambda}G'(\lambda)$ is nonincreasing.
Integrating $G'(\lambda)\leq e^\lambda G'(0)$ for $\lambda\geq0$ gives
\eqref{eq:binary-trace-exp}. Applying it with $L=\log\mu$ in the
variational bound gives
\begin{equation}\label{eq:binary-variational}
 D(\nu\|\mu)\geq \lambda\operatorname{Tr}(\nu B)
 -\log\bigl(1+(e^\lambda-1)\operatorname{Tr}(\mu B)\bigr),
 \qquad \lambda\geq0.
\end{equation}

\paragraph{Passage to the Gibbs density.}
The faithful compact density $\rho$ has an orthonormal eigenbasis $e_j$
with eigenvalues $r_j>0$. Let $Q_m$ project onto the first $m$ vectors
(or the entire space once exhausted). Put $a_m=\operatorname{Tr}(Q_m\sigma)$,
$b_m=\operatorname{Tr}(Q_m\rho)$ and, on $Q_m\mathcal H$, set
\[
 \sigma_m=Q_m\sigma Q_m/a_m,\qquad \rho_m=Q_m\rho Q_m/b_m .
\]
The masses increase to one by summing the diagonal entries, so $a_m>0$
for all sufficiently large $m$, and $\rho_m$ is faithful there.
When extended by zero, $\rho_m$ tends to $\rho$ in trace norm since
$\|\rho_m-\rho\|_1\leq 2(1-b_m)$. Write
$\sigma=\sum_{i=1}^r s_i|v_i\rangle\langle v_i|$ on its support.
The rank-one trace norm is $\||v\rangle\langle w|\|_1=\|v\|\|w\|$,
from its single possible nonzero singular value. It gives
\[
 \|Q_m\sigma Q_m-\sigma\|_1
 \leq 2\sum_{i=1}^r s_i\|(I-Q_m)v_i\|\longrightarrow0.
\]
Normalization adds at most $1-a_m$, so $\sigma_m\to\sigma$ in trace norm.

For the entropy term, both densities $\sigma_m,\sigma$ have rank at
most $r$. On the finite span of their two ranges, their $k$th largest
eigenvalues differ by at most $\|\sigma_m-\sigma\|$ for each $k\leq r$.
Indeed the span of the top $k$ eigenvectors for one matrix intersects
the span from the $k$th eigenvector to the last for the other. Comparing
Rayleigh quotients on a unit vector in the intersection gives one
direction of the bound, and exchanging the matrices gives the other.
The operator norm is bounded by the trace norm, so continuity of
$x\log x$ on $[0,1]$, including at zero, proves convergence of
$\operatorname{Tr}(\sigma_m\log\sigma_m)$.
For the energy term, diagonalization gives
\[
 \operatorname{Tr}(\sigma_m(-\log\rho_m))
 = a_m^{-1}\sum_{j\leq m}(-\log r_j)\langle e_j,\sigma e_j\rangle+\log b_m
 \longrightarrow \operatorname{Tr}(\sigma(-\log\rho)).
\]
Here the partial sums increase to the finite form expectation since
$0<r_j\leq1$. Thus $D(\sigma_m\|\rho_m)\to D(\sigma\|\rho)$.

\paragraph{Reduction to two probabilities.}
If $\sigma=\rho$, \eqref{eq:cutoff-pinsker} is immediate. Otherwise let
$P$ be the positive spectral projection of $\sigma-\rho$, and put
$p=\operatorname{Tr}(\sigma P)$, $q=\operatorname{Tr}(\rho P)$. The
difference has trace zero and has both positive and negative spectrum,
so $P$ and $I-P$ are nonzero, $0<q<1$ by faithfulness, and
$p-q=\frac12\|\sigma-\rho\|_1>0$. On $Q_m\mathcal H$ the compression
$B=Q_m P Q_m$ satisfies $0\leq B\leq I$. Its expectations in $\sigma_m$
and $\rho_m$ equal those of $P$ against the zero extensions and converge
to $p,q$ by trace-norm convergence. Indeed for a self-adjoint trace-class
$T$, diagonalizing $T$ gives $|\operatorname{Tr}(TP)|\leq\|T\|_1$.
Taking $m\to\infty$ in \eqref{eq:binary-variational} for each fixed
$\lambda\geq0$ gives
\[
 D(\sigma\|\rho)\geq \lambda p-\log(1-q+q e^\lambda).
\]
For $q<p<1$ choose $\lambda=\log[p(1-q)/(q(1-p))]$ to obtain the lower
bound $d(p\|q)=p\log(p/q)+(1-p)\log((1-p)/(1-q))$. When $p=1$, taking
$\lambda\to\infty$ gives $-\log q=d(1\|q)$. For fixed $q$, the function
$d(u\|q)$ and its first derivative vanish at $u=q$, while its second
derivative is $1/[u(1-u)]\geq4$ on $(0,1)$. Integrating twice gives
$d(p\|q)\geq 2(p-q)^2$, extending to $p=1$ by continuity. Substitution of
$p-q=\frac12\|\sigma-\rho\|_1$ proves \eqref{eq:cutoff-pinsker}.

\begingroup\raggedright
\bibliographystyle{plain}
\bibliography{refs-R6}
\endgroup
\end{document}